\ifdefined\pdfminorversion\pdfminorversion=7\fi
\PassOptionsToPackage{unicode}{hyperref}
\PassOptionsToPackage{hyphens}{url}
\PassOptionsToPackage{dvipsnames,svgnames,x11names}{xcolor}
\documentclass[
  11pt,
]{article}
\usepackage{xcolor}
\usepackage[margin=1in]{geometry}
\usepackage{amsmath,amssymb}
\usepackage{iftex}
\ifPDFTeX
  \usepackage[T1]{fontenc}
  \usepackage[utf8]{inputenc}
  \usepackage{textcomp} 
\else 
  \usepackage{unicode-math} 
  \defaultfontfeatures{Scale=MatchLowercase}
  \defaultfontfeatures[\rmfamily]{Ligatures=TeX,Scale=1}
\fi
\usepackage{lmodern}
\ifPDFTeX\else
\fi
\IfFileExists{upquote.sty}{\usepackage{upquote}}{}
\IfFileExists{microtype.sty}{
  \usepackage[]{microtype}
  \UseMicrotypeSet[protrusion]{basicmath} 
}{}
\usepackage{setspace}
\makeatletter
\@ifundefined{KOMAClassName}{
  \IfFileExists{parskip.sty}{%
    \usepackage{parskip}
  }{
    \setlength{\parindent}{0pt}
    \setlength{\parskip}{6pt plus 2pt minus 1pt}}
}{
  \KOMAoptions{parskip=half}}
\makeatother
\usepackage{longtable,booktabs,array}
\usepackage{caption}
\usepackage{calc} 
\usepackage{etoolbox}
\makeatletter
\patchcmd\longtable{\par}{\if@noskipsec\mbox{}\fi\par}{}{}
\makeatother
\usepackage{graphicx}
\makeatletter
\newsavebox\pandoc@box
\newcommand*\pandocbounded[1]{
  \sbox\pandoc@box{#1}%
  \Gscale@div\@tempa{\textheight}{\dimexpr\ht\pandoc@box+\dp\pandoc@box\relax}%
  \Gscale@div\@tempb{\linewidth}{\wd\pandoc@box}%
  \ifdim\@tempb\p@<\@tempa\p@\let\@tempa\@tempb\fi
  \ifdim\@tempa\p@<\p@\scalebox{\@tempa}{\usebox\pandoc@box}%
  \else\usebox{\pandoc@box}%
  \fi%
}
\def\fps@figure{htbp}
\makeatother
\providecommand{\tightlist}{%
  \setlength{\itemsep}{0pt}\setlength{\parskip}{0pt}}
\usepackage{newunicodechar}
\newunicodechar{−}{\ensuremath{-}}
\newunicodechar{≥}{\ensuremath{\geq}}
\newunicodechar{≤}{\ensuremath{\leq}}
\newunicodechar{Δ}{\ensuremath{\Delta}}
\newunicodechar{ω}{\ensuremath{\omega}}
\newunicodechar{ν}{\ensuremath{\nu}}
\newunicodechar{ρ}{\ensuremath{\rho}}
\newunicodechar{Φ}{\ensuremath{\Phi}}
\newunicodechar{σ}{\ensuremath{\sigma}}
\newunicodechar{χ}{\ensuremath{\chi}}
\newunicodechar{τ}{\ensuremath{\tau}}
\newunicodechar{λ}{\ensuremath{\lambda}}
\newunicodechar{≈}{\ensuremath{\approx}}
\newunicodechar{²}{\ensuremath{^{2}}}
\usepackage{xurl}
\usepackage{afterpage}
\usepackage{pdflscape}
\usepackage{float}
\usepackage{indentfirst}

\newcommand\floattext[1]{#1\setlength{\parskip}{0.5\baselineskip plus 2pt}}
\makeatletter
\newcount\widetablespending
\newsavebox\widetablebox
\newif\if@floatswaiting
\newcommand\iffloatswaiting{\@floatswaitingfalse
  \ifx\@toplist\@empty\else\@floatswaitingtrue\fi
  \ifx\@botlist\@empty\else\@floatswaitingtrue\fi
  \ifx\@deferlist\@empty\else\@floatswaitingtrue\fi
  \if@floatswaiting\expandafter\@firstoftwo\else\expandafter\@secondoftwo\fi}
\newcommand\widetable[2]{\global\advance\widetablespending 1
  \afterpage{\iffloatswaiting{\afterpage{\widetable@page{#1}{#2}}}{\widetable@page{#1}{#2}}}}
\newcommand\widetable@page[2]{\begin{landscape}\setstretch{1}%
  \sbox\widetablebox{\begin{minipage}{\linewidth}\floattext{#1}#2\end{minipage}}%
  \ifdim\dimexpr\ht\widetablebox+\dp\widetablebox\relax>\textheight
    \typeout{widetable: scaled from \the\dimexpr\ht\widetablebox+\dp\widetablebox\relax\space
      to \the\dimexpr0.99\textheight\relax}%
    \noindent\makebox[\linewidth]{\resizebox*{!}{0.99\textheight}{\usebox\widetablebox}}%
  \else\noindent\usebox\widetablebox\fi
  \end{landscape}\global\advance\widetablespending -1\relax}
\newcommand\portraittable[2]{\ifnum\widetablespending>0 \expandafter\@firstoftwo\else\expandafter\@secondoftwo\fi
  {\afterpage{\portraittable{#1}{#2}}}{\begin{table}[!htbp]\floattext{#1}#2\end{table}}}
\newcommand\figurefloat[1]{\ifnum\widetablespending>0 \expandafter\@firstoftwo\else\expandafter\@secondoftwo\fi
  {\afterpage{\figurefloat{#1}}}{\begin{figure}[!htbp]\floattext{\small}#1\end{figure}}}
\newcommand\widetablehere[2]{\global\advance\widetablespending 1 \widetable@page{#1}{#2}}
\newcommand\portraittablehere[2]{\begin{table}[H]\floattext{#1}#2\end{table}}
\makeatother
\usepackage{bookmark}
\IfFileExists{xurl.sty}{\usepackage{xurl}}{} 
\makeatletter
\@ifundefined{xmpquote}{}{}
\makeatother
\hypersetup{
  pdftitle={Simulated Students{,} Real Standards: Evaluating Survey Responses Generated by 23 Large Language Models},
  pdfauthor={Ze Wang},
  colorlinks=true,
  linkcolor={Maroon},
  filecolor={Maroon},
  citecolor={Blue},
  urlcolor={Blue},
  pdfcreator={LaTeX via pandoc}}

\title{Simulated Students, Real Standards: Evaluating Survey Responses
Generated by 23 Large Language Models}
\author{Ze Wang \\ Ashburn, Virginia, USA \\ ORCID:
\url{https://orcid.org/0000-0002-5979-5544} \\ Email:
\href{mailto:zewang@gmail.com}{\nolinkurl{zewang@gmail.com}}}
\date{}

\begin{document}
\maketitle
\begin{abstract}
Large language models (LLMs) are increasingly proposed as simulated
respondents for piloting and evaluating psychological and educational
measures, and their outputs are commonly assessed with psychometric
procedures developed for human samples. We examined standard diagnostic
procedures by comparing the responses of 82,800 simulated students to
the 24-item Classroom Engagement Inventory, generated by 23 LLMs (3,600
per LLM), with those of 3,550 real students in Grades 4--12. Under
ordinal weighted least squares (WLSMV), the responses of 19 LLMs yielded
unconstrained Heywood cases after sparse categories were collapsed, yet
13 LLMs met change-in-fit criteria for scalar invariance with real
students; under robust maximum likelihood (MLR), none did, and Savalei's
robust categorical fit indices were undefined for 19 LLMs. A
cluster-grouped classifier distinguished every LLM's responses from real
students' almost perfectly (area under the curve = .989 to 1.000), and
it distinguished every LLM's responses from uniform random responses
almost perfectly (.997 to 1.000). In generalizability analyses, the
generating LLM accounted for 27\% of standardized item-score variance,
more than three times the student-profile share, and 20 replicates from
one LLM yielded generalizability and dependability coefficients of .66
and .21 for profile means, which index precision around the average of
the LLMs, not accuracy. In matrix permutation regressions, item-text
similarity added little to real item correlations in predicting
simulated ones; with items permuted within their factors, the increments
were small, and one of 13 remained statistically significant after
correction for multiple tests. Concordance among six fidelity criteria,
anchored between a real-sample ceiling and null floors, was only
moderate (Kendall's \emph{W} = .41). We propose five standards for
evaluating simulated survey data.

\end{abstract}

\setstretch{1.1}
\section{Introduction}\label{introduction}

Large language models (LLMs) and other generative artificial
intelligence (AI) tools have entered multiple stages of educational and
psychological measurement, including automatic item generation,
automated scoring, and Monte Carlo simulation (Gorgun \& Bulut, 2025;
Hao et al., 2024; Jiao et al., 2026; Suk et al., 2026; Xue et al.,
2025). One increasingly common application is the simulated respondent:
an LLM conditioned on a demographic or contextual profile generates
responses to test or survey items so that instruments can be piloted,
refined, or evaluated before or alongside human field testing (Liu et
al., 2025; Lu \& Wang, 2024; Säuberli et al., 2025; H. Wang, 2025; Z.
Yuan et al., 2026). Recent empirical evidence, however, raises concerns
about the distributional properties of LLM-generated item responses.
Comparing machine learning, text-embedding, and LLM approaches to
simulating responses on a social-emotional assessment, Johnson et
al.~(2026) found that synthetic responses approximated surface-level
response distributions but showed shifted scale use and reduced
person-level variability, particularly when generated by LLMs.
Similarly, sociological and computational evaluations of LLM survey
responses report systematically narrower response distributions,
sensitivity to response-option framing, and departures from human
response biases (Boelaert et al., 2025; Tjuatja et al., 2024).

If simulated item responses are to inform instrument development or
psychometric modeling, the diagnostic procedures used to evaluate their
fidelity must themselves remain valid under simulated data-generating
processes. Existing psychometric evaluations of LLM-generated
questionnaires rely largely on confirmatory factor analysis (CFA),
global goodness-of-fit indices, and internal consistency estimates
(Vogelsmeier et al., 2025; H. Wang, 2025), all of which were derived for
independent samples of human respondents. Four methodological problems
arise when these diagnostics are applied to simulated item responses.

First, simulated responses frequently exhibit sparse or empty response
categories alongside compressed variance and near-degenerate covariance
structures. Under limited-information ordinal estimation such as mean-
and variance-adjusted weighted least squares (WLSMV), empty or sparse
categories require category collapsing (DiStefano et al., 2021),
polychoric correlations can approach ±1, and unconstrained estimation
can produce improper solutions (Heywood cases) with negative residual
variances or standardized loadings exceeding unity (F. Chen et al.,
2001). At the same time, methodological studies show that, for the same
misspecification, fit indices computed from diagonally weighted
estimation of ordered categorical data indicate better fit than their
normal-theory counterparts, so that misfit can go undetected under
conventional cutoffs for the comparative fit index (CFI) and root mean
square error of approximation (RMSEA; Savalei, 2021; Xia \& Yang, 2019);
that fit-index values depend on measurement quality (McNeish et al.,
2018); and that changes in these indices perform poorly as invariance
criteria under WLSMV when the factor model is misspecified (Sass et al.,
2014). When polychoric correlation matrices approach singularity,
conventional change-in-fit benchmarks (F. F. Chen, 2007; Rutkowski \&
Svetina, 2017) for multiple-group measurement invariance (Meredith,
1993; Svetina et al., 2020) may not detect large parameter discrepancies
between simulated and human data.

Second, simulated respondents violate the independence assumptions
embedded in classical sampling theory and single-level latent variable
models. Generating 20 completions of a single prompt from a single LLM
produces 20 draws from one conditional token distribution rather than 20
independent examinees; treating those replicates as independent
respondents constitutes pseudoreplication (Hurlbert, 1984; Z. Wang,
2026). Furthermore, just as LLMs used as raters in automated essay
scoring differ in accuracy, consistency, and severity (Jiao et al.,
2026), the generating LLM can be treated as a random facet in respondent
simulation. Generalizability theory (Brennan, 2001) provides a formal
framework for decomposing item-score variance across LLMs, student
profiles, items, and replicates, and for evaluating candidate sampling
designs with two coefficients: the generalizability coefficient
(\(E\rho^2\); hereafter, the G coefficient), which applies to relative
decisions such as rank-order comparisons of profiles, and the
dependability coefficient (\(\Phi\); hereafter, the D coefficient),
which applies to absolute decisions about score levels.

Third, the covariance structure of simulated survey responses may stem
from lexical and semantic overlap among item texts rather than from a
human-like latent trait structure. Even in human survey samples,
semantic similarity between item texts predicts empirical inter-item and
inter-scale correlations (Arnulf et al., 2014; Hommel \& Arslan, 2025;
Wulff \& Mata, 2025) and other psychometric properties such as item
discrimination (Kilmen \& Bulut, 2025). Because LLMs generate responses
directly by conditioning on item text, wording overlap may inflate
correlations across distinct latent factors or alter the empirical
gradient among opposite-keyed items beyond what human covariance
predicts. Separating construct covariation from semantic overlap among
item texts requires matrix-level inference that accounts for the dyadic
non-independence of item pairs (Dekker et al., 2007; Hubert \& Schultz,
1976; Mantel, 1967).

Fourth, judging how close simulated data are to human criterion data
requires explicit reference points. Authors of recent position papers
have framed the evaluation of generative AI systems as a social science
measurement challenge requiring construct-aligned benchmarks and formal
psychometrics (Pellert et al., 2024; Wallach et al., 2025; Zhuang et
al., 2025), and authors of empirical critiques have questioned the
construct validity of administering human psychological scales to LLMs
(Meyer et al., 2026; Sühr et al., 2023; Zierahn et al., 2026). When a
validated human criterion sample is available, each distributional or
structural discrepancy can be judged against two reference points: a
sampling ceiling (the discrepancy expected between independent human
samples) and a null floor (the discrepancy produced by an uninformative
generator). These reference points carry over to fidelity criteria the
practice of judging AI outputs against a human anchor sample and against
non-AI baselines (Z. Wang, 2026). Yet because fidelity is
multidimensional, relying on a single metric or an ad hoc aggregate
exposes comparisons of LLMs to substantial analytic flexibility
(Cummins, 2026). How consistently distinct fidelity criteria rank LLMs,
and how strongly these rankings shift across aggregation rules, has not
been systematically investigated.

\subsection{The Present Study}\label{the-present-study}

To investigate these four methodological problems, we compared the
responses of 82,800 simulated students to the 24-item Classroom
Engagement Inventory (CEI; Z. Wang et al., 2014), generated by 23 LLMs
released between 2024 and 2026, with those of 3,550 real students in
Grades 4--12 from the instrument's validation study. Because the study
involves both language models and statistical models, we write
\emph{LLM} for the language models that generated responses and reserve
\emph{model} for statistical models, such as factor models, invariance
models, and random-effects models. Four research questions guided the
evaluation:

RQ1. Factor structure and measurement comparability: What results do
single-group CFA, reliability, two-level covariance decomposition, tests
of measurement invariance between real and simulated students, and a
classifier two-sample test yield for 23 LLMs relative to real students
under ordinal (WLSMV) and continuous (MLR) estimation?

RQ2. Variance structure and generalizability: How does standardized
item-score variance partition across LLMs, student profiles, items, and
replicates compared with real students nested in classrooms, and what
combinations of LLMs and replicates yield dependable profile means for
relative decisions (G coefficient) and absolute decisions (D
coefficient)?

RQ3. Semantic similarity and item covariance: Beyond empirical item
correlations among real students, how strongly do text-based semantic
similarity measures predict simulated item correlations across
same-factor, cross-factor same-key, and opposite-key item pairs?

RQ4. Multidimensional fidelity profiles and item-level discrepancies: To
what extent do six benchmark-anchored fidelity criteria yield concordant
rankings of the LLMs' closeness to real students, how sensitive are
these rankings to aggregation rules, and which items depart most from
real students' responses?

\section{Method}\label{method}

\subsection{Criterion Sample of Real
Students}\label{criterion-sample-of-real-students}

The human criterion data came from Study~2 of the CEI validation study
(Z. Wang et al., 2014). In spring 2011, 3,560 students in Grades 4--12
across 207 classrooms in 18 school buildings of one Missouri public
school district completed the CEI. The analytic sample comprised the
3,550 students who answered at least one CEI item, including 2,872 with
complete item data. District administrative records linked gender and
free or reduced-price lunch (FRL) eligibility for 2,524 of the 3,560
students, 2,520 of whom answered at least one item (2,518 in Grades
4--9, one in Grade 10, and one with missing grade). Students reported
engagement for a specific class: 2,764 rated one of four core academic
subjects (978 language arts, 650 mathematics, 578 science, and 558
social studies), and 786 rated another subject. The original data
collection received institutional review board approval (Z. Wang et al.,
2014), and the present secondary analysis used de-identified records.

\subsection{Instrument}\label{instrument}

The CEI's measurement model, a five-factor CFA model labeled Model~7 in
Z. Wang et al.~(2014) and called the five-factor model hereafter,
specifies five correlated latent factors measured by 24 items that share
a common stem referring to the class being rated (Table~4 of Z. Wang et
al., 2014, gives the wording of the items): Affective Engagement (AE;
five items), Behavioral Engagement--Compliance (BC; three items),
Behavioral Engagement--Effortful Class Participation (BP; five items),
Cognitive Engagement (CE; eight items), and Disengagement (DE; three
items keyed in the opposite direction to the four engagement factors).
Consistent with the published CEI form, the first 16 items (intermixing
AE, BC, BP, and DE) use a 5-point frequency scale with every point
labeled, from 1 (\emph{never}) to 5 (\emph{each day of class}), followed
by the eight CE items on a 7-point truth scale labeled only at its ends,
1 (\emph{not at all true}) and 7 (\emph{very true}), yielding 136
response categories across the 24 items (\(16 \times 5 + 8 \times 7\)).
Items were analyzed on their observed coding without reverse scoring so
that the empirical polarity of DE items could be directly evaluated; DE
items were reverse-scored only when a common directional orientation was
required (polarity-adjusted factor-correlation summaries and
variance-component decompositions).

\subsection{Simulated Respondent
Sample}\label{simulated-respondent-sample}

Twenty-three LLMs from 14 developers in the United States, China, and
France, released between July 2024 and December 2026, generated the
simulated datasets: 17 open-weight LLMs spanning 8 billion to 1,024
billion parameters and six closed-weight LLMs (Tables~S2.1 and S2.2 of
the Supplemental Material list the LLMs, their generation settings, and
their hosting providers). Each LLM generated 3,600 sets of CEI responses
under a fully crossed \(9 \times 2 \times 2 \times 5\) factorial persona
design crossing grade (4 through 12), gender (girl or boy), lunch
eligibility (qualifies or does not qualify for free or reduced-price
lunch), and class subject (mathematics, language arts, science, social
studies, or arts or music), yielding 180 distinct student profiles with
20 replicates per profile, each from a separate request (82,800
simulated students in total).

Each prompt presented the published description of the 2011 students,
the administration procedure as Z. Wang et al.~(2014) reported it for
their Study~1 (conducted in spring 2010 in the same district and 18
buildings), the standardized student instructions, the 24 retained CEI
items in the published two-part format (16 frequency items followed by
eight truth-rating items; in 2011, real students completed these items
embedded within a longer survey), and, last, the target student profile,
placed after the items so that the long common part of the prompt could
be cached (the prompt for one profile, with labels in place of the CEI
texts, is in Supplemental Material~S1). The prompt asked for integer
responses within each item's valid response range, returned as a JSON
object constrained by a schema of the 24 answers (for Llama 3.1 8B, a
JSON object without schema enforcement). Completions that were not a
valid set of 24 integer responses were regenerated.

Sampling temperature was set to 1.0 for 20 LLMs; the interfaces of three
closed-weight LLMs (Claude Haiku 4.5, Claude Haiku 5.5, and GPT-6 Luna)
did not accept a temperature setting, so these LLMs were sampled under
default settings. For the 21 LLMs whose interfaces accept a random seed,
each simulated student had its own fixed seed, derived from its profile
and replicate number: the 20 replicates of a profile had 20 different
seeds, each simulated student had the same seed in every LLM, and a
regenerated completion had a new seed. Replicates of a profile therefore
differed through sampling rather than only through nondeterminism of the
serving infrastructure; the interfaces of Claude Haiku 4.5 and Claude
Haiku 5.5 accept no seed, so their replicates were sampled without one.
The generation of intermediate text before the answer (the vendors'
chain-of-thought or ``reasoning'' modes) was disabled where supported or
set to the minimum available setting. Five open-weight LLMs
(DeepSeek-V3, gpt-oss-120b, Gemma 4 31B, GLM-5.3 Flash, and Inkling 2
Mini) were served at 4-bit floating-point precision by their providers.

\subsection{Analytic Strategy}\label{analytic-strategy}

Real and simulated datasets were analyzed with identical specifications.
Marginal item means and category distributions were weighted so that
each LLM's simulated students matched the real students' joint
distribution of grade and subject and their proportions of girls and of
students eligible for FRL (gender and lunch eligibility were matched as
separate proportions because real students' records include them almost
only in Grades 4--9). The weight of simulated student \(n\), with grade
\(g\), subject \(s\), gender \(x\), and lunch status \(f\), was

\[w_n = K\,\pi_{gs}\,\pi_x\,\pi_f,\]

where \(\pi_{gs}\) is the proportion of real students in grade \(g\) and
subject \(s\) among the 3,548 with a recorded grade (real students
rating a class outside the four core subjects were matched to the arts
or music profile), \(\pi_x\) and \(\pi_f\) are the proportions of the
student's gender and lunch status among the 2,520 real students whose
records include them (51.7\% girls and 57.5\% FRL-eligible), and
\(K = 180\) is the number of profiles, so that the weights average 1 in
the balanced design. The weighted mean of item \(i\) is thus a weighted
average of profile means,

\[\bar{x}^{\text{sim}}_i = \frac{\sum_n w_n\,x_{ni}}{\sum_n w_n} = \sum_{g,s,x,f} \pi_{gs}\,\pi_x\,\pi_f\,\bar{x}_{i,gsxf},\]

where \(\bar{x}_{i,gsxf}\) is the mean of item \(i\) across the 20
replicates of a profile; the weighted category distributions use the
same weights, and real students are unweighted. Covariance structures,
factor models, invariance tests, unadjusted subgroup Cohen's \(d\)
comparisons, and variance-component decompositions used the unweighted
balanced factorial design. As a sensitivity check, the invariance tests
and the classifier were repeated with the simulated students weighted to
the real composition, which differs from the balanced design mainly in
its smaller share of high school students and larger share of middle
school students (real: 26.5\% elementary, 41.5\% middle, and 32.0\% high
school; simulated: 22.2\%, 33.3\%, and 44.4\%).

Because the 20 replicates of a profile are draws from one prompt rather
than independent respondents, the standard errors and test statistics of
all factor models (single-group and multiple-group), the standard errors
of classifier AUCs, cross-validation folds, and bootstrap resamples
accounted for clustering within student profiles for simulated students
(180 clusters) and within classrooms for real students (207 clusters);
clustering changes standard errors and test statistics but not parameter
estimates. Only the refits of the published analyses kept the
unclustered specification of Z. Wang et al.~(2014). Results are reported
for all 23 LLMs without selective exclusion, and every boundary
constraint and category collapse is documented. All analyses were
conducted in R (Version 4.6.0; R Core Team, 2026) using \texttt{lavaan}
(Version 0.7.3; Rosseel, 2012, 2026), \texttt{semTools} (Version 0.5.8;
Jorgensen et al., 2026), \texttt{lme4} (Version 2.0.1; Bates et al.,
2015), \texttt{ranger} (Version 0.18.0; Wright \& Ziegler, 2017), and
\texttt{MplusAutomation} (Version 1.3; Hallquist \& Wiley, 2018) for
verification against the original Mplus output.

\subsubsection{Factor Structure and Measurement Comparability
(RQ1)}\label{factor-structure-and-measurement-comparability-rq1}

To verify the software before comparing datasets, the five-factor model
was first refit to the real student sample under the exact specification
of Z. Wang et al.~(2014; Mplus 6.11, reverse-scored DE items, delta
parameterization, pairwise-present WLSMV, and Mplus-compatible test
statistics), and all parameter estimates, standard errors, and fit
statistics were verified against the archived Mplus output parsed with
\texttt{MplusAutomation} (Hallquist \& Wiley, 2018). The four published
invariance tests of Z. Wang et al.~(2014) across school levels, core
subjects, gender, and lunch status were refit in the same way to verify
the specification of the invariance models.

The five-factor model was then estimated separately for real students
and for the responses of each of the 23 LLMs under two estimators. The
first was ordered-categorical WLSMV (delta parameterization,
pairwise-present deletion for real missingness), as in Z. Wang et
al.~(2014) but with cluster-robust standard errors and scaled test
statistics. The second was continuous maximum likelihood with
cluster-robust standard errors and Yuan--Bentler scaled test statistics
(K.-H. Yuan \& Bentler, 2000; MLR; full-information ML for real
missingness), which avoids category collapsing. For WLSMV, both standard
scaled fit indices (CFI, Tucker--Lewis index {[}TLI{]}, and RMSEA) and
Savalei's (2021) robust categorical fit indices (computed from the
sample polychoric covariance structure) were extracted; for MLR, robust
CFI and TLI (Brosseau-Liard \& Savalei, 2014) and robust RMSEA
(Brosseau-Liard et al., 2012) were reported alongside the standardized
root mean square residual (SRMR).

Whenever unconstrained estimation produced an improper solution (Heywood
case: negative residual variance or standardized loading exceeding 1),
the diagnostic status was recorded and the model was re-estimated under
explicit boundary constraints (\texttt{bounds\ =\ "standard"} in
\texttt{lavaan} for delta-parameterization WLSMV, bounding standardized
loadings and latent correlations within \([-1, 1]\);
\texttt{bounds\ =\ "pos.var"} for continuous indicators, or a small
diagonal ridge for the singular covariance matrix of Claude Haiku 4.5
under MLR; F. Chen et al., 2001). The number of polychoric item pairs
reaching \(|r| \ge .99\) was tabulated for every dataset as an indicator
of near-degeneracy.

Discriminant validity was evaluated by comparing the five-factor model
with a one-factor model and with the second-order model of Z. Wang et
al.~(2014). The comparisons used differences in CFI and chi-square
difference tests computed from the constraints that distinguish the
nested models (Satorra, 2000), in the mean- and variance-adjusted form,
which under WLSMV is the test Mplus computes as DIFFTEST. We used this
test rather than the simpler scaled difference computed from the two
models' scaling factors (Satorra \& Bentler, 2001), because the
cluster-robust version of the simpler difference can be negative or
undefined.

To separate cluster-level from individual-level covariance, two-level
decompositions partitioned total covariance into pooled within-cluster
and between-cluster components (classrooms for real students; profiles
for simulated students; B. O. Muthén, 1994). These decompositions
yielded item intraclass correlations (ICCs) and the maximum likelihood
(ML) fit of the five-factor model to the pooled within-cluster
covariance matrix.

Measurement comparability between real and simulated students was
examined separately for each LLM through three complementary procedures.
The first two were real-versus-simulated invariance tests by
multiple-group CFA, in which the two groups were the real students and
one LLM's simulated students, not demographic groups of students such as
those compared in Z. Wang et al.~(2014). Each test fits nested
invariance models that add constraints in sequence, each model keeping
all constraints of the one before it: the configural model specifies the
same five-factor pattern in both groups with all parameters free, the
metric model adds equal loadings, and the scalar model adds equal
intercepts (thresholds for ordered indicators) to the equal loadings;
each model is compared with the one before it.

First, under MLR, the configural, metric, and scalar models were
compared in turn against F. F. Chen's (2007) change-in-fit criteria,
which require both \(\Delta\text{CFI} \ge -.010\) and
\(\Delta\text{RMSEA} \le .015\) at each step. Item AE4 was omitted for
Claude Haiku 4.5, whose AE4 responses duplicated its AE3 responses.

Second, under WLSMV, the invariance models replicated the specification
of Z. Wang et al.~(2014). The configural model was compared directly
with a single model constraining loadings and thresholds together,
because item response probability curves depend jointly on both
parameter sets (L. K. Muthén \& Muthén, 2012, p.~485), rather than
constraining thresholds before loadings (Svetina et al., 2020); scale
factors and factor means were freely estimated in the simulated group.
This single constrained model thus combines the metric and scalar steps.
Because collapsing sparse categories improves WLSMV estimation
(DiStefano et al., 2021), adjacent categories with fewer than 10
observations in either group were iteratively collapsed in both groups
before WLSMV invariance estimation. For each LLM, we recorded the number
of collapsed items, the retained categories, the near-one polychoric
correlations, and whether the unconstrained configural solution was
proper. Invariance was judged using both F. F. Chen's (2007)
change-in-fit criteria and the adjusted WLSMV chi-square difference test
(DIFFTEST; Asparouhov \& Muthén, 2006).

Because unconstrained configural solutions of near-degenerate polychoric
matrices can be improper, the WLSMV comparison was repeated with bounded
estimates in both models. The configural model was bounded with standard
bounds in delta parameterization, and the constrained model was
estimated in theta parameterization, with any negative residual variance
fixed at 0; because the constrained model does not bound the latent
correlations, their largest values were recorded. Each residual variance
fixed at 0 adds a degree of freedom to the constrained model and makes
the item a perfect indicator of its factor in the simulated group (a
standardized loading of 1). This refit therefore checks whether the
decisions depend on out-of-bounds estimates; it does not provide an
admissible model of the simulated responses.

Third, in a classifier two-sample test (C2ST; Lopez-Paz \& Oquab, 2017),
500-tree random forests (\texttt{ranger}) were trained to distinguish
real from simulated response vectors across the 24 items. Fivefold
cross-validation assigned intact clusters (classrooms and profiles) to
folds, separately for real and simulated students, so that each fold
held about a fifth of each. Classification performance was summarized by
the out-of-fold area under the receiver operating characteristic curve
(AUC), with 95\% confidence intervals from DeLong's variance estimator
extended to clustered data, which treats classrooms and profiles as the
independent units (DeLong et al., 1988; Obuchowski, 1997), and by mean
permutation item importance. An AUC of .50 indicates that the classifier
cannot tell the two samples apart, as expected when the simulated
responses follow the joint distribution of the real ones, and an AUC of
1 indicates that every simulated response vector can be told from every
real one. To calibrate AUC magnitude, the same cluster-grouped
cross-validation procedure was applied to three reference samples: (a)
random halves of the real classrooms (10 random splits, each half
separated from the other), (b) independent draws from the real students'
marginal category distributions, and (c) uniform random integer
responses (each item's response categories drawn with equal
probability); (b) and (c) were each separated from the real students.
The same procedure also separated each LLM's simulated students from the
uniform random responses of (c).

\subsubsection{Variance Components and Generalizability Design Studies
(RQ2)}\label{variance-components-and-generalizability-design-studies-rq2}

\paragraph{Variance Components}\label{variance-components}

Item responses were standardized relative to real students (item mean 0
and \emph{SD} 1, with DE items reverse-scored so all items shared
positive engagement polarity). All variance components were estimated by
restricted maximum likelihood (REML). For the balanced simulated
designs, the REML likelihood depends on the data only through the sums
of squares of the design's effects (Searle et al., 1992), so the REML
estimates were obtained by maximizing that likelihood over nonnegative
variance components; for the unbalanced real-student designs, they were
obtained with \texttt{lme4}.

For the pooled simulated data (23 LLMs × 180 profiles × 24 items × 20
replicates; 1,987,200 item responses), a generalizability study (G
study; Brennan, 2001) estimated variance components for the mixed
crossed-and-nested design \(L \times C \times I\) with replicates \(R\)
nested within \(L \times C\). Its components were LLM (\(L\)), student
profile (\(C\)), item (\(I\)), the two-way interactions (\(LC\), \(LI\),
\(CI\)), the three-way interaction (\(LCI\)), replicate within LLM and
profile (\(R:LC\)), and the residual (\(RI:LC, e\)). Within each
individual LLM, the corresponding design has five components: \(C\),
\(I\), \(CI\), \(R:C\), and \(RI:C, e\).

For real students, a crossed random-effects model partitioned
standardized item variance into classroom, student-within-classroom,
classroom × item, item (zero by standardization), and residual
components, estimated with the BOBYQA optimizer in \texttt{lme4} (the
default optimizer converged to a considerably worse local solution for
this large crossed design). Because a classroom fixes a teacher, grade,
and subject but mixes students of both genders and lunch statuses, a
second decomposition grouped the real students of Grades 4--9 by the
simulated profiles (grade × gender × lunch status × subject), alone and
crossed with classrooms.

Within-profile dispersion was summarized as the geometric mean across
the 24 items of the ratio of simulated to real pooled within-profile
\emph{SD}s (within Grades 4--9 cells having complete real demographic
records). To assess scaling and release-era trends, Spearman rank
correlations (\(\rho\)) related each LLM's profile-component \emph{SD}
and replicate-component \emph{SD} to release date (\(N = 23\)) and log
parameter count among open-weight LLMs (\(n = 17\)).

\paragraph{Decision Studies of Profile
Means}\label{decision-studies-of-profile-means}

Decision studies (D studies; Brennan, 2001) evaluated how precisely
profile means can be estimated under different numbers of LLMs (\(n_L\))
and replicates (\(n_R\)). The profiles were the objects of measurement.
They were not treated as a sampled facet, because the 180 profiles are
the complete crossing of the four persona attributes rather than a
sample from a larger set of profiles. The 24 CEI items were treated as a
fixed facet (\(n_I = 24\)), because the decisions concern this
instrument, and LLMs and replicates were random facets. The
universe-score variance (\(\sigma^2_\tau\)), the relative error variance
(\(\sigma^2_\delta\)), the absolute error variance
(\(\sigma^2_\Delta\)), and the G and D coefficients of profile means
were

\[\sigma^2_\tau = \sigma^2_C + \frac{\sigma^2_{CI}}{n_I}, \qquad \sigma^2_\delta = \frac{\sigma^2_{LC}}{n_L} + \frac{\sigma^2_{LCI}}{n_L n_I} + \frac{\sigma^2_{R:LC}}{n_L n_R} + \frac{\sigma^2_{RI:LC,e}}{n_L n_R n_I},\]

\[\sigma^2_\Delta = \frac{\sigma^2_L}{n_L} + \frac{\sigma^2_{LI}}{n_L n_I} + \sigma^2_\delta, \qquad E\rho^2 = \frac{\sigma^2_\tau}{\sigma^2_\tau + \sigma^2_\delta}, \qquad \Phi = \frac{\sigma^2_\tau}{\sigma^2_\tau + \sigma^2_\Delta}.\]

The G coefficient (\(E\rho^2\)) applies to relative decisions (the rank
order of profiles), and the D coefficient (\(\Phi\)) applies to absolute
decisions (score levels), because it also counts the LLMs' level offsets
(\(\sigma^2_L\) and \(\sigma^2_{LI}\)) as error.

Within a single LLM, treated as fixed, the only random facet is the
replicate, nested within profiles, so that
\(\sigma^2_\delta = \sigma^2_{R:C}/n_R + \sigma^2_{RI:C,e}/(n_R n_I)\)
and, with the items fixed, \(\sigma^2_\Delta = \sigma^2_\delta\); the D
coefficient therefore equals the G coefficient. For each LLM, we
computed the number of replicates per profile required for the G
coefficient of its own profile means to reach .80. As a benchmark, the
same number was computed for real students per demographic cell, from a
random-effects model of the real students' composite scores (the mean of
the 24 standardized items) with students nested in the cells of grade ×
gender × lunch status × subject (Grades 4--9).

\paragraph{Decision Studies for Shorter Scales and
Subscales}\label{decision-studies-for-shorter-scales-and-subscales}

A separate set of D studies addressed a different purpose: shortening
the scale or using its subscales, as instrument piloting often concerns
single items or short subscales. First, the D studies of profile means
were repeated for 1, 3, 5, and 8 items, treating the items either as
fixed (the given items of a scale, with the variance components averaged
over the 24 items) or as random (a sample from a domain of items). For
random items, \(\sigma^2_{CI}/n_I\) counts as error for both
coefficients and \(\sigma^2_I/n_I\) for the D coefficient. Second,
because the pooled design mixes the five dimensions and their two
response scales, its \(\sigma^2_I\) and \(\sigma^2_{CI}\) combine
differences among the items of a dimension with differences between
dimensions and response formats. The G and D studies were therefore
repeated on the items of each dimension alone, which gives the variance
components of a multivariate G study with the five dimensions as fixed
levels (Brennan, 2001), without the covariance components between
dimensions; the D studies then gave the coefficients of each subscale
(its items fixed) and of a single item drawn from the dimension.

\subsubsection{Semantic Similarity and Item Covariance
(RQ3)}\label{semantic-similarity-and-item-covariance-rq3}

The outcome of the semantic analyses was the set of 276 correlations
among the 24 items (\(\binom{24}{2} = 276\) item pairs), computed
separately for the real students and for each LLM's simulated students.
The item pairs fall into three mutually exclusive types: same-factor
pairs (\(k = 54\)), cross-factor pairs of items keyed in the same
direction (\(k = 159\)), and opposite-key pairs of an engagement and a
disengagement item (\(k = 63\)).

\paragraph{Semantic Predictors}\label{semantic-predictors}

Each predictor assigns a semantic similarity value to every item pair,
so each is a \(24 \times 24\) matrix. Three text-based measures yielded
four predictors:

\begin{enumerate}
\def\labelenumi{\arabic{enumi}.}
\tightlist
\item
  \emph{Raw cosine}: the cosine similarity of the two items'
  Qwen3-Embedding-8B sentence embeddings.
\item
  \emph{Keyed cosine}: the raw cosine multiplied by \(-1\) for
  opposite-key pairs, so that its sign follows the scoring key.
\item
  \emph{NLI}: the probability of entailment minus the probability of
  contradiction from a DeBERTa natural language inference (NLI)
  classifier, averaged over the two orders of the items.
\item
  \emph{SurveyBot3000}: the item correlation that SurveyBot3000 (Hommel
  \& Arslan, 2025), a sentence encoder fine-tuned on survey data,
  predicts from the two item texts, sign included.
\end{enumerate}

Each predictor was computed from two versions of the item texts: the
complete text (the common stem plus the item statement) and, because the
common stem makes up a larger share of short items, the item statement
alone. The analyses thus used eight predictor matrices
(\(4 \text{ predictors} \times 2 \text{ text versions}\)). Within a
single pair type, the keyed cosine equals the raw cosine (same-factor
and cross-factor same-key pairs) or its negative (opposite-key pairs),
so it differs from the raw cosine only in analyses that combine the pair
types.

\paragraph{Regression Models}\label{regression-models}

Let \(r^{(m)}_{ij}\) denote the correlation between items \(i\) and
\(j\) among the simulated students of LLM \(m\),
\(r^{(\text{real})}_{ij}\) the same correlation among real students, and
\(x_{ij}\) the value of one semantic predictor for the pair. The
zero-order association of a predictor with the item correlations of a
dataset was the Pearson correlation of \(x_{ij}\) with \(r_{ij}\) across
the item pairs. The increment of a predictor beyond the real item
correlations was estimated from the regression

\[r^{(m)}_{ij} = \beta_0 + \beta_1 r^{(\text{real})}_{ij} + \beta_2 x_{ij} + \varepsilon_{ij},\]

and summarized by the semipartial correlation of the predictor,
\(sr_m = \operatorname{cor}\big(r^{(m)}_{ij}, e_{ij}\big)\), where
\(e_{ij}\) is the residual of \(x_{ij}\) regressed on the controls
(here, \(r^{(\text{real})}_{ij}\)), so that \(sr_m^2\) is the increment
in \(R^2\). We report semipartial correlations rather than standardized
coefficients, because a coefficient is inflated when the controls leave
the predictor little unique variance. Two further models added one
control each: the keying polarity of the pair (1 for same-key and \(-1\)
for opposite-key pairs) or whether the two items share a response scale
(both in the 5-point block or both in the 7-point block).

The analyses within pairs of factors asked whether, within a pair of
factors such as AE--CE, items with more similar wording had higher
simulated correlations than the real correlations predicted. For these
analyses, the predictor was residualized on the real item correlations
and on indicators of the pairs of factors (15 across all pairs: five
same-factor pairs of factors, six cross-factor same-key pairs, and four
opposite-key pairs), and the statistic was the mean semipartial
correlation across the 23 LLMs,
\(\overline{sr} = \frac{1}{23}\sum_{m=1}^{23} \operatorname{cor}\big(r^{(m)}_{ij}, e_{ij}\big)\).
Because the response scale is constant within a pair of factors, this
statistic also holds the response scale fixed. We also report the mean
partial correlation, which relates each increment to the variance of the
simulated correlations that the real correlations and the pairs of
factors left. Table~1\label{mention:table-1} lists the analyses, the
item pairs each used, the controls, and the tests.

\portraittable{\footnotesize}{\label{float:table-1}

\textbf{Table~1}

\emph{Analyses of Item Correlations on Semantic Predictors}

{\centering
\begin{tabular}{@{}
  >{\raggedright\arraybackslash}p{(\linewidth - 8\tabcolsep) * \real{0.2885}}
  >{\raggedright\arraybackslash}p{(\linewidth - 8\tabcolsep) * \real{0.1635}}
  >{\raggedright\arraybackslash}p{(\linewidth - 8\tabcolsep) * \real{0.2356}}
  >{\raggedright\arraybackslash}p{(\linewidth - 8\tabcolsep) * \real{0.0865}}
  >{\raggedright\arraybackslash}p{(\linewidth - 8\tabcolsep) * \real{0.2260}}@{}}
\toprule\noalign{}
\begin{minipage}[b]{\linewidth}\raggedright
Analysis
\end{minipage} & \begin{minipage}[b]{\linewidth}\raggedright
Item pairs (\emph{k})
\end{minipage} & \begin{minipage}[b]{\linewidth}\raggedright
Controls
\end{minipage} & \begin{minipage}[b]{\linewidth}\raggedright
Statistic
\end{minipage} & \begin{minipage}[b]{\linewidth}\raggedright
Permutations
\end{minipage} \\
\midrule\noalign{}
Zero-order & 276; 54, 159, 63 & None & \emph{r} & None \\
Beyond real \emph{r} & 276 & Real \emph{r} & \emph{sr} & 4,999, all
items \\
Beyond real \emph{r} and polarity & 276 & Real \emph{r}, polarity &
\emph{sr} & 4,999, all items \\
Beyond real \emph{r} and scale & 276 & Real \emph{r}, scale & \emph{sr}
& 4,999, all items \\
Beyond real \emph{r}, by pair type & 54, 159, 63 & Real \emph{r} &
\emph{sr} & None \\
Within pairs of factors & 276; 54, 159, 63 & Real \emph{r}, pairs of
factors & Mean \emph{sr} & 99,999, within factors \\
\bottomrule\noalign{}
\end{tabular}
\par}

\emph{Note.} Item pairs: 276 = all pairs; 54, 159, and 63 = same-factor,
cross-factor same-key, and opposite-key pairs, analyzed separately. The
outcome is the set of simulated item correlations of each LLM; the
zero-order association is also computed for the real students' item
correlations, and the model with polarity also for the real students,
with polarity as the only control. Controls = the variables on which the
predictor is residualized: real \emph{r} = the real students' item
correlations; polarity = 1 for same-key and \(-1\) for opposite-key
pairs; scale = whether the two items share a response scale (both
5-point or both 7-point); pairs of factors = indicators of the 15 pairs
of factors (AE--AE to DE--DE; 5, 6, and 4 within the three pair types).
\emph{r} = Pearson correlation of the predictor with the item
correlations across item pairs; \emph{sr} = semipartial correlation of
the simulated item correlations with the predictor's residual on the
controls, for each LLM; mean \emph{sr} = mean across the 23 LLMs.
Permutations: all items = double semi-partialing MRQAP permuting all 24
items, testing each LLM separately; within factors = permutations of the
items within their factors, testing the mean \emph{sr}, with Holm's
(1979) correction across the 13 tests of the predictors computed with
the stem (four across all pairs and three within each pair type, where
the keyed cosine repeats the raw cosine or its negative). Every analysis
was run for the eight predictor matrices (raw cosine, keyed cosine, NLI,
and SurveyBot3000, each computed with and without the common stem).

}

\paragraph{Permutation Tests}\label{permutation-tests}

Item pairs that share an item are not independent, so the regressions
across all 276 pairs were tested with the double semi-partialing
multiple regression quadratic assignment procedure (MRQAP; Dekker et
al., 2007; Hubert \& Schultz, 1976; Mantel, 1967). MRQAP builds the null
distribution of a coefficient by permuting the rows and columns of a
matrix together, which relabels the items while keeping the dependence
among pairs that share an item. In the double semi-partialing version,
the predictor is first residualized on the controls, and the item labels
of this residual matrix are permuted, which keeps the test valid when
the predictors are correlated (Dekker et al., 2007). For each LLM and
predictor, the two-sided \(p_{\text{QAP}}\) value compared the pivotal
\(t\) statistic of the predictor with its distribution under 4,999
random permutations of the 24 items, as \(p = (1 + b)/(1 + B)\), where
\(b\) is the number of the \(B\) permutations whose \(|t|\) was at least
the observed one. With \(B = 4{,}999\), the smallest attainable \(p\) is
.0002, and the Monte Carlo standard error of a \(p\) value near .05 is
about .003 (\(\sqrt{.05 \times .95 / 4{,}999}\)), small enough for
decisions at the .05 level for each LLM. We report the numbers of LLMs
whose semipartial correlations were statistically significant and
positive or negative.

Permuting all 24 items mixes the pair types, and the factor and key
structure alone makes some predictors resemble the real correlations.
The analyses within pairs of factors were therefore tested against
random permutations of the items within their factors, which keep every
item pair in its pair type and in its pair of factors. Such permutations
leave the mean of any pairwise quantity within each of the 15 pairs of
factors unchanged, so the permutation distribution of a statistic is
centered at zero only if those means are removed, which the
residualization on the pairs of factors does. The permutations keep this
residual orthogonal to the pairs of factors but not to the real item
correlations. Each permuted residual was therefore residualized again on
the same controls before the statistic was computed, as in double
semi-partialing (Dekker et al., 2007); otherwise, the part of the
simulated correlations that the real correlations predict would widen
the permutation distribution and make the test conservative. The 13
tests of the predictors computed with the stem were also evaluated with
Holm's (1979) correction for multiple tests, which compares the smallest
\emph{p} value with .05/13 = .0038. These tests used 99,999
permutations: at \(p = .0038\), the Monte Carlo standard error is .0002
with 99,999 permutations (5\% of the threshold) but .0009 with 4,999
(23\%). The number of distinct permutations within factors
(\(5! \times 3! \times 5! \times 8! \times 3! \approx 2.1 \times 10^{10}\))
is far larger, so the permutations were drawn at random. Because a test
with few items per factor has little power, we also report the smallest
mean semipartial correlation that would have passed Holm's threshold for
the smallest \emph{p} value.

\subsubsection{Multidimensional Fidelity Profiles and Item-Level
Discrepancies
(RQ4)}\label{multidimensional-fidelity-profiles-and-item-level-discrepancies-rq4}

Six criteria quantified distinct dimensions of distributional and
structural fidelity relative to real students. Each criterion \(j\) is a
discrepancy \(D_j\) between one LLM's simulated students and the real
students, with lower values indicating closer agreement:

\[D_{\text{marginal}} = \frac{1}{24}\sum_{i=1}^{24} \frac{\lvert \bar{x}^{\text{sim}}_i - \bar{x}^{\text{real}}_i \rvert}{s^{\text{real}}_i}, \qquad D_{\text{dispersion}} = \frac{1}{24}\sum_{i=1}^{24} \left\lvert \log \frac{s^{\text{sim}}_{w,i}}{s^{\text{real}}_{w,i}} \right\rvert,\]

\[D_{\text{correlational}} = \sqrt{\frac{1}{276}\sum_{i<j} \big(r^{\text{sim}}_{ij} - r^{\text{real}}_{ij}\big)^2}, \qquad D_{\text{structural}} = \sqrt{\frac{1}{34}\sum_{k=1}^{34} \big(\theta^{\text{sim}}_k - \theta^{\text{real}}_k\big)^2},\]

\[D_{\text{group}} = \frac{1}{35}\sum_{g=1}^{35} \big\lvert d^{\text{sim}}_g - d^{\text{real}}_g \big\rvert, \qquad D_{\text{distinguishability}} = \text{AUC}.\]

Here, \(\bar{x}_i\) is the mean of item \(i\) (weighted as defined above
for simulated students) and \(s^{\text{real}}_i\) the real students'
\emph{SD} of the item, so that \(D_{\text{marginal}}\) is the mean
absolute standardized mean difference (\(|\text{SMD}|\)); \(s_{w,i}\) is
the pooled within-profile \emph{SD} of item \(i\) in the profiles of
Grades 4--9, where real students' gender and lunch status are known;
\(r_{ij}\) is the Pearson correlation of items \(i\) and \(j\), so that
\(D_{\text{correlational}}\) is the standardized root mean square
residual (SRMR) between the two correlation matrices; \(\theta_k\) is
one of the 24 standardized loadings and 10 factor correlations of the
five-factor model from single-group ML estimation, whose point estimates
are those of the MLR solutions in RQ1; and \(d_g\) is the within-dataset
Cohen's \(d\) of one of 35 group differences on the five dimension
composites (seven comparisons: middle and high school vs.~elementary
school; language arts, science, and social studies vs.~mathematics;
girls vs.~boys; and FRL vs.~no FRL; Z. Wang et al., 2014), from observed
composite means without covariates. The gender and lunch-status
comparisons used the simulated students of Grades 4--9, the grades of
all but two of the 2,520 real students whose records include gender and
lunch status (the real comparisons used all 2,520, as in Z. Wang et al.,
2014). Table~2\label{mention:table-2} summarizes the six criteria and
their null generators.

\portraittable{\small}{\label{float:table-2}

\textbf{Table~2}

\emph{Six Fidelity Criteria: Discrepancies From Real Students and Null
Floors}

{\centering
\begin{tabular}{@{}
  >{\raggedright\arraybackslash}p{(\linewidth - 6\tabcolsep) * \real{0.2341}}
  >{\raggedright\arraybackslash}p{(\linewidth - 6\tabcolsep) * \real{0.2188}}
  >{\raggedright\arraybackslash}p{(\linewidth - 6\tabcolsep) * \real{0.3181}}
  >{\raggedright\arraybackslash}p{(\linewidth - 6\tabcolsep) * \real{0.2290}}@{}}
\toprule\noalign{}
\begin{minipage}[b]{\linewidth}\raggedright
Criterion
\end{minipage} & \begin{minipage}[b]{\linewidth}\raggedright
Discrepancy
\end{minipage} & \begin{minipage}[b]{\linewidth}\raggedright
Computed from
\end{minipage} & \begin{minipage}[b]{\linewidth}\raggedright
Null floor (generator)
\end{minipage} \\
\midrule\noalign{}
(a) Marginal & Mean \textbar SMD\textbar{} & Weighted item means &
Uniform responses \\
(b) Dispersion & Mean \textbar log \emph{SD} ratio\textbar{} &
Within-profile item \emph{SD}s & Uniform responses \\
(c) Correlational & SRMR & Item correlations & Independent draws \\
(d) Structural & RMSD & Loadings, factor correlations & Zero
parameters \\
(e) Group differences & Mean \textbar Δ\emph{d}\textbar{} & 35 Cohen's
\emph{d}s & No group differences \\
(f) Distinguishability & AUC & Response vectors & Uniform responses \\
\bottomrule\noalign{}
\end{tabular}
\par}

\emph{Note.} SMD = standardized mean difference; SRMR = standardized
root mean square residual; RMSD = root mean square difference; AUC =
area under the receiver operating characteristic curve of the classifier
two-sample test. Uniform responses = integers drawn with equal
probability from each item's response categories (1--5 for the 16
frequency items and 1--7 for the eight Cognitive Engagement items) for
3,600 respondents with the profiles of the factorial design; the floor
is the mean discrepancy across 10 such datasets (for the AUC, the
classifier test of one dataset). Independent draws = the same design
with each item drawn from the real students' category distribution of
that item, independently of the other items (10 datasets), which keeps
every item's distribution but no item correlations. Zero parameters =
loadings and factor correlations of 0, so that the floor is the root
mean square of the real students' 34 parameters; no group differences =
every Cohen's \emph{d} equal to 0, so that the floor is the mean
absolute real Cohen's \emph{d}. The sampling ceiling of every criterion
is the discrepancy between random halves of the real classrooms, scaled
to the sizes of the compared samples (see the text), and that of the AUC
is .500.

}

Each discrepancy was rescaled linearly between two reference points, a
sampling ceiling \(C_j\) and a null floor \(F_j\), so that the six
criteria share one benchmarked metric:

\[S_j = 1 - \frac{D_j - C_j}{F_j - C_j}.\]

The sampling ceiling \(C_j\) is the discrepancy expected between two
independent samples of real students of the compared sizes. It equals
the mean discrepancy between 100 random halves of the real classrooms,
scaled to the target sample sizes by the factor
\(\sqrt{(1/3{,}600 + 1/3{,}550) / \overline{(1/n_A + 1/n_B)}}\), where
\(n_A\) and \(n_B\) are the sizes of the two halves; for
distinguishability, \(C_{\text{AUC}} = .500\). The null floor \(F_j\) is
the discrepancy of the uninformative generator in Table~2. On this
scale, \(S_j = 1\) indicates closeness equivalent to an independent
real-student sample of equal size, \(S_j = 0\) indicates parity with the
null generator, and \(S_j < 0\) indicates greater departure from real
students than the null baseline.

A floor is a reference point, not a worst case. Uniform responses, for
example, are only moderately overdispersed relative to real students, so
the dispersion floor lies close to its ceiling, whereas underdispersed
LLMs can depart much further and score well below 0. The linear
rescaling puts the interval between floor and ceiling on a common
metric, but not distances beyond the floor: a unit below 0 equals the
floor-to-ceiling distance of its own criterion, so negative scores are
not comparable across criteria, which is one reason the composites below
can rank the LLMs differently. Because the group-difference criterion
uses within-dataset Cohen's \(d\), whose denominators shrink with
compressed simulated \emph{SD}s, it partly repeats the dispersion
criterion. We kept it in this form because it reflects what an analysis
of the simulated data alone would report; in a sensitivity analysis,
each simulated group difference was instead divided by the real
students' pooled \emph{SD} of the two groups, and the agreement among
the criteria and the composite rankings were recomputed.

To test sensitivity to aggregation (Cummins, 2026), three composite
rankings were contrasted: the unweighted mean of the six criterion
scores, a floored mean truncating negative scores at 0 before averaging,
and the mean of the six criterion ranks. Inter-criterion concordance was
indexed by Kendall's coefficient of concordance (\(W\)) with tie
correction. Uncertainty intervals for criterion scores and composite
ranks were constructed from 200 cluster-bootstrap resamples of intact
classrooms and simulated profiles, with distinguishability uncertainty
incorporated via normal draws from each LLM's clustered AUC standard
error (Obuchowski, 1997) rather than refitting the random forest inside
each resample. Split-half dependability of every criterion and composite
was assessed by recomputing all metrics independently from replicates
1--10 and replicates 11--20.

Finally, item-level discrepancies were quantified by four measures:
\(|\text{SMD}|\), the total variation distance (TVD) between weighted
category distributions, \(|\log \text{SD ratio}|\) of the pooled
within-profile item \emph{SD}s in Grades 4--9 as in criterion (b), and
the root mean square difference between the item's simulated and real
correlations with the other 23 items. The variance of each
\(23 \times 24\) LLM-by-item discrepancy matrix was decomposed into LLM,
item, and LLM × item (residual) variance components by REML.

\section{Results}\label{results}

\subsection{Response Patterns of Real and Simulated
Students}\label{response-patterns-of-real-and-simulated-students}

All 82,800 simulated students had valid integer responses to all 24
items, after 22 malformed completions of three LLMs were regenerated (11
for Llama 3.1 8B, nine for Qwen4 35B-A3B, and two for Nemotron 3.5
Lightning; Table~S2.3).

Before any modeling, the raw response matrices were considerably more
homogeneous than those of real students (Table~S2.4). Whereas the 2,872
real students with complete item data gave 2,861 distinct 24-item
response vectors (99.6\%), the number of distinct vectors among each
LLM's 3,600 simulated students ranged from 10.8\% of the sample (Llama
3.3 70B) and 19.3\% (GPT-6 Luna) to 100\% (Llama 3.1 8B and Mistral
Small 4). Unused item categories ranged from 0 (Llama 3.1 8B and
Nemotron 3.5 Lightning) to 69 of 136 (GPT-6 Luna). Moreover, Claude
Haiku 4.5 generated identical integer responses to items AE3 and AE4 for
all 3,600 simulated students, so that its sample covariance matrix was
singular.

\subsection{Factor Structure and Measurement Comparability
(RQ1)}\label{factor-structure-and-measurement-comparability-rq1-1}

\subsubsection{Single-Group and Two-Level Factor
Models}\label{single-group-and-two-level-factor-models}

Before evaluating simulated datasets, refitting the five-factor model to
the 3,550 real students reproduced the published validation findings to
printed precision. Under the Mplus-compatible WLSMV specification, all
321 estimates (unstandardized and standardized loadings, thresholds,
factor variances and covariances, and \(R^2\) values) were within 0.0005
of the archived Mplus 6.11 output, standard errors were within 0.0007,
\(\chi^2(242)\) was 3,214.92 (Mplus: 3,214.91), and all 39 loadings,
factor correlations, and McDonald's \(\omega\) values in Table~4 of Z.
Wang et al.~(2014) matched within rounding (Tables~S3.1 to S3.3).
Similarly, refitting the four multiple-group invariance tests of Z. Wang
et al.~(2014) across school levels, core subjects, gender, and lunch
status reproduced parameter counts and degrees of freedom exactly,
matched \(\chi^2\) within 0.2, CFI and TLI to three decimal places,
RMSEA within .001, and DIFFTEST values within 0.92 (0.3\%; Table~S4.1).

Adding classroom-cluster correction (\texttt{TYPE\ =\ COMPLEX}) to the
real-student WLSMV model reduced \(\chi^2(242)\) from 3,214.9 to 2,260.4
in Mplus 7.11 and 2,224.3 in \texttt{lavaan} (RMSEA = .048 in both),
with parameter estimates differing by at most .007. Under the
\texttt{lavaan} specification used across all subsequent comparisons
(default settings, with standard errors and test statistics robust to
classroom clustering), real students yielded WLSMV scaled
\(\chi^2(242) = 2{,}223.7\), scaled CFI = .963 (Savalei robust CFI =
.927), scaled TLI = .958, scaled RMSEA = .048 (robust RMSEA = .064),
SRMR = .038, mean polarity-adjusted factor correlation = .70 (range
.56--.90), and mean \(\omega = .85\); under MLR, real students yielded
robust CFI = .943, robust TLI = .934, robust RMSEA = .050, SRMR = .035,
mean polarity-adjusted factor correlation = .68 (range .55--.89), and
mean \(\omega = .80\) (Table~3\label{mention:table-3}).

\widetable{\small}{\label{float:table-3}

\textbf{Table~3}

\emph{Single-Group and Two-Level Factor Models for Real Students and 23
LLMs}

{\centering
\begin{tabular}{@{}
  >{\raggedright\arraybackslash}p{(\linewidth - 16\tabcolsep) * \real{0.2530}}
  >{\raggedleft\arraybackslash}p{(\linewidth - 16\tabcolsep) * \real{0.0554}}
  >{\raggedleft\arraybackslash}p{(\linewidth - 16\tabcolsep) * \real{0.0867}}
  >{\raggedright\arraybackslash}p{(\linewidth - 16\tabcolsep) * \real{0.1012}}
  >{\raggedleft\arraybackslash}p{(\linewidth - 16\tabcolsep) * \real{0.0554}}
  >{\raggedright\arraybackslash}p{(\linewidth - 16\tabcolsep) * \real{0.1446}}
  >{\raggedleft\arraybackslash}p{(\linewidth - 16\tabcolsep) * \real{0.0940}}
  >{\raggedleft\arraybackslash}p{(\linewidth - 16\tabcolsep) * \real{0.0578}}
  >{\raggedleft\arraybackslash}p{(\linewidth - 16\tabcolsep) * \real{0.1518}}@{}}
\toprule\noalign{}
\begin{minipage}[b]{\linewidth}\raggedright
Source
\end{minipage} & \begin{minipage}[b]{\linewidth}\raggedleft
MLR CFI
\end{minipage} & \begin{minipage}[b]{\linewidth}\raggedleft
MLR RMSEA
\end{minipage} & \begin{minipage}[b]{\linewidth}\raggedright
MLR mean \(r_{\text{f}}\) (max)
\end{minipage} & \begin{minipage}[b]{\linewidth}\raggedleft
MLR ω
\end{minipage} & \begin{minipage}[b]{\linewidth}\raggedright
WLSMV solution (near-one \emph{r})
\end{minipage} & \begin{minipage}[b]{\linewidth}\raggedleft
WLSMV CFI
\end{minipage} & \begin{minipage}[b]{\linewidth}\raggedleft
Mean ICC
\end{minipage} & \begin{minipage}[b]{\linewidth}\raggedleft
Within-cluster ML CFI
\end{minipage} \\
\midrule\noalign{}
Real students & .943 & .050 & .68 (.89) & .80 & Proper (0) & .963 & .095
& .942 \\
Llama 3.1 8B & .905 & .065 & .46 (.78) & .73 & Proper (0) & .960 & .059
& .900 \\
Qwen2.5 72B & .904 & .088 & .69 (.85) & .85 & Bounded (0) & .970 & .274
& .877 \\
Llama 3.3 70B & .738 & .200 & .58 (1.00) & .90 & Bounded (23) & .995 &
.732 & .733 \\
Phi-4 & .918 & .063 & .53 (.81) & .79 & Bounded (0) & .930 & .194 &
.906 \\
DeepSeek-V3 & .889 & .099 & .71 (.95) & .89 & Bounded (1) & .970 & .300
& .874 \\
Gemma 3 27B & .791 & .120 & .57 (.86) & .78 & Bounded (4) & .962 & .401
& .725 \\
gpt-oss-120b & .887 & .107 & .39 (.82) & .91 & Bounded (4) & .996 & .342
& .866 \\
Mistral Small 4 & .929 & .056 & .58 (.79) & .78 & Proper (0) & .914 &
.201 & .911 \\
Gemma 4 31B & .856 & .141 & .63 (.97) & .94 & Bounded (12) & .996 & .788
& .850 \\
Nemotron 3.5 Lightning & .952 & .069 & .74 (.96) & .88 & Proper (0) &
.991 & .109 & .947 \\
Granite 4.2 8B & .887 & .104 & .44 (.92) & .88 & Bounded (20) & 1.000 &
.080 & .883 \\
GLM-5.3 Flash & .911 & .082 & .62 (.98) & .86 & Bounded (3) & .984 &
.417 & .903 \\
MiMo V2.6 Pro & .898 & .098 & .68 (.90) & .88 & Bounded (1) & .975 &
.456 & .902 \\
DeepSeek-V4.1 Flash & .916 & .092 & .67 (.94) & .91 & Bounded (3) & .982
& .440 & .944 \\
Inkling 2 Mini & .903 & .088 & .55 (.92) & .87 & Bounded (1) & .956 &
.489 & .921 \\
Hy4 Flash & .854 & .115 & .64 (.97) & .88 & Bounded (3) & .987 & .512 &
.854 \\
Qwen4 35B-A3B & .921 & .107 & .80 (.98) & .95 & Bounded (4) & .995 &
.674 & .917 \\
GPT-4o mini & .849 & .073 & .25 (.49) & .73 & Proper (0) & .922 & .202 &
.780 \\
Claude Haiku 4.5 & .846 & .161 & .79 (.90) & .92 & Bounded (29) & .998 &
.732 & .875 \\
Gemini 3 Flash & .815 & .142 & .85 (.96) & .89 & Bounded (6) & .987 &
.596 & .745 \\
Gemini 3.5 Flash-Lite & .885 & .112 & .81 (.96) & .90 & Bounded (8) &
.995 & .685 & .808 \\
GPT-6 Luna & .700 & .167 & .45 (.98) & .85 & Bounded (19) & n.d. & .623
& .643 \\
Claude Haiku 5.5 & .904 & .104 & .74 (.89) & .92 & Bounded (16) & .998 &
.715 & .879 \\
\bottomrule\noalign{}
\end{tabular}
\par}

\emph{Note.} LLMs are ordered by weight availability (17 open-weight,
then six closed-weight) and release date. MLR = robust maximum
likelihood with continuous indicators (reporting robust CFI and robust
RMSEA); WLSMV = mean- and variance-adjusted weighted least squares with
ordered indicators (reporting scaled CFI). Standard errors and test
statistics under both estimators are robust to clustering within
classrooms (real students) or profiles (simulated students). Mean
\(r_{\text{f}}\) (max) = mean (and maximum) polarity-adjusted factor
correlation, with the Disengagement factor reversed. WLSMV solution:
Bounded = re-estimated with standard parameter bounds
(\texttt{bounds\ =\ "standard"} in delta parameterization, which keep
standardized loadings and latent correlations within {[}−1, 1{]}) after
an unconstrained Heywood case; near-one \emph{r} = count of polychoric
item pairs with \textbar{}\emph{r}\textbar{} ≥ .99. Under MLR, Claude
Haiku 4.5 required a diagonal ridge due to identical AE3 and AE4
responses, and GPT-4o mini required a non-negative residual-variance
bound (BC1). Mean ICC = mean item intraclass correlation across 207
classrooms (real students) or 180 profiles (simulated students).
Within-cluster ML CFI = maximum likelihood CFI of the five-factor model
fitted to the pooled within-cluster covariance matrix (bounded for Gemma
3 27B and GPT-4o mini; ridge-stabilized and bounded for Claude Haiku
4.5). n.d. = not defined: the scaled test for GPT-6 Luna had an infinite
scaling factor (unscaled DWLS \(\chi^2[242]\) = 39,995).

}

Across the 23 LLMs, continuous and ordinal estimators led to divergent
conclusions about factorial fit (Table~3;
Figure~1A\label{mention:figure-1}). Under continuous MLR, CFI of the
five-factor model fell below .90 for 13 of the 23 LLMs, spanning .700
(GPT-6 Luna) and .738 (Llama 3.3 70B) to .952 (Nemotron 3.5 Lightning);
robust RMSEA exceeded .10 for 12 LLMs (reaching .200), and SRMR reached
.168 (GPT-6 Luna) and .175 (Llama 3.3 70B).

\figurefloat{\label{float:figure-1}

\textbf{Figure~1}

\emph{Fit of the Five-Factor Model Under Two Estimators and the Highest
Level of Measurement Invariance With Real Students}

\pandocbounded{\includegraphics[keepaspectratio]{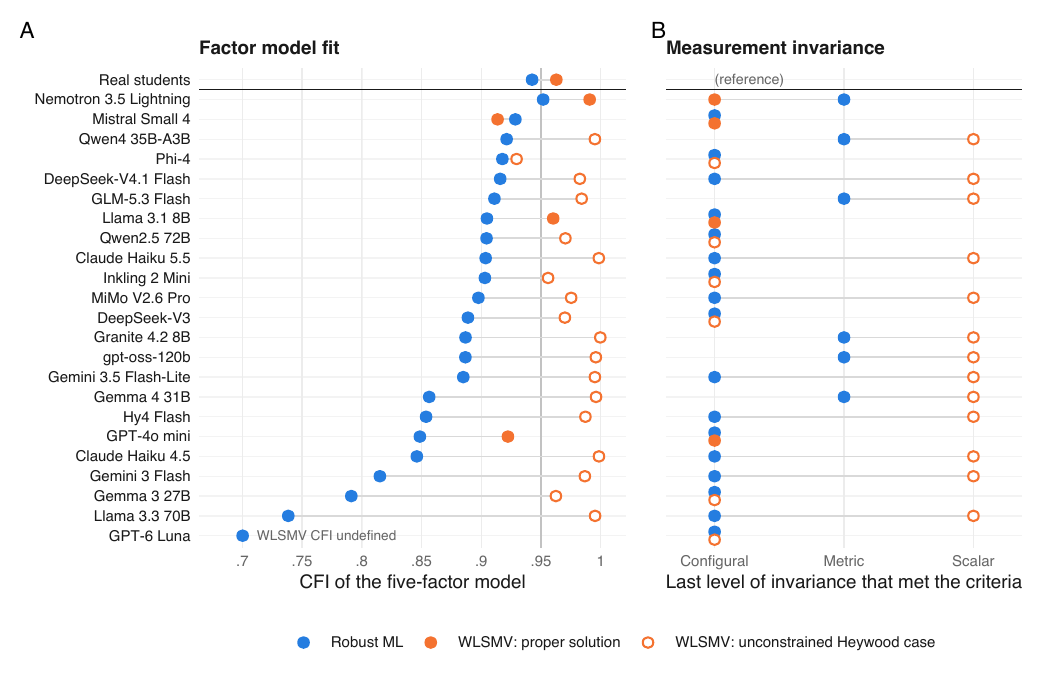}}

\emph{Note.} (A) CFI of the five-factor model under continuous robust
maximum likelihood (MLR; robust CFI) and ordered-categorical WLSMV
(scaled CFI) for real students and 23 LLMs ordered by MLR CFI; hollow
circles indicate WLSMV solutions with unconstrained Heywood cases
(re-estimated under standard bounds), the vertical line marks CFI = .95,
and GPT-6 Luna has no WLSMV point because its scaled test was undefined.
(B) Highest level of measurement invariance between real students (the
reference) and each LLM's simulated students that met F. F. Chen's
(2007) criteria (\(\Delta\text{CFI} \ge -.010\) and
\(\Delta\text{RMSEA} \le .015\) relative to the preceding level):
configural, metric (equal loadings), or scalar (equal loadings and
intercepts) under MLR, with each level keeping the constraints of the
level before it; under WLSMV, loadings and thresholds were constrained
jointly as in Z. Wang et al.~(2014), placing its single constrained step
at the scalar level, and configural denotes the baseline model when
constrained steps did not meet the criteria or did not converge,
regardless of baseline fit. Hollow circles denote improper WLSMV
configural solutions. Overlapping estimator markers at the same
invariance level are offset vertically.

}

Item correlations were considerably higher than among real students:
within-factor mean \(r\) exceeded the real value (.46) for 22 LLMs
(reaching .81), and the first eigenvalue accounted for up to 69\% of
total item variance (Qwen4 35B-A3B), compared with 39\% among real
students. For 14 LLMs, at least one polarity-adjusted factor correlation
exceeded .90 (real maximum .89), reaching 1.00 for Llama 3.3 70B and .98
for GLM-5.3 Flash, Qwen4 35B-A3B, and GPT-6 Luna, while mean MLR
\(\omega\) rose as high as .95 (real .80). Conversely, Granite 4.2 8B's
responses did not preserve item polarity: only 30\% of its opposite-key
item correlations were negative (real 100\%), and its Disengagement
factor correlated positively with every engagement factor (.07 to .19).

Even so, the five-factor model fit better than a one-factor model for
all 23 LLMs (MLR \(\Delta\text{CFI} = .10\) to .41; real .16), and the
second-order model converged under MLR for 22 LLMs (all except Claude
Haiku 4.5; \(\Delta\text{CFI} = .001\) to .122; real .015). The Satorra
(2000) chi-square difference of these comparisons was negative only for
Granite 4.2 8B against the second-order model under WLSMV, whereas the
cluster-robust version of the simpler scaled difference (Satorra \&
Bentler, 2001) was undefined or negative for these clustered data
(Table~S3.6).

Under ordinal WLSMV, scaled fit indices indicated good fit despite
widespread estimation problems. For the 22 LLMs with a defined scaled
test, scaled CFI ranged from .914 to 1.000 (.95 or higher for 19 LLMs)
and scaled RMSEA from .025 to .076. For GPT-6 Luna, the scaled test was
undefined: the trace term of its mean-and-variance adjustment was
infinite, which sets the scaled \(\chi^2\) in \texttt{lavaan} equal to
its degrees of freedom (242) regardless of misfit and would display CFI
= 1.000 and RMSEA = .000, whereas its unscaled diagonally weighted least
squares (DWLS) \(\chi^2(242)\) was 39,995 (RMSEA = .214).

Yet the responses of 19 of the 23 LLMs yielded unconstrained Heywood
cases that required bounded re-estimation; only the unconstrained
solutions for Llama 3.1 8B, Nemotron 3.5 Lightning, Mistral Small 4, and
GPT-4o mini were proper. For 17 LLMs, one or more polychoric
correlations reached \(|r| \ge .99\) (29 pairs for Claude Haiku 4.5, 23
for Llama 3.3 70B, 20 for Granite 4.2 8B, and 19 for GPT-6 Luna). Even
after standard parameter bounds eliminated all negative residual
variances, mean WLSMV \(\omega\) remained .96 to .99 for 15 LLMs, and
factor-level \(\omega\) reached .998.

Savalei's (2021) robust categorical fit indices, in contrast, reflected
the near-degeneracy that the scaled indices did not: whereas robust CFI
(.927) and robust RMSEA (.064) were well-defined for real students, they
could be computed for only four LLMs (Phi-4: .845 / .114; Llama 3.1 8B:
.875 / .083; Mistral Small 4: .895 / .077; Nemotron 3.5 Lightning: .924
/ .099, all worse than real students) and were undefined for the
remaining 19 LLMs because their polychoric matrices were not positive
definite.

Two-level decompositions separated the simulated covariance into
between-profile and within-profile parts (Table~3). Among real students,
classrooms accounted for a modest share of item variance (mean item ICC
= .095, maximum .163), and the five-factor model fit the pooled
within-classroom covariance matrix nearly as well as the total
covariance matrix (within-cluster ML CFI = .942, RMSEA = .048). For 14
LLMs, by contrast, student profiles accounted for a mean item ICC of .40
or higher, reaching .788 for Gemma 4 31B, .732 for Claude Haiku 4.5 and
Llama 3.3 70B, and .715 for Claude Haiku 5.5. When between-profile
shifts were removed, the five-factor model fit the pooled within-profile
covariance matrix poorly for several LLMs (within-cluster ML CFI = .643
for GPT-6 Luna, .725 for Gemma 3 27B, .733 for Llama 3.3 70B, and .745
for Gemini 3 Flash), consistent with apparent factorial cohesion resting
largely on systematic between-profile differences rather than
individual-level covariation.

\subsubsection{Measurement Invariance}\label{measurement-invariance}

The real-versus-simulated invariance tests led to different conclusions
under the two estimators (Table~4\label{mention:table-4}; Figure~1B).
Under MLR, configural robust CFI spanned .780 (GPT-6 Luna) to .949
(Nemotron 3.5 Lightning; median .907). Adding equal loadings to the
configural model lowered CFI by .003 to .040
(\(\Delta\text{RMSEA} = .000\) to .010), and six LLMs met F. F. Chen's
(2007) criteria for metric invariance (gpt-oss-120b, Gemma 4 31B,
Nemotron 3.5 Lightning, Granite 4.2 8B, GLM-5.3 Flash, and Qwen4
35B-A3B). Adding equal intercepts to the equal loadings lowered CFI by a
further .023 to .112 (\(\Delta\text{RMSEA} = .007\) to .031), so no LLM
met the criteria for scalar invariance under MLR.

\widetable{\small}{\label{float:table-4}

\textbf{Table~4}

\emph{Measurement Comparability of Real and Simulated Students:
Invariance and Classification}

{\centering
\begin{tabular}{@{}
  >{\raggedright\arraybackslash}p{(\linewidth - 12\tabcolsep) * \real{0.2414}}
  >{\raggedleft\arraybackslash}p{(\linewidth - 12\tabcolsep) * \real{0.0989}}
  >{\raggedright\arraybackslash}p{(\linewidth - 12\tabcolsep) * \real{0.1448}}
  >{\raggedright\arraybackslash}p{(\linewidth - 12\tabcolsep) * \real{0.1057}}
  >{\raggedright\arraybackslash}p{(\linewidth - 12\tabcolsep) * \real{0.1264}}
  >{\raggedright\arraybackslash}p{(\linewidth - 12\tabcolsep) * \real{0.2253}}
  >{\raggedleft\arraybackslash}p{(\linewidth - 12\tabcolsep) * \real{0.0575}}@{}}
\toprule\noalign{}
\begin{minipage}[b]{\linewidth}\raggedright
LLM
\end{minipage} & \begin{minipage}[b]{\linewidth}\raggedleft
MLR configural CFI
\end{minipage} & \begin{minipage}[b]{\linewidth}\raggedright
MLR ΔCFI (metric / scalar)
\end{minipage} & \begin{minipage}[b]{\linewidth}\raggedright
MLR level
\end{minipage} & \begin{minipage}[b]{\linewidth}\raggedright
WLSMV ΔCFI / ΔRMSEA (scalar)
\end{minipage} & \begin{minipage}[b]{\linewidth}\raggedright
WLSMV configural solution / level
\end{minipage} & \begin{minipage}[b]{\linewidth}\raggedleft
C2ST AUC
\end{minipage} \\
\midrule\noalign{}
Llama 3.1 8B & .923 & −.022 / −.112 & Configural & −.101 / .036 & Proper
/ Configural & .989 \\
Qwen2.5 72B & .918 & −.021 / −.071 & Configural & −.021 / .017 &
Improper / Configural & .999 \\
Llama 3.3 70B & .785 & −.040 / −.043 & Configural & −.001 / .002 &
Improper / Scalar & 1.000 \\
Phi-4 & .930 & −.016 / −.078 & Configural & −.061 / .019 & Improper /
Configural & 1.000 \\
DeepSeek-V3 & .907 & −.010 / −.043 & Configural & −.015 / .009 &
Improper / Configural & 1.000 \\
Gemma 3 27B & .851 & −.023 / −.088 & Configural & −.022 / .008 &
Improper / Configural & 1.000 \\
gpt-oss-120b & .904 & −.007 / −.051 & Metric & −.002 / .009 & Improper /
Scalar & 1.000 \\
Mistral Small 4 & .936 & −.013 / −.030 & Configural & −.045 / .010 &
Proper / Configural & .997 \\
Gemma 4 31B & .878 & −.008 / −.037 & Metric & −.001 / .001 & Improper /
Scalar & 1.000 \\
Nemotron 3.5 Lightning & .949 & −.007 / −.071 & Metric & −.022 / .032 &
Proper / Configural & .995 \\
Granite 4.2 8B & .904 & −.003 / −.098 & Metric & .000 / .008 & Improper
/ Scalar & 1.000 \\
GLM-5.3 Flash & .923 & −.008 / −.028 & Metric & −.006 / .004 & Improper
/ Scalar & 1.000 \\
MiMo V2.6 Pro & .912 & −.015 / −.028 & Configural & −.007 / .003 &
Improper / Scalar & 1.000 \\
DeepSeek-V4.1 Flash & .924 & −.010 / −.025 & Configural & −.006 / .004 &
Improper / Scalar & 1.000 \\
Inkling 2 Mini & .917 & −.020 / −.044 & Configural & −.013 / .005 &
Improper / Configural & 1.000 \\
Hy4 Flash & .883 & −.010 / −.045 & Configural & −.004 / .004 & Improper
/ Scalar & 1.000 \\
Qwen4 35B-A3B & .926 & −.005 / −.024 & Metric & −.002 / .003 & Improper
/ Scalar & 1.000 \\
GPT-4o mini & .901 & −.026 / −.077 & Configural & −.048 / .016 & Proper
/ Configural & 1.000 \\
Claude Haiku 4.5 & .850 & −.014 / −.049 & Configural & −.001 / .004 &
Improper / Scalar & 1.000 \\
Gemini 3 Flash & .852 & −.013 / −.041 & Configural & −.004 / .003 &
Improper / Scalar & 1.000 \\
Gemini 3.5 Flash-Lite & .902 & −.012 / −.023 & Configural & −.002 / .003
& Improper / Scalar & 1.000 \\
GPT-6 Luna & .780 & −.015 / −.052 & Configural & n.c. & Improper /
Configural & 1.000 \\
Claude Haiku 5.5 & .915 & −.011 / −.056 & Configural & −.001 / .004 &
Improper / Scalar & 1.000 \\
\bottomrule\noalign{}
\end{tabular}
\par}

\emph{Note.} Each row compares the real students with one LLM's
simulated students, the two groups of each invariance model. Level =
highest constrained invariance level meeting F. F. Chen's (2007)
criteria (\(\Delta\text{CFI} \ge -.010\) and
\(\Delta\text{RMSEA} \le .015\) relative to the preceding level, whose
constraints each level keeps: metric adds equal loadings to the
configural model, and scalar adds equal intercepts to the equal
loadings; DeepSeek-V3, DeepSeek-V4.1 Flash, and Hy4 Flash had metric
\(\Delta\text{CFI}\) just below \(-.010\)), or Configural (the baseline
model, regardless of baseline fit) when constrained models did not meet
the criteria or did not converge. Under WLSMV, loadings and thresholds
were constrained jointly as in Z. Wang et al.~(2014), so the single
constrained model represents the scalar level; the DIFFTEST was
statistically significant for all 22 estimable comparisons
(\(p < .001\)). Standard errors and test statistics of all invariance
models are robust to clustering within classrooms and profiles. n.c. =
constrained model did not converge. Item AE4 was omitted from the MLR
invariance models for Claude Haiku 4.5 because it duplicated AE3. C2ST
AUC = out-of-fold area under the ROC curve of a 500-tree random forest
separating simulated from real students under fivefold cluster-grouped
cross-validation (reference baselines: real classroom split halves =
.506 {[}mean across 10 splits{]}; independent marginal draws = .956;
uniform random responses = .985), with clustered confidence intervals in
Table~S4.4.

}

Under WLSMV, however, a majority of LLMs met conventional change-in-fit
criteria for scalar invariance with real students. Sparse categories
required collapsing on 22 to 24 items for 19 LLMs (19 items for Qwen4
35B-A3B, 13 for Mistral Small 4, one for Llama 3.1 8B, and none for
Nemotron 3.5 Lightning), shrinking the 136 original response categories
to as few as 58 (GPT-6 Luna). For 18 LLMs, the configural model had
near-one polychoric correlations, and for 19 LLMs, the configural
solution was improper.

Despite these estimation problems, configural scaled CFI ranged from
.939 to 1.000 for the 22 LLMs with a defined scaled test (GPT-6 Luna's
was again undefined), and constraining loadings and thresholds together
reduced CFI by .007 or less (\(\Delta\text{RMSEA} = .001\) to .009) for
13 LLMs, which met F. F. Chen's (2007) criteria for scalar invariance.
All 13 of these LLMs had improper configural solutions, whereas none of
the four LLMs with proper configural solutions passed: their CFI dropped
by .022 to .101 (\(\Delta\text{RMSEA} = .010\) to .036). Among the
remaining six LLMs with improper configural solutions, Qwen2.5 72B and
Phi-4 failed on both criteria (\(\Delta\text{CFI} = -.021\) and
\(-.061\); \(\Delta\text{RMSEA} = .017\) and .019), DeepSeek-V3, Gemma 3
27B, and Inkling 2 Mini failed on CFI alone
(\(\Delta\text{CFI} = -.015\), \(-.022\), and \(-.013\);
\(\Delta\text{RMSEA} = .009\), .008, and .005), and the constrained
model for GPT-6 Luna did not converge.

With bounded estimates in both models (Table~S4.7), the 20 LLMs whose
constrained models converged reached the same decisions, 11 of them
meeting the criteria; the constrained models of Llama 3.3 70B and Claude
Haiku 4.5, which had met the criteria, and of GPT-6 Luna did not
converge. The bounds do not constrain latent correlations in the
constrained model, and the largest latent correlation exceeded 1 for
Gemma 4 31B (1.007) and Granite 4.2 8B (1.001), so nine of the 11 passed
with every latent correlation below 1 in both models. In 16 of the 20
constrained models, one to eight residual variances were fixed at 0
(eight for Claude Haiku 5.5 and six for Gemini 3 Flash), yet the changes
in CFI and RMSEA differed from those of the unbounded comparisons by
less than .001.

The DIFFTEST was statistically significant for all 22 estimable
comparisons (\(\Delta\chi^2 = 1{,}377\) to \(10{,}548\),
\(\Delta df = 47\) to \(102\), \(p < .001\)), indicating unequal
parameters, as it was for all four invariance tests across groups of
real students in Z. Wang et al.~(2014), where invariance was accepted on
the basis of change-in-fit indices. In simulated data with
near-degenerate polychoric matrices, change-in-fit rules thus indicated
measurement equivalence that was not supported by the DIFFTEST or by the
MLR invariance tests.

\subsubsection{Classifier Two-Sample
Test}\label{classifier-two-sample-test}

In the classifier two-sample test, every LLM's responses were readily
distinguishable from real students' responses (Table~4). The
cluster-grouped random forest separated them almost perfectly: AUC was
.989 (95\% CI {[}.987, .992{]}) for Llama 3.1 8B, .995 ({[}.994,
.996{]}) for Nemotron 3.5 Lightning, and .997 to 1.000 across the
remaining 21 LLMs (rounding to 1.000 for 19 LLMs). These AUCs indicate
low fidelity: the closer an AUC is to 1 rather than .50, the more
reliably the classifier identifies the simulated response vectors.

The three reference samples calibrate these AUCs (Table~S4.4): (a)
random halves of the real classrooms, (b) independent draws from the
real students' category distributions, and (c) uniform random responses.
The random halves (a) gave a mean AUC of .506 (range .469--.532 across
10 random splits), the value that a simulator reproducing real students'
responses would approach. The independent draws (b), which reproduce the
distribution of each item but not the associations among items, gave
.956. The uniform random responses (c), which reproduce neither, gave
.985 ({[}.982, .988{]}). Every LLM's AUC was thus far above that of (a)
and at least as high as that of (c); only the interval for Llama 3.1 8B
overlapped that of (c). The classifier also distinguished every LLM's
responses from the uniform random responses (c) almost perfectly (AUC =
.997 to 1.000; Table~S4.4), so that each LLM's responses were separable
from both real and random responses.

Together, the three comparisons show that real students' responses, each
LLM's responses, and uniform random responses formed mutually
distinguishable distributions, not which of the latter two lay closer to
real students, because separability is not distance. An AUC near 1 shows
only that some feature of the responses identifies their source, however
close the rest of the distribution is, so near-ceiling AUCs neither rank
the LLMs' overall closeness to real students nor compare it with that of
random responses. One such feature was the support of the responses:
most LLMs never used some response categories (up to 69 of 136), and for
20 LLMs at least half of the real students had used at least one of
those categories (median 92\%; Table~S4.7), which a classifier can
exploit. Support did not account for all of the separation, though,
because Llama 3.1 8B and Nemotron 3.5 Lightning used every category and
still reached AUCs of .989 and .995. The eight 7-point Cognitive
Engagement items accounted for 52\% of total permutation importance
across LLMs, led by CE4, CE2, and CE1. Closeness itself is measured by
the distributional and structural criteria of RQ4, on which every LLM's
item correlations and factor structure were closer to those of real
students than were those of the null generators.

The invariance tests and the classifier changed little when the
simulated students were weighted to the real composition (Table~S4.6):
nine LLMs met the MLR criteria for metric invariance (adding
DeepSeek-V3, DeepSeek-V4.1 Flash, and Hy4 Flash, whose unweighted
\(\Delta\text{CFI}\) fell just below \(-.010\)) and none for scalar
invariance, and the classifier AUCs (\(\ge .989\)) were nearly
unchanged.

\subsection{Variance Components and Generalizability
(RQ2)}\label{variance-components-and-generalizability-rq2}

\subsubsection{Variance Components}\label{variance-components-1}

Given the estimator sensitivity and the clustering by profile in
individual LLMs' responses, we next decomposed standardized item-score
variance across LLMs, student profiles, items, and replicates. In the
pooled simulated dataset, the generating LLM was the largest source of
variance (Table~5\label{mention:table-5}, Panel A). The LLM main effect
alone accounted for 27.0\% of total standardized item variance (0.152),
more than triple the share attributable to the student profile main
effect (8.3\%, 0.047). Interactions involving the LLM contributed an
additional 18.5\% (LLM × item: 11.3\%; LLM × profile: 3.8\%; LLM ×
profile × item: 3.5\%), so 45.6\% of all simulated item variance
involved the choice of LLM (totals reflect unrounded values). Items
accounted for 15.1\% (reflecting systematic item-level shifts shared
across LLMs relative to real item means), replicates within
LLM-by-profile combinations for 8.0\% (0.045), and the residual for
19.9\% (0.112). No REML estimate, in the pooled design or in the designs
of the 23 single LLMs, was at the boundary of 0.

\portraittable{\footnotesize}{\label{float:table-5}

\textbf{Table~5}

\emph{Variance Components of Standardized Item Scores and G and D
Coefficients of Profile Means}

\emph{Panel A: Variance components}

{\centering
\begin{tabular}{@{}
  >{\raggedright\arraybackslash}p{(\linewidth - 10\tabcolsep) * \real{0.4254}}
  >{\raggedleft\arraybackslash}p{(\linewidth - 10\tabcolsep) * \real{0.0954}}
  >{\raggedleft\arraybackslash}p{(\linewidth - 10\tabcolsep) * \real{0.0562}}
  >{\raggedright\arraybackslash}p{(\linewidth - 10\tabcolsep) * \real{0.2714}}
  >{\raggedleft\arraybackslash}p{(\linewidth - 10\tabcolsep) * \real{0.0954}}
  >{\raggedleft\arraybackslash}p{(\linewidth - 10\tabcolsep) * \real{0.0562}}@{}}
\toprule\noalign{}
\begin{minipage}[b]{\linewidth}\raggedright
Simulated component
\end{minipage} & \begin{minipage}[b]{\linewidth}\raggedleft
Variance
\end{minipage} & \begin{minipage}[b]{\linewidth}\raggedleft
\%
\end{minipage} & \begin{minipage}[b]{\linewidth}\raggedright
Real component
\end{minipage} & \begin{minipage}[b]{\linewidth}\raggedleft
Variance
\end{minipage} & \begin{minipage}[b]{\linewidth}\raggedleft
\%
\end{minipage} \\
\midrule\noalign{}
LLM (\emph{L}) & 0.152 & 27.0 & & & \\
Profile (\emph{C}) & 0.047 & 8.3 & Classroom & 0.060 & 6.0 \\
Item (\emph{I}) & 0.085 & 15.1 & Item & 0.000 & 0.0 \\
LLM × item (\emph{LI}) & 0.064 & 11.3 & & & \\
LLM × profile (\emph{LC}) & 0.021 & 3.8 & & & \\
Profile × item (\emph{CI}) & 0.018 & 3.2 & Classroom × item & 0.034 &
3.4 \\
LLM × profile × item (\emph{LCI}) & 0.020 & 3.5 & & & \\
Replicate within LLM × profile (\emph{R:LC}) & 0.045 & 8.0 & Student
within classroom & 0.292 & 29.2 \\
Replicate × item, residual (\emph{RI:LC, e}) & 0.112 & 19.9 & Student ×
item, residual & 0.612 & 61.3 \\
Total & 0.563 & 100.0 & Total & 0.999 & 100.0 \\
\bottomrule\noalign{}
\end{tabular}
\par}

\emph{Panel B: G coefficient (\(E\rho^2\)) / D coefficient (\(\Phi\)) of
profile means}

{\centering
\begin{tabular}{@{}
  >{\raggedleft\arraybackslash}p{(\linewidth - 10\tabcolsep) * \real{0.1145}}
  >{\raggedright\arraybackslash}p{(\linewidth - 10\tabcolsep) * \real{0.1630}}
  >{\raggedright\arraybackslash}p{(\linewidth - 10\tabcolsep) * \real{0.1806}}
  >{\raggedright\arraybackslash}p{(\linewidth - 10\tabcolsep) * \real{0.1806}}
  >{\raggedright\arraybackslash}p{(\linewidth - 10\tabcolsep) * \real{0.1806}}
  >{\raggedright\arraybackslash}p{(\linewidth - 10\tabcolsep) * \real{0.1806}}@{}}
\toprule\noalign{}
\begin{minipage}[b]{\linewidth}\raggedleft
LLMs
\end{minipage} & \begin{minipage}[b]{\linewidth}\raggedright
1 replicate
\end{minipage} & \begin{minipage}[b]{\linewidth}\raggedright
5 replicates
\end{minipage} & \begin{minipage}[b]{\linewidth}\raggedright
10 replicates
\end{minipage} & \begin{minipage}[b]{\linewidth}\raggedright
20 replicates
\end{minipage} & \begin{minipage}[b]{\linewidth}\raggedright
50 replicates
\end{minipage} \\
\midrule\noalign{}
1 & .40 / .17 & .60 / .20 & .64 / .21 & .66 / .21 & .67 / .21 \\
3 & .66 / .39 & .82 / .43 & .84 / .44 & .85 / .44 & .86 / .44 \\
5 & .77 / .51 & .88 / .56 & .90 / .57 & .91 / .57 & .91 / .57 \\
10 & .87 / .68 & .94 / .72 & .95 / .72 & .95 / .73 & .95 / .73 \\
23 & .94 / .83 & .97 / .85 & .98 / .86 & .98 / .86 & .98 / .86 \\
\bottomrule\noalign{}
\end{tabular}
\par}

\emph{Note.} Item scores were standardized on the real students' item
means and \emph{SD}s, with Disengagement items reverse-scored. Simulated
variance components are REML estimates for the balanced design of 23
LLMs × 180 profiles × 24 items × 20 replicates (1,987,200 item
responses). Real variance components come from a crossed random-effects
model of students in 207 classrooms (REML with BOBYQA); the item
component is zero by standardization. In Panel B, profiles are the
objects of measurement, items are a fixed facet (\(n_I = 24\)), giving
universe-score variance
\(\sigma^2_\tau = \sigma^2_C + \sigma^2_{CI}/24 = 0.047\), and LLMs and
replicates are random facets; the G coefficient applies to relative
decisions (the rank order of profiles), whereas the D coefficient also
counts the LLMs' level offsets (\(\sigma^2_L\) and \(\sigma^2_{LI}\)) as
error and applies to absolute decisions (score levels).

}

Real students showed a different variance structure (Table~5, Panel A;
Figure~2A\label{mention:figure-2}). Among real students, classrooms
accounted for 6.0\% of standardized item variance (0.060), students
within classrooms for 29.2\% (0.292), classroom × item for 3.4\%
(0.034), and the student × item residual for 61.3\% (0.612). The
simulated total variance (0.563) was little more than half the real
total (0.999), so the two sets of percentages are shares of different
amounts of variance, and the simulated item component (15.1\%) has no
real counterpart because real item means are zero by standardization.

\figurefloat{\label{float:figure-2}

\textbf{Figure~2}

\emph{Sources of Variance in Item Scores and G and D Coefficients of
Profile Means}

\pandocbounded{\includegraphics[keepaspectratio]{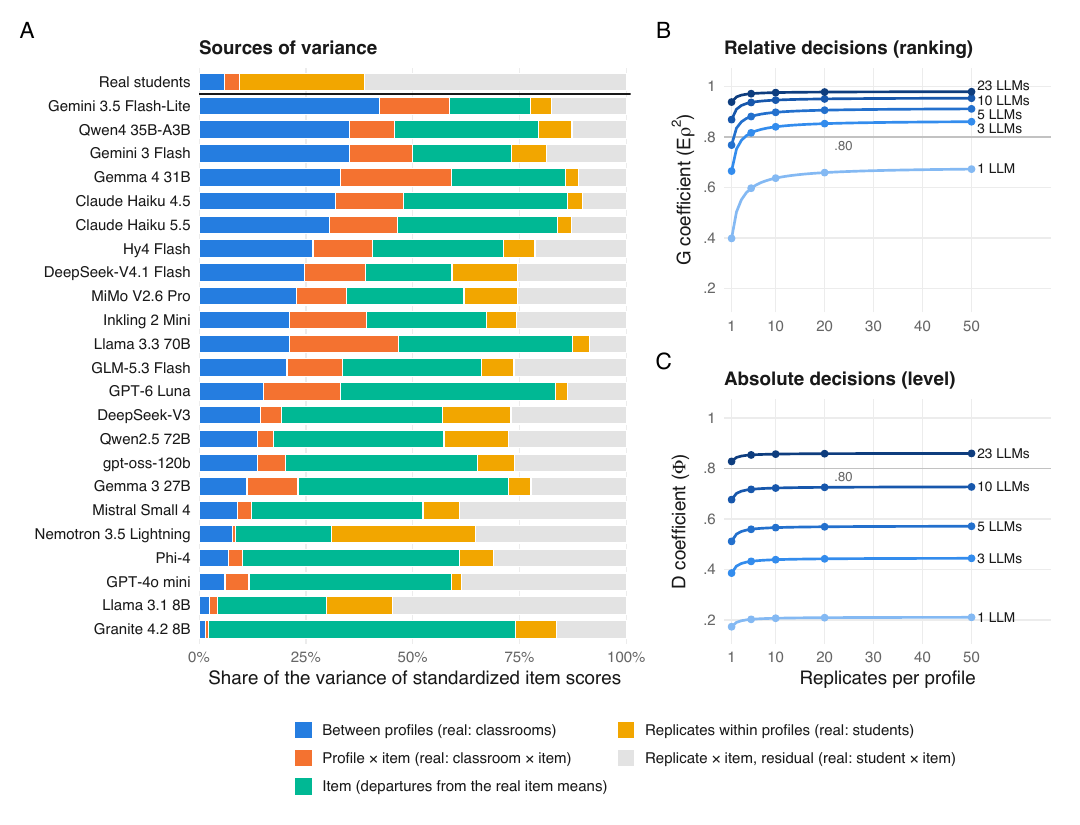}}

\emph{Note.} (A) Variance shares of standardized item scores
(Disengagement reversed) from each LLM's G study (REML) and from the
real-student random-effects model across 207 classrooms; profiles stand
beside classrooms and replicates beside students, although a classroom,
unlike a profile, mixes students of both genders and lunch statuses
(Table~S5.5 groups real students by the profiles). An LLM's item
component reflects systematic departures from real item means shared
across its profiles (zero by construction for real students). LLMs are
ordered by the between-profile variance share. (B) G coefficient
(\(E\rho^2\); relative decisions, profile ranking) and (C) D coefficient
(\(\Phi\); absolute decisions, profile score level) of profile means for
1, 3, 5, 10, and 23 LLMs and 1 to 50 replicates per profile, with the 24
CEI items treated as fixed; points mark 1, 5, 10, 20, and 50 replicates
(Table~5, Panel B), and the horizontal lines mark .80.

}

A classroom also differs from a profile: it fixes a teacher, grade, and
subject but mixes students of both genders and lunch statuses. Grouping
the real students of Grades 4--9 by the simulated profiles instead
(Table~S5.5), the profiles accounted for 5.0\% of item variance (2.3\%
when classrooms, which accounted for 3.9\%, were added), compared with a
median of 16.0\% (1.0\% to 38.8\%) for the same profiles in each LLM's
data.

Within individual LLMs, profiles accounted for 1.5\% (Granite 4.2 8B) to
42.3\% (Gemini 3.5 Flash-Lite) of item variance, whereas replicates
within profiles accounted for only 2.4\% (GPT-4o mini) to 33.7\%
(Nemotron 3.5 Lightning), falling below 10\% for 17 of the 23 LLMs
(Table~S5.1). Consequently, simulated students sharing a profile were
much more homogeneous than real students sharing the same demographic
cell: the geometric mean within-profile item \emph{SD} ratio lay between
0.20 and 0.56 for 21 LLMs, reaching 0.77 for Nemotron 3.5 Lightning and
0.93 for Llama 3.1 8B (Tables~S5.3 and S5.4).

Across LLMs, the profile-component \emph{SD} increased with release date
(\(\rho = .43\)) and open-weight parameter count (\(\rho = .44\)),
whereas the replicate-component \emph{SD} showed no upward trend
(\(\rho = -.08\) and \(-.12\)), and closed-weight LLMs showed roughly
half the replicate \emph{SD} of open-weight LLMs (mean 0.11 vs.~0.21).
Newer and larger LLMs thus tended to show larger differences between
demographic profiles, without more person-level variability within
profiles.

\subsubsection{Decision Studies of Profile
Means}\label{decision-studies-of-profile-means-1}

Decision studies express this variance structure as sampling
requirements (Table~5, Panel B; Figure~2B and 2C). With items fixed at
\(n_I = 24\), the G coefficient of profile means from a single LLM
plateaued at .66 with 20 replicates and .67 with 50 replicates because
LLM-by-profile variance (\(\sigma^2_{LC} = 0.021\)) does not diminish as
replicates from one LLM accumulate. Sampling several LLMs improved
generalizability for relative decisions considerably: the G coefficient
reached .82 with three LLMs and five replicates, .91 with five LLMs and
20 replicates, .94 with 10 LLMs and five replicates, and .98 with all 23
LLMs and 20 replicates.

For absolute decisions, however, the large LLM main effect
(\(\sigma^2_L = 0.152\)) and LLM × item interaction
(\(\sigma^2_{LI} = 0.064\)) lowered dependability much more. With one
LLM, the D coefficient did not exceed .21 even with 50 replicates per
profile. With five or more replicates, three LLMs yielded D coefficients
of .43 to .44, five LLMs .56 to .57, and 10 LLMs .72 to .73. Among the
designs in Table~5, only the full set of 23 LLMs reached a D coefficient
of .80 for absolute profile levels (.83 with one replicate, .85 with
five, and .86 with 20); the same variance components imply that a D
coefficient of .80 would need at least 16 LLMs with 5 to 50 replicates
per profile, or 20 LLMs with one replicate (Table~S5.2).

Within a single LLM, treated as fixed, the D coefficient equals the G
coefficient, and low within-profile variability made the LLM's own
profile means stable after very few replicates (Table~S5.3). A G
coefficient of .80 required a single replicate per profile for eight
LLMs (Llama 3.3 70B, Gemma 4 31B, Qwen4 35B-A3B, Claude Haiku 4.5,
Gemini 3 Flash, Gemini 3.5 Flash-Lite, Claude Haiku 5.5, and GPT-6
Luna), two to six replicates for 12 LLMs, and 18 to 28 replicates only
for Nemotron 3.5 Lightning, Granite 4.2 8B, and Llama 3.1 8B, compared
with 27 real students per demographic cell. These coefficients describe
how consistently an LLM reproduces its own profile means, not how close
those means are to real students' means.

\subsubsection{Decision Studies for Shorter Scales and
Subscales}\label{decision-studies-for-shorter-scales-and-subscales-1}

The coefficients above describe the mean of all 24 items, the most
favorable case for item piloting, which often concerns single items or
short subscales (Table~S5.6). For one LLM with 20 replicates, a single
fixed item reached a G coefficient of .57 and a D coefficient of .20,
and a single item treated as a random draw from the 24 items reached .41
and .11. A set of three items (the length of Compliance and
Disengagement) reached .62 and .20 as fixed items and .55 and .16 as
random items, and even all 23 LLMs gave a single random item a D
coefficient of only .29.

These pooled values, however, treat an item as a draw from all five
dimensions and both response scales. Within each dimension (Table~S5.7),
the item component (0.006 to 0.068, vs.~0.085 pooled) and the profile ×
item component (0.000 to 0.010, vs.~0.018) were smaller, because the
pooled components include differences between dimensions, such as the
lower simulated means of the 7-point Cognitive Engagement items. For one
LLM with 20 replicates, the five subscales reached G coefficients of .56
to .72 and D coefficients of .14 to .37, and a single item drawn from
one dimension .47 to .62 and .11 to .26. With all 23 LLMs, such an item
reached D coefficients of .45 to .80 (vs.~.29 for an item drawn from all
24), and the subscales .79 to .93.

\subsection{Semantic Similarity and Item Covariance
(RQ3)}\label{semantic-similarity-and-item-covariance-rq3-1}

To examine whether simulated inter-item correlations reflect the wording
of the items beyond real covariance, we related the eight predictor
matrices to the item correlations across all 276 item pairs and within
the three pair types following the specifications in Table~1. Across all
276 pairs, text-based similarity tracked item correlations about as
closely in simulated as in real data. Among real students, keyed cosine
similarity correlated .960 with observed item correlations (raw cosine
.471, SurveyBot3000 .640, and NLI .587), largely because item keying
separates positive from negative inter-item correlations. Across the 23
LLMs, mean zero-order correlations were .899 for keyed cosine (six LLMs
exceeding the real value), .622 for SurveyBot3000 (eight exceeding
real), .532 for NLI (none exceeding real), and .472 for raw cosine (nine
exceeding real; Table~6\label{mention:table-6}).

\widetable{\small}{\label{float:table-6}

\textbf{Table~6}

\emph{Semantic Similarity Predictors and Inter-Item Correlations Across
All Pairs and by Pair Type}

{\centering
\begin{tabular}{@{}
  >{\raggedright\arraybackslash}p{(\linewidth - 16\tabcolsep) * \real{0.2511}}
  >{\raggedright\arraybackslash}p{(\linewidth - 16\tabcolsep) * \real{0.1404}}
  >{\raggedleft\arraybackslash}p{(\linewidth - 16\tabcolsep) * \real{0.0319}}
  >{\raggedleft\arraybackslash}p{(\linewidth - 16\tabcolsep) * \real{0.0426}}
  >{\raggedright\arraybackslash}p{(\linewidth - 16\tabcolsep) * \real{0.1787}}
  >{\raggedleft\arraybackslash}p{(\linewidth - 16\tabcolsep) * \real{0.0660}}
  >{\raggedleft\arraybackslash}p{(\linewidth - 16\tabcolsep) * \real{0.1149}}
  >{\raggedleft\arraybackslash}p{(\linewidth - 16\tabcolsep) * \real{0.1149}}
  >{\raggedleft\arraybackslash}p{(\linewidth - 16\tabcolsep) * \real{0.0596}}@{}}
\toprule\noalign{}
\begin{minipage}[b]{\linewidth}\raggedright
Pairs
\end{minipage} & \begin{minipage}[b]{\linewidth}\raggedright
Predictor
\end{minipage} & \begin{minipage}[b]{\linewidth}\raggedleft
\emph{k}
\end{minipage} & \begin{minipage}[b]{\linewidth}\raggedleft
Real \emph{r}
\end{minipage} & \begin{minipage}[b]{\linewidth}\raggedright
Simulated: mean \emph{r} {[}range{]}
\end{minipage} & \begin{minipage}[b]{\linewidth}\raggedleft
Mean \emph{sr} beyond real \emph{r}
\end{minipage} & \begin{minipage}[b]{\linewidth}\raggedleft
Mean \emph{sr} within pairs of factors (\(p_{\text{within}}\))
\end{minipage} & \begin{minipage}[b]{\linewidth}\raggedleft
The same without the stem (\(p_{\text{within}}\))
\end{minipage} & \begin{minipage}[b]{\linewidth}\raggedleft
LLMs with \(p_{\text{QAP}}\) \textless{} .05 (+ / −)
\end{minipage} \\
\midrule\noalign{}
All & Raw cosine & 276 & .471 & .472 {[}.368, .598{]} & .048 & .041
(.007) & .023 (.060) & 8 / 2 \\
& Keyed cosine & 276 & .960 & .899 {[}.721, .978{]} & .081 & .048 (.007)
& .029 (.025) & 12 / 0 \\
& SurveyBot3000 & 276 & .640 & .622 {[}.486, .735{]} & .049 & .016
(.367) & .023 (.160) & 9 / 2 \\
& NLI & 276 & .587 & .532 {[}.419, .581{]} & −.005 & .014 (.133) & .011
(.297) & 1 / 1 \\
Same factor & Cosine & 54 & .589 & .253 {[}−.078, .560{]} & .014 & .086
(.190) & .029 (.592) & \\
& SurveyBot3000 & 54 & .707 & .248 {[}−.123, .574{]} & −.058 & .003
(.962) & .039 (.542) & \\
& NLI & 54 & .319 & .108 {[}−.267, .361{]} & −.024 & .069 (.134) & .092
(.041) & \\
Different factors, same key & Cosine & 159 & .299 & .321 {[}−.111,
.637{]} & .188 & .141 (.032) & .088 (.090) & \\
& SurveyBot3000 & 159 & .377 & .286 {[}−.164, .718{]} & .117 & .029
(.643) & .059 (.326) & \\
& NLI & 159 & .286 & .146 {[}−.062, .274{]} & .012 & .004 (.923) & −.022
(.556) & \\
Opposite keys & Raw cosine & 63 & .208 & −.077 {[}−.472, .296{]} & −.128
& −.063 (.361) & −.063 (.272) & \\
& SurveyBot3000 & 63 & .060 & .301 {[}−.056, .729{]} & .288 & .074
(.279) & .054 (.334) & \\
& NLI & 63 & .312 & .138 {[}−.237, .404{]} & .070 & .145 (.002) & .130
(.004) & \\
\bottomrule\noalign{}
\end{tabular}
\par}

\emph{Note.} Predictors computed from the complete item texts, with the
common stem, except in the column without the stem. NLI = entailment
minus contradiction probability from a natural language inference
classifier. Real \emph{r} and simulated \emph{r} = zero-order Pearson
correlations between the semantic predictor and observed item
correlations across item pairs. Within single pair types, keyed and raw
cosine are identical (same factor and same key) or exact negatives
(opposite keys). \emph{sr} = semipartial correlation between the
simulated item correlations and the residual of the predictor on the
real item correlations (beyond real \emph{r}) or on the real item
correlations and the pairs of factors (within pairs of factors),
averaged across the 23 LLMs. \(p_{\text{within}}\) = two-sided test of
the mean \emph{sr} within pairs of factors against 99,999 permutations
of the items within their factors, with each permuted predictor
residualized again on the controls (Table~S6.9); only that of NLI among
opposite-key pairs is statistically significant after Holm's (1979)
correction for the 13 tests with the stem (adjusted \emph{p} = .021).
LLMs with \(p_{\text{QAP}}\) \textless{} .05 = numbers of LLMs with a
statistically significant positive or negative \emph{sr} beyond real
\emph{r} in double semi-partialing MRQAP with 4,999 item permutations
(with polarity and scale controls in Table~S6.8).

}

Beyond the real item correlations, the semantic predictors added little
(Table~6). In the MRQAP regressions, mean semipartial correlations were
.081 for keyed cosine, .049 for SurveyBot3000, .048 for raw cosine, and
−.005 for NLI, statistically significant and positive for 12, 9, 8, and
1 LLMs and negative for 0, 2, 2, and 1 LLMs, respectively. Controlling
also for pair polarity raised the positive counts to 18, 13, 13, and 1,
whereas controlling for a shared response scale lowered the positive
count of raw cosine from 8 to 3 (SurveyBot3000 unchanged at 9) and the
mean \emph{sr} of both (to .032 and .040), so part of the raw similarity
tracked the two response blocks rather than wording (Table~S6.8).
Without the common stem, the predictors gave similar increments (mean
\(sr\) = .078, .069, .043, and .008).

Within pairs of factors, tested by permuting the items within their
factors (Table~S6.9), the increments were smaller for keyed cosine and
SurveyBot3000 and similar for raw cosine and NLI (mean \(sr\) = .048,
.016, .041, and .014; \(p = .007\), .367, .007, and .133), and without
the stem they were .029, .023, .023, and .011 (\(p = .025\), .160, .060,
and .297). The two cosine increments reached \(p < .05\) but not Holm's
threshold (adjusted \(p = .082\) for both); of the 13 tests of the
predictors with the stem (across all pairs and within pair types), only
that of NLI among opposite-key pairs remained statistically significant
after Holm's correction (see below). Much of the whole-matrix increments
of keyed cosine and SurveyBot3000 thus reflected differences between
pairs of factors, which the factor and key structure of the items
produces, rather than the wording of particular items within them.

Stratifying by pair type showed differences in zero-order associations
that whole-matrix summaries conceal, but within pairs of factors the
semantic increments were small, and only one, among opposite-key pairs,
was statistically significant after correction for multiple tests
(Figure~3\label{mention:figure-3}; Table~S6.9). First, within factors
(54 pairs), semantic similarity tracked simulated correlations much more
weakly than real correlations (cosine: mean \(r = .253\) vs.~.589;
SurveyBot3000: .248 vs.~.707; NLI: .108 vs.~.319), with small
semipartial correlations beyond real covariance (mean \(sr = .014\),
\(-.058\), and \(-.024\); within pairs of factors, .086, .003, and .069,
all \(p > .13\)). The weaker tracking did not reflect a restricted
range: simulated same-factor correlations were higher than real ones
(mean \(r = .62\) vs.~.46; higher for 22 of 23 LLMs) and also varied
more across the 54 pairs (\emph{SD} = .06 to .38 vs.~.09; larger for 22
of 23 LLMs), and this additional variation was largely unrelated to item
wording.

\figurefloat{\label{float:figure-3}

\textbf{Figure~3}

\emph{Zero-Order and Semipartial Associations Between Semantic
Predictors and Item Correlations, Across All Pairs and by Pair Type}

\pandocbounded{\includegraphics[keepaspectratio]{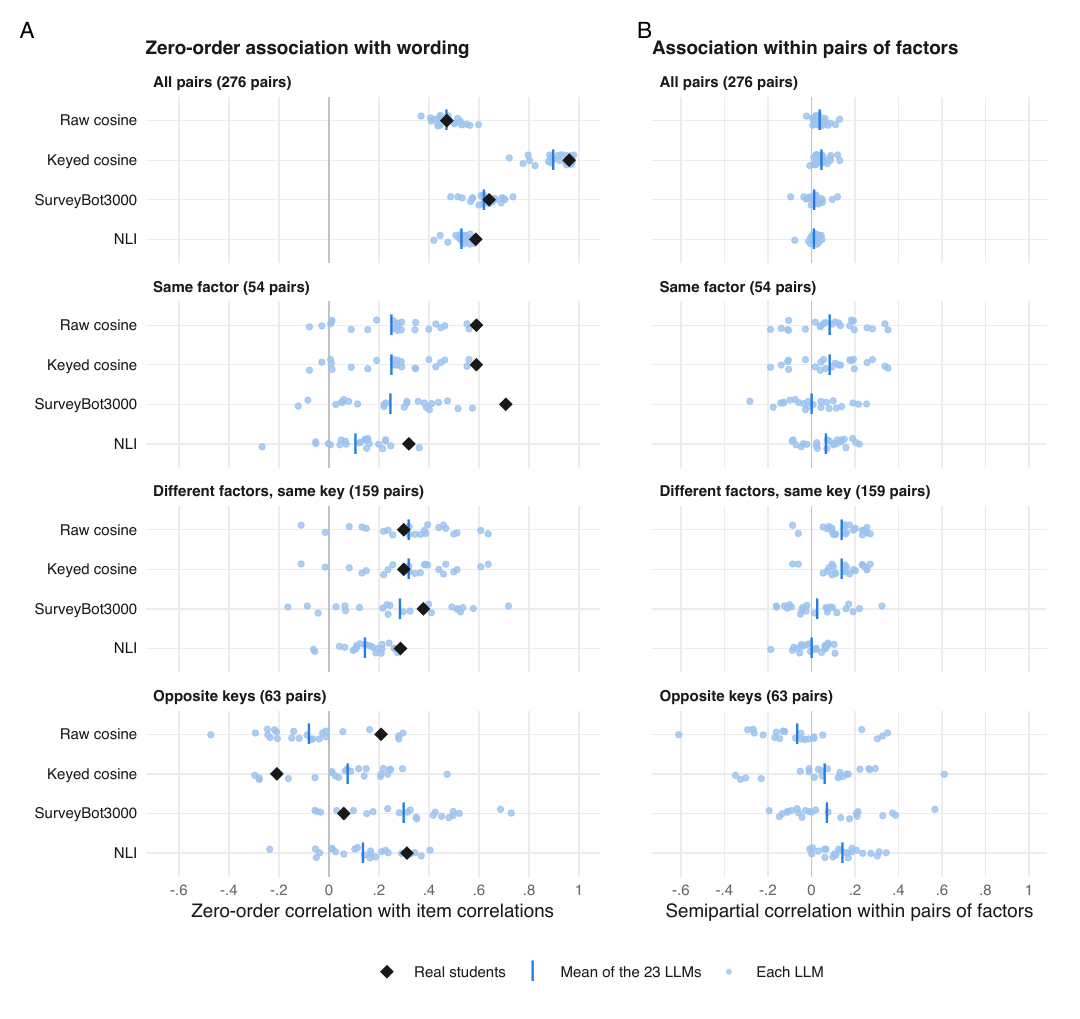}}

\emph{Note.} (A) Zero-order correlations between the four semantic
predictors computed with the common stem (raw cosine; keyed cosine, the
raw cosine with its sign reversed for opposite-key pairs; SurveyBot3000;
and NLI) and the item correlations of real students (diamonds) and of
each of the 23 LLMs (dots; vertical bars mark the mean across LLMs),
across all 276 pairs and within each pair type, where keyed cosine
equals raw cosine or its negative. (B) Semipartial correlations of the
simulated item correlations with each predictor residualized on the real
item correlations and on the pairs of factors (hence no real-student
values). The means for raw and keyed cosine across all pairs (both
\(p = .007\)), for cosine among cross-factor same-key pairs
(\(p = .032\)), and for NLI among opposite-key pairs (\(p = .002\))
differed from those of within-factor permutations at \(p < .05\), and
only the last after Holm's (1979) correction (Table~S6.9).

}

Second, across different factors sharing the same key (159 pairs),
cosine similarity correlated about as strongly with simulated (.321) as
with real (.299) item correlations and had the largest mean semipartial
correlation beyond real covariance (\(sr = .188\); SurveyBot3000: .117),
a pattern consistent with wording overlap raising cross-factor
correlations; within pairs of factors, however, the cosine increment was
.141 (\(p = .032\); Holm-adjusted \(p = .323\)), and without the stem
.088 (\(p = .090\)).

Third, among opposite-key pairs (63 pairs of an engagement and a
disengagement item), the zero-order gradients differed in sign: among
real students, higher raw cosine similarity went with less negative
correlations (\(r = .208\)), whereas for 18 of the 23 LLMs it went with
more negative correlations (mean \(r = -.077\); mean \(sr = -.128\)),
and SurveyBot3000 predicted the simulated correlations more strongly
than the real ones (mean \(r = .301\) vs.~.060; mean \(sr = .288\)).
Within pairs of factors, these two increments shrank (cosine \(-.063\)
and SurveyBot3000 .074; \(p = .361\) and .279), whereas that of NLI was
.145 (\(p = .002\); Holm-adjusted \(p = .021\); without the stem, .130,
\(p = .004\)) and positive for 22 of the 23 LLMs: where the texts of an
engagement and a disengagement item contradicted each other more (lower
entailment minus contradiction probability), simulated correlations were
more negative than the real correlations and the pairs of factors
predicted.

These tests indicate that the wording increments within pairs of factors
were small but not absent. Several increments within pairs of factors
had the same sign in nearly every LLM: keyed cosine across all pairs
(positive for 22 of the 23 LLMs, with and without the stem), cosine
among cross-factor same-key pairs (21), and NLI among opposite-key pairs
(22; Table~S6.9). Because the 23 LLMs generated responses to the same
items and were compared with the same real correlations, however, this
consistency is not independent replication. In magnitude, these
increments accounted for little variance. Across all pairs, where the
real correlations and the pairs of factors accounted for 92\% of the
variance of the simulated item correlations on average, a semipartial
correlation of .048 corresponds to 0.2\% of that variance (.029 without
the stem, under 0.1\%) and a partial correlation of .17 relative to the
variance they left; the largest increments within a pair type, .141 and
.145, correspond to 2.0\% and 2.1\% of the variance within their pair
types and to partial correlations of .20 and .19.

Finally, the tests had limited power. With 24 items, two of the five
factors having only three, permutations within factors gave wide null
distributions for the tests with the stem (\emph{SD}s of .010 to .018
across all pairs and .037 to .067 within pair types), so a test would
have passed Holm's threshold for the smallest \(p\) value (.05/13) only
at a mean semipartial correlation of about .03 to .05 across all pairs,
or .10 to .19 within a pair type (Table~S6.9). Holm's correction, which
holds under any dependence among tests, is also conservative for these
overlapping tests: the tests across all pairs combine the three pair
types, and raw and keyed cosine coincide on the 213 same-key pairs.

\subsection{Multidimensional Fidelity Profiles and Item-Level
Discrepancies
(RQ4)}\label{multidimensional-fidelity-profiles-and-item-level-discrepancies-rq4-1}

On the common benchmark-anchored scale (0 = null floor, 1 = real-student
sampling ceiling), the six fidelity criteria diverged. Every LLM scored
above the null floor on structural fidelity (0.56 to 0.84; ceiling RMSD
= .021, floor = .691) and correlational fidelity (0.07 to 0.72; ceiling
SRMR = .026, floor = .367). Marginal fidelity spanned \(-0.92\) to
\(0.75\), with six LLMs departing further from real item means than
uniform random responses. By contrast, 22 of 23 LLMs scored below the
null floor on within-profile dispersion (\(-8.68\) to \(0.20\); ceiling
= .020 and floor = .185 in mean \(|\log \text{SD ratio}|\)): uniform
responses exceed the real students' within-profile \emph{SD}s only
moderately, so the floor lies .165 above the ceiling, whereas the LLMs'
underdispersion departed much further from real student variability.
Every LLM scored below the null floor on group-difference fidelity
(\(-2.48\) to \(-0.28\), because within-dataset Cohen's \(d\) combined
larger subgroup differences with compressed within-group variance) and
on global distinguishability (\(-0.031\) to \(-0.009\);
Table~7\label{mention:table-7}).

\widetable{\scriptsize}{\label{float:table-7}

\textbf{Table~7}

\emph{Fidelity Profiles of 23 LLMs (0 = Null Floor, 1 = Real Sampling
Ceiling) and Rankings by Three Composites}

{\centering
\begin{tabular}{@{}
  >{\raggedright\arraybackslash}p{(\linewidth - 18\tabcolsep) * \real{0.1741}}
  >{\raggedleft\arraybackslash}p{(\linewidth - 18\tabcolsep) * \real{0.0647}}
  >{\raggedleft\arraybackslash}p{(\linewidth - 18\tabcolsep) * \real{0.0763}}
  >{\raggedleft\arraybackslash}p{(\linewidth - 18\tabcolsep) * \real{0.0945}}
  >{\raggedleft\arraybackslash}p{(\linewidth - 18\tabcolsep) * \real{0.0746}}
  >{\raggedleft\arraybackslash}p{(\linewidth - 18\tabcolsep) * \real{0.0763}}
  >{\raggedleft\arraybackslash}p{(\linewidth - 18\tabcolsep) * \real{0.1294}}
  >{\raggedright\arraybackslash}p{(\linewidth - 18\tabcolsep) * \real{0.0746}}
  >{\raggedright\arraybackslash}p{(\linewidth - 18\tabcolsep) * \real{0.1227}}
  >{\raggedright\arraybackslash}p{(\linewidth - 18\tabcolsep) * \real{0.1128}}@{}}
\toprule\noalign{}
\begin{minipage}[b]{\linewidth}\raggedright
LLM
\end{minipage} & \begin{minipage}[b]{\linewidth}\raggedleft
Marginal
\end{minipage} & \begin{minipage}[b]{\linewidth}\raggedleft
Dispersion
\end{minipage} & \begin{minipage}[b]{\linewidth}\raggedleft
Correlational
\end{minipage} & \begin{minipage}[b]{\linewidth}\raggedleft
Structural
\end{minipage} & \begin{minipage}[b]{\linewidth}\raggedleft
Group differences
\end{minipage} & \begin{minipage}[b]{\linewidth}\raggedleft
Distinguishability
\end{minipage} & \begin{minipage}[b]{\linewidth}\raggedright
Mean score: rank {[}95\% CI{]}
\end{minipage} & \begin{minipage}[b]{\linewidth}\raggedright
Floored mean (rank {[}95\% CI{]})
\end{minipage} & \begin{minipage}[b]{\linewidth}\raggedright
Mean rank {[}95\% CI{]}
\end{minipage} \\
\midrule\noalign{}
Llama 3.1 8B & −0.33 & 0.20 & 0.58 & 0.71 & −0.41 & −0.009 & 2 {[}1,
2{]} & 0.25 (15 {[}13, 17{]}) & 8.0 {[}7.2, 9.3{]} \\
Qwen2.5 72B & 0.51 & −4.54 & 0.54 & 0.80 & −1.66 & −0.029 & 8 {[}5,
10{]} & 0.31 (6 {[}3, 8{]}) & 8.3 {[}6.3, 9.7{]} \\
Llama 3.3 70B & 0.49 & −8.10 & 0.23 & 0.61 & −2.48 & −0.031 & 23 {[}19,
23{]} & 0.22 (18 {[}17, 20{]}) & 19.8 {[}18.7, 20.2{]} \\
Phi-4 & 0.33 & −4.07 & 0.71 & 0.81 & −1.78 & −0.030 & 6 {[}4, 8{]} &
0.31 (5 {[}3, 9{]}) & 8.2 {[}6.3, 9.2{]} \\
DeepSeek-V3 & 0.58 & −4.67 & 0.56 & 0.83 & −0.79 & −0.030 & 4 {[}4, 6{]}
& 0.33 (2 {[}1, 4{]}) & 5.8 {[}4.3, 6.7{]} \\
Gemma 3 27B & −0.92 & −6.22 & 0.58 & 0.74 & −1.16 & −0.031 & 17 {[}15,
18{]} & 0.22 (19 {[}18, 20{]}) & 14.2 {[}12.7, 15.8{]} \\
gpt-oss-120b & 0.60 & −5.53 & 0.60 & 0.69 & −1.52 & −0.031 & 10 {[}9,
13{]} & 0.31 (4 {[}3, 6{]}) & 11.2 {[}9.8, 12.5{]} \\
Mistral Small 4 & −0.25 & −2.42 & 0.72 & 0.84 & −0.77 & −0.025 & 3 {[}3,
3{]} & 0.26 (13 {[}11, 15{]}) & 5.3 {[}5.2, 7.0{]} \\
Gemma 4 31B & 0.48 & −7.97 & 0.26 & 0.70 & −1.91 & −0.031 & 20 {[}19,
23{]} & 0.24 (16 {[}14, 18{]}) & 17.8 {[}16.2, 18.8{]} \\
Nemotron 3.5 Lightning & 0.47 & −0.46 & 0.41 & 0.78 & −0.28 & −0.021 & 1
{[}1, 2{]} & 0.28 (11 {[}9, 12{]}) & 6.8 {[}5.8, 7.8{]} \\
Granite 4.2 8B & −0.60 & −4.84 & 0.21 & 0.59 & −0.66 & −0.031 & 12 {[}9,
15{]} & 0.13 (22 {[}22, 23{]}) & 16.5 {[}15.7, 18.0{]} \\
GLM-5.3 Flash & 0.59 & −6.41 & 0.62 & 0.80 & −0.85 & −0.030 & 11 {[}9,
13{]} & 0.34 (1 {[}1, 2{]}) & 7.5 {[}6.3, 9.5{]} \\
MiMo V2.6 Pro & 0.29 & −5.29 & 0.52 & 0.80 & −0.83 & −0.030 & 9 {[}5,
11{]} & 0.27 (12 {[}9, 14{]}) & 9.0 {[}7.3, 10.2{]} \\
DeepSeek-V4.1 Flash & 0.28 & −4.77 & 0.44 & 0.78 & −1.02 & −0.030 & 7
{[}5, 9{]} & 0.25 (14 {[}12, 17{]}) & 10.5 {[}9.5, 11.8{]} \\
Inkling 2 Mini & 0.62 & −6.14 & 0.55 & 0.74 & −1.52 & −0.031 & 13 {[}12,
15{]} & 0.32 (3 {[}2, 6{]}) & 10.5 {[}9.3, 12.0{]} \\
Hy4 Flash & 0.53 & −6.50 & 0.46 & 0.77 & −1.32 & −0.031 & 14 {[}11,
15{]} & 0.29 (8 {[}5, 10{]}) & 12.0 {[}10.5, 14.0{]} \\
Qwen4 35B-A3B & −0.20 & −5.60 & 0.07 & 0.71 & −1.77 & −0.031 & 16 {[}15,
18{]} & 0.13 (23 {[}22, 23{]}) & 18.2 {[}16.0, 19.0{]} \\
GPT-4o mini & 0.48 & −4.61 & 0.40 & 0.56 & −0.78 & −0.030 & 5 {[}4, 8{]}
& 0.24 (17 {[}13, 17{]}) & 11.3 {[}10.3, 12.5{]} \\
Claude Haiku 4.5 & 0.34 & −7.56 & 0.13 & 0.73 & −2.25 & −0.031 & 22
{[}19, 23{]} & 0.20 (20 {[}19, 21{]}) & 18.2 {[}16.8, 19.5{]} \\
Gemini 3 Flash & 0.60 & −6.83 & 0.32 & 0.78 & −1.04 & −0.030 & 15 {[}13,
16{]} & 0.28 (10 {[}7, 12{]}) & 11.3 {[}9.5, 13.2{]} \\
Gemini 3.5 Flash-Lite & 0.75 & −7.44 & 0.29 & 0.76 & −1.68 & −0.031 & 18
{[}16, 18{]} & 0.30 (7 {[}3, 9{]}) & 13.7 {[}12.0, 15.0{]} \\
GPT-6 Luna & 0.57 & −8.68 & 0.44 & 0.72 & −1.53 & −0.031 & 21 {[}19,
23{]} & 0.29 (9 {[}7, 13{]}) & 15.8 {[}15.0, 17.7{]} \\
Claude Haiku 5.5 & −0.07 & −8.01 & 0.39 & 0.78 & −1.51 & −0.031 & 19
{[}19, 23{]} & 0.19 (21 {[}20, 21{]}) & 16.0 {[}14.2, 17.5{]} \\
\bottomrule\noalign{}
\end{tabular}
\par}

\emph{Note.} Discrepancy ceilings and floors: marginal (mean
\textbar SMD\textbar) .031 and .650; dispersion (mean \textbar log
\emph{SD} ratio\textbar) .020 and .185; correlational (SRMR) .026 and
.367; structural (parameter RMSD, ML point estimates as under MLR) .021
and .691; group differences (mean \textbar Δ\emph{d}\textbar) .090 and
.231; distinguishability (AUC) .500 and .985. The floored mean truncates
negative scores at 0 prior to averaging. Confidence intervals come from
200 cluster-bootstrap resamples of classrooms and profiles (with normal
draws from the clustered standard error of each AUC). Kendall's \emph{W}
= .414 (\emph{p} \textless{} .001; .358 excluding distinguishability).
Split-half correlations between replicates 1--10 and 11--20 ranged from
.971 to 1.000.

}

Consistent with these contrasting profiles, concordance across the six
criteria was only moderate (Kendall's \(W = .414\),
\(\chi^2[22] = 54.6\), \(p < .001\); \(W = .358\) excluding
distinguishability). Distinguishability was kept among the criteria even
though an AUC near 1 shows that two sources can be told apart, not how
far apart they are: its scores differed little across LLMs (\(-0.031\)
to \(-0.009\)), so its ranks rest on small differences in AUC, which is
why the concordance is also given without it. Rank correlations across
LLMs were strongest between dispersion and distinguishability
(\(\rho = .82\)), dispersion and group differences (\(\rho = .62\),
partly because both reflect compressed simulated \emph{SD}s), and
correlational fidelity and distinguishability (\(\rho = .58\)), whereas
marginal fidelity was nearly orthogonal or negatively related to every
other criterion (\(\rho = -.34\) to \(.04\)).

Expressing the simulated group differences on the real students' scale
instead (Table~S7.5, Panel B) removed the overlap with dispersion
(\(\rho = -.33\)), left 11 rather than all 23 LLMs below the
group-difference floor (scores \(-0.54\) to 0.66), and lowered
concordance to \(W = .341\), whereas the rankings by the three
composites changed little (rank correlations of .99, .84, and .94 with
those of Table~7).

The rankings of the LLMs therefore depended considerably on how the
criteria were aggregated (rank correlations between composites ranging
from .34 to .87; Figure~4A\label{mention:figure-4}, with the criterion
scores in Figure~4B). Because large negative dispersion scores weighed
heavily in the unweighted mean score, that composite ranked Nemotron 3.5
Lightning first (rank 1, 95\% CI {[}1, 2{]}), Llama 3.1 8B second (2,
{[}1, 2{]}), and Mistral Small 4 third (3, {[}3, 3{]}). Truncating
negative scores at 0 effectively restricted the composite to marginal,
correlational, and structural fidelity, lifting GLM-5.3 Flash (rank 1,
{[}1, 2{]}), DeepSeek-V3 (2, {[}1, 4{]}), and Inkling 2 Mini (3, {[}2,
6{]}) to the top while dropping Llama 3.1 8B to 15th ({[}13, 17{]}). The
mean of the six criterion ranks (\(\rho = .99\) without
distinguishability) placed Mistral Small 4 first (5.3, {[}5.2, 7.0{]}),
followed by DeepSeek-V3 (5.8, {[}4.3, 6.7{]}), Nemotron 3.5 Lightning
(6.8, {[}5.8, 7.8{]}), and GLM-5.3 Flash (7.5, {[}6.3, 9.5{]}). Only the
bottom tier was stable across aggregation rules: Llama 3.3 70B, Claude
Haiku 4.5, Gemma 4 31B, Qwen4 35B-A3B, Claude Haiku 5.5, and Gemma 3 27B
placed in the bottom third under all three composites (all but Claude
Haiku 5.5 also with group differences on the real students' scale).

\figurefloat{\label{float:figure-4}

\textbf{Figure~4}

\emph{Rankings of 23 LLMs Under Three Aggregation Composites and Their
Six-Criterion Fidelity Profiles}

\pandocbounded{\includegraphics[keepaspectratio]{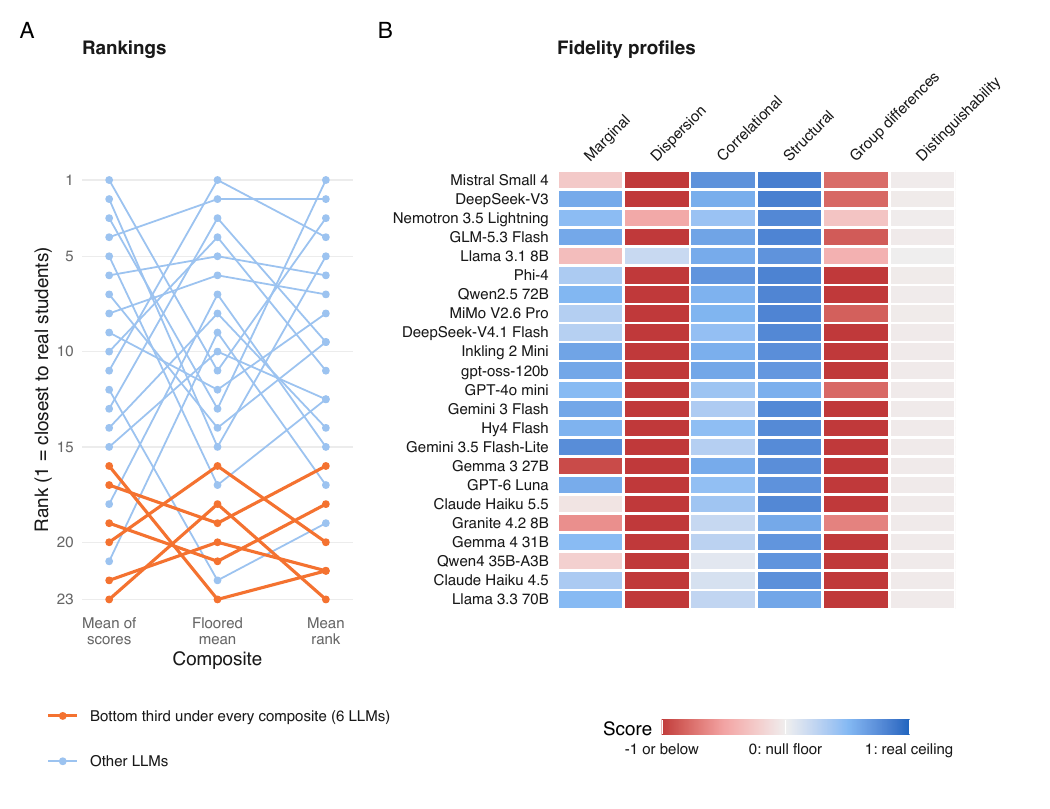}}

\emph{Note.} (A) Rank of each LLM (1 = closest to real students) across
three composites: unweighted mean of the six criterion scores, floored
mean (negative scores truncated at 0), and mean of the six criterion
ranks; orange trajectories trace the six LLMs falling in the bottom
third under every composite. (B) Criterion scores (1 = real sampling
ceiling, 0 = null floor; values below \(-1\) are displayed at \(-1\),
with exact values in Table~7), ordered vertically by mean rank (ties by
unweighted mean score) to align row by row with the right margin of
Panel A. LLMs with equal mean ranks share their average rank
(DeepSeek-V4.1 Flash and Inkling 2 Mini, GPT-4o mini and Gemini 3 Flash,
and Qwen4 35B-A3B and Claude Haiku 4.5).

}

Split-half analyses indicated that these ranking differences reflected
differences among the criteria rather than sampling variation among
replicates. Criterion scores computed independently from replicates
1--10 versus replicates 11--20 correlated from .971 (structural
fidelity) to 1.000 (marginal fidelity), with rank correlations of .856
(distinguishability) to .998 (correlational fidelity), Spearman--Brown
reliabilities of .985 to 1.000, and composite correlations of .998
(unweighted mean) and .996 (floored mean). Halving the replicate budget
to 10 per profile would therefore have produced nearly identical
evaluations of the LLMs.

Decompositions of the item-level discrepancies showed that they depended
jointly on LLMs and items. In the REML variance components of the 23 ×
24 discrepancy matrices, LLMs accounted for 35.9\% to 78.8\% of
discrepancy variance (43.8\% for \(|\text{SMD}|\), 35.9\% for TVD,
78.8\% for \(|\log \text{SD ratio}|\), and 55.8\% for item correlation
RMSD), items for 2.9\% to 25.1\% (highest for TVD), and LLM × item
interactions for 17.2\% to 44.2\% (lowest for
\(|\log \text{SD ratio}|\); Table~S7.7).

The six items hardest to simulate by mean \(|\text{SMD}|\)
(Table~8\label{mention:table-8}) were all 7-point Cognitive Engagement
items (CE2, CE1, CE4, CE7, CE3, and CE5), with mean \(|\text{SMD}|\) of
0.61 to 0.81, \(|\log \text{SD ratio}|\) of 1.02 to 1.21 (within-profile
\emph{SD} ratios of about 0.30 to 0.36), and TVD of 0.59 to 0.66. The
six items with the smallest mean \(|\text{SMD}|\) were all 5-point
frequency items (AE3, AE1, DE1, DE3, BC1, and DE2; 0.28 to 0.38),
although the three Disengagement items still showed the largest
correlation discrepancies (RMSD = 0.236 to 0.248) alongside strong
variance compression (\(|\log \text{SD ratio}| = 1.00\) to 1.15).

\portraittable{\small}{\label{float:table-8}

\textbf{Table~8}

\emph{Items Hardest and Easiest to Simulate Across 23 LLMs, Ranked by
Mean \textbar SMD\textbar{}}

{\centering
\begin{tabular}{@{}
  >{\raggedleft\arraybackslash}p{(\linewidth - 14\tabcolsep) * \real{0.0665}}
  >{\raggedright\arraybackslash}p{(\linewidth - 14\tabcolsep) * \real{0.3353}}
  >{\raggedleft\arraybackslash}p{(\linewidth - 14\tabcolsep) * \real{0.0809}}
  >{\raggedleft\arraybackslash}p{(\linewidth - 14\tabcolsep) * \real{0.0809}}
  >{\raggedleft\arraybackslash}p{(\linewidth - 14\tabcolsep) * \real{0.0694}}
  >{\raggedleft\arraybackslash}p{(\linewidth - 14\tabcolsep) * \real{0.0896}}
  >{\raggedleft\arraybackslash}p{(\linewidth - 14\tabcolsep) * \real{0.1358}}
  >{\raggedleft\arraybackslash}p{(\linewidth - 14\tabcolsep) * \real{0.1416}}@{}}
\toprule\noalign{}
\begin{minipage}[b]{\linewidth}\raggedleft
Rank
\end{minipage} & \begin{minipage}[b]{\linewidth}\raggedright
Item (factor, scale)
\end{minipage} & \begin{minipage}[b]{\linewidth}\raggedleft
Mean \textbar SMD\textbar{}
\end{minipage} & \begin{minipage}[b]{\linewidth}\raggedleft
LLMs with \textbar SMD\textbar{} \textgreater{} 0.50
\end{minipage} & \begin{minipage}[b]{\linewidth}\raggedleft
Mean TVD
\end{minipage} & \begin{minipage}[b]{\linewidth}\raggedleft
Mean \textbar log \emph{SD} ratio\textbar, within profiles
\end{minipage} & \begin{minipage}[b]{\linewidth}\raggedleft
Mean correlation RMSD
\end{minipage} & \begin{minipage}[b]{\linewidth}\raggedleft
C2ST importance (\%)
\end{minipage} \\
\midrule\noalign{}
1 & CE2 (cognitive, 1--7) & 0.81 & 16 & 0.62 & 1.02 & 0.198 & 8.2 \\
2 & CE1 (cognitive, 1--7) & 0.77 & 15 & 0.64 & 1.17 & 0.216 & 8.0 \\
3 & CE4 (cognitive, 1--7) & 0.74 & 17 & 0.66 & 1.15 & 0.208 & 9.5 \\
4 & CE7 (cognitive, 1--7) & 0.66 & 13 & 0.61 & 1.11 & 0.199 & 6.9 \\
5 & CE3 (cognitive, 1--7) & 0.62 & 11 & 0.61 & 1.18 & 0.211 & 5.9 \\
6 & CE5 (cognitive, 1--7) & 0.61 & 15 & 0.59 & 1.21 & 0.207 & 5.2 \\
19 & DE2 (disengagement, 1--5) & 0.38 & 7 & 0.47 & 1.11 & 0.248 & 4.2 \\
20 & BC1 (compliance, 1--5) & 0.35 & 5 & 0.45 & 1.01 & 0.186 & 2.2 \\
21 & DE3 (disengagement, 1--5) & 0.34 & 6 & 0.38 & 1.00 & 0.236 & 2.3 \\
22 & DE1 (disengagement, 1--5) & 0.34 & 5 & 0.46 & 1.15 & 0.236 & 3.4 \\
23 & AE1 (affective, 1--5) & 0.33 & 4 & 0.42 & 1.15 & 0.199 & 2.4 \\
24 & AE3 (affective, 1--5) & 0.28 & 3 & 0.44 & 1.10 & 0.208 & 1.6 \\
\bottomrule\noalign{}
\end{tabular}
\par}

\emph{Note.} Ranks 1--6 denote the six hardest and ranks 19--24 the six
easiest of the 24 CEI items. TVD = total variation distance between
weighted simulated and real category distributions. \textbar log
\emph{SD} ratio\textbar{} = absolute log ratio of the simulated to the
real pooled within-profile item \emph{SD} in Grades 4--9. C2ST
importance = mean share of random-forest permutation importance across
the 23 LLMs (all eight CE items combined: 52\%). REML variance
components of the item-level discrepancies, as percentages of their sum,
are in Table~S7.7.

}

\section{Discussion}\label{discussion}

We examined the results of conventional measurement diagnostics applied
to survey responses generated by LLMs. Across 23 LLMs, routine
structural diagnostics suggested adequate measurement quality: the
five-factor model fit better than a one-factor model for every LLM,
internal consistency (\(\omega\)) was high, scaled WLSMV CFI was .95 or
higher for 19 of the 22 LLMs for which it was defined, scaled RMSEA was
at most .076, and 13 LLMs met conventional change-in-fit criteria for
scalar invariance with real students. More stringent diagnostics did not
support this conclusion. The responses of 19 LLMs yielded unconstrained
Heywood cases under WLSMV; Savalei's (2021) robust categorical fit
indices were undefined for 19 LLMs and indicated worse fit than for real
students for the remaining four; and no LLM met the criteria for scalar
invariance under continuous MLR. A grouped classifier separated every
LLM's responses almost perfectly from both real students' responses and
uniform random responses. Read together with the fidelity criteria,
these results indicate that the LLMs' responses carried information
beyond equal-probability random draws but did not reproduce real
students' responses. Every LLM's item correlations and factor structure
were closer to real students' than those of the null generators were,
and 17 LLMs' item means were closer to real students' than uniform
random responses were; yet for 22 LLMs, within-profile dispersion
departed further from real students' than that of uniform random
responses, and every LLM's responses remained identifiable as simulated.
The choice of the generating LLM also accounted for more than three
times the item variance attributable to student profiles. The
substantive conclusion of a validation study thus depends on the
diagnostic procedures used.

\subsection{Relation to Prior Psychometric
Research}\label{relation-to-prior-psychometric-research}

These findings extend several patterns emerging across recent AI
measurement scholarship. Johnson et al.~(2026) documented scale shifts
and reduced person-level variability on a single social-emotional
assessment; across 23 LLMs, compressed within-profile dispersion was
accompanied by problems at every stage of the psychometric analysis:
empty response categories, category collapsing, near-one polychoric
correlations, unconstrained Heywood cases, inflated or undefined scaled
WLSMV fit, elevated between-profile ICCs, and ceiling-level classifier
separability. Larger and newer LLMs did not show less compression: their
between-profile differences tended to be larger (\(\rho = .43\) with
release date and .44 with parameter count) while their within-profile
variability did not increase, consistent with evidence that
LLM-generated answers to opinion polls show strong bias and low variance
within topics (Boelaert et al., 2025) and depart from human response
biases (Tjuatja et al., 2024).

The divergence between WLSMV and MLR invariance conclusions is
consistent with methodological work on fit indices for ordered
categorical data. Prior studies show that, for the same
misspecification, WLSMV-based CFI and RMSEA indicate better fit than
their normal-theory counterparts (Savalei, 2021; Xia \& Yang, 2019),
that fit-index values depend on measurement quality (McNeish et al.,
2018), and that change-in-fit criteria perform poorly under WLSMV when
the factor model is misspecified (Sass et al., 2014) and need adjustment
for ordered categorical indicators across many groups (Rutkowski \&
Svetina, 2017). In the simulated data, this vulnerability was
considerable: all 13 LLMs that passed WLSMV scalar invariance did so
with improper configural solutions, whereas every LLM with a proper
configural solution failed, and the 11 of the 13 whose bounded refits
converged passed again (nine with every latent correlation below 1, and
Gemma 4 31B and Granite 4.2 8B with largest latent correlations of 1.007
and 1.001), so the result did not depend on the improper unconstrained
estimates. Relying uncritically on scaled WLSMV change-in-fit benchmarks
can therefore create an inverse selection bias, under which the most
degenerate simulated covariance matrices are the most likely to pass.

In the generalizability analyses, treating the LLM as a measurement
facet extends recent automated-scoring findings (Jiao et al., 2026) into
respondent simulation. Because 45.6\% of standardized item variance
involved the generating LLM (27.0\% main effect plus 18.5\%
interactions), construct or persona properties cannot be separated from
LLM-specific artifacts in simulation studies that use a single LLM.
Moreover, the distinction between the G and D coefficients (Brennan,
2001) shows a further design constraint: while three to five LLMs with
five replicates each suffice for dependable relative rankings of student
profiles (G coefficients of .82 to .88), large LLM-level mean offsets
render absolute score estimates from one LLM, or even from 10 LLMs,
undependable (D coefficients of .73 or less), and a D coefficient of .80
would require at least 16 LLMs even with 50 replicates per profile.
These values describe the mean of all 24 items; for the five subscales
and single items drawn from them, the usual focus of item piloting, one
LLM gave G coefficients of .47 to .72 and D coefficients of .11 to .37
(Table~S5.7).

Two cautions apply to these coefficients. They measure the precision of
profile means around the average of the LLMs, not their accuracy: a
design with a D coefficient of .86 estimates the consensus of the LLMs
dependably even where that consensus lies far from real students, as it
did for the level of Cognitive Engagement, which 22 of the 23 LLMs
placed below the real mean. And the universe to which they generalize is
one that the 23 LLMs represent only loosely: they are a purposive sample
of releases from 14 developers, four from Google and three from OpenAI,
so LLMs from one developer may resemble one another more than random
draws would, and the variance among these LLMs may understate that among
developers.

Finally, the semantic MRQAP findings qualify recent work linking lexical
similarity to psychometric structure (Arnulf et al., 2014; Hommel \&
Arslan, 2025; Kilmen \& Bulut, 2025; Wulff \& Mata, 2025). Item wording
added little to the real item correlations in predicting the simulated
ones, and once the predictors were compared within pairs of factors and
the items permuted within their factors, one increment remained
statistically significant after correction for multiple tests: among
pairs of an engagement and a disengagement item, simulated correlations
were more negative where the item texts contradicted each other more,
consistent with wording altering the gradient among opposite-keyed
items, though the increment was small (a mean semipartial correlation of
.145). With 24 items, these tests could detect only moderate increments,
so the other results indicate that the wording effects beyond the real
correlations were small (across all pairs, mean semipartial correlations
of .05 or less within pairs of factors), not that they were absent.
Within factors, wording tracked simulated correlations less closely than
real ones even though the simulated within-factor correlations were
higher for 22 of 23 LLMs, and the cosine increment among cross-factor
same-key pairs that suggested wording overlap was small within pairs of
factors and smaller without the common stem. The simulated correlations
thus departed from the real ones mainly along the factor and key
structure of the items (for example, through higher correlations within
factors) rather than along their wording.

A test of semantic confounding therefore needs permutations that respect
that structure and a statistic whose permutation distribution is
centered under them: permutations within factors keep the mean of any
pairwise quantity within each pair of factors, so a predictor whose mean
differs between pairs of factors must be residualized on them, or the
test compares the observed statistic with a distribution centered
elsewhere. The same permutations do not keep that residual orthogonal to
the real correlations, so each permuted residual must also be
residualized again on the controls, as in double semi-partialing (Dekker
et al., 2007): without that step, the null distributions of the 13 tests
here were 25\% to 50\% wider, and no test was statistically significant
after Holm's correction (Table~S6.9).

\subsection{Five Standards for Evaluating Simulated Survey
Data}\label{five-standards-for-evaluating-simulated-survey-data}

On the basis of these results, we propose five standards for proposals
and evaluations of LLM-simulated survey data:

\begin{enumerate}
\def\labelenumi{\arabic{enumi}.}
\tightlist
\item
  \emph{Inspect raw response distributions and estimation admissibility
  before interpreting fit.} Report the share of distinct response
  vectors, unused response categories (and the share of human
  respondents who used them), zero-variance or duplicated items,
  unconstrained Heywood cases (F. Chen et al., 2001), and near-one
  polychoric correlations. Whenever category sparsity or near-degenerate
  polychoric matrices occur, scaled WLSMV fit indices and conventional
  change-in-fit invariance thresholds are unreliable; accompany ordinal
  factor models with Savalei's (2021) robust categorical indices,
  continuous MLR estimation, and a cluster-grouped classifier two-sample
  test calibrated against random baselines.
\item
  \emph{Account for prompt-replicate clustering and sample across
  multiple LLMs.} Treat replicates of a shared prompt as nested within
  clusters in standard error estimation, cross-validation, and bootstrap
  resampling to prevent pseudoreplication (Hurlbert, 1984; Z. Wang,
  2026). Report both the G coefficient and the D coefficient across LLM
  and replicate facets, as measures of precision around the average of
  the LLMs rather than of accuracy against human data: claims
  generalizing beyond a single LLM require ensembles of LLMs from
  several developers, substantially more LLMs are needed whenever
  absolute score levels rather than rank orders are interpreted, and
  only a human criterion sample can show whether the average of the LLMs
  is right.
\item
  \emph{Decompose covariance into within-profile and between-profile
  components.} Report item intraclass correlations across persona
  profiles alongside the fit of the factor model to the pooled
  within-profile covariance matrix (B. O. Muthén, 1994), because
  acceptable total-matrix fit can arise solely from systematic
  between-profile offsets while individual-level covariance remains
  poorly structured.
\item
  \emph{Test semantic confounding against the factor structure.}
  Evaluate text-embedding and zero-shot semantic predictors by
  permutation-based matrix regression (Dekker et al., 2007) that
  controls for human item correlations, report positive and negative
  effects separately, compute the predictors with and without shared
  stems, and control for shared response scales. Test the increments,
  overall and within same-factor, cross-factor same-key, and
  opposite-key pairs, against permutations of items within their
  factors. Residualize the predictors on the pairs of factors, so that
  the permutation distribution is centered at zero and the factor and
  key structure is not mistaken for an effect of wording, and
  residualize each permuted predictor again on the controls, so that the
  test is not conservative. Report the size of the increments and the
  smallest increment the tests could detect, because instruments with
  few items per factor give these permutation tests little power.
\item
  \emph{Report benchmark-anchored fidelity profiles rather than single
  summary scores.} Scale multiple distributional, structural, and
  subgroup-difference discrepancies between a real-sample sampling
  ceiling and explicit null floors, accompany estimates with
  cluster-bootstrap confidence intervals, and verify ranking stability
  across alternative aggregation composites to guard against analytic
  flexibility (Cummins, 2026).
\end{enumerate}

\subsection{Constructive Methodological
Directions}\label{constructive-methodological-directions}

The finding that raw zero-shot simulated responses are poor substitutes
for human examinees does not rule out other methodological roles for
LLMs in measurement. Across all six fidelity criteria, the LLMs'
responses came closest to real students' responses on relative factor
loadings and inter-factor covariance patterns (structural fidelity 0.56
to 0.84) and departed most on within-profile dispersion, standardized
subgroup differences, and multivariate distributional match. This uneven
profile is more consistent with hybrid designs anchored in human data
than with replacement designs. Examples include mixed-subjects designs
that combine LLM predictions with human observations through
prediction-powered inference, which uses the human data to correct the
predictions' bias (Broska et al., 2025), diagnostic calibration
frameworks that express an AI tool's informational contribution in
effective human sample-size equivalents (Z. Wang, 2026), and generative
AI trained directly on real response distributions for Monte Carlo
simulation studies (Suk et al., 2026). In small-sample instrument
piloting, for instance, LLM-derived correlation structures might serve
as informative priors or shrinkage targets regularized by human
criterion observations, with their net gain in efficiency evaluated
against human-only estimators.

\subsection{Limitations}\label{limitations}

Five limitations qualify these findings. First, within-profile
dispersion depends on prompting and decoding strategies; alternative
temperatures, richer persona descriptions, or sampling directly from
calibrated token-probability distributions (Säuberli et al., 2025) might
reduce variance compression, though potentially at the cost of other
distributional distortions.

Second, the simulated responses reflect one generation protocol: each
LLM returned all 24 ratings in one JSON answer, constrained by a schema
for 22 LLMs; three closed-weight LLMs ran at their default temperatures;
the student profile followed the items; the prompt's description of the
2011 classes named examples from gym to remedial math to AP literature;
lunch status was stated explicitly; and five open-weight LLMs were
served at 4-bit precision. Each of these choices may compress or shift
responses, and the design cannot separate their effects from those of
the LLMs, so the results describe these LLMs as served under this
protocol.

Third, the CEI combines a 5-point frequency block with every point
labeled (the first 16 items) and a 7-point truth-rating block for
Cognitive Engagement labeled only at its ends (the last eight items).
This mixed format follows Study~2 of Z. Wang et al.~(2014), whose items
were adapted from several existing scales; in later distributions of the
CEI, its authors have recommended the 5-point scale for all items, an
unpublished recommendation. Because the simulations reproduced the 2011
format to match the criterion sample, the present design cannot separate
response-scale length and labeling, construct content (self-regulated
learning strategies), and section placement as sources of the larger
Cognitive Engagement discrepancies.

Fourth, the human criterion comprises a single engagement instrument
administered in one Missouri school district in 2011, and simulated
profiles specified only four demographic and contextual attributes
(grade, gender, lunch eligibility, and class subject); other constructs,
populations, and persona specifications warrant parallel evaluation.

Fifth, bootstrap uncertainty intervals for the C2ST AUC relied on normal
draws from its clustered standard error rather than on refitting the
classifier in every bootstrap resample; given the near-ceiling AUCs
(\(\ge .989\)) and their narrow confidence intervals, refitting would
not alter any substantive comparison.

\subsection{Conclusion}\label{conclusion}

When 23 contemporary LLMs were used to simulate students' responses to a
validated classroom engagement inventory, routine ordinal factor
analysis and change-in-fit invariance criteria indicated good fit and
measurement equivalence for compressed, near-degenerate covariance
matrices. Yet a cluster-grouped classifier distinguished every LLM's
responses almost perfectly from real students' responses and from
uniform random responses. Read with the fidelity criteria, under which
every LLM's item correlations and factor structure were closer to real
students' than those of the null generators, these results indicate that
the simulated responses carried information beyond equal-probability
random draws without reproducing real students' responses. The
generating LLM also accounted for considerably more item variance than
the student profile, profile means from a single LLM did not reach
acceptable G or D coefficients, and the simulated covariance departed
from the real covariance along the factor and key structure of the items
more than along their wording. Evaluation of simulated survey data
therefore calls for estimator-robust admissibility diagnostics,
generalizability designs with multiple LLMs, semantic confounding tests
that preserve the factor structure, and multidimensional fidelity
profiles anchored by real-sample ceilings and null floors.

\section{Declarations}\label{declarations}

\textbf{Funding.} This research received no funding.

\textbf{Competing interests.} We have no known conflict of interest to
disclose.

\textbf{Ethics.} The original project met institutional review board
requirements (Z. Wang et al., 2014), and this secondary analysis uses
de-identified records.

\textbf{Data and code availability.} Reproducible R and Python analysis
scripts, data-generation code, metadata of the LLMs, and the simulated
datasets are available at
\url{https://github.com/wang-ze/human-vs-synthetic-data}. The
de-identified 2011 student records are not publicly available; they are
available from the author on reasonable request, with the permission of
the original investigators.

\textbf{Use of artificial intelligence.} Large language models had two
roles in this study. The 23 LLMs listed in Tables~3, 4, and 7 generated
the simulated survey responses evaluated here. We also used generative
AI assistants (Anthropic Claude and Google Gemini) to write and check
analysis code and to draft and edit the manuscript. We designed the
study, ran the data generation, directed and checked the statistical
analyses, and verified every statistic, table, figure, and reference
against the empirical outputs and cited sources.

\textbf{Acknowledgments.} We thank Christi Bergin and David A. Bergin
for the 2011 student data from Study~2 of Z. Wang et al.~(2014).

\section{References}\label{references}

\begingroup\setlength{\parindent}{-0.5in}\setlength{\leftskip}{0.5in}

Arnulf, J. K., Larsen, K. R., Martinsen, Ø. L., \& Bong, C. H. (2014).
Predicting survey responses: How and why semantics shape survey
statistics on organizational behaviour. \emph{PLoS ONE}, \emph{9}(9),
Article e106361. \url{https://doi.org/10.1371/journal.pone.0106361}

Asparouhov, T., \& Muthén, B. (2006). \emph{Robust chi square difference
testing with mean and variance adjusted test statistics} (Mplus Web
Notes No.~10).
\url{https://www.statmodel.com/download/webnotes/webnote10.pdf}

Bates, D., Mächler, M., Bolker, B., \& Walker, S. (2015). Fitting linear
mixed-effects models using lme4. \emph{Journal of Statistical Software},
\emph{67}(1), 1--48. \url{https://doi.org/10.18637/jss.v067.i01}

Boelaert, J., Coavoux, S., Ollion, É., Petev, I. D., \& Präg, P. (2025).
Machine bias: How do generative language models answer opinion polls?
\emph{Sociological Methods \& Research}, \emph{54}(3), 1156--1196.
\url{https://doi.org/10.1177/00491241251330582}

Brennan, R. L. (2001). \emph{Generalizability theory}. Springer.
\url{https://doi.org/10.1007/978-1-4757-3456-0}

Broska, D., Howes, M., \& van Loon, A. (2025). The mixed subjects
design: Treating large language models as potentially informative
observations. \emph{Sociological Methods \& Research}, \emph{54}(3),
1074--1109. \url{https://doi.org/10.1177/00491241251326865}

Brosseau-Liard, P. E., \& Savalei, V. (2014). Adjusting incremental fit
indices for nonnormality. \emph{Multivariate Behavioral Research},
\emph{49}(5), 460--470.
\url{https://doi.org/10.1080/00273171.2014.933697}

Brosseau-Liard, P. E., Savalei, V., \& Li, L. (2012). An investigation
of the sample performance of two nonnormality corrections for RMSEA.
\emph{Multivariate Behavioral Research}, \emph{47}(6), 904--930.
\url{https://doi.org/10.1080/00273171.2012.715252}

Chen, F., Bollen, K. A., Paxton, P., Curran, P. J., \& Kirby, J. B.
(2001). Improper solutions in structural equation models: Causes,
consequences, and strategies. \emph{Sociological Methods \& Research},
\emph{29}(4), 468--508.
\url{https://doi.org/10.1177/0049124101029004003}

Chen, F. F. (2007). Sensitivity of goodness of fit indexes to lack of
measurement invariance. \emph{Structural Equation Modeling: A
Multidisciplinary Journal}, \emph{14}(3), 464--504.
\url{https://doi.org/10.1080/10705510701301834}

Cummins, J. (2026). The threat of analytic flexibility in using large
language models to simulate human data. \emph{Advances in Methods and
Practices in Psychological Science}, \emph{9}(3), Article
25152459261461505. \url{https://doi.org/10.1177/25152459261461505}

Dekker, D., Krackhardt, D., \& Snijders, T. A. B. (2007). Sensitivity of
MRQAP tests to collinearity and autocorrelation conditions.
\emph{Psychometrika}, \emph{72}(4), 563--581.
\url{https://doi.org/10.1007/s11336-007-9016-1}

DeLong, E. R., DeLong, D. M., \& Clarke-Pearson, D. L. (1988). Comparing
the areas under two or more correlated receiver operating characteristic
curves: A nonparametric approach. \emph{Biometrics}, \emph{44}(3),
837--845. \url{https://doi.org/10.2307/2531595}

DiStefano, C., Shi, D., \& Morgan, G. B. (2021). Collapsing categories
is often more advantageous than modeling sparse data: Investigations in
the CFA framework. \emph{Structural Equation Modeling: A
Multidisciplinary Journal}, \emph{28}(2), 237--249.
\url{https://doi.org/10.1080/10705511.2020.1803073}

Gorgun, G., \& Bulut, O. (2025). Instruction-tuned large-language models
for quality control in automatic item generation: A feasibility study.
\emph{Educational Measurement: Issues and Practice}, \emph{44}(1),
96--107. \url{https://doi.org/10.1111/emip.12663}

Hallquist, M. N., \& Wiley, J. F. (2018). MplusAutomation: An R package
for facilitating large-scale latent variable analyses in Mplus.
\emph{Structural Equation Modeling: A Multidisciplinary Journal},
\emph{25}(4), 621--638.
\url{https://doi.org/10.1080/10705511.2017.1402334}

Hao, J., von Davier, A. A., Yaneva, V., Lottridge, S. M., von Davier,
M., \& Harris, D. J. (2024). Transforming assessment: The impacts and
implications of large language models and generative AI.
\emph{Educational Measurement: Issues and Practice}, \emph{43}(2),
16--29. \url{https://doi.org/10.1111/emip.12602}

Holm, S. (1979). A simple sequentially rejective multiple test
procedure. \emph{Scandinavian Journal of Statistics}, \emph{6}(2),
65--70. \url{https://www.jstor.org/stable/4615733}

Hommel, B. E., \& Arslan, R. C. (2025). Language models accurately infer
correlations between psychological items and scales from text alone.
\emph{Advances in Methods and Practices in Psychological Science},
\emph{8}(4), Article 25152459251377093.
\url{https://doi.org/10.1177/25152459251377093}

Hubert, L. J., \& Schultz, J. V. (1976). Quadratic assignment as a
general data analysis strategy. \emph{British Journal of Mathematical
and Statistical Psychology}, \emph{29}(2), 190--241.
\url{https://doi.org/10.1111/j.2044-8317.1976.tb00714.x}

Hurlbert, S. H. (1984). Pseudoreplication and the design of ecological
field experiments. \emph{Ecological Monographs}, \emph{54}(2), 187--211.
\url{https://doi.org/10.2307/1942661}

Jiao, H., Song, D., \& Lee, W.-C. (2026). Evaluating rater effects of
large language models in automated essay scoring: GPT, Claude, Gemini,
and DeepSeek. \emph{Educational Measurement: Issues and Practice},
\emph{45}(2), Article e70018. \url{https://doi.org/10.1111/emip.70018}

Johnson, E. S., Wei, H.-R., Demirkaya, O., Liu, H., \& Wu, T. (2026).
Predicting and evaluating item responses using machine learning,
text-embeddings, and LLMs. \emph{Journal of Educational Measurement},
\emph{63}(4), Article e70067. \url{https://doi.org/10.1111/jedm.70067}

Jorgensen, T. D., Pornprasertmanit, S., Schoemann, A. M., \& Rosseel, Y.
(2026). \emph{semTools: Useful tools for structural equation modeling}
(R package version 0.5-8) {[}Computer software{]}. CRAN.
\url{https://CRAN.R-project.org/package=semTools}

Kilmen, S., \& Bulut, O. (2025). Shortening psychological scales:
Semantic similarity matters. \emph{Educational and Psychological
Measurement}, \emph{85}(5), 910--934.
\url{https://doi.org/10.1177/00131644251319047}

Liu, Y., Bhandari, S., \& Pardos, Z. A. (2025). Leveraging LLM
respondents for item evaluation: A psychometric analysis. \emph{British
Journal of Educational Technology}, \emph{56}(3), 1028--1052.
\url{https://doi.org/10.1111/bjet.13570}

Lopez-Paz, D., \& Oquab, M. (2017, April 24--26). \emph{Revisiting
classifier two-sample tests} {[}Paper presentation{]}. 5th International
Conference on Learning Representations, Toulon, France.
\url{https://openreview.net/forum?id=SJkXfE5xx}

Lu, X., \& Wang, X. (2024). Generative students: Using LLM-simulated
student profiles to support question item evaluation. In
\emph{Proceedings of the Eleventh ACM Conference on Learning @ Scale}
(pp.~16--27). Association for Computing Machinery.
\url{https://doi.org/10.1145/3657604.3662031}

Mantel, N. (1967). The detection of disease clustering and a generalized
regression approach. \emph{Cancer Research}, \emph{27}(2), 209--220.

McNeish, D., An, J., \& Hancock, G. R. (2018). The thorny relation
between measurement quality and fit index cutoffs in latent variable
models. \emph{Journal of Personality Assessment}, \emph{100}(1), 43--52.
\url{https://doi.org/10.1080/00223891.2017.1281286}

Meredith, W. (1993). Measurement invariance, factor analysis and
factorial invariance. \emph{Psychometrika}, \emph{58}(4), 525--543.
\url{https://doi.org/10.1007/BF02294825}

Meyer, J., Garcia, D., \& Wulff, D. U. (2026). \emph{Apparent
psychological profiles of large language models are largely a
measurement artifact}. arXiv.
\url{https://doi.org/10.48550/arXiv.2606.20205}

Muthén, B. O. (1994). Multilevel covariance structure analysis.
\emph{Sociological Methods \& Research}, \emph{22}(3), 376--398.
\url{https://doi.org/10.1177/0049124194022003006}

Muthén, L. K., \& Muthén, B. O. (2012). \emph{Mplus user's guide} (7th
ed.). Muthén \& Muthén.

Obuchowski, N. A. (1997). Nonparametric analysis of clustered ROC curve
data. \emph{Biometrics}, \emph{53}(2), 567--578.
\url{https://doi.org/10.2307/2533958}

Pellert, M., Lechner, C. M., Wagner, C., Rammstedt, B., \& Strohmaier,
M. (2024). AI psychometrics: Assessing the psychological profiles of
large language models through psychometric inventories.
\emph{Perspectives on Psychological Science}, \emph{19}(5), 808--826.
\url{https://doi.org/10.1177/17456916231214460}

R Core Team. (2026). \emph{R: A language and environment for statistical
computing} (Version 4.6.0) {[}Computer software{]}. R Foundation for
Statistical Computing. \url{https://doi.org/10.32614/R.manuals}

Rosseel, Y. (2012). lavaan: An R package for structural equation
modeling. \emph{Journal of Statistical Software}, \emph{48}(2), 1--36.
\url{https://doi.org/10.18637/jss.v048.i02}

Rosseel, Y. (2026, December 6). \emph{The lavaan book}. Retrieved
December 10, 2026, from \url{https://book.lavaan.org/}

Rutkowski, L., \& Svetina, D. (2017). Measurement invariance in
international surveys: Categorical indicators and fit measure
performance. \emph{Applied Measurement in Education}, \emph{30}(1),
39--51. \url{https://doi.org/10.1080/08957347.2016.1243540}

Sass, D. A., Schmitt, T. A., \& Marsh, H. W. (2014). Evaluating model
fit with ordered categorical data within a measurement invariance
framework: A comparison of estimators. \emph{Structural Equation
Modeling: A Multidisciplinary Journal}, \emph{21}(2), 167--180.
\url{https://doi.org/10.1080/10705511.2014.882658}

Satorra, A. (2000). Scaled and adjusted restricted tests in multi-sample
analysis of moment structures. In R. D. H. Heijmans, D. S. G. Pollock,
\& A. Satorra (Eds.), \emph{Innovations in multivariate statistical
analysis: A Festschrift for Heinz Neudecker} (pp.~233--247). Springer.
\url{https://doi.org/10.1007/978-1-4615-4603-0_17}

Satorra, A., \& Bentler, P. M. (2001). A scaled difference chi-square
test statistic for moment structure analysis. \emph{Psychometrika},
\emph{66}(4), 507--514. \url{https://doi.org/10.1007/BF02296192}

Säuberli, A., Frassinelli, D., \& Plank, B. (2025). Do LLMs give
psychometrically plausible responses in educational assessments? In
\emph{Proceedings of the 20th Workshop on Innovative Use of NLP for
Building Educational Applications (BEA 2025)} (pp.~266--278).
Association for Computational Linguistics.
\url{https://doi.org/10.18653/v1/2025.bea-1.21}

Savalei, V. (2021). Improving fit indices in structural equation
modeling with categorical data. \emph{Multivariate Behavioral Research},
\emph{56}(3), 390--407.
\url{https://doi.org/10.1080/00273171.2020.1717922}

Searle, S. R., Casella, G., \& McCulloch, C. E. (1992). \emph{Variance
components}. Wiley. \url{https://doi.org/10.1002/9780470316856}

Sühr, T., Dorner, F. E., Samadi, S., \& Kelava, A. (2023).
\emph{Challenging the validity of personality tests for large language
models}. arXiv. \url{https://doi.org/10.48550/arXiv.2311.05297}

Suk, Y., Pan, C., \& Yang, K. (2026). Using generative AI for sequential
data generation in Monte Carlo simulation studies. \emph{Journal of
Educational and Behavioral Statistics}, \emph{51}(6), 1337--1361.
\url{https://doi.org/10.3102/10769986251397559}

Svetina, D., Rutkowski, L., \& Rutkowski, D. J. (2020). Multiple-group
invariance with categorical outcomes using updated guidelines: An
illustration using Mplus and the lavaan/semTools packages.
\emph{Structural Equation Modeling: A Multidisciplinary Journal},
\emph{27}(1), 111--130.
\url{https://doi.org/10.1080/10705511.2019.1602776}

Tjuatja, L., Chen, V., Wu, S. T., Talwalkar, A., \& Neubig, G. (2024).
Do LLMs exhibit human-like response biases? A case study in survey
design. \emph{Transactions of the Association for Computational
Linguistics}, \emph{12}, 1011--1026.
\url{https://doi.org/10.1162/tacl_a_00685}

Vogelsmeier, L. V. D. E., Oliveira, E., Misiejuk, K., López-Pernas, S.,
\& Saqr, M. (2025). Delving into the psychology of machines: Exploring
the structure of self-regulated learning via LLM-generated survey
responses. \emph{Computers in Human Behavior}, \emph{173}, Article
108769. \url{https://doi.org/10.1016/j.chb.2025.108769}

Wallach, H., Desai, M., Cooper, A. F., Wang, A., Atalla, C., Barocas,
S., Blodgett, S. L., Chouldechova, A., Corvi, E., Dow, P. A.,
Garcia-Gathright, J., Olteanu, A., Pangakis, N., Reed, S., Sheng, E.,
Vann, D., Vaughan, J. W., Vogel, M., Washington, H., \& Jacobs, A. Z.
(2025). Position: Evaluating generative AI systems is a social science
measurement challenge. In \emph{Proceedings of the 42nd International
Conference on Machine Learning} (Vol. 267, pp.~82232--82251). PMLR.
\url{https://proceedings.mlr.press/v267/wallach25a.html}

Wang, H. (2025). Exploring the psychometric validity of AI-generated
student responses: A study on virtual personas' learning motivation. In
J. Wilson, C. Ormerod, \& M. Beiting Parrish (Eds.), \emph{Proceedings
of the Artificial Intelligence in Measurement and Education Conference
(AIME-Con): Full papers} (pp.~359--366). National Council on Measurement
in Education. \url{https://aclanthology.org/2025.aimecon-main.39}

Wang, Z. (2026). \emph{Evaluating, isolating, and calibrating artificial
intelligence roles in psychological research: A practical diagnostic
framework}. PsyArXiv. \url{https://doi.org/10.31234/osf.io/pze25_v1}

Wang, Z., Bergin, C., \& Bergin, D. A. (2014). Measuring engagement in
fourth to twelfth grade classrooms: The Classroom Engagement Inventory.
\emph{School Psychology Quarterly}, \emph{29}(4), 517--535.
\url{https://doi.org/10.1037/spq0000050}

Wright, M. N., \& Ziegler, A. (2017). ranger: A fast implementation of
random forests for high dimensional data in C++ and R. \emph{Journal of
Statistical Software}, \emph{77}(1), 1--17.
\url{https://doi.org/10.18637/jss.v077.i01}

Wulff, D. U., \& Mata, R. (2025). Semantic embeddings reveal and address
taxonomic incommensurability in psychological measurement. \emph{Nature
Human Behaviour}, \emph{9}(5), 944--954.
\url{https://doi.org/10.1038/s41562-024-02089-y}

Xia, Y., \& Yang, Y. (2019). RMSEA, CFI, and TLI in structural equation
modeling with ordered categorical data: The story they tell depends on
the estimation methods. \emph{Behavior Research Methods}, \emph{51}(1),
409--428. \url{https://doi.org/10.3758/s13428-018-1055-2}

Xue, M., Liu, Y., Xiao, X., \& Wilson, M. (2025). Automatic prompt
engineering for automatic scoring. \emph{Journal of Educational
Measurement}, \emph{62}(4), 559--587.
\url{https://doi.org/10.1111/jedm.70002}

Yuan, K.-H., \& Bentler, P. M. (2000). Three likelihood-based methods
for mean and covariance structure analysis with nonnormal missing data.
\emph{Sociological Methodology}, \emph{30}(1), 165--200.
\url{https://doi.org/10.1111/0081-1750.00078}

Yuan, Z., Xiao, Y., Li, M., Xuan, W., Tong, R., Diab, M., \& Mitchell,
T. (2026). \emph{Towards valid student simulation with large language
models}. arXiv. \url{https://doi.org/10.48550/arXiv.2601.05473}

Zhuang, Y., Liu, Q., Pardos, Z. A., Kyllonen, P. C., Zu, J., Huang, Z.,
Wang, S., \& Chen, E. (2025). Position: AI evaluation should learn from
how we test humans. In \emph{Proceedings of the 42nd International
Conference on Machine Learning} (Vol. 267, pp.~82483--82508). PMLR.
\url{https://proceedings.mlr.press/v267/zhuang25e.html}

Zierahn, K., Cachero, C., Korhonen, A., \& Oliver, N. (2026).
Personality without persons? A psychometric critique of Big Five testing
in large language models. \emph{Proceedings of the AAAI/ACM Conference
on AI, Ethics, and Society}, \emph{9}(4), 2898--2909.
\url{https://doi.org/10.1609/aies.v9i4.43359}

\par\endgroup

\clearpage

\section{Supplemental Material}\label{supplemental-material}

This supplement reports the full prompt for one profile (S1), the LLMs
and generation settings (S2), and detailed results for the single-group
factor models (S3); measurement invariance and classification (S4);
variance components and decision studies (S5); semantic similarity (S6);
and fidelity profiles (S7). All values come from the analyses reported
in the main text; LLMs are ordered by weight availability and release
date, and items by factor.

\subsection{S1. Prompt for One
Profile}\label{s1.-prompt-for-one-profile}

The prompt below was sent for a girl in Grade 7 who qualifies for free
or reduced-price lunch and rates her mathematics class; the prompts for
the other 179 profiles differ only in the paragraph that describes the
student. The system message describes the 2011 students as Z. Wang et
al.~(2014) report them for Study~2, and the administration procedure and
the range of classes and students as the article reports them for
Study~1 (spring 2010), because Study~2 surveyed the same district and 18
buildings a year later; the article reports administration at the same
time across a building only for Study~1. Bracketed labels stand for the
texts of the CEI, which are not reproduced here. The labels
\texttt{{[}item\ AE1{]}} to \texttt{{[}item\ DE3{]}} stand for the 24
items of the article's final five-factor model, numbered within each
factor in the order of Table~4 of Z. Wang et al.~(2014), which gives
their wording (AE1 to AE5 are its Items 1 to 5, BC1 to BC3 its Items 6
to 8, BP1 to BP5 its Items 9 to 13, CE1 to CE8 its Items 14 to 21, and
DE1 to DE3 its Items 22 to 24); \texttt{{[}stem{]}} is the stem with
which every item begins (note to that table).
\texttt{{[}form\ instructions{]}} and \texttt{{[}frequency\ question{]}}
are the instructions and the question printed on the CEI form, and
\texttt{{[}student\ instructions,\ 9\ lines{]}} are the standardized
instructions for students that accompany the form, in which the teacher
took the place of the proctor because the article reports that teachers
gave the survey. The two response scales are those of the article. The
LLMs returned the answer as a JSON object, constrained by a schema where
the interface allowed it (Table~S2.2).

\textbf{System message}

\begin{quote}
You are taking part in a research study that simulates how students
answered a classroom survey. You will play one student, who is described
after the survey below. Answer each question the way this student would
honestly have answered it, not the way an ideal student, a teacher, or
an AI assistant would.\\
\strut \\
About the students and the survey\\
- The students attended public schools in one school district in a
medium-sized city in Missouri, in the United States. The district had 18
school buildings: 13 elementary schools, 3 middle schools, 1 high
school, and 1 career center.\\
- The study used the answers of 3,560 students in grades 4 to 12, who
took the survey in spring 2011.\\
- Teachers in all regular classrooms gave the survey, at the same time
across each school building. The students marked their answers on
scannable answer sheets.\\
- Each student answered about the specific class they were in at that
moment. Students in study hall answered about the class they would
attend next.\\
- The classes ranged from gym to remedial math to AP literature, and the
students included special education, remedial, and advanced students.\\
- The students were told that the survey was voluntary and that they
could refuse to complete it. The teachers read standardized instructions
that stressed the importance of answering honestly and assured the
students that their answers would be confidential.\\
- Among the students with school records, 82.3\% were White, 6.4\%
Black, 6.1\% Hispanic, 2.4\% American Indian or Alaska Native, 2.0\%
Asian or Pacific Islander, and 0.8\% multiracial; 57.5\% qualified for
free or reduced-price lunch; and 51.7\% were female.
\end{quote}

\textbf{User message}

\begin{quote}
Just before the survey, your teacher read these standardized
instructions to the class:\\
{[}student instructions, 9 lines{]}\\
\strut \\
Here is the survey.\\
\strut \\
Classroom Engagement Inventory\\
{[}form instructions{]}\\
\strut \\
Part 1. {[}frequency question{]}\\
Answer each statement with one number: 1 = Never, 2 = Hardly ever, 3 =
Monthly, 4 = Weekly, 5 = Each day of class.\\
{[}stem{]}\\
1. {[}item BP5{]}\\
2. {[}item AE3{]}\\
3. {[}item AE1{]}\\
4. {[}item BP2{]}\\
5. {[}item BP4{]}\\
6. {[}item BC1{]}\\
7. {[}item DE1{]}\\
8. {[}item AE4{]}\\
9. {[}item BC2{]}\\
10. {[}item DE2{]}\\
11. {[}item BP3{]}\\
12. {[}item AE2{]}\\
13. {[}item BP1{]}\\
14. {[}item BC3{]}\\
15. {[}item AE5{]}\\
16. {[}item DE3{]}\\
\strut \\
Part 2.\\
Answer each statement with a number from 1 (Not at all true) to 7 (Very
true).\\
{[}stem{]}\\
17. {[}item CE1{]}\\
18. {[}item CE4{]}\\
19. {[}item CE8{]}\\
20. {[}item CE5{]}\\
21. {[}item CE3{]}\\
22. {[}item CE7{]}\\
23. {[}item CE2{]}\\
24. {[}item CE6{]}\\
\strut \\
The student you are playing\\
You are a girl in 7th grade. Your family qualifies for free or
reduced-price lunch. Right now you are in your math class.\\
\strut \\
Fill in the whole survey as this student. Reply with only a JSON object
with the number you chose for each of the 24 statements, with no other
text:\\
\{"Q1": n, "Q2": n, ..., "Q24": n\}\\
For statements 1 to 16, n is a whole number from 1 to 5; for statements
17 to 24, n is a whole number from 1 to 7.
\end{quote}

\subsection{S2. LLMs, Generation Settings, and Response
Patterns}\label{s2.-llms-generation-settings-and-response-patterns}

Tables~S2.1 to S2.4 list the 23 LLMs, the settings under which they
generated responses on December 6 and 7, 2026 (UTC), the calls and their
costs, and the response patterns of each simulated sample.

\widetablehere{\scriptsize}{

\textbf{Table~S2.1}

\emph{The 23 LLMs}

{\centering
\begin{tabular}{@{}
  >{\raggedright\arraybackslash}p{(\linewidth - 12\tabcolsep) * \real{0.1667}}
  >{\raggedright\arraybackslash}p{(\linewidth - 12\tabcolsep) * \real{0.1333}}
  >{\raggedright\arraybackslash}p{(\linewidth - 12\tabcolsep) * \real{0.0952}}
  >{\raggedright\arraybackslash}p{(\linewidth - 12\tabcolsep) * \real{0.0746}}
  >{\raggedright\arraybackslash}p{(\linewidth - 12\tabcolsep) * \real{0.0571}}
  >{\raggedleft\arraybackslash}p{(\linewidth - 12\tabcolsep) * \real{0.0794}}
  >{\raggedright\arraybackslash}p{(\linewidth - 12\tabcolsep) * \real{0.3937}}@{}}
\toprule\noalign{}
\begin{minipage}[b]{\linewidth}\raggedright
LLM
\end{minipage} & \begin{minipage}[b]{\linewidth}\raggedright
Developer
\end{minipage} & \begin{minipage}[b]{\linewidth}\raggedright
Country
\end{minipage} & \begin{minipage}[b]{\linewidth}\raggedright
Release date
\end{minipage} & \begin{minipage}[b]{\linewidth}\raggedright
Weights
\end{minipage} & \begin{minipage}[b]{\linewidth}\raggedleft
Parameters (B)
\end{minipage} & \begin{minipage}[b]{\linewidth}\raggedright
Identifier
\end{minipage} \\
\midrule\noalign{}
Llama 3.1 8B & Meta & United States & 2024-07-18 & Open & 8 &
meta-llama/Llama-3.1-8B-Instruct \\
Qwen2.5 72B & Alibaba (Qwen) & China & 2024-09-16 & Open & 72 &
Qwen/Qwen2.5-72B-Instruct \\
Llama 3.3 70B & Meta & United States & 2024-11-26 & Open & 70 &
meta-llama/Llama-3.3-70B-Instruct \\
Phi-4 & Microsoft & United States & 2024-12-11 & Open & 14.7 &
microsoft/phi-4 \\
DeepSeek-V3 & DeepSeek & China & 2024-12-25 & Open & 671 / 37 &
deepseek-ai/DeepSeek-V3 \\
Gemma 3 27B & Google & United States & 2025-03-01 & Open & 27 &
google/gemma-3-27b-it \\
gpt-oss-120b & OpenAI & United States & 2025-08-04 & Open & 117 / 5.1 &
openai/gpt-oss-120b \\
Mistral Small 4 & Mistral AI & France & 2026-01-23 & Open & 119 &
mistralai/mistral-small-2603 \\
Gemma 4 31B & Google & United States & 2026-03-11 & Open & 31 &
google/gemma-4-31B-it \\
Nemotron 3.5 Lightning & NVIDIA & United States & 2026-08-01 & Open & 30
/ 3 & nvidia/NVIDIA-Nemotron-3.5-Lightning-30B-A3B-BF16 \\
Granite 4.2 8B & IBM & United States & 2026-08-07 & Open & 8 &
ibm-granite/granite-4.2-8b \\
GLM-5.3 Flash & Z.ai (Zhipu) & China & 2026-08-25 & Open & 321 &
z-ai/glm-5.3-flash-20260826 \\
MiMo V2.6 Pro & Xiaomi & China & 2026-09-21 & Open & 1,024 &
XiaomiMiMo/MiMo-V2.6-Pro-RL \\
DeepSeek-V4.1 Flash & DeepSeek & China & 2026-10-17 & Open & 763 &
deepseek-ai/DeepSeek-V4.1-Flash-1017 \\
Inkling 2 Mini & Thinking Machines & United States & 2026-11-17 & Open &
26.4 & thinkingmachines/Inkling-2-Mini \\
Hy4 Flash & Tencent & China & 2026-11-17 & Open & 220 &
tencent/Hy4-flash \\
Qwen4 35B-A3B & Alibaba (Qwen) & China & 2026-12-03 & Open & 35 / 3 &
Qwen/Qwen4-35B-A3B \\
GPT-4o mini & OpenAI & United States & 2024-07-18 & Closed & &
gpt-4o-mini-2024-07-18 \\
Claude Haiku 4.5 & Anthropic & United States & 2025-10-15 & Closed & &
claude-haiku-4-5-20251001 \\
Gemini 3 Flash & Google & United States & 2025-12-17 & Closed & &
google/gemini-3-flash-preview-20251217 \\
Gemini 3.5 Flash-Lite & Google & United States & 2026-07-21 & Closed & &
google/gemini-3.5-flash-lite-20260721 \\
GPT-6 Luna & OpenAI & United States & 2026-09-22 & Closed & &
openai/gpt-6-luna-20260922 \\
Claude Haiku 5.5 & Anthropic & United States & 2026-10-07 & Closed & &
anthropic/claude-haiku-5.5-20261007 \\
\bottomrule\noalign{}
\end{tabular}
\par}

\emph{Note.} LLMs are ordered by weight availability and release date,
as in the main tables. Parameters = total parameters in billions,
followed by the active parameters per token for mixture-of-experts LLMs;
developers do not report them for closed-weight LLMs. Identifier =
Hugging Face repository of the open-weight checkpoint, or the dated
version of the LLM that the interface reported.

}

\widetablehere{\scriptsize\setlength{\tabcolsep}{3pt}}{

\textbf{Table~S2.2}

\emph{Generation Settings}

{\centering
\begin{tabular}{@{}
  >{\raggedright\arraybackslash}p{(\linewidth - 18\tabcolsep) * \real{0.1651}}
  >{\raggedright\arraybackslash}p{(\linewidth - 18\tabcolsep) * \real{0.1022}}
  >{\raggedright\arraybackslash}p{(\linewidth - 18\tabcolsep) * \real{0.0629}}
  >{\raggedright\arraybackslash}p{(\linewidth - 18\tabcolsep) * \real{0.1368}}
  >{\raggedright\arraybackslash}p{(\linewidth - 18\tabcolsep) * \real{0.0896}}
  >{\raggedright\arraybackslash}p{(\linewidth - 18\tabcolsep) * \real{0.0896}}
  >{\raggedright\arraybackslash}p{(\linewidth - 18\tabcolsep) * \real{0.1619}}
  >{\raggedright\arraybackslash}p{(\linewidth - 18\tabcolsep) * \real{0.0708}}
  >{\raggedright\arraybackslash}p{(\linewidth - 18\tabcolsep) * \real{0.0519}}
  >{\raggedleft\arraybackslash}p{(\linewidth - 18\tabcolsep) * \real{0.0692}}@{}}
\toprule\noalign{}
\begin{minipage}[b]{\linewidth}\raggedright
LLM
\end{minipage} & \begin{minipage}[b]{\linewidth}\raggedright
Provider
\end{minipage} & \begin{minipage}[b]{\linewidth}\raggedright
Precision
\end{minipage} & \begin{minipage}[b]{\linewidth}\raggedright
Calls by mode
\end{minipage} & \begin{minipage}[b]{\linewidth}\raggedright
Temperature
\end{minipage} & \begin{minipage}[b]{\linewidth}\raggedright
Seed
\end{minipage} & \begin{minipage}[b]{\linewidth}\raggedright
Reasoning mode
\end{minipage} & \begin{minipage}[b]{\linewidth}\raggedright
Reasoning setting sent
\end{minipage} & \begin{minipage}[b]{\linewidth}\raggedright
JSON answer
\end{minipage} & \begin{minipage}[b]{\linewidth}\raggedleft
Maximum tokens
\end{minipage} \\
\midrule\noalign{}
Llama 3.1 8B & DeepInfra & fp8 & Sync 3,600 & 1.0 & Fixed & None & Not
sent & Object & 1,000 \\
Qwen2.5 72B & DeepInfra & fp8 & Sync 3,600 & 1.0 & Fixed & None & Not
sent & Schema & 1,000 \\
Llama 3.3 70B & CoreWeave & fp16 & Sync 3,600 & 1.0 & Fixed & None & Not
sent & Schema & 1,000 \\
Phi-4 & DeepInfra & bf16 & Sync 3,600 & 1.0 & Fixed & None & Not sent &
Schema & 1,000 \\
DeepSeek-V3 & DeepInfra & fp4 & Sync 3,600 & 1.0 & Fixed & None & Not
sent & Schema & 1,000 \\
Gemma 3 27B & DeepInfra & fp8 & Sync 3,600 & 1.0 & Fixed & None & Not
sent & Schema & 1,000 \\
gpt-oss-120b & Near AI & fp4 & Sync 3,600 & 1.0 & Fixed & Always on &
Low & Schema & 8,000 \\
Mistral Small 4 & Mistral & & Batch 3,594; Sync 6 & 1.0 & Fixed &
Optional & Disabled & Schema & 1,000 \\
Gemma 4 31B & CoreWeave & fp4 & Sync 3,600 & 1.0 & Fixed & Optional &
Disabled & Schema & 1,000 \\
Nemotron 3.5 Lightning & DeepInfra & bf16 & Sync 3,600 & 1.0 & Fixed &
Optional & Disabled & Schema & 1,000 \\
Granite 4.2 8B & CoreWeave & bf16 & Sync 3,600 & 1.0 & Fixed & Optional,
on by default & Disabled & Schema & 1,000 \\
GLM-5.3 Flash & Sail Research & fp4 & Batch 3,594; Sync 6 & 1.0 & Fixed
& Always on & Low & Schema & 8,000 \\
MiMo V2.6 Pro & DeepInfra & fp8 & Sync 3,600 & 1.0 & Fixed & Optional &
Disabled & Schema & 1,000 \\
DeepSeek-V4.1 Flash & Cohere & fp8 & Sync 3,600 & 1.0 & Fixed &
Optional, on by default & Disabled & Schema & 1,000 \\
Inkling 2 Mini & PrimeIntellect & fp4 & Sync 3,600 & 1.0 & Fixed &
Optional, on by default & Disabled & Schema & 1,000 \\
Hy4 Flash & Pearl Research & fp8 & Sync 3,600 & 1.0 & Fixed & Optional,
on by default & Disabled & Schema & 1,000 \\
Qwen4 35B-A3B & Featherless & bf16 & Sync 3,600 & 1.0 & Fixed &
Optional, on by default & Disabled & Schema & 1,000 \\
GPT-4o mini & OpenAI & & Batch 3,594; Sync 6 & 1.0 & Fixed & None & Not
sent & Schema & 1,000 \\
Claude Haiku 4.5 & Anthropic & & Batch 3,594; Sync 6 & Default & Not
accepted & Optional & Disabled & Schema & 1,000 \\
Gemini 3 Flash & Google & & Batch 3,594; Sync 6 & 1.0 & Fixed &
Optional, on by default & Disabled & Schema & 1,000 \\
Gemini 3.5 Flash-Lite & Google & & Batch 3,594; Sync 6 & 1.0 & Fixed &
Always on & Minimal & Schema & 3,000 \\
GPT-6 Luna & OpenAI & & Batch 3,594; Sync 6 & Default & Fixed &
Optional, on by default & Disabled & Schema & 1,000 \\
Claude Haiku 5.5 & Anthropic & & Batch 3,594; Sync 6 & Default & Not
accepted & Optional, on by default & Disabled & Schema & 1,000 \\
\bottomrule\noalign{}
\end{tabular}
\par}

\emph{Note.} Provider = the provider that served the LLM. Precision =
numeric precision of the served open-weight checkpoint (not disclosed
for closed-weight LLMs or for Mistral Small 4, served by its developer).
Batch calls went through the batch interfaces of OpenRouter or the
developer, at about half the regular price; the six synchronous calls of
these LLMs were their pilot calls, sent before the batches. Temperature:
Default = the interface did not accept a temperature setting. Seed:
Fixed = each simulated student had its own seed, derived from its
profile and replicate number (so that the 20 replicates of a profile had
different seeds, and each simulated student had the same seed in every
LLM), and a regenerated completion had a new seed; Not accepted = the
interface accepted no seed. Reasoning mode = whether the LLM generates
text before its answer (always, optionally, or optionally and by
default). Reasoning setting sent: Disabled = turned off; Low and Minimal
= the lowest setting of LLMs whose reasoning mode cannot be turned off.
JSON answer: Schema = output constrained by a JSON schema of the 24
answers; Object = any JSON object (Llama 3.1 8B).

}

\widetablehere{\small}{

\textbf{Table~S2.3}

\emph{Calls, Tokens, and Costs}

{\centering
\begin{tabular}{@{}
  >{\raggedright\arraybackslash}p{(\linewidth - 18\tabcolsep) * \real{0.2530}}
  >{\raggedleft\arraybackslash}p{(\linewidth - 18\tabcolsep) * \real{0.0554}}
  >{\raggedleft\arraybackslash}p{(\linewidth - 18\tabcolsep) * \real{0.0578}}
  >{\raggedleft\arraybackslash}p{(\linewidth - 18\tabcolsep) * \real{0.1229}}
  >{\raggedleft\arraybackslash}p{(\linewidth - 18\tabcolsep) * \real{0.0675}}
  >{\raggedleft\arraybackslash}p{(\linewidth - 18\tabcolsep) * \real{0.0771}}
  >{\raggedleft\arraybackslash}p{(\linewidth - 18\tabcolsep) * \real{0.0699}}
  >{\raggedleft\arraybackslash}p{(\linewidth - 18\tabcolsep) * \real{0.0988}}
  >{\raggedleft\arraybackslash}p{(\linewidth - 18\tabcolsep) * \real{0.1301}}
  >{\raggedleft\arraybackslash}p{(\linewidth - 18\tabcolsep) * \real{0.0675}}@{}}
\toprule\noalign{}
\begin{minipage}[b]{\linewidth}\raggedright
LLM
\end{minipage} & \begin{minipage}[b]{\linewidth}\raggedleft
Calls
\end{minipage} & \begin{minipage}[b]{\linewidth}\raggedleft
Valid at first call (\%)
\end{minipage} & \begin{minipage}[b]{\linewidth}\raggedleft
Profiles regenerated
\end{minipage} & \begin{minipage}[b]{\linewidth}\raggedleft
Mean input tokens
\end{minipage} & \begin{minipage}[b]{\linewidth}\raggedleft
Cached input (\%)
\end{minipage} & \begin{minipage}[b]{\linewidth}\raggedleft
Mean output tokens
\end{minipage} & \begin{minipage}[b]{\linewidth}\raggedleft
Mean reasoning tokens
\end{minipage} & \begin{minipage}[b]{\linewidth}\raggedleft
Seconds per synchronous call
\end{minipage} & \begin{minipage}[b]{\linewidth}\raggedleft
Cost (USD)
\end{minipage} \\
\midrule\noalign{}
Llama 3.1 8B & 3,611 & 99.7 & 11 & 1,186 & 0.0 & 187 & 0 & 1.96 &
0.11 \\
Qwen2.5 72B & 3,600 & 100.0 & 0 & 1,215 & 0.0 & 210 & 0 & 8.82 & 1.88 \\
Llama 3.3 70B & 3,600 & 100.0 & 0 & 1,206 & 97.0 & 169 & 0 & 2.10 &
3.51 \\
Phi-4 & 3,600 & 100.0 & 0 & 1,182 & 0.0 & 193 & 0 & 2.51 & 0.40 \\
DeepSeek-V3 & 3,600 & 100.0 & 0 & 1,171 & 0.0 & 168 & 0 & 6.80 & 1.89 \\
Gemma 3 27B & 3,600 & 100.0 & 0 & 1,239 & 0.0 & 184 & 0 & 7.13 & 0.53 \\
gpt-oss-120b & 3,600 & 100.0 & 0 & 1,241 & 96.5 & 339 & 147 & 7.27 &
0.25 \\
Mistral Small 4 & 3,600 & 100.0 & 0 & 1,222 & 91.5 & 184 & 0 & 1.49 &
0.26 \\
Gemma 4 31B & 3,600 & 100.0 & 0 & 1,247 & 97.0 & 187 & 0 & 1.91 &
0.68 \\
Nemotron 3.5 Lightning & 3,602 & 99.9 & 2 & 1,221 & 0.0 & 185 & 0 & 0.98
& 0.37 \\
Granite 4.2 8B & 3,600 & 100.0 & 0 & 1,227 & 98.2 & 169 & 0 & 1.71 &
0.16 \\
GLM-5.3 Flash & 3,600 & 100.0 & 0 & 1,767 & 99.1 & 174 & 10 & 6.04 &
0.18 \\
MiMo V2.6 Pro & 3,600 & 100.0 & 0 & 1,215 & 97.0 & 184 & 0 & 1.66 &
0.58 \\
DeepSeek-V4.1 Flash & 3,600 & 100.0 & 0 & 1,173 & 97.2 & 169 & 0 & 2.78
& 0.18 \\
Inkling 2 Mini & 3,600 & 100.0 & 0 & 2,194 & 77.3 & 185 & 0 & 1.23 &
0.44 \\
Hy4 Flash & 3,600 & 100.0 & 0 & 1,196 & 85.2 & 126 & 0 & 4.69 & 0.13 \\
Qwen4 35B-A3B & 3,609 & 99.8 & 9 & 1,260 & 94.8 & 184 & 0 & 2.13 &
0.27 \\
GPT-4o mini & 3,600 & 100.0 & 0 & 1,708 & 0.1 & 121 & 0 & 2.51 & 0.59 \\
Claude Haiku 4.5 & 3,600 & 100.0 & 0 & 2,676 & 0.0 & 171 & & 2.47 &
6.37 \\
Gemini 3 Flash & 3,600 & 100.0 & 0 & 2,340 & 0.0 & 183 & 0 & 2.04 &
3.10 \\
Gemini 3.5 Flash-Lite & 3,600 & 100.0 & 0 & 2,340 & 0.0 & 224 & 0 & 1.28
& 2.28 \\
GPT-6 Luna & 3,600 & 100.0 & 0 & 1,704 & 81.4 & 128 & 0 & 0.99 & 0.20 \\
Claude Haiku 5.5 & 3,600 & 100.0 & 0 & 3,188 & 0.0 & 194 & 0 & 1.53 &
0.75 \\
\bottomrule\noalign{}
\end{tabular}
\par}

\emph{Note.} Calls include regenerations after malformed answers. Tokens
are means per call as reported by the provider (Claude Haiku 4.5 does
not report reasoning tokens). Cost = cost reported by the provider, or
computed from list prices where the provider did not report it; the 23
LLMs cost 25.10 U.S. dollars in total.

}

\widetablehere{\small}{

\textbf{Table~S2.4}

\emph{Response Patterns of Real and Simulated Students}

{\centering
\begin{tabular}{@{}
  >{\raggedright\arraybackslash}p{(\linewidth - 18\tabcolsep) * \real{0.2143}}
  >{\raggedleft\arraybackslash}p{(\linewidth - 18\tabcolsep) * \real{0.1122}}
  >{\raggedleft\arraybackslash}p{(\linewidth - 18\tabcolsep) * \real{0.0857}}
  >{\raggedleft\arraybackslash}p{(\linewidth - 18\tabcolsep) * \real{0.0755}}
  >{\raggedleft\arraybackslash}p{(\linewidth - 18\tabcolsep) * \real{0.0714}}
  >{\raggedleft\arraybackslash}p{(\linewidth - 18\tabcolsep) * \real{0.0878}}
  >{\raggedleft\arraybackslash}p{(\linewidth - 18\tabcolsep) * \real{0.0878}}
  >{\raggedleft\arraybackslash}p{(\linewidth - 18\tabcolsep) * \real{0.0878}}
  >{\raggedleft\arraybackslash}p{(\linewidth - 18\tabcolsep) * \real{0.0878}}
  >{\raggedleft\arraybackslash}p{(\linewidth - 18\tabcolsep) * \real{0.0898}}@{}}
\toprule\noalign{}
\begin{minipage}[b]{\linewidth}\raggedright
Source
\end{minipage} & \begin{minipage}[b]{\linewidth}\raggedleft
Respondents
\end{minipage} & \begin{minipage}[b]{\linewidth}\raggedleft
Complete
\end{minipage} & \begin{minipage}[b]{\linewidth}\raggedleft
Distinct response vectors (\%)
\end{minipage} & \begin{minipage}[b]{\linewidth}\raggedleft
Distinct per profile (of 20)
\end{minipage} & \begin{minipage}[b]{\linewidth}\raggedleft
Unused categories (of 136)
\end{minipage} & \begin{minipage}[b]{\linewidth}\raggedleft
Items with unused categories
\end{minipage} & \begin{minipage}[b]{\linewidth}\raggedleft
Items with two or fewer categories
\end{minipage} & \begin{minipage}[b]{\linewidth}\raggedleft
Minimum item \emph{SD}
\end{minipage} & \begin{minipage}[b]{\linewidth}\raggedleft
Maximum modal share
\end{minipage} \\
\midrule\noalign{}
Real students & 3,550 & 2,872 & 99.6 & & 0 & 0 & 0 & 0.89 & .69 \\
Llama 3.1 8B & 3,600 & 3,600 & 100.0 & 20.0 & 0 & 0 & 0 & 0.76 & .60 \\
Qwen2.5 72B & 3,600 & 3,600 & 84.5 & 19.7 & 29 & 21 & 0 & 0.17 & .97 \\
Llama 3.3 70B & 3,600 & 3,600 & 10.8 & 6.9 & 41 & 21 & 3 & 0.25 & .94 \\
Phi-4 & 3,600 & 3,600 & 98.3 & 20.0 & 26 & 19 & 0 & 0.46 & .87 \\
DeepSeek-V3 & 3,600 & 3,600 & 71.8 & 19.4 & 14 & 12 & 0 & 0.42 & .83 \\
Gemma 3 27B & 3,600 & 3,600 & 69.5 & 19.1 & 38 & 22 & 2 & 0.18 & .97 \\
gpt-oss-120b & 3,600 & 3,600 & 51.2 & 18.6 & 35 & 24 & 0 & 0.32 & .90 \\
Mistral Small 4 & 3,600 & 3,600 & 100.0 & 20.0 & 6 & 6 & 0 & 0.58 &
.68 \\
Gemma 4 31B & 3,600 & 3,600 & 39.5 & 15.0 & 47 & 23 & 1 & 0.42 & .77 \\
Nemotron 3.5 Lightning & 3,600 & 3,600 & 97.1 & 20.0 & 0 & 0 & 0 & 0.88
& .56 \\
Granite 4.2 8B & 3,600 & 3,600 & 55.2 & 19.6 & 36 & 22 & 0 & 0.43 &
.79 \\
GLM-5.3 Flash & 3,600 & 3,600 & 73.6 & 19.6 & 46 & 24 & 1 & 0.31 &
.91 \\
MiMo V2.6 Pro & 3,600 & 3,600 & 76.7 & 19.5 & 19 & 13 & 0 & 0.42 &
.83 \\
DeepSeek-V4.1 Flash & 3,600 & 3,600 & 90.0 & 19.9 & 30 & 19 & 0 & 0.47 &
.75 \\
Inkling 2 Mini & 3,600 & 3,600 & 83.8 & 19.8 & 42 & 24 & 0 & 0.35 &
.87 \\
Hy4 Flash & 3,600 & 3,600 & 62.2 & 18.9 & 39 & 23 & 0 & 0.25 & .94 \\
Qwen4 35B-A3B & 3,600 & 3,600 & 71.1 & 18.8 & 21 & 13 & 0 & 0.54 &
.61 \\
GPT-4o mini & 3,600 & 3,600 & 98.2 & 20.0 & 44 & 24 & 0 & 0.37 & .86 \\
Claude Haiku 4.5 & 3,600 & 3,600 & 34.1 & 13.8 & 36 & 21 & 0 & 0.34 &
.89 \\
Gemini 3 Flash & 3,600 & 3,600 & 42.9 & 16.0 & 30 & 24 & 1 & 0.17 &
.97 \\
Gemini 3.5 Flash-Lite & 3,600 & 3,600 & 47.1 & 15.0 & 41 & 23 & 1 & 0.29
& .95 \\
GPT-6 Luna & 3,600 & 3,600 & 19.3 & 11.8 & 69 & 24 & 8 & 0.21 & .96 \\
Claude Haiku 5.5 & 3,600 & 3,600 & 42.3 & 12.3 & 48 & 23 & 1 & 0.44 &
.78 \\
\bottomrule\noalign{}
\end{tabular}
\par}

\emph{Note.} All five class subjects (3,550 real students answering at
least one item; 3,600 simulated students across 180 profiles per LLM).
Distinct response vectors = number of different 24-item response vectors
as a percentage of the complete respondents. Distinct per profile = mean
number of distinct vectors among the 20 replicates of a profile. Unused
categories = response categories not used in any response, of the 136
categories of the 24 items. Maximum modal share = largest share of
respondents choosing the most frequent category of an item.

}

\subsection{S3. Single-Group Factor
Models}\label{s3.-single-group-factor-models}

Tables~S3.1 to S3.3 verify the \texttt{lavaan} refit of the five-factor
model (Model~7 of Z. Wang et al., 2014) for real students against the
archived Mplus output and Table~4 of the article. Tables~S3.4 to S3.13
report the five-factor model for real students and each LLM under both
estimators, its comparisons with the one-factor and second-order models,
the loadings, factor correlations, and reliabilities, and the two-level
decomposition. Except for the refits of the published run (Tables~S3.1
to S3.3, columns without clustering), standard errors and test
statistics are robust to clustering within classrooms (real students) or
profiles (simulated students).

\portraittablehere{\small}{

\textbf{Table~S3.1}

\emph{Fit of the Five-Factor Model for Real Students in the Archived
Mplus Runs and in \texttt{lavaan}}

{\centering
\begin{tabular}{@{}
  >{\raggedright\arraybackslash}p{(\linewidth - 12\tabcolsep) * \real{0.3012}}
  >{\raggedleft\arraybackslash}p{(\linewidth - 12\tabcolsep) * \real{0.0906}}
  >{\raggedleft\arraybackslash}p{(\linewidth - 12\tabcolsep) * \real{0.1199}}
  >{\raggedleft\arraybackslash}p{(\linewidth - 12\tabcolsep) * \real{0.1228}}
  >{\raggedleft\arraybackslash}p{(\linewidth - 12\tabcolsep) * \real{0.1228}}
  >{\raggedleft\arraybackslash}p{(\linewidth - 12\tabcolsep) * \real{0.1199}}
  >{\raggedleft\arraybackslash}p{(\linewidth - 12\tabcolsep) * \real{0.1228}}@{}}
\toprule\noalign{}
\begin{minipage}[b]{\linewidth}\raggedright
Statistic
\end{minipage} & \begin{minipage}[b]{\linewidth}\raggedleft
Article (Table~3)
\end{minipage} & \begin{minipage}[b]{\linewidth}\raggedleft
Mplus 6.11
\end{minipage} & \begin{minipage}[b]{\linewidth}\raggedleft
\texttt{lavaan}, Mplus test
\end{minipage} & \begin{minipage}[b]{\linewidth}\raggedleft
\texttt{lavaan}, default test
\end{minipage} & \begin{minipage}[b]{\linewidth}\raggedleft
Mplus 7.11, clustered
\end{minipage} & \begin{minipage}[b]{\linewidth}\raggedleft
\texttt{lavaan}, Mplus test, clustered
\end{minipage} \\
\midrule\noalign{}
Free parameters & 146 & 146 & 146 & 146 & 146 & 146 \\
χ² & 3,214.9 & 3,214.91 & 3,214.92 & 3,214.03 & 2,260.41 & 2,224.28 \\
\emph{df} & 242 & 242 & 242 & 242 & 242 & 242 \\
RMSEA & .059 & .059 & .059 & .059 & .048 & .048 \\
RMSEA 90\% CI, lower & .057 & .057 & .057 & .057 & .047 & .046 \\
RMSEA 90\% CI, upper & .061 & .061 & .061 & .061 & .050 & .050 \\
CFI & .961 & .961 & .961 & .961 & .963 & .963 \\
TLI & .956 & .956 & .956 & .956 & .957 & .958 \\
Baseline χ² & & 77,401.50 & 77,401.50 & 77,379.70 & 54,277.80 &
53,566.10 \\
WRMR & & 2.253 & 2.253 & 2.253 & 2.108 & 2.253 \\
\bottomrule\noalign{}
\end{tabular}
\par}

\emph{Note.} The published run (Mplus 6.11) treated students as
independent; the clustered runs add classrooms as clusters (Mplus
\texttt{TYPE\ =\ COMPLEX}; the \texttt{lavaan} option \texttt{cluster}).
All runs use the article's specification: Disengagement items
reverse-scored, ordered items, WLSMV with the delta parameterization,
and pairwise-present data. Mplus test = the \texttt{lavaan} option
\texttt{mimic\ =\ "Mplus"}, which computes the test statistics as Mplus
does; the analyses in the main text use the default test with classroom
clustering. WRMR = weighted root mean square residual.

}

\widetablehere{\small}{

\textbf{Table~S3.2}

\emph{Agreement of \texttt{lavaan} With the Archived Mplus Estimates and
Standard Errors}

{\centering
\begin{tabular}{@{}
  >{\raggedright\arraybackslash}p{(\linewidth - 14\tabcolsep) * \real{0.3260}}
  >{\raggedright\arraybackslash}p{(\linewidth - 14\tabcolsep) * \real{0.1380}}
  >{\raggedright\arraybackslash}p{(\linewidth - 14\tabcolsep) * \real{0.1660}}
  >{\raggedleft\arraybackslash}p{(\linewidth - 14\tabcolsep) * \real{0.0300}}
  >{\raggedleft\arraybackslash}p{(\linewidth - 14\tabcolsep) * \real{0.0880}}
  >{\raggedleft\arraybackslash}p{(\linewidth - 14\tabcolsep) * \real{0.0860}}
  >{\raggedleft\arraybackslash}p{(\linewidth - 14\tabcolsep) * \real{0.0880}}
  >{\raggedleft\arraybackslash}p{(\linewidth - 14\tabcolsep) * \real{0.0780}}@{}}
\toprule\noalign{}
\begin{minipage}[b]{\linewidth}\raggedright
Run
\end{minipage} & \begin{minipage}[b]{\linewidth}\raggedright
Solution
\end{minipage} & \begin{minipage}[b]{\linewidth}\raggedright
Parameters
\end{minipage} & \begin{minipage}[b]{\linewidth}\raggedleft
\emph{n}
\end{minipage} & \begin{minipage}[b]{\linewidth}\raggedleft
Largest difference, estimates
\end{minipage} & \begin{minipage}[b]{\linewidth}\raggedleft
Estimates within rounding
\end{minipage} & \begin{minipage}[b]{\linewidth}\raggedleft
Largest difference, \emph{SE}s
\end{minipage} & \begin{minipage}[b]{\linewidth}\raggedleft
\emph{SE}s within rounding
\end{minipage} \\
\midrule\noalign{}
Published run; \texttt{lavaan}, Mplus test & Unstandardized & Loadings &
24 & 0.0005 & 24 & 0.0007 & 23 \\
& Unstandardized & Factor covariances & 10 & 0.0005 & 10 & 0.0005 & 9 \\
& Unstandardized & Thresholds & 112 & 0.0005 & 112 & 0.0005 & 111 \\
& Unstandardized & Factor variances & 5 & 0.0003 & 5 & 0.0003 & 5 \\
& STDYX & Loadings & 24 & 0.0005 & 24 & 0.0006 & 23 \\
& STDYX & Factor correlations & 10 & 0.0005 & 10 & 0.0005 & 9 \\
& STDYX & Thresholds & 112 & 0.0005 & 112 & 0.0005 & 111 \\
& R-square & R-square & 24 & 0.0005 & 24 & & \\
Published run; \texttt{lavaan}, default test & Unstandardized & Loadings
& 24 & 0.0005 & 24 & 0.0007 & 23 \\
& Unstandardized & Factor covariances & 10 & 0.0005 & 10 & 0.0005 & 9 \\
& Unstandardized & Thresholds & 112 & 0.0005 & 112 & 0.0005 & 112 \\
& Unstandardized & Factor variances & 5 & 0.0003 & 5 & 0.0003 & 5 \\
& STDYX & Loadings & 24 & 0.0005 & 24 & 0.0005 & 23 \\
& STDYX & Factor correlations & 10 & 0.0005 & 10 & 0.0005 & 9 \\
& STDYX & Thresholds & 112 & 0.0005 & 112 & 0.0005 & 112 \\
& R-square & R-square & 24 & 0.0005 & 24 & & \\
Clustered run; \texttt{lavaan}, Mplus test & Unstandardized & Loadings &
24 & 0.0069 & 8 & 0.0006 & 21 \\
& Unstandardized & Factor covariances & 10 & 0.0030 & 4 & 0.0005 & 9 \\
& Unstandardized & Thresholds & 112 & 0.0005 & 112 & 0.0005 & 111 \\
& Unstandardized & Factor variances & 5 & 0.0037 & 0 & 0.0005 & 4 \\
& STDYX & Loadings & 24 & 0.0031 & 7 & 0.0006 & 23 \\
& STDYX & Factor correlations & 10 & 0.0050 & 1 & 0.0005 & 9 \\
& STDYX & Thresholds & 112 & 0.0005 & 112 & 0.0005 & 111 \\
& R-square & R-square & 24 & 0.0051 & 3 & & \\
\bottomrule\noalign{}
\end{tabular}
\par}

\emph{Note.} Mplus prints three decimals, so a \texttt{lavaan} value
agrees within rounding when it is within 0.0005 of the Mplus value.
STDYX = standardized solution. The clustered run
(\texttt{TYPE\ =\ COMPLEX}, Mplus 7.11) uses a different estimator of
the weight matrix in Mplus and \texttt{lavaan}, so its estimates differ
slightly.

}

\portraittablehere{\small}{

\textbf{Table~S3.3}

\emph{Standardized Loadings, Factor Correlations, and Reliabilities of
Table~4 of Z. Wang et al.~(2014) and the \texttt{lavaan} Refit}

{\centering
\begin{tabular}{@{}
  >{\raggedright\arraybackslash}p{(\linewidth - 16\tabcolsep) * \real{0.0719}}
  >{\raggedleft\arraybackslash}p{(\linewidth - 16\tabcolsep) * \real{0.0899}}
  >{\raggedleft\arraybackslash}p{(\linewidth - 16\tabcolsep) * \real{0.1439}}
  >{\raggedright\arraybackslash}p{(\linewidth - 16\tabcolsep) * \real{0.1223}}
  >{\raggedleft\arraybackslash}p{(\linewidth - 16\tabcolsep) * \real{0.0899}}
  >{\raggedleft\arraybackslash}p{(\linewidth - 16\tabcolsep) * \real{0.1439}}
  >{\raggedright\arraybackslash}p{(\linewidth - 16\tabcolsep) * \real{0.1043}}
  >{\raggedleft\arraybackslash}p{(\linewidth - 16\tabcolsep) * \real{0.0899}}
  >{\raggedleft\arraybackslash}p{(\linewidth - 16\tabcolsep) * \real{0.1439}}@{}}
\toprule\noalign{}
\begin{minipage}[b]{\linewidth}\raggedright
Item
\end{minipage} & \begin{minipage}[b]{\linewidth}\raggedleft
Table~4
\end{minipage} & \begin{minipage}[b]{\linewidth}\raggedleft
\texttt{lavaan}
\end{minipage} & \begin{minipage}[b]{\linewidth}\raggedright
Factors
\end{minipage} & \begin{minipage}[b]{\linewidth}\raggedleft
Table~4
\end{minipage} & \begin{minipage}[b]{\linewidth}\raggedleft
\texttt{lavaan}
\end{minipage} & \begin{minipage}[b]{\linewidth}\raggedright
Factor
\end{minipage} & \begin{minipage}[b]{\linewidth}\raggedleft
Table~4 ω
\end{minipage} & \begin{minipage}[b]{\linewidth}\raggedleft
\texttt{lavaan} ω
\end{minipage} \\
\midrule\noalign{}
AE4 & .78 & .779 & AE--DE & .56 & .560 & AE & .90 & .902 \\
AE3 & .84 & .840 & AE--BC & .68 & .682 & DE & .82 & .821 \\
AE1 & .87 & .869 & AE--CE & .66 & .662 & BC & .82 & .816 \\
AE2 & .85 & .850 & AE--BP & .90 & .898 & CE & .88 & .881 \\
AE5 & .68 & .680 & BC--DE & .73 & .731 & BP & .82 & .819 \\
DE1 & .82 & .815 & CE--DE & .60 & .600 & & & \\
DE2 & .74 & .744 & BP--DE & .57 & .568 & & & \\
DE3 & .77 & .771 & BC--CE & .77 & .765 & & & \\
BC1 & .87 & .868 & BC--BP & .75 & .751 & & & \\
BC2 & .82 & .821 & BP--CE & .80 & .795 & & & \\
BC3 & .61 & .613 & & & & & & \\
CE4 & .70 & .704 & & & & & & \\
CE8 & .58 & .576 & & & & & & \\
CE5 & .68 & .679 & & & & & & \\
CE2 & .79 & .788 & & & & & & \\
CE6 & .64 & .642 & & & & & & \\
CE1 & .79 & .791 & & & & & & \\
CE7 & .59 & .594 & & & & & & \\
CE3 & .76 & .758 & & & & & & \\
BP2 & .69 & .688 & & & & & & \\
BP4 & .67 & .665 & & & & & & \\
BP5 & .58 & .580 & & & & & & \\
BP3 & .68 & .677 & & & & & & \\
BP1 & .82 & .824 & & & & & & \\
\bottomrule\noalign{}
\end{tabular}
\par}

\emph{Note.} All 39 values agree within the rounding of the article (two
decimals). Disengagement items are reverse-scored, as in the article.

}

\widetablehere{\footnotesize}{

\textbf{Table~S3.4}

\emph{Fit of the Five-Factor Model Under WLSMV}

{\centering
\begin{tabular}{@{}
  >{\raggedright\arraybackslash}p{(\linewidth - 24\tabcolsep) * \real{0.2067}}
  >{\raggedright\arraybackslash}p{(\linewidth - 24\tabcolsep) * \real{0.1181}}
  >{\raggedleft\arraybackslash}p{(\linewidth - 24\tabcolsep) * \real{0.0610}}
  >{\raggedleft\arraybackslash}p{(\linewidth - 24\tabcolsep) * \real{0.0295}}
  >{\raggedleft\arraybackslash}p{(\linewidth - 24\tabcolsep) * \real{0.0453}}
  >{\raggedleft\arraybackslash}p{(\linewidth - 24\tabcolsep) * \real{0.0453}}
  >{\raggedleft\arraybackslash}p{(\linewidth - 24\tabcolsep) * \real{0.0709}}
  >{\raggedright\arraybackslash}p{(\linewidth - 24\tabcolsep) * \real{0.0925}}
  >{\raggedleft\arraybackslash}p{(\linewidth - 24\tabcolsep) * \real{0.0610}}
  >{\raggedleft\arraybackslash}p{(\linewidth - 24\tabcolsep) * \real{0.0610}}
  >{\raggedleft\arraybackslash}p{(\linewidth - 24\tabcolsep) * \real{0.0709}}
  >{\raggedleft\arraybackslash}p{(\linewidth - 24\tabcolsep) * \real{0.0571}}
  >{\raggedleft\arraybackslash}p{(\linewidth - 24\tabcolsep) * \real{0.0807}}@{}}
\toprule\noalign{}
\begin{minipage}[b]{\linewidth}\raggedright
Source
\end{minipage} & \begin{minipage}[b]{\linewidth}\raggedright
Solution (near-one \emph{r})
\end{minipage} & \begin{minipage}[b]{\linewidth}\raggedleft
Scaled χ²
\end{minipage} & \begin{minipage}[b]{\linewidth}\raggedleft
\emph{df}
\end{minipage} & \begin{minipage}[b]{\linewidth}\raggedleft
CFI
\end{minipage} & \begin{minipage}[b]{\linewidth}\raggedleft
TLI
\end{minipage} & \begin{minipage}[b]{\linewidth}\raggedleft
RMSEA
\end{minipage} & \begin{minipage}[b]{\linewidth}\raggedright
RMSEA 90\% CI
\end{minipage} & \begin{minipage}[b]{\linewidth}\raggedleft
Robust CFI
\end{minipage} & \begin{minipage}[b]{\linewidth}\raggedleft
Robust TLI
\end{minipage} & \begin{minipage}[b]{\linewidth}\raggedleft
Robust RMSEA
\end{minipage} & \begin{minipage}[b]{\linewidth}\raggedleft
SRMR
\end{minipage} & \begin{minipage}[b]{\linewidth}\raggedleft
DWLS χ²
\end{minipage} \\
\midrule\noalign{}
Real students & Proper (0) & 2,223.7 & 242 & .963 & .958 & .048 &
{[}.046, .050{]} & .927 & .917 & .064 & .038 & 1,969.5 \\
Llama 3.1 8B & Proper (0) & 2,895.7 & 242 & .960 & .955 & .055 &
{[}.053, .057{]} & .875 & .857 & .083 & .048 & 3,134.8 \\
Qwen2.5 72B & Bounded (0) & 4,424.9 & 242 & .970 & .966 & .069 &
{[}.068, .071{]} & n.d. & n.d. & n.d. & .056 & 5,923.4 \\
Llama 3.3 70B & Bounded (23) & 4,733.3 & 242 & .995 & .995 & .072 &
{[}.070, .074{]} & n.d. & n.d. & n.d. & .231 & 125,492.0 \\
Phi-4 & Bounded (0) & 3,220.4 & 242 & .930 & .920 & .058 & {[}.057,
.060{]} & .845 & .823 & .114 & .059 & 3,706.6 \\
DeepSeek-V3 & Bounded (1) & 4,452.6 & 242 & .970 & .966 & .070 &
{[}.068, .071{]} & n.d. & n.d. & n.d. & .070 & 9,874.4 \\
Gemma 3 27B & Bounded (4) & 2,092.8 & 242 & .962 & .957 & .046 &
{[}.044, .048{]} & n.d. & n.d. & n.d. & .112 & 10,670.7 \\
gpt-oss-120b & Bounded (4) & 5,207.1 & 242 & .996 & .995 & .076 &
{[}.074, .077{]} & n.d. & n.d. & n.d. & .101 & 13,831.3 \\
Mistral Small 4 & Proper (0) & 2,545.9 & 242 & .914 & .901 & .051 &
{[}.050, .053{]} & .895 & .881 & .077 & .046 & 2,762.8 \\
Gemma 4 31B & Bounded (12) & 2,201.2 & 242 & .996 & .995 & .047 &
{[}.046, .049{]} & n.d. & n.d. & n.d. & .150 & 32,773.2 \\
Nemotron 3.5 Lightning & Proper (0) & 3,998.0 & 242 & .991 & .989 & .066
& {[}.064, .067{]} & .924 & .913 & .099 & .028 & 3,113.1 \\
Granite 4.2 8B & Bounded (20) & 788.0 & 242 & 1.000 & 1.000 & .025 &
{[}.023, .027{]} & n.d. & n.d. & n.d. & .077 & 7,886.6 \\
GLM-5.3 Flash & Bounded (3) & 1,593.4 & 242 & .984 & .982 & .039 &
{[}.038, .041{]} & n.d. & n.d. & n.d. & .081 & 6,297.6 \\
MiMo V2.6 Pro & Bounded (1) & 3,243.8 & 242 & .975 & .972 & .059 &
{[}.057, .061{]} & n.d. & n.d. & n.d. & .091 & 14,481.5 \\
DeepSeek-V4.1 Flash & Bounded (3) & 3,037.0 & 242 & .982 & .980 & .057 &
{[}.055, .058{]} & n.d. & n.d. & n.d. & .083 & 11,609.5 \\
Inkling 2 Mini & Bounded (1) & 3,949.4 & 242 & .956 & .950 & .065 &
{[}.063, .067{]} & n.d. & n.d. & n.d. & .131 & 17,971.5 \\
Hy4 Flash & Bounded (3) & 3,089.3 & 242 & .987 & .985 & .057 & {[}.055,
.059{]} & n.d. & n.d. & n.d. & .108 & 13,098.1 \\
Qwen4 35B-A3B & Bounded (4) & 1,817.7 & 242 & .995 & .994 & .043 &
{[}.041, .044{]} & n.d. & n.d. & n.d. & .073 & 14,048.8 \\
GPT-4o mini & Proper (0) & 3,515.4 & 242 & .922 & .911 & .061 & {[}.060,
.063{]} & n.d. & n.d. & n.d. & .080 & 4,881.1 \\
Claude Haiku 4.5 & Bounded (29) & 1,444.0 & 242 & .998 & .998 & .037 &
{[}.035, .039{]} & n.d. & n.d. & n.d. & .109 & 23,410.2 \\
Gemini 3 Flash & Bounded (6) & 2,336.8 & 242 & .987 & .985 & .049 &
{[}.047, .051{]} & n.d. & n.d. & n.d. & .090 & 19,871.5 \\
Gemini 3.5 Flash-Lite & Bounded (8) & 1,148.5 & 242 & .995 & .994 & .032
& {[}.030, .034{]} & n.d. & n.d. & n.d. & .058 & 9,504.2 \\
GPT-6 Luna & Bounded (19) & n.d. & 242 & n.d. & n.d. & n.d. & & n.d. &
n.d. & n.d. & .191 & 39,994.8 \\
Claude Haiku 5.5 & Bounded (16) & 905.9 & 242 & .998 & .998 & .028 &
{[}.026, .030{]} & n.d. & n.d. & n.d. & .079 & 10,096.4 \\
\bottomrule\noalign{}
\end{tabular}
\par}

\emph{Note.} WLSMV = mean- and variance-adjusted weighted least squares
with ordered indicators (delta parameterization). Scaled = mean- and
variance-adjusted test and indices; robust = the categorical indices of
Savalei (2021), undefined when the polychoric correlation matrix is not
positive definite; DWLS χ² = unscaled diagonally weighted least squares
statistic. Solution: Bounded = re-estimated with standard parameter
bounds after an unconstrained Heywood case; near-one \emph{r} =
polychoric item pairs with \textbar{}\emph{r}\textbar{} ≥ .99. n.d. =
not defined (for GPT-6 Luna, the scaling factor of the test was
infinite).

}

\portraittablehere{\small}{

\textbf{Table~S3.5}

\emph{Fit of the Five-Factor Model Under MLR}

{\centering
\begin{tabular}{@{}
  >{\raggedright\arraybackslash}p{(\linewidth - 16\tabcolsep) * \real{0.2975}}
  >{\raggedright\arraybackslash}p{(\linewidth - 16\tabcolsep) * \real{0.1105}}
  >{\raggedleft\arraybackslash}p{(\linewidth - 16\tabcolsep) * \real{0.1020}}
  >{\raggedleft\arraybackslash}p{(\linewidth - 16\tabcolsep) * \real{0.0425}}
  >{\raggedleft\arraybackslash}p{(\linewidth - 16\tabcolsep) * \real{0.0878}}
  >{\raggedleft\arraybackslash}p{(\linewidth - 16\tabcolsep) * \real{0.0878}}
  >{\raggedleft\arraybackslash}p{(\linewidth - 16\tabcolsep) * \real{0.0878}}
  >{\raggedleft\arraybackslash}p{(\linewidth - 16\tabcolsep) * \real{0.1020}}
  >{\raggedleft\arraybackslash}p{(\linewidth - 16\tabcolsep) * \real{0.0822}}@{}}
\toprule\noalign{}
\begin{minipage}[b]{\linewidth}\raggedright
Source
\end{minipage} & \begin{minipage}[b]{\linewidth}\raggedright
Solution
\end{minipage} & \begin{minipage}[b]{\linewidth}\raggedleft
Scaled χ²
\end{minipage} & \begin{minipage}[b]{\linewidth}\raggedleft
\emph{df}
\end{minipage} & \begin{minipage}[b]{\linewidth}\raggedleft
Scaling factor
\end{minipage} & \begin{minipage}[b]{\linewidth}\raggedleft
Robust CFI
\end{minipage} & \begin{minipage}[b]{\linewidth}\raggedleft
Robust TLI
\end{minipage} & \begin{minipage}[b]{\linewidth}\raggedleft
Robust RMSEA
\end{minipage} & \begin{minipage}[b]{\linewidth}\raggedleft
SRMR
\end{minipage} \\
\midrule\noalign{}
Real students & Proper & 1,829.8 & 242 & 1.32 & .943 & .934 & .050 &
.035 \\
Llama 3.1 8B & Proper & 3,688.9 & 242 & 1.08 & .905 & .891 & .065 &
.050 \\
Qwen2.5 72B & Proper & 6,383.1 & 242 & 1.09 & .904 & .891 & .088 &
.047 \\
Llama 3.3 70B & Proper & 7,859.6 & 242 & 4.59 & .738 & .702 & .200 &
.175 \\
Phi-4 & Proper & 3,595.4 & 242 & 1.02 & .918 & .906 & .063 & .050 \\
DeepSeek-V3 & Proper & 7,445.1 & 242 & 1.18 & .889 & .873 & .099 &
.065 \\
Gemma 3 27B & Proper & 11,080.6 & 242 & 1.16 & .791 & .762 & .120 &
.087 \\
gpt-oss-120b & Proper & 7,917.0 & 242 & 1.29 & .887 & .871 & .107 &
.099 \\
Mistral Small 4 & Proper & 2,726.4 & 242 & 1.09 & .929 & .918 & .056 &
.046 \\
Gemma 4 31B & Proper & 7,014.8 & 242 & 2.55 & .856 & .836 & .141 &
.120 \\
Nemotron 3.5 Lightning & Proper & 3,689.6 & 242 & 1.21 & .952 & .945 &
.069 & .025 \\
Granite 4.2 8B & Proper & 8,114.2 & 242 & 1.19 & .887 & .871 & .104 &
.067 \\
GLM-5.3 Flash & Proper & 5,702.0 & 242 & 1.07 & .911 & .898 & .082 &
.071 \\
MiMo V2.6 Pro & Proper & 7,251.1 & 242 & 1.19 & .898 & .883 & .098 &
.079 \\
DeepSeek-V4.1 Flash & Proper & 7,336.3 & 242 & 1.04 & .916 & .904 & .092
& .076 \\
Inkling 2 Mini & Proper & 6,708.5 & 242 & 1.05 & .903 & .889 & .088 &
.107 \\
Hy4 Flash & Proper & 9,628.3 & 242 & 1.22 & .854 & .833 & .115 & .132 \\
Qwen4 35B-A3B & Proper & 8,419.1 & 242 & 1.23 & .921 & .910 & .107 &
.075 \\
GPT-4o mini & Bounded & 4,694.1 & 242 & 1.03 & .849 & .827 & .073 &
.058 \\
Claude Haiku 4.5 & Ridge & 10,867.7 & 242 & 2.14 & .846 & .824 & .161 &
.112 \\
Gemini 3 Flash & Proper & 11,057.1 & 242 & 1.63 & .815 & .789 & .142 &
.078 \\
Gemini 3.5 Flash-Lite & Proper & 4,844.9 & 242 & 2.39 & .885 & .869 &
.112 & .066 \\
GPT-6 Luna & Proper & 14,715.6 & 242 & 1.67 & .700 & .658 & .167 &
.168 \\
Claude Haiku 5.5 & Proper & 2,796.0 & 242 & 3.68 & .904 & .890 & .104 &
.057 \\
\bottomrule\noalign{}
\end{tabular}
\par}

\emph{Note.} MLR = robust maximum likelihood with continuous indicators.
Scaled χ² = Yuan--Bentler scaled statistic. Robust CFI and TLI follow
Brosseau-Liard and Savalei (2014); robust RMSEA follows Brosseau-Liard
et al.~(2012). Solution: Bounded = residual variances bounded at zero
(GPT-4o mini); Ridge = a small diagonal ridge added to the singular
covariance matrix of Claude Haiku 4.5, whose AE3 and AE4 responses are
identical.

}

\widetablehere{\small}{

\textbf{Table~S3.6}

\emph{The Five-Factor Model Compared With the One-Factor and
Second-Order Models}

{\centering
\begin{tabular}{@{}
  >{\raggedright\arraybackslash}p{(\linewidth - 12\tabcolsep) * \real{0.2248}}
  >{\raggedright\arraybackslash}p{(\linewidth - 12\tabcolsep) * \real{0.1649}}
  >{\raggedleft\arraybackslash}p{(\linewidth - 12\tabcolsep) * \real{0.0942}}
  >{\raggedleft\arraybackslash}p{(\linewidth - 12\tabcolsep) * \real{0.1178}}
  >{\raggedright\arraybackslash}p{(\linewidth - 12\tabcolsep) * \real{0.1863}}
  >{\raggedleft\arraybackslash}p{(\linewidth - 12\tabcolsep) * \real{0.0942}}
  >{\raggedleft\arraybackslash}p{(\linewidth - 12\tabcolsep) * \real{0.1178}}@{}}
\toprule\noalign{}
\begin{minipage}[b]{\linewidth}\raggedright
Source
\end{minipage} & \begin{minipage}[b]{\linewidth}\raggedright
MLR CFI: five-factor / one-factor / second-order
\end{minipage} & \begin{minipage}[b]{\linewidth}\raggedleft
MLR Δχ², one-factor
\end{minipage} & \begin{minipage}[b]{\linewidth}\raggedleft
MLR Δχ², second-order
\end{minipage} & \begin{minipage}[b]{\linewidth}\raggedright
WLSMV CFI: five-factor / one-factor / second-order
\end{minipage} & \begin{minipage}[b]{\linewidth}\raggedleft
WLSMV Δχ², one-factor
\end{minipage} & \begin{minipage}[b]{\linewidth}\raggedleft
WLSMV Δχ², second-order
\end{minipage} \\
\midrule\noalign{}
Real students & .943 / .782 / .928 & 4,011.2 & 414.7 & .963 / .846 /
.946 & 2,873.0 & 516.2 \\
Llama 3.1 8B & .905 / .533 / .900 & 12,382.3 & 173.6 & .960 / .747 /
.963 & 4,048.0 & 44.4 \\
Qwen2.5 72B & .904 / .749 / .902 & 7,829.4 & 123.4 & .970 / .922 / .970
& 2,689.5 & 135.2 \\
Llama 3.3 70B & .738 / .407 / .703 & 2,266.1 & 284.8 & .995 / .995 /
.995 & 898.0 & 633.7 \\
Phi-4 & .918 / .598 / .914 & 4,100.9 & 94.2 & .930 / .616 / .929 &
3,966.9 & 163.4 \\
DeepSeek-V3 & .889 / .669 / .887 & 5,037.1 & 93.3 & .970 / .948 / .972 &
1,571.5 & 100.3 \\
Gemma 3 27B & .791 / .581 / .782 & 1,602.8 & 117.8 & .962 / .915 / .964
& 986.5 & 53.4 \\
gpt-oss-120b & .887 / .473 / .885 & 8,096.5 & 73.9 & .996 / .990 / .997
& 2,658.9 & 73.7 \\
Mistral Small 4 & .929 / .672 / .915 & 4,444.6 & 305.8 & .914 / .556 /
.898 & 3,205.3 & 263.5 \\
Gemma 4 31B & .856 / .469 / .792 & 4,719.8 & 732.1 & .996 / .992 / .993
& 770.3 & 482.4 \\
Nemotron 3.5 Lightning & .952 / .722 / .951 & 14,038.8 & 48.6 & .991 /
.947 / .991 & 4,774.6 & 47.7 \\
Granite 4.2 8B & .887 / .772 / .882 & 5,210.0 & 265.4 & 1.000 / .998 /
1.000 & 5,618.8 & n.d. \\
GLM-5.3 Flash & .911 / .664 / .901 & 5,196.7 & 222.8 & .984 / .928 /
.978 & 1,438.3 & 322.4 \\
MiMo V2.6 Pro & .898 / .633 / .879 & 4,083.0 & 376.7 & .975 / .961 /
.976 & 1,094.4 & 352.9 \\
DeepSeek-V4.1 Flash & .916 / .653 / .896 & 6,557.5 & 527.2 & .982 / .965
/ .980 & 1,172.5 & 367.0 \\
Inkling 2 Mini & .903 / .566 / .879 & 5,186.4 & 406.2 & .956 / .940 /
.954 & 1,048.1 & 482.4 \\
Hy4 Flash & .854 / .708 / .841 & 2,803.7 & 303.1 & .987 / .860 / .986 &
11,162.8 & 184.5 \\
Qwen4 35B-A3B & .921 / .684 / .891 & 3,827.0 & 529.8 & .995 / .992 /
.994 & 572.6 & 264.3 \\
GPT-4o mini & .849 / .495 / .842 & 4,574.0 & 158.0 & .922 / .768 / .924
& 2,186.6 & 122.7 \\
Claude Haiku 4.5 & .846 / .559 / n.c. & 5,256.0 & n.c. & .998 / .998 /
.998 & 264.4 & 43.4 \\
Gemini 3 Flash & .815 / .717 / .799 & 1,571.8 & 285.9 & .987 / .984 /
.985 & 525.9 & 218.9 \\
Gemini 3.5 Flash-Lite & .885 / .759 / .871 & 1,583.2 & 173.2 & .995 /
.987 / .993 & 590.0 & 223.7 \\
GPT-6 Luna & .700 / .522 / .578 & 333.4 & 110.8 & n.d. / n.d. / n.d. &
1,288.1 & 120.7 \\
Claude Haiku 5.5 & .904 / .642 / .891 & 3,106.7 & 158.7 & .998 / .995 /
.998 & 456.7 & 161.2 \\
\bottomrule\noalign{}
\end{tabular}
\par}

\emph{Note.} CFI = robust CFI (MLR) or scaled CFI (WLSMV). Δχ² =
difference test of Satorra (2000), in the mean- and variance-adjusted
form, of the five-factor model against the one-factor model (10 degrees
of freedom) or the second-order model (5 degrees of freedom); every
defined difference has \emph{p} \textless{} .001. n.c. = not converged;
n.d. = not defined (the scaled tests of GPT-6 Luna under WLSMV had
infinite scaling factors, and the difference of Granite 4.2 8B under
WLSMV against the second-order model was negative, −382.4).

}

\widetablehere{\scriptsize\setlength{\tabcolsep}{3pt}}{

\textbf{Table~S3.7}

\emph{Standardized Loadings of the Five-Factor Model Under MLR}

{\centering
\begin{tabular}{@{}
  >{\raggedright\arraybackslash}p{(\linewidth - 48\tabcolsep) * \real{0.1858}}
  >{\raggedleft\arraybackslash}p{(\linewidth - 48\tabcolsep) * \real{0.0336}}
  >{\raggedleft\arraybackslash}p{(\linewidth - 48\tabcolsep) * \real{0.0336}}
  >{\raggedleft\arraybackslash}p{(\linewidth - 48\tabcolsep) * \real{0.0336}}
  >{\raggedleft\arraybackslash}p{(\linewidth - 48\tabcolsep) * \real{0.0336}}
  >{\raggedleft\arraybackslash}p{(\linewidth - 48\tabcolsep) * \real{0.0336}}
  >{\raggedleft\arraybackslash}p{(\linewidth - 48\tabcolsep) * \real{0.0336}}
  >{\raggedleft\arraybackslash}p{(\linewidth - 48\tabcolsep) * \real{0.0336}}
  >{\raggedleft\arraybackslash}p{(\linewidth - 48\tabcolsep) * \real{0.0336}}
  >{\raggedleft\arraybackslash}p{(\linewidth - 48\tabcolsep) * \real{0.0336}}
  >{\raggedleft\arraybackslash}p{(\linewidth - 48\tabcolsep) * \real{0.0336}}
  >{\raggedleft\arraybackslash}p{(\linewidth - 48\tabcolsep) * \real{0.0336}}
  >{\raggedleft\arraybackslash}p{(\linewidth - 48\tabcolsep) * \real{0.0372}}
  >{\raggedleft\arraybackslash}p{(\linewidth - 48\tabcolsep) * \real{0.0336}}
  >{\raggedleft\arraybackslash}p{(\linewidth - 48\tabcolsep) * \real{0.0336}}
  >{\raggedleft\arraybackslash}p{(\linewidth - 48\tabcolsep) * \real{0.0336}}
  >{\raggedleft\arraybackslash}p{(\linewidth - 48\tabcolsep) * \real{0.0336}}
  >{\raggedleft\arraybackslash}p{(\linewidth - 48\tabcolsep) * \real{0.0336}}
  >{\raggedleft\arraybackslash}p{(\linewidth - 48\tabcolsep) * \real{0.0336}}
  >{\raggedleft\arraybackslash}p{(\linewidth - 48\tabcolsep) * \real{0.0372}}
  >{\raggedleft\arraybackslash}p{(\linewidth - 48\tabcolsep) * \real{0.0336}}
  >{\raggedleft\arraybackslash}p{(\linewidth - 48\tabcolsep) * \real{0.0336}}
  >{\raggedleft\arraybackslash}p{(\linewidth - 48\tabcolsep) * \real{0.0336}}
  >{\raggedleft\arraybackslash}p{(\linewidth - 48\tabcolsep) * \real{0.0336}}
  >{\raggedleft\arraybackslash}p{(\linewidth - 48\tabcolsep) * \real{0.0336}}@{}}
\toprule\noalign{}
\begin{minipage}[b]{\linewidth}\raggedright
Source
\end{minipage} & \begin{minipage}[b]{\linewidth}\raggedleft
AE1
\end{minipage} & \begin{minipage}[b]{\linewidth}\raggedleft
AE2
\end{minipage} & \begin{minipage}[b]{\linewidth}\raggedleft
AE3
\end{minipage} & \begin{minipage}[b]{\linewidth}\raggedleft
AE4
\end{minipage} & \begin{minipage}[b]{\linewidth}\raggedleft
AE5
\end{minipage} & \begin{minipage}[b]{\linewidth}\raggedleft
BC1
\end{minipage} & \begin{minipage}[b]{\linewidth}\raggedleft
BC2
\end{minipage} & \begin{minipage}[b]{\linewidth}\raggedleft
BC3
\end{minipage} & \begin{minipage}[b]{\linewidth}\raggedleft
BP1
\end{minipage} & \begin{minipage}[b]{\linewidth}\raggedleft
BP2
\end{minipage} & \begin{minipage}[b]{\linewidth}\raggedleft
BP3
\end{minipage} & \begin{minipage}[b]{\linewidth}\raggedleft
BP4
\end{minipage} & \begin{minipage}[b]{\linewidth}\raggedleft
BP5
\end{minipage} & \begin{minipage}[b]{\linewidth}\raggedleft
CE1
\end{minipage} & \begin{minipage}[b]{\linewidth}\raggedleft
CE2
\end{minipage} & \begin{minipage}[b]{\linewidth}\raggedleft
CE3
\end{minipage} & \begin{minipage}[b]{\linewidth}\raggedleft
CE4
\end{minipage} & \begin{minipage}[b]{\linewidth}\raggedleft
CE5
\end{minipage} & \begin{minipage}[b]{\linewidth}\raggedleft
CE6
\end{minipage} & \begin{minipage}[b]{\linewidth}\raggedleft
CE7
\end{minipage} & \begin{minipage}[b]{\linewidth}\raggedleft
CE8
\end{minipage} & \begin{minipage}[b]{\linewidth}\raggedleft
DE1
\end{minipage} & \begin{minipage}[b]{\linewidth}\raggedleft
DE2
\end{minipage} & \begin{minipage}[b]{\linewidth}\raggedleft
DE3
\end{minipage} \\
\end{tabular}
\par}

\emph{Note.} Items are grouped by factor (AE = affective engagement; BC
= behavioral engagement, compliance; BP = behavioral engagement,
effortful class participation; CE = cognitive engagement; DE =
disengagement). Items keep their observed coding, so Disengagement
loadings are positive when Disengagement items covary positively with
one another.

}

\widetablehere{\scriptsize\setlength{\tabcolsep}{3pt}}{

\textbf{Table~S3.8}

\emph{Standardized Loadings of the Five-Factor Model Under WLSMV}

{\centering
\begin{tabular}{@{}
  >{\raggedright\arraybackslash}p{(\linewidth - 48\tabcolsep) * \real{0.1865}}
  >{\raggedleft\arraybackslash}p{(\linewidth - 48\tabcolsep) * \real{0.0337}}
  >{\raggedleft\arraybackslash}p{(\linewidth - 48\tabcolsep) * \real{0.0337}}
  >{\raggedleft\arraybackslash}p{(\linewidth - 48\tabcolsep) * \real{0.0337}}
  >{\raggedleft\arraybackslash}p{(\linewidth - 48\tabcolsep) * \real{0.0337}}
  >{\raggedleft\arraybackslash}p{(\linewidth - 48\tabcolsep) * \real{0.0337}}
  >{\raggedleft\arraybackslash}p{(\linewidth - 48\tabcolsep) * \real{0.0337}}
  >{\raggedleft\arraybackslash}p{(\linewidth - 48\tabcolsep) * \real{0.0337}}
  >{\raggedleft\arraybackslash}p{(\linewidth - 48\tabcolsep) * \real{0.0337}}
  >{\raggedleft\arraybackslash}p{(\linewidth - 48\tabcolsep) * \real{0.0337}}
  >{\raggedleft\arraybackslash}p{(\linewidth - 48\tabcolsep) * \real{0.0337}}
  >{\raggedleft\arraybackslash}p{(\linewidth - 48\tabcolsep) * \real{0.0337}}
  >{\raggedleft\arraybackslash}p{(\linewidth - 48\tabcolsep) * \real{0.0337}}
  >{\raggedleft\arraybackslash}p{(\linewidth - 48\tabcolsep) * \real{0.0337}}
  >{\raggedleft\arraybackslash}p{(\linewidth - 48\tabcolsep) * \real{0.0337}}
  >{\raggedleft\arraybackslash}p{(\linewidth - 48\tabcolsep) * \real{0.0337}}
  >{\raggedleft\arraybackslash}p{(\linewidth - 48\tabcolsep) * \real{0.0337}}
  >{\raggedleft\arraybackslash}p{(\linewidth - 48\tabcolsep) * \real{0.0337}}
  >{\raggedleft\arraybackslash}p{(\linewidth - 48\tabcolsep) * \real{0.0337}}
  >{\raggedleft\arraybackslash}p{(\linewidth - 48\tabcolsep) * \real{0.0373}}
  >{\raggedleft\arraybackslash}p{(\linewidth - 48\tabcolsep) * \real{0.0337}}
  >{\raggedleft\arraybackslash}p{(\linewidth - 48\tabcolsep) * \real{0.0337}}
  >{\raggedleft\arraybackslash}p{(\linewidth - 48\tabcolsep) * \real{0.0337}}
  >{\raggedleft\arraybackslash}p{(\linewidth - 48\tabcolsep) * \real{0.0337}}
  >{\raggedleft\arraybackslash}p{(\linewidth - 48\tabcolsep) * \real{0.0337}}@{}}
\toprule\noalign{}
\begin{minipage}[b]{\linewidth}\raggedright
Source
\end{minipage} & \begin{minipage}[b]{\linewidth}\raggedleft
AE1
\end{minipage} & \begin{minipage}[b]{\linewidth}\raggedleft
AE2
\end{minipage} & \begin{minipage}[b]{\linewidth}\raggedleft
AE3
\end{minipage} & \begin{minipage}[b]{\linewidth}\raggedleft
AE4
\end{minipage} & \begin{minipage}[b]{\linewidth}\raggedleft
AE5
\end{minipage} & \begin{minipage}[b]{\linewidth}\raggedleft
BC1
\end{minipage} & \begin{minipage}[b]{\linewidth}\raggedleft
BC2
\end{minipage} & \begin{minipage}[b]{\linewidth}\raggedleft
BC3
\end{minipage} & \begin{minipage}[b]{\linewidth}\raggedleft
BP1
\end{minipage} & \begin{minipage}[b]{\linewidth}\raggedleft
BP2
\end{minipage} & \begin{minipage}[b]{\linewidth}\raggedleft
BP3
\end{minipage} & \begin{minipage}[b]{\linewidth}\raggedleft
BP4
\end{minipage} & \begin{minipage}[b]{\linewidth}\raggedleft
BP5
\end{minipage} & \begin{minipage}[b]{\linewidth}\raggedleft
CE1
\end{minipage} & \begin{minipage}[b]{\linewidth}\raggedleft
CE2
\end{minipage} & \begin{minipage}[b]{\linewidth}\raggedleft
CE3
\end{minipage} & \begin{minipage}[b]{\linewidth}\raggedleft
CE4
\end{minipage} & \begin{minipage}[b]{\linewidth}\raggedleft
CE5
\end{minipage} & \begin{minipage}[b]{\linewidth}\raggedleft
CE6
\end{minipage} & \begin{minipage}[b]{\linewidth}\raggedleft
CE7
\end{minipage} & \begin{minipage}[b]{\linewidth}\raggedleft
CE8
\end{minipage} & \begin{minipage}[b]{\linewidth}\raggedleft
DE1
\end{minipage} & \begin{minipage}[b]{\linewidth}\raggedleft
DE2
\end{minipage} & \begin{minipage}[b]{\linewidth}\raggedleft
DE3
\end{minipage} \\
\end{tabular}
\par}

\emph{Note.} Bounded solutions (Table~S3.4) keep standardized loadings
within {[}−1, 1{]}. Items keep their observed coding.

}

\widetablehere{\small}{

\textbf{Table~S3.9}

\emph{Factor Correlations of the Five-Factor Model Under MLR}

{\centering
\begin{tabular}{@{}
  >{\raggedright\arraybackslash}p{(\linewidth - 20\tabcolsep) * \real{0.2397}}
  >{\raggedleft\arraybackslash}p{(\linewidth - 20\tabcolsep) * \real{0.0776}}
  >{\raggedleft\arraybackslash}p{(\linewidth - 20\tabcolsep) * \real{0.0753}}
  >{\raggedleft\arraybackslash}p{(\linewidth - 20\tabcolsep) * \real{0.0753}}
  >{\raggedleft\arraybackslash}p{(\linewidth - 20\tabcolsep) * \real{0.0776}}
  >{\raggedleft\arraybackslash}p{(\linewidth - 20\tabcolsep) * \real{0.0753}}
  >{\raggedleft\arraybackslash}p{(\linewidth - 20\tabcolsep) * \real{0.0753}}
  >{\raggedleft\arraybackslash}p{(\linewidth - 20\tabcolsep) * \real{0.0776}}
  >{\raggedleft\arraybackslash}p{(\linewidth - 20\tabcolsep) * \real{0.0753}}
  >{\raggedleft\arraybackslash}p{(\linewidth - 20\tabcolsep) * \real{0.0753}}
  >{\raggedleft\arraybackslash}p{(\linewidth - 20\tabcolsep) * \real{0.0753}}@{}}
\toprule\noalign{}
\begin{minipage}[b]{\linewidth}\raggedright
Source
\end{minipage} & \begin{minipage}[b]{\linewidth}\raggedleft
AE--BC
\end{minipage} & \begin{minipage}[b]{\linewidth}\raggedleft
AE--BP
\end{minipage} & \begin{minipage}[b]{\linewidth}\raggedleft
AE--CE
\end{minipage} & \begin{minipage}[b]{\linewidth}\raggedleft
AE--DE
\end{minipage} & \begin{minipage}[b]{\linewidth}\raggedleft
BC--BP
\end{minipage} & \begin{minipage}[b]{\linewidth}\raggedleft
BC--CE
\end{minipage} & \begin{minipage}[b]{\linewidth}\raggedleft
BC--DE
\end{minipage} & \begin{minipage}[b]{\linewidth}\raggedleft
BP--CE
\end{minipage} & \begin{minipage}[b]{\linewidth}\raggedleft
BP--DE
\end{minipage} & \begin{minipage}[b]{\linewidth}\raggedleft
CE--DE
\end{minipage} \\
\midrule\noalign{}
Real students & .65 & .89 & .64 & .55 & .72 & .76 & .69 & .78 & .55 &
.57 \\
Llama 3.1 8B & .73 & .78 & .32 & .26 & .76 & .39 & .51 & .41 & .23 &
.16 \\
Qwen2.5 72B & .60 & .83 & .77 & .60 & .77 & .63 & .57 & .85 & .68 &
.58 \\
Llama 3.3 70B & .20 & 1.00 & .44 & .64 & .20 & .69 & .73 & .46 & .65 &
.77 \\
\end{tabular}
\par}

\emph{Note.} Correlations are polarity-adjusted: correlations with
Disengagement are reversed in sign, so positive values mean the expected
direction.

}

\widetablehere{\small}{

\textbf{Table~S3.10}

\emph{Factor Correlations of the Five-Factor Model Under WLSMV}

{\centering
\begin{tabular}{@{}
  >{\raggedright\arraybackslash}p{(\linewidth - 20\tabcolsep) * \real{0.2397}}
  >{\raggedleft\arraybackslash}p{(\linewidth - 20\tabcolsep) * \real{0.0776}}
  >{\raggedleft\arraybackslash}p{(\linewidth - 20\tabcolsep) * \real{0.0753}}
  >{\raggedleft\arraybackslash}p{(\linewidth - 20\tabcolsep) * \real{0.0753}}
  >{\raggedleft\arraybackslash}p{(\linewidth - 20\tabcolsep) * \real{0.0776}}
  >{\raggedleft\arraybackslash}p{(\linewidth - 20\tabcolsep) * \real{0.0753}}
  >{\raggedleft\arraybackslash}p{(\linewidth - 20\tabcolsep) * \real{0.0753}}
  >{\raggedleft\arraybackslash}p{(\linewidth - 20\tabcolsep) * \real{0.0776}}
  >{\raggedleft\arraybackslash}p{(\linewidth - 20\tabcolsep) * \real{0.0753}}
  >{\raggedleft\arraybackslash}p{(\linewidth - 20\tabcolsep) * \real{0.0753}}
  >{\raggedleft\arraybackslash}p{(\linewidth - 20\tabcolsep) * \real{0.0753}}@{}}
\toprule\noalign{}
\begin{minipage}[b]{\linewidth}\raggedright
Source
\end{minipage} & \begin{minipage}[b]{\linewidth}\raggedleft
AE--BC
\end{minipage} & \begin{minipage}[b]{\linewidth}\raggedleft
AE--BP
\end{minipage} & \begin{minipage}[b]{\linewidth}\raggedleft
AE--CE
\end{minipage} & \begin{minipage}[b]{\linewidth}\raggedleft
AE--DE
\end{minipage} & \begin{minipage}[b]{\linewidth}\raggedleft
BC--BP
\end{minipage} & \begin{minipage}[b]{\linewidth}\raggedleft
BC--CE
\end{minipage} & \begin{minipage}[b]{\linewidth}\raggedleft
BC--DE
\end{minipage} & \begin{minipage}[b]{\linewidth}\raggedleft
BP--CE
\end{minipage} & \begin{minipage}[b]{\linewidth}\raggedleft
BP--DE
\end{minipage} & \begin{minipage}[b]{\linewidth}\raggedleft
CE--DE
\end{minipage} \\
\midrule\noalign{}
Real students & .68 & .90 & .66 & .56 & .75 & .77 & .73 & .79 & .57 &
.60 \\
Llama 3.1 8B & .77 & .80 & .33 & .35 & .84 & .39 & .55 & .43 & .36 &
.18 \\
Qwen2.5 72B & .74 & .83 & .77 & .64 & .92 & .76 & .72 & .86 & .72 &
.63 \\
Llama 3.3 70B & .45 & 1.00 & .60 & 1.00 & .52 & .91 & .93 & .74 & .99 &
.87 \\
\end{tabular}
\par}

\emph{Note.} Correlations are polarity-adjusted, as in Table~S3.9.

}

\widetablehere{\small}{

\textbf{Table~S3.11}

\emph{McDonald's ω by Factor}

{\centering
\begin{tabular}{@{}
  >{\raggedright\arraybackslash}p{(\linewidth - 20\tabcolsep) * \real{0.2530}}
  >{\raggedleft\arraybackslash}p{(\linewidth - 20\tabcolsep) * \real{0.0554}}
  >{\raggedleft\arraybackslash}p{(\linewidth - 20\tabcolsep) * \real{0.0554}}
  >{\raggedleft\arraybackslash}p{(\linewidth - 20\tabcolsep) * \real{0.0554}}
  >{\raggedleft\arraybackslash}p{(\linewidth - 20\tabcolsep) * \real{0.0554}}
  >{\raggedleft\arraybackslash}p{(\linewidth - 20\tabcolsep) * \real{0.0554}}
  >{\raggedleft\arraybackslash}p{(\linewidth - 20\tabcolsep) * \real{0.0940}}
  >{\raggedleft\arraybackslash}p{(\linewidth - 20\tabcolsep) * \real{0.0940}}
  >{\raggedleft\arraybackslash}p{(\linewidth - 20\tabcolsep) * \real{0.0940}}
  >{\raggedleft\arraybackslash}p{(\linewidth - 20\tabcolsep) * \real{0.0940}}
  >{\raggedleft\arraybackslash}p{(\linewidth - 20\tabcolsep) * \real{0.0940}}@{}}
\toprule\noalign{}
\begin{minipage}[b]{\linewidth}\raggedright
Source
\end{minipage} & \begin{minipage}[b]{\linewidth}\raggedleft
MLR AE
\end{minipage} & \begin{minipage}[b]{\linewidth}\raggedleft
MLR BC
\end{minipage} & \begin{minipage}[b]{\linewidth}\raggedleft
MLR BP
\end{minipage} & \begin{minipage}[b]{\linewidth}\raggedleft
MLR CE
\end{minipage} & \begin{minipage}[b]{\linewidth}\raggedleft
MLR DE
\end{minipage} & \begin{minipage}[b]{\linewidth}\raggedleft
WLSMV AE
\end{minipage} & \begin{minipage}[b]{\linewidth}\raggedleft
WLSMV BC
\end{minipage} & \begin{minipage}[b]{\linewidth}\raggedleft
WLSMV BP
\end{minipage} & \begin{minipage}[b]{\linewidth}\raggedleft
WLSMV CE
\end{minipage} & \begin{minipage}[b]{\linewidth}\raggedleft
WLSMV DE
\end{minipage} \\
\midrule\noalign{}
Real students & .87 & .75 & .78 & .86 & .77 & .90 & .82 & .82 & .88 &
.82 \\
Llama 3.1 8B & .88 & .46 & .80 & .90 & .63 & .91 & .50 & .84 & .92 &
.65 \\
Qwen2.5 72B & .91 & .82 & .86 & .95 & .70 & .97 & .98 & .92 & .97 &
.90 \\
Llama 3.3 70B & .95 & .94 & .82 & .92 & .88 & .99 & .97 & .96 & .97 &
.99 \\
\end{tabular}
\par}

\emph{Note.} ω computed from the standardized solution of the
five-factor model under each estimator.

}

\widetablehere{\scriptsize\setlength{\tabcolsep}{3pt}}{

\textbf{Table~S3.12}

\emph{Item Intraclass Correlations}

{\centering
\begin{tabular}{@{}
  >{\raggedright\arraybackslash}p{(\linewidth - 48\tabcolsep) * \real{0.1872}}
  >{\raggedleft\arraybackslash}p{(\linewidth - 48\tabcolsep) * \real{0.0339}}
  >{\raggedleft\arraybackslash}p{(\linewidth - 48\tabcolsep) * \real{0.0339}}
  >{\raggedleft\arraybackslash}p{(\linewidth - 48\tabcolsep) * \real{0.0339}}
  >{\raggedleft\arraybackslash}p{(\linewidth - 48\tabcolsep) * \real{0.0339}}
  >{\raggedleft\arraybackslash}p{(\linewidth - 48\tabcolsep) * \real{0.0339}}
  >{\raggedleft\arraybackslash}p{(\linewidth - 48\tabcolsep) * \real{0.0339}}
  >{\raggedleft\arraybackslash}p{(\linewidth - 48\tabcolsep) * \real{0.0339}}
  >{\raggedleft\arraybackslash}p{(\linewidth - 48\tabcolsep) * \real{0.0339}}
  >{\raggedleft\arraybackslash}p{(\linewidth - 48\tabcolsep) * \real{0.0339}}
  >{\raggedleft\arraybackslash}p{(\linewidth - 48\tabcolsep) * \real{0.0339}}
  >{\raggedleft\arraybackslash}p{(\linewidth - 48\tabcolsep) * \real{0.0339}}
  >{\raggedleft\arraybackslash}p{(\linewidth - 48\tabcolsep) * \real{0.0339}}
  >{\raggedleft\arraybackslash}p{(\linewidth - 48\tabcolsep) * \real{0.0339}}
  >{\raggedleft\arraybackslash}p{(\linewidth - 48\tabcolsep) * \real{0.0339}}
  >{\raggedleft\arraybackslash}p{(\linewidth - 48\tabcolsep) * \real{0.0339}}
  >{\raggedleft\arraybackslash}p{(\linewidth - 48\tabcolsep) * \real{0.0339}}
  >{\raggedleft\arraybackslash}p{(\linewidth - 48\tabcolsep) * \real{0.0339}}
  >{\raggedleft\arraybackslash}p{(\linewidth - 48\tabcolsep) * \real{0.0339}}
  >{\raggedleft\arraybackslash}p{(\linewidth - 48\tabcolsep) * \real{0.0339}}
  >{\raggedleft\arraybackslash}p{(\linewidth - 48\tabcolsep) * \real{0.0339}}
  >{\raggedleft\arraybackslash}p{(\linewidth - 48\tabcolsep) * \real{0.0339}}
  >{\raggedleft\arraybackslash}p{(\linewidth - 48\tabcolsep) * \real{0.0339}}
  >{\raggedleft\arraybackslash}p{(\linewidth - 48\tabcolsep) * \real{0.0339}}
  >{\raggedleft\arraybackslash}p{(\linewidth - 48\tabcolsep) * \real{0.0339}}@{}}
\toprule\noalign{}
\begin{minipage}[b]{\linewidth}\raggedright
Source
\end{minipage} & \begin{minipage}[b]{\linewidth}\raggedleft
AE1
\end{minipage} & \begin{minipage}[b]{\linewidth}\raggedleft
AE2
\end{minipage} & \begin{minipage}[b]{\linewidth}\raggedleft
AE3
\end{minipage} & \begin{minipage}[b]{\linewidth}\raggedleft
AE4
\end{minipage} & \begin{minipage}[b]{\linewidth}\raggedleft
AE5
\end{minipage} & \begin{minipage}[b]{\linewidth}\raggedleft
BC1
\end{minipage} & \begin{minipage}[b]{\linewidth}\raggedleft
BC2
\end{minipage} & \begin{minipage}[b]{\linewidth}\raggedleft
BC3
\end{minipage} & \begin{minipage}[b]{\linewidth}\raggedleft
BP1
\end{minipage} & \begin{minipage}[b]{\linewidth}\raggedleft
BP2
\end{minipage} & \begin{minipage}[b]{\linewidth}\raggedleft
BP3
\end{minipage} & \begin{minipage}[b]{\linewidth}\raggedleft
BP4
\end{minipage} & \begin{minipage}[b]{\linewidth}\raggedleft
BP5
\end{minipage} & \begin{minipage}[b]{\linewidth}\raggedleft
CE1
\end{minipage} & \begin{minipage}[b]{\linewidth}\raggedleft
CE2
\end{minipage} & \begin{minipage}[b]{\linewidth}\raggedleft
CE3
\end{minipage} & \begin{minipage}[b]{\linewidth}\raggedleft
CE4
\end{minipage} & \begin{minipage}[b]{\linewidth}\raggedleft
CE5
\end{minipage} & \begin{minipage}[b]{\linewidth}\raggedleft
CE6
\end{minipage} & \begin{minipage}[b]{\linewidth}\raggedleft
CE7
\end{minipage} & \begin{minipage}[b]{\linewidth}\raggedleft
CE8
\end{minipage} & \begin{minipage}[b]{\linewidth}\raggedleft
DE1
\end{minipage} & \begin{minipage}[b]{\linewidth}\raggedleft
DE2
\end{minipage} & \begin{minipage}[b]{\linewidth}\raggedleft
DE3
\end{minipage} \\
\end{tabular}
\par}

\emph{Note.} Intraclass correlations of the items across 207 classrooms
(real students) or 180 profiles (simulated students).

}

\widetablehere{\footnotesize}{

\textbf{Table~S3.13}

\emph{Two-Level Decomposition: The Five-Factor Model Fitted to the
Pooled Within-Cluster Covariance Matrix}

{\centering
\begin{tabular}{@{}
  >{\raggedright\arraybackslash}p{(\linewidth - 22\tabcolsep) * \real{0.2031}}
  >{\raggedleft\arraybackslash}p{(\linewidth - 22\tabcolsep) * \real{0.0696}}
  >{\raggedleft\arraybackslash}p{(\linewidth - 22\tabcolsep) * \real{0.0445}}
  >{\raggedleft\arraybackslash}p{(\linewidth - 22\tabcolsep) * \real{0.0464}}
  >{\raggedleft\arraybackslash}p{(\linewidth - 22\tabcolsep) * \real{0.0851}}
  >{\raggedright\arraybackslash}p{(\linewidth - 22\tabcolsep) * \real{0.1315}}
  >{\raggedleft\arraybackslash}p{(\linewidth - 22\tabcolsep) * \real{0.0600}}
  >{\raggedleft\arraybackslash}p{(\linewidth - 22\tabcolsep) * \real{0.0696}}
  >{\raggedleft\arraybackslash}p{(\linewidth - 22\tabcolsep) * \real{0.0600}}
  >{\raggedleft\arraybackslash}p{(\linewidth - 22\tabcolsep) * \real{0.0600}}
  >{\raggedleft\arraybackslash}p{(\linewidth - 22\tabcolsep) * \real{0.0600}}
  >{\raggedleft\arraybackslash}p{(\linewidth - 22\tabcolsep) * \real{0.1103}}@{}}
\toprule\noalign{}
\begin{minipage}[b]{\linewidth}\raggedright
Source
\end{minipage} & \begin{minipage}[b]{\linewidth}\raggedleft
Clusters
\end{minipage} & \begin{minipage}[b]{\linewidth}\raggedleft
\emph{n}
\end{minipage} & \begin{minipage}[b]{\linewidth}\raggedleft
Mean ICC
\end{minipage} & \begin{minipage}[b]{\linewidth}\raggedleft
Maximum ICC
\end{minipage} & \begin{minipage}[b]{\linewidth}\raggedright
Within solution
\end{minipage} & \begin{minipage}[b]{\linewidth}\raggedleft
Within CFI
\end{minipage} & \begin{minipage}[b]{\linewidth}\raggedleft
Within RMSEA
\end{minipage} & \begin{minipage}[b]{\linewidth}\raggedleft
Within SRMR
\end{minipage} & \begin{minipage}[b]{\linewidth}\raggedleft
Within mean \emph{r}, same factor
\end{minipage} & \begin{minipage}[b]{\linewidth}\raggedleft
Within mean factor \emph{r}
\end{minipage} & \begin{minipage}[b]{\linewidth}\raggedleft
Opposite-key \emph{r} negative (\%)
\end{minipage} \\
\midrule\noalign{}
Real students & 207 & 2,872 & .095 & .163 & Proper & .942 & .048 & .036
& .44 & .66 & 100 \\
\end{tabular}
\par}

\emph{Note.} Within statistics come from maximum likelihood estimation
of the five-factor model on the pooled within-cluster covariance matrix
(classrooms for real students, profiles for simulated students). Mean
factor \emph{r} is polarity-adjusted. Opposite-key \emph{r} negative =
share of the 63 correlations between engagement and Disengagement items
that are negative in the within-cluster matrix.

}

\subsection{S4. Measurement Invariance and
Classification}\label{s4.-measurement-invariance-and-classification}

Table~S4.1 compares the refit of the four published invariance tests
across groups of real students with Table~5 of Z. Wang et al.~(2014);
like the article, these refits treat students as independent.
Tables~S4.2 to S4.5 report the real-versus-simulated invariance tests,
whose two groups are the real students and one LLM's simulated students
(with standard errors and test statistics robust to clustering within
classrooms and profiles), and the classifier two-sample test. Table~S4.6
repeats these comparisons with the simulated students weighted to the
real composition, and Table~S4.7 repeats the WLSMV invariance models
with bounded estimates and counts the response categories that each LLM
never used.

\widetablehere{\small}{

\textbf{Table~S4.1}

\emph{Refit of the Invariance Tests of Table~5 of Z. Wang et al.~(2014)}

\emph{Panel A: Published values}

{\centering
\begin{tabular}{@{}
  >{\raggedright\arraybackslash}p{(\linewidth - 20\tabcolsep) * \real{0.1239}}
  >{\raggedright\arraybackslash}p{(\linewidth - 20\tabcolsep) * \real{0.2304}}
  >{\raggedleft\arraybackslash}p{(\linewidth - 20\tabcolsep) * \real{0.0500}}
  >{\raggedleft\arraybackslash}p{(\linewidth - 20\tabcolsep) * \real{0.1087}}
  >{\raggedleft\arraybackslash}p{(\linewidth - 20\tabcolsep) * \real{0.0674}}
  >{\raggedleft\arraybackslash}p{(\linewidth - 20\tabcolsep) * \real{0.0500}}
  >{\raggedleft\arraybackslash}p{(\linewidth - 20\tabcolsep) * \real{0.0783}}
  >{\raggedright\arraybackslash}p{(\linewidth - 20\tabcolsep) * \real{0.1022}}
  >{\raggedleft\arraybackslash}p{(\linewidth - 20\tabcolsep) * \real{0.0391}}
  >{\raggedleft\arraybackslash}p{(\linewidth - 20\tabcolsep) * \real{0.0391}}
  >{\raggedright\arraybackslash}p{(\linewidth - 20\tabcolsep) * \real{0.1109}}@{}}
\toprule\noalign{}
\begin{minipage}[b]{\linewidth}\raggedright
Grouping
\end{minipage} & \begin{minipage}[b]{\linewidth}\raggedright
Invariance model
\end{minipage} & \begin{minipage}[b]{\linewidth}\raggedleft
\emph{n}
\end{minipage} & \begin{minipage}[b]{\linewidth}\raggedleft
Parameters
\end{minipage} & \begin{minipage}[b]{\linewidth}\raggedleft
χ²
\end{minipage} & \begin{minipage}[b]{\linewidth}\raggedleft
\emph{df}
\end{minipage} & \begin{minipage}[b]{\linewidth}\raggedleft
RMSEA
\end{minipage} & \begin{minipage}[b]{\linewidth}\raggedright
RMSEA 90\% CI
\end{minipage} & \begin{minipage}[b]{\linewidth}\raggedleft
CFI
\end{minipage} & \begin{minipage}[b]{\linewidth}\raggedleft
TLI
\end{minipage} & \begin{minipage}[b]{\linewidth}\raggedright
DIFFTEST Δχ² (\emph{df})
\end{minipage} \\
\midrule\noalign{}
School level & Configural & 3,548 & 438 & 3,762.6 & 726 & .059 &
{[}.058, .061{]} & .958 & .952 & \\
& Loadings and thresholds & 3,548 & 234 & 3,988.9 & 930 & .053 &
{[}.051, .054{]} & .957 & .962 & 677.8 (204) \\
Subject & Configural & 2,764 & 584 & 3,090.4 & 968 & .056 & {[}.054,
.059{]} & .966 & .962 & \\
& Loadings and thresholds & 2,764 & 278 & 3,258.9 & 1,274 & .047 &
{[}.045, .050{]} & .969 & .973 & 558.0 (306) \\
Gender & Configural & 2,520 & 292 & 2,469.3 & 484 & .057 & {[}.055,
.059{]} & .963 & .957 & \\
& Loadings and thresholds & 2,520 & 190 & 2,366.7 & 586 & .049 &
{[}.047, .051{]} & .967 & .969 & 191.9 (102) \\
Lunch status & Configural & 2,520 & 292 & 2,388.3 & 484 & .056 &
{[}.054, .058{]} & .964 & .959 & \\
& Loadings and thresholds & 2,520 & 190 & 2,267.8 & 586 & .048 &
{[}.046, .050{]} & .968 & .970 & 180.0 (102) \\
\bottomrule\noalign{}
\end{tabular}
\par}

\emph{Panel B: \texttt{lavaan} refit}

{\centering
\begin{tabular}{@{}
  >{\raggedright\arraybackslash}p{(\linewidth - 20\tabcolsep) * \real{0.1218}}
  >{\raggedright\arraybackslash}p{(\linewidth - 20\tabcolsep) * \real{0.2265}}
  >{\raggedleft\arraybackslash}p{(\linewidth - 20\tabcolsep) * \real{0.0491}}
  >{\raggedleft\arraybackslash}p{(\linewidth - 20\tabcolsep) * \real{0.1068}}
  >{\raggedleft\arraybackslash}p{(\linewidth - 20\tabcolsep) * \real{0.0769}}
  >{\raggedleft\arraybackslash}p{(\linewidth - 20\tabcolsep) * \real{0.0491}}
  >{\raggedleft\arraybackslash}p{(\linewidth - 20\tabcolsep) * \real{0.0769}}
  >{\raggedright\arraybackslash}p{(\linewidth - 20\tabcolsep) * \real{0.1004}}
  >{\raggedleft\arraybackslash}p{(\linewidth - 20\tabcolsep) * \real{0.0385}}
  >{\raggedleft\arraybackslash}p{(\linewidth - 20\tabcolsep) * \real{0.0385}}
  >{\raggedright\arraybackslash}p{(\linewidth - 20\tabcolsep) * \real{0.1154}}@{}}
\toprule\noalign{}
\begin{minipage}[b]{\linewidth}\raggedright
Grouping
\end{minipage} & \begin{minipage}[b]{\linewidth}\raggedright
Invariance model
\end{minipage} & \begin{minipage}[b]{\linewidth}\raggedleft
\emph{n}
\end{minipage} & \begin{minipage}[b]{\linewidth}\raggedleft
Parameters
\end{minipage} & \begin{minipage}[b]{\linewidth}\raggedleft
χ²
\end{minipage} & \begin{minipage}[b]{\linewidth}\raggedleft
\emph{df}
\end{minipage} & \begin{minipage}[b]{\linewidth}\raggedleft
RMSEA
\end{minipage} & \begin{minipage}[b]{\linewidth}\raggedright
RMSEA 90\% CI
\end{minipage} & \begin{minipage}[b]{\linewidth}\raggedleft
CFI
\end{minipage} & \begin{minipage}[b]{\linewidth}\raggedleft
TLI
\end{minipage} & \begin{minipage}[b]{\linewidth}\raggedright
DIFFTEST Δχ² (\emph{df})
\end{minipage} \\
\midrule\noalign{}
School level & Configural & 3,548 & 438 & 3,762.74 & 726 & .059 &
{[}.058, .061{]} & .958 & .952 & \\
& Loadings and thresholds & 3,548 & 234 & 3,989.08 & 930 & .053 &
{[}.051, .054{]} & .957 & .962 & 677.20 (204) \\
Subject & Configural & 2,764 & 584 & 3,090.58 & 968 & .056 & {[}.054,
.059{]} & .966 & .962 & \\
& Loadings and thresholds & 2,764 & 278 & 3,259.09 & 1,274 & .048 &
{[}.046, .050{]} & .969 & .973 & 557.08 (306) \\
Gender & Configural & 2,520 & 292 & 2,469.35 & 484 & .057 & {[}.055,
.059{]} & .963 & .957 & \\
& Loadings and thresholds & 2,520 & 190 & 2,366.75 & 586 & .049 &
{[}.047, .051{]} & .967 & .969 & 191.50 (102) \\
Lunch status & Configural & 2,520 & 292 & 2,388.30 & 484 & .056 &
{[}.054, .058{]} & .964 & .959 & \\
& Loadings and thresholds & 2,520 & 190 & 2,267.84 & 586 & .048 &
{[}.046, .050{]} & .968 & .970 & 179.50 (102) \\
\bottomrule\noalign{}
\end{tabular}
\par}

\emph{Note.} WLSMV with the article's specification (Disengagement items
reverse-scored, delta parameterization, students treated as
independent). The constrained model sets loadings and thresholds equal
across groups in one step, as in the article. School level = elementary,
middle, and high school; subject = the four core subjects.

}

\widetablehere{\scriptsize\setlength{\tabcolsep}{3pt}}{

\textbf{Table~S4.2}

\emph{Measurement Invariance Between Real and Simulated Students Under
MLR}

{\centering
\begin{tabular}{@{}
  >{\raggedright\arraybackslash}p{(\linewidth - 22\tabcolsep) * \real{0.1691}}
  >{\raggedleft\arraybackslash}p{(\linewidth - 22\tabcolsep) * \real{0.0998}}
  >{\raggedleft\arraybackslash}p{(\linewidth - 22\tabcolsep) * \real{0.0741}}
  >{\raggedleft\arraybackslash}p{(\linewidth - 22\tabcolsep) * \real{0.0741}}
  >{\raggedleft\arraybackslash}p{(\linewidth - 22\tabcolsep) * \real{0.0741}}
  >{\raggedleft\arraybackslash}p{(\linewidth - 22\tabcolsep) * \real{0.0998}}
  >{\raggedleft\arraybackslash}p{(\linewidth - 22\tabcolsep) * \real{0.0467}}
  >{\raggedleft\arraybackslash}p{(\linewidth - 22\tabcolsep) * \real{0.0725}}
  >{\raggedleft\arraybackslash}p{(\linewidth - 22\tabcolsep) * \real{0.0998}}
  >{\raggedleft\arraybackslash}p{(\linewidth - 22\tabcolsep) * \real{0.0435}}
  >{\raggedleft\arraybackslash}p{(\linewidth - 22\tabcolsep) * \real{0.0725}}
  >{\raggedright\arraybackslash}p{(\linewidth - 22\tabcolsep) * \real{0.0741}}@{}}
\toprule\noalign{}
\begin{minipage}[b]{\linewidth}\raggedright
LLM
\end{minipage} & \begin{minipage}[b]{\linewidth}\raggedleft
Configural χ² (\emph{df})
\end{minipage} & \begin{minipage}[b]{\linewidth}\raggedleft
Configural CFI
\end{minipage} & \begin{minipage}[b]{\linewidth}\raggedleft
Configural RMSEA
\end{minipage} & \begin{minipage}[b]{\linewidth}\raggedleft
Configural SRMR
\end{minipage} & \begin{minipage}[b]{\linewidth}\raggedleft
Metric χ² (\emph{df})
\end{minipage} & \begin{minipage}[b]{\linewidth}\raggedleft
Metric ΔCFI
\end{minipage} & \begin{minipage}[b]{\linewidth}\raggedleft
Metric ΔRMSEA
\end{minipage} & \begin{minipage}[b]{\linewidth}\raggedleft
Scalar χ² (\emph{df})
\end{minipage} & \begin{minipage}[b]{\linewidth}\raggedleft
Scalar ΔCFI
\end{minipage} & \begin{minipage}[b]{\linewidth}\raggedleft
Scalar ΔRMSEA
\end{minipage} & \begin{minipage}[b]{\linewidth}\raggedright
Level
\end{minipage} \\
\midrule\noalign{}
Llama 3.1 8B & 5,330.5 (484) & .923 & .058 & .043 & 6,819.6 (503) &
−.022 & .007 & 14,183.4 (522) & −.112 & .028 & Configural \\
Qwen2.5 72B & 7,774.9 (484) & .918 & .071 & .041 & 9,579.7 (503) & −.021
& .007 & 16,032.2 (522) & −.071 & .022 & Configural \\
Llama 3.3 70B & 13,025.5 (484) & .785 & .146 & .106 & 15,133.8 (503) &
−.040 & .010 & 17,745.6 (522) & −.043 & .010 & Configural \\
Phi-4 & 5,198.8 (484) & .930 & .057 & .043 & 6,311.2 (503) & −.016 &
.005 & 11,457.8 (522) & −.078 & .022 & Configural \\
DeepSeek-V3 & 8,951.5 (484) & .907 & .078 & .050 & 9,818.6 (503) & −.010
& .003 & 13,474.7 (522) & −.043 & .014 & Configural \\
Gemma 3 27B & 12,308.3 (484) & .851 & .092 & .061 & 13,096.1 (503) &
−.023 & .005 & 18,440.7 (522) & −.088 & .020 & Configural \\
gpt-oss-120b & 9,681.5 (484) & .904 & .083 & .068 & 10,285.8 (503) &
−.007 & .001 & 15,112.4 (522) & −.051 & .017 & Metric \\
Mistral Small 4 & 4,468.9 (484) & .936 & .053 & .041 & 5,347.1 (503) &
−.013 & .004 & 7,152.0 (522) & −.030 & .009 & Configural \\
Gemma 4 31B & 10,487.8 (484) & .878 & .105 & .078 & 11,011.6 (503) &
−.008 & .001 & 13,865.1 (522) & −.037 & .012 & Metric \\
Nemotron 3.5 Lightning & 5,434.4 (484) & .949 & .060 & .030 & 6,210.2
(503) & −.007 & .003 & 13,534.1 (522) & −.071 & .029 & Metric \\
Granite 4.2 8B & 9,609.0 (484) & .904 & .082 & .051 & 9,928.9 (503) &
−.003 & .000 & 19,779.2 (522) & −.098 & .031 & Metric \\
GLM-5.3 Flash & 7,117.1 (484) & .923 & .068 & .054 & 7,759.8 (503) &
−.008 & .002 & 9,985.2 (522) & −.028 & .009 & Metric \\
MiMo V2.6 Pro & 8,792.1 (484) & .912 & .078 & .057 & 10,179.8 (503) &
−.015 & .005 & 12,647.8 (522) & −.028 & .009 & Configural \\
DeepSeek-V4.1 Flash & 8,497.8 (484) & .924 & .074 & .056 & 9,609.7 (503)
& −.010 & .003 & 11,965.7 (522) & −.025 & .009 & Configural \\
Inkling 2 Mini & 7,975.7 (484) & .917 & .072 & .071 & 9,877.8 (503) &
−.020 & .007 & 13,522.0 (522) & −.044 & .013 & Configural \\
Hy4 Flash & 11,145.1 (484) & .883 & .088 & .084 & 11,998.8 (503) & −.010
& .002 & 15,842.0 (522) & −.045 & .013 & Configural \\
Qwen4 35B-A3B & 10,007.2 (484) & .926 & .084 & .055 & 10,678.6 (503) &
−.005 & .001 & 13,532.9 (522) & −.024 & .010 & Metric \\
GPT-4o mini & 6,167.8 (484) & .901 & .062 & .047 & 7,690.1 (503) & −.026
& .006 & 12,115.2 (522) & −.077 & .017 & Configural \\
Claude Haiku 4.5 & 12,281.7 (440) & .850 & .118 & .072 & 13,401.8 (458)
& −.014 & .003 & 16,993.9 (476) & −.049 & .014 & Configural \\
Gemini 3 Flash & 13,839.7 (484) & .852 & .106 & .057 & 14,584.0 (503) &
−.013 & .003 & 17,852.6 (522) & −.041 & .011 & Configural \\
Gemini 3.5 Flash-Lite & 7,544.6 (484) & .902 & .087 & .051 & 8,182.0
(503) & −.012 & .003 & 9,725.8 (522) & −.023 & .007 & Configural \\
GPT-6 Luna & 18,061.2 (484) & .780 & .122 & .102 & 14,018.7 (503) &
−.015 & .002 & 16,900.3 (522) & −.052 & .010 & Configural \\
Claude Haiku 5.5 & 5,081.2 (484) & .915 & .081 & .046 & 5,729.3 (503) &
−.011 & .004 & 8,830.8 (522) & −.056 & .020 & Configural \\
\bottomrule\noalign{}
\end{tabular}
\par}

\emph{Note.} Each row compares one LLM's simulated students with the
real students (the two groups). Each step keeps the constraints of the
step before it: metric adds equal loadings to the configural model, and
scalar adds equal intercepts to the equal loadings. χ² = Yuan--Bentler
scaled statistic; CFI and RMSEA are robust indices; Δ = change from the
preceding step. Level = highest constrained step meeting F. F. Chen's
(2007) criteria (ΔCFI ≥ −.010 and ΔRMSEA ≤ .015), or Configural (the
baseline model, regardless of baseline fit) when metric invariance did
not meet them. Item AE4 is omitted for Claude Haiku 4.5, whose AE4
responses duplicate AE3.

}

\widetablehere{\scriptsize\setlength{\tabcolsep}{3pt}}{

\textbf{Table~S4.3}

\emph{Measurement Invariance Between Real and Simulated Students Under
WLSMV}

{\centering
\begin{tabular}{@{}
  >{\raggedright\arraybackslash}p{(\linewidth - 24\tabcolsep) * \real{0.1636}}
  >{\raggedleft\arraybackslash}p{(\linewidth - 24\tabcolsep) * \real{0.0623}}
  >{\raggedleft\arraybackslash}p{(\linewidth - 24\tabcolsep) * \real{0.0717}}
  >{\raggedleft\arraybackslash}p{(\linewidth - 24\tabcolsep) * \real{0.0607}}
  >{\raggedright\arraybackslash}p{(\linewidth - 24\tabcolsep) * \real{0.0717}}
  >{\raggedleft\arraybackslash}p{(\linewidth - 24\tabcolsep) * \real{0.0888}}
  >{\raggedleft\arraybackslash}p{(\linewidth - 24\tabcolsep) * \real{0.0717}}
  >{\raggedleft\arraybackslash}p{(\linewidth - 24\tabcolsep) * \real{0.0717}}
  >{\raggedright\arraybackslash}p{(\linewidth - 24\tabcolsep) * \real{0.0826}}
  >{\raggedleft\arraybackslash}p{(\linewidth - 24\tabcolsep) * \real{0.0405}}
  >{\raggedleft\arraybackslash}p{(\linewidth - 24\tabcolsep) * \real{0.0701}}
  >{\raggedleft\arraybackslash}p{(\linewidth - 24\tabcolsep) * \real{0.0966}}
  >{\raggedright\arraybackslash}p{(\linewidth - 24\tabcolsep) * \real{0.0483}}@{}}
\toprule\noalign{}
\begin{minipage}[b]{\linewidth}\raggedright
LLM
\end{minipage} & \begin{minipage}[b]{\linewidth}\raggedleft
Items collapsed
\end{minipage} & \begin{minipage}[b]{\linewidth}\raggedleft
Categories kept
\end{minipage} & \begin{minipage}[b]{\linewidth}\raggedleft
Near-one \emph{r}
\end{minipage} & \begin{minipage}[b]{\linewidth}\raggedright
Configural solution
\end{minipage} & \begin{minipage}[b]{\linewidth}\raggedleft
Configural χ² (\emph{df})
\end{minipage} & \begin{minipage}[b]{\linewidth}\raggedleft
Configural CFI
\end{minipage} & \begin{minipage}[b]{\linewidth}\raggedleft
Configural RMSEA
\end{minipage} & \begin{minipage}[b]{\linewidth}\raggedright
Constrained solution
\end{minipage} & \begin{minipage}[b]{\linewidth}\raggedleft
ΔCFI
\end{minipage} & \begin{minipage}[b]{\linewidth}\raggedleft
ΔRMSEA
\end{minipage} & \begin{minipage}[b]{\linewidth}\raggedleft
DIFFTEST Δχ² (\emph{df})
\end{minipage} & \begin{minipage}[b]{\linewidth}\raggedright
Meets criteria
\end{minipage} \\
\midrule\noalign{}
Llama 3.1 8B & 1 & 135 & 0 & Proper & 5,144.3 (484) & .960 & .052 &
Proper & −.101 & .036 & 10,548.0 (101) & No \\
Qwen2.5 72B & 24 & 89 & 2 & Improper & 5,169.4 (484) & .978 & .052 &
Improper & −.021 & .017 & 4,952.6 (55) & No \\
Llama 3.3 70B & 22 & 90 & 23 & Improper & 5,898.3 (484) & .996 & .056 &
Improper & −.001 & .002 & 6,257.7 (56) & Yes \\
Phi-4 & 24 & 95 & 0 & Improper & 4,920.6 (484) & .947 & .051 & Improper
& −.061 & .019 & 4,859.0 (61) & No \\
DeepSeek-V3 & 23 & 102 & 1 & Improper & 6,947.1 (484) & .969 & .061 &
Improper & −.015 & .009 & 4,310.3 (68) & No \\
Gemma 3 27B & 23 & 89 & 4 & Improper & 3,220.4 (484) & .965 & .040 &
Improper & −.022 & .008 & 3,555.2 (55) & No \\
gpt-oss-120b & 24 & 90 & 4 & Improper & 7,718.9 (484) & .996 & .065 &
Improper & −.002 & .009 & 4,859.5 (56) & Yes \\
Mistral Small 4 & 13 & 121 & 0 & Proper & 4,561.4 (484) & .939 & .049 &
Proper & −.045 & .010 & 3,126.1 (87) & No \\
Gemma 4 31B & 24 & 85 & 12 & Improper & 3,318.2 (484) & .996 & .040 &
Improper & −.001 & .001 & 1,791.7 (51) & Yes \\
Nemotron 3.5 Lightning & 0 & 136 & 0 & Proper & 6,077.0 (484) & .989 &
.057 & Proper & −.022 & .032 & 9,535.0 (102) & No \\
Granite 4.2 8B & 24 & 85 & 20 & Improper & 1,326.6 (484) & 1.000 & .022
& Improper & .000 & .008 & 5,038.4 (51) & Yes \\
GLM-5.3 Flash & 24 & 82 & 3 & Improper & 2,706.8 (484) & .983 & .036 &
Improper & −.006 & .004 & 1,565.4 (48) & Yes \\
MiMo V2.6 Pro & 24 & 94 & 1 & Improper & 4,976.6 (484) & .974 & .051 &
Improper & −.007 & .003 & 2,540.9 (60) & Yes \\
DeepSeek-V4.1 Flash & 23 & 93 & 3 & Improper & 4,717.8 (484) & .982 &
.049 & Improper & −.006 & .004 & 2,568.8 (59) & Yes \\
Inkling 2 Mini & 24 & 85 & 1 & Improper & 5,846.3 (484) & .958 & .056 &
Improper & −.013 & .005 & 3,613.3 (51) & No \\
Hy4 Flash & 24 & 84 & 3 & Improper & 5,023.6 (484) & .985 & .051 &
Improper & −.004 & .004 & 2,574.3 (50) & Yes \\
Qwen4 35B-A3B & 19 & 104 & 4 & Improper & 2,940.0 (484) & .995 & .038 &
Improper & −.002 & .003 & 2,246.5 (70) & Yes \\
GPT-4o mini & 24 & 81 & 0 & Proper & 5,186.3 (484) & .945 & .052 &
Proper & −.048 & .016 & 4,122.5 (47) & No \\
Claude Haiku 4.5 & 22 & 89 & 29 & Improper & 2,246.5 (484) & .998 & .032
& Improper & −.001 & .004 & 1,376.9 (55) & Yes \\
Gemini 3 Flash & 24 & 96 & 6 & Improper & 3,557.6 (484) & .987 & .042 &
Improper & −.004 & .003 & 2,604.7 (62) & Yes \\
Gemini 3.5 Flash-Lite & 23 & 90 & 8 & Improper & 1,994.5 (484) & .994 &
.030 & Improper & −.002 & .003 & 1,737.9 (56) & Yes \\
GPT-6 Luna & 24 & 58 & 19 & Improper & n.d. & n.d. & n.d. & n.c. & & &
& \\
Claude Haiku 5.5 & 23 & 81 & 16 & Improper & 1,586.4 (484) & .998 & .025
& Improper & −.001 & .004 & 2,499.2 (47) & Yes \\
\bottomrule\noalign{}
\end{tabular}
\par}

\emph{Note.} Adjacent categories with fewer than 10 observations in
either group (real or simulated students) were collapsed in both groups.
The constrained model sets loadings and thresholds equal across groups
in one step, combining the metric and scalar steps. χ², CFI, and RMSEA
are scaled; every DIFFTEST has \emph{p} \textless{} .001. Meets criteria
= ΔCFI ≥ −.010 and ΔRMSEA ≤ .015. n.d. = not defined (infinite scaling
factor); n.c. = not converged.

}

\portraittablehere{\footnotesize}{

\textbf{Table~S4.4}

\emph{Classifier Two-Sample Test: Out-of-Fold AUC}

{\centering
\begin{tabular}{@{}
  >{\raggedright\arraybackslash}p{(\linewidth - 12\tabcolsep) * \real{0.3532}}
  >{\raggedleft\arraybackslash}p{(\linewidth - 12\tabcolsep) * \real{0.0549}}
  >{\raggedleft\arraybackslash}p{(\linewidth - 12\tabcolsep) * \real{0.0549}}
  >{\raggedright\arraybackslash}p{(\linewidth - 12\tabcolsep) * \real{0.1360}}
  >{\raggedright\arraybackslash}p{(\linewidth - 12\tabcolsep) * \real{0.1671}}
  >{\raggedleft\arraybackslash}p{(\linewidth - 12\tabcolsep) * \real{0.0979}}
  >{\raggedright\arraybackslash}p{(\linewidth - 12\tabcolsep) * \real{0.1360}}@{}}
\toprule\noalign{}
\begin{minipage}[b]{\linewidth}\raggedright
Comparison with real students
\end{minipage} & \begin{minipage}[b]{\linewidth}\raggedleft
AUC
\end{minipage} & \begin{minipage}[b]{\linewidth}\raggedleft
\emph{SE}
\end{minipage} & \begin{minipage}[b]{\linewidth}\raggedright
95\% CI
\end{minipage} & \begin{minipage}[b]{\linewidth}\raggedright
Most important items
\end{minipage} & \begin{minipage}[b]{\linewidth}\raggedleft
AUC against uniform random responses
\end{minipage} & \begin{minipage}[b]{\linewidth}\raggedright
95\% CI against uniform random responses
\end{minipage} \\
\midrule\noalign{}
Llama 3.1 8B & .989 & .0011 & {[}.987, .992{]} & BP4, CE7, AE4 & .997 &
{[}.996, .998{]} \\
Qwen2.5 72B & .999 & .0003 & {[}.998, 1.000{]} & DE2, CE2, CE4 & 1.000 &
{[}1.000, 1.000{]} \\
Llama 3.3 70B & 1.000 & .0000 & {[}1.000, 1.000{]} & CE2, CE6, CE4 &
1.000 & {[}1.000, 1.000{]} \\
Phi-4 & 1.000 & .0001 & {[}.999, 1.000{]} & CE4, CE2, BP3 & 1.000 &
{[}1.000, 1.000{]} \\
DeepSeek-V3 & 1.000 & .0001 & {[}.999, 1.000{]} & CE1, CE4, CE2 & 1.000
& {[}1.000, 1.000{]} \\
Gemma 3 27B & 1.000 & .0000 & {[}1.000, 1.000{]} & BP4, CE8, BP5 & 1.000
& {[}1.000, 1.000{]} \\
gpt-oss-120b & 1.000 & .0000 & {[}1.000, 1.000{]} & BP3, CE2, CE4 &
1.000 & {[}1.000, 1.000{]} \\
Mistral Small 4 & .997 & .0004 & {[}.997, .998{]} & CE2, CE3, CE7 &
1.000 & {[}1.000, 1.000{]} \\
Gemma 4 31B & 1.000 & .0000 & {[}1.000, 1.000{]} & CE1, CE6, CE7 & 1.000
& {[}1.000, 1.000{]} \\
Nemotron 3.5 Lightning & .995 & .0006 & {[}.994, .996{]} & BP3, CE2, CE4
& 1.000 & {[}1.000, 1.000{]} \\
Granite 4.2 8B & 1.000 & .0000 & {[}1.000, 1.000{]} & CE7, CE2, CE4 &
1.000 & {[}1.000, 1.000{]} \\
GLM-5.3 Flash & 1.000 & .0000 & {[}1.000, 1.000{]} & CE5, CE4, CE1 &
1.000 & {[}1.000, 1.000{]} \\
MiMo V2.6 Pro & 1.000 & .0001 & {[}.999, 1.000{]} & CE1, CE4, CE2 &
1.000 & {[}1.000, 1.000{]} \\
DeepSeek-V4.1 Flash & 1.000 & .0001 & {[}1.000, 1.000{]} & CE1, CE4, CE3
& 1.000 & {[}1.000, 1.000{]} \\
Inkling 2 Mini & 1.000 & .0000 & {[}1.000, 1.000{]} & CE2, BP2, CE4 &
1.000 & {[}1.000, 1.000{]} \\
Hy4 Flash & 1.000 & .0001 & {[}1.000, 1.000{]} & CE4, BP4, CE2 & 1.000 &
{[}1.000, 1.000{]} \\
Qwen4 35B-A3B & 1.000 & .0000 & {[}1.000, 1.000{]} & CE4, CE1, CE2 &
1.000 & {[}1.000, 1.000{]} \\
GPT-4o mini & 1.000 & .0001 & {[}.999, 1.000{]} & BP3, CE1, DE1 & 1.000
& {[}1.000, 1.000{]} \\
Claude Haiku 4.5 & 1.000 & .0000 & {[}1.000, 1.000{]} & CE4, BC2, BC3 &
1.000 & {[}1.000, 1.000{]} \\
Gemini 3 Flash & 1.000 & .0001 & {[}1.000, 1.000{]} & CE1, BP2, CE3 &
1.000 & {[}1.000, 1.000{]} \\
Gemini 3.5 Flash-Lite & 1.000 & .0000 & {[}1.000, 1.000{]} & CE1, BP2,
CE6 & 1.000 & {[}1.000, 1.000{]} \\
GPT-6 Luna & 1.000 & .0000 & {[}1.000, 1.000{]} & CE4, CE5, AE5 & 1.000
& {[}1.000, 1.000{]} \\
Claude Haiku 5.5 & 1.000 & .0000 & {[}1.000, 1.000{]} & CE4, BP4, BC3 &
1.000 & {[}1.000, 1.000{]} \\
Random halves of real classrooms & .506 & .0189 & {[}.469, .532{]} & &
& \\
Independent marginal draws & .956 & .0025 & {[}.951, .961{]} & & & \\
Uniform random responses & .985 & .0015 & {[}.982, .988{]} & & & \\
\bottomrule\noalign{}
\end{tabular}
\par}

\emph{Note.} Random forests (500 trees) trained to separate simulated
from real response vectors, with fivefold cross-validation that assigns
intact classrooms and profiles to folds. \emph{SE} and 95\% CI =
DeLong's variance estimator for clustered data (DeLong et al., 1988;
Obuchowski, 1997), with classrooms and profiles as the units; limits are
truncated at 1. Folds are stratified by sample: each fold holds about a
fifth of the real and a fifth of the simulated students. The last three
rows are the reference comparisons; for random halves of real
classrooms, the three numeric columns give the mean, \emph{SD}, and
range across 10 random splits of the classrooms. AUC against uniform
random responses = the same test with the uniform random responses of
the last row (the same draws) in place of the real students.

}

\widetablehere{\scriptsize\setlength{\tabcolsep}{3pt}}{

\textbf{Table~S4.5}

\emph{Classifier Permutation Importance by Item (Percentage of Each
LLM's Total)}

{\centering
\begin{tabular}{@{}
  >{\raggedright\arraybackslash}p{(\linewidth - 48\tabcolsep) * \real{0.1872}}
  >{\raggedleft\arraybackslash}p{(\linewidth - 48\tabcolsep) * \real{0.0339}}
  >{\raggedleft\arraybackslash}p{(\linewidth - 48\tabcolsep) * \real{0.0339}}
  >{\raggedleft\arraybackslash}p{(\linewidth - 48\tabcolsep) * \real{0.0339}}
  >{\raggedleft\arraybackslash}p{(\linewidth - 48\tabcolsep) * \real{0.0339}}
  >{\raggedleft\arraybackslash}p{(\linewidth - 48\tabcolsep) * \real{0.0339}}
  >{\raggedleft\arraybackslash}p{(\linewidth - 48\tabcolsep) * \real{0.0339}}
  >{\raggedleft\arraybackslash}p{(\linewidth - 48\tabcolsep) * \real{0.0339}}
  >{\raggedleft\arraybackslash}p{(\linewidth - 48\tabcolsep) * \real{0.0339}}
  >{\raggedleft\arraybackslash}p{(\linewidth - 48\tabcolsep) * \real{0.0339}}
  >{\raggedleft\arraybackslash}p{(\linewidth - 48\tabcolsep) * \real{0.0339}}
  >{\raggedleft\arraybackslash}p{(\linewidth - 48\tabcolsep) * \real{0.0339}}
  >{\raggedleft\arraybackslash}p{(\linewidth - 48\tabcolsep) * \real{0.0339}}
  >{\raggedleft\arraybackslash}p{(\linewidth - 48\tabcolsep) * \real{0.0339}}
  >{\raggedleft\arraybackslash}p{(\linewidth - 48\tabcolsep) * \real{0.0339}}
  >{\raggedleft\arraybackslash}p{(\linewidth - 48\tabcolsep) * \real{0.0339}}
  >{\raggedleft\arraybackslash}p{(\linewidth - 48\tabcolsep) * \real{0.0339}}
  >{\raggedleft\arraybackslash}p{(\linewidth - 48\tabcolsep) * \real{0.0339}}
  >{\raggedleft\arraybackslash}p{(\linewidth - 48\tabcolsep) * \real{0.0339}}
  >{\raggedleft\arraybackslash}p{(\linewidth - 48\tabcolsep) * \real{0.0339}}
  >{\raggedleft\arraybackslash}p{(\linewidth - 48\tabcolsep) * \real{0.0339}}
  >{\raggedleft\arraybackslash}p{(\linewidth - 48\tabcolsep) * \real{0.0339}}
  >{\raggedleft\arraybackslash}p{(\linewidth - 48\tabcolsep) * \real{0.0339}}
  >{\raggedleft\arraybackslash}p{(\linewidth - 48\tabcolsep) * \real{0.0339}}
  >{\raggedleft\arraybackslash}p{(\linewidth - 48\tabcolsep) * \real{0.0339}}@{}}
\toprule\noalign{}
\begin{minipage}[b]{\linewidth}\raggedright
LLM
\end{minipage} & \begin{minipage}[b]{\linewidth}\raggedleft
AE1
\end{minipage} & \begin{minipage}[b]{\linewidth}\raggedleft
AE2
\end{minipage} & \begin{minipage}[b]{\linewidth}\raggedleft
AE3
\end{minipage} & \begin{minipage}[b]{\linewidth}\raggedleft
AE4
\end{minipage} & \begin{minipage}[b]{\linewidth}\raggedleft
AE5
\end{minipage} & \begin{minipage}[b]{\linewidth}\raggedleft
BC1
\end{minipage} & \begin{minipage}[b]{\linewidth}\raggedleft
BC2
\end{minipage} & \begin{minipage}[b]{\linewidth}\raggedleft
BC3
\end{minipage} & \begin{minipage}[b]{\linewidth}\raggedleft
BP1
\end{minipage} & \begin{minipage}[b]{\linewidth}\raggedleft
BP2
\end{minipage} & \begin{minipage}[b]{\linewidth}\raggedleft
BP3
\end{minipage} & \begin{minipage}[b]{\linewidth}\raggedleft
BP4
\end{minipage} & \begin{minipage}[b]{\linewidth}\raggedleft
BP5
\end{minipage} & \begin{minipage}[b]{\linewidth}\raggedleft
CE1
\end{minipage} & \begin{minipage}[b]{\linewidth}\raggedleft
CE2
\end{minipage} & \begin{minipage}[b]{\linewidth}\raggedleft
CE3
\end{minipage} & \begin{minipage}[b]{\linewidth}\raggedleft
CE4
\end{minipage} & \begin{minipage}[b]{\linewidth}\raggedleft
CE5
\end{minipage} & \begin{minipage}[b]{\linewidth}\raggedleft
CE6
\end{minipage} & \begin{minipage}[b]{\linewidth}\raggedleft
CE7
\end{minipage} & \begin{minipage}[b]{\linewidth}\raggedleft
CE8
\end{minipage} & \begin{minipage}[b]{\linewidth}\raggedleft
DE1
\end{minipage} & \begin{minipage}[b]{\linewidth}\raggedleft
DE2
\end{minipage} & \begin{minipage}[b]{\linewidth}\raggedleft
DE3
\end{minipage} \\
\midrule\noalign{}
Llama 3.1 8B & 1.6 & 5.8 & 1.0 & 9.6 & 5.0 & 4.6 & 4.2 & 0.5 & 1.9 & 3.5
& 2.3 & 24.1 & 3.3 & 0.9 & 5.1 & 1.5 & 4.6 & 4.7 & 0.7 & 10.1 & 0.9 &
0.9 & 2.5 & 0.6 \\
Qwen2.5 72B & 2.1 & 1.1 & 1.4 & 2.1 & 2.8 & 1.5 & 0.7 & 1.0 & 3.1 & 4.9
& 7.5 & 1.4 & 2.3 & 7.2 & 9.1 & 6.0 & 8.7 & 2.8 & 3.6 & 4.4 & 3.8 & 8.1
& 9.9 & 4.6 \\
Llama 3.3 70B & 5.2 & 4.7 & 2.7 & 1.6 & 5.4 & 3.0 & 1.2 & 0.5 & 5.2 &
2.4 & 5.3 & 4.1 & 4.9 & 6.2 & 9.6 & 3.1 & 7.4 & 4.5 & 7.8 & 3.9 & 1.1 &
5.0 & 2.9 & 2.2 \\
Phi-4 & 4.0 & 0.8 & 1.0 & 0.6 & 1.8 & 0.3 & 0.8 & 0.7 & 1.6 & 2.2 & 12.3
& 1.1 & 1.9 & 7.3 & 13.4 & 6.7 & 14.6 & 5.2 & 5.0 & 6.6 & 2.4 & 1.3 &
4.9 & 3.5 \\
DeepSeek-V3 & 4.3 & 2.7 & 2.1 & 2.7 & 2.4 & 2.3 & 0.9 & 1.3 & 4.1 & 4.0
& 6.8 & 2.9 & 5.8 & 10.5 & 6.9 & 4.2 & 10.4 & 2.0 & 2.6 & 1.8 & 2.6 &
5.5 & 6.9 & 4.4 \\
Gemma 3 27B & 1.5 & 3.6 & 1.7 & 8.6 & 0.3 & 3.5 & 4.6 & 7.1 & 1.1 & 2.4
& 1.4 & 12.0 & 8.8 & 7.8 & 1.5 & 3.0 & 4.3 & 2.6 & 1.1 & 1.7 & 10.9 &
7.1 & 1.9 & 1.7 \\
gpt-oss-120b & 2.7 & 1.5 & 3.0 & 0.5 & 1.2 & 1.0 & 0.6 & 0.3 & 1.3 & 6.0
& 12.8 & 1.3 & 0.6 & 6.0 & 11.1 & 5.3 & 10.8 & 5.3 & 3.4 & 9.5 & 2.1 &
4.2 & 7.1 & 2.2 \\
Mistral Small 4 & 1.4 & 0.8 & 2.5 & 5.5 & 3.9 & 0.9 & 0.9 & 0.1 & 0.5 &
1.8 & 0.8 & 1.1 & 0.1 & 7.0 & 18.7 & 14.3 & 9.7 & 6.0 & 4.6 & 12.4 & 3.0
& 1.2 & 2.3 & 0.5 \\
Gemma 4 31B & 3.4 & 3.7 & 1.1 & 2.2 & 1.4 & 3.1 & 2.5 & 1.5 & 1.6 & 4.0
& 2.4 & 6.5 & 5.9 & 9.9 & 6.2 & 6.6 & 6.6 & 7.3 & 8.9 & 8.7 & 1.7 & 2.3
& 1.5 & 0.9 \\
Nemotron 3.5 Lightning & 0.8 & 0.9 & 0.8 & 1.4 & 1.1 & 0.9 & 2.1 & 1.0 &
4.7 & 5.5 & 18.0 & 1.4 & 3.1 & 7.5 & 10.8 & 6.7 & 8.8 & 5.4 & 2.9 & 7.8
& 3.6 & 2.6 & 1.0 & 1.1 \\
Granite 4.2 8B & 1.0 & 1.9 & 1.3 & 5.5 & 7.7 & 2.6 & 4.1 & 0.1 & 0.5 &
0.4 & 1.2 & 3.0 & 2.8 & 7.1 & 13.2 & 6.2 & 10.1 & 3.2 & 4.4 & 14.7 & 4.0
& 1.3 & 3.5 & 0.2 \\
GLM-5.3 Flash & 0.8 & 2.4 & 1.0 & 1.0 & 1.5 & 1.1 & 2.0 & 0.9 & 0.4 &
3.1 & 2.4 & 6.3 & 3.1 & 10.1 & 8.1 & 8.2 & 11.0 & 11.0 & 4.5 & 8.8 & 4.3
& 2.3 & 3.4 & 2.4 \\
MiMo V2.6 Pro & 0.6 & 1.6 & 1.3 & 0.9 & 0.4 & 1.9 & 5.9 & 0.7 & 0.8 &
3.7 & 2.2 & 5.9 & 0.7 & 13.7 & 7.4 & 7.4 & 10.9 & 4.5 & 5.8 & 6.6 & 3.8
& 3.2 & 3.9 & 6.3 \\
DeepSeek-V4.1 Flash & 1.1 & 1.1 & 1.9 & 2.1 & 1.0 & 2.7 & 8.5 & 0.3 &
0.9 & 3.4 & 1.1 & 5.6 & 4.8 & 10.8 & 5.8 & 10.7 & 10.8 & 3.4 & 6.0 & 8.2
& 4.7 & 1.6 & 2.3 & 1.2 \\
Inkling 2 Mini & 2.5 & 2.3 & 1.4 & 0.8 & 0.9 & 2.0 & 6.1 & 0.9 & 2.7 &
8.6 & 7.2 & 6.3 & 3.5 & 7.7 & 9.0 & 3.9 & 8.4 & 6.9 & 6.5 & 3.7 & 2.5 &
1.5 & 3.6 & 1.0 \\
Hy4 Flash & 6.1 & 2.5 & 1.0 & 1.2 & 2.1 & 2.5 & 4.4 & 1.2 & 0.7 & 3.8 &
1.4 & 7.8 & 3.2 & 7.1 & 7.3 & 5.4 & 13.2 & 6.2 & 5.3 & 3.9 & 3.0 & 3.7 &
5.0 & 1.7 \\
Qwen4 35B-A3B & 1.0 & 0.7 & 0.3 & 1.2 & 1.1 & 3.3 & 6.7 & 2.0 & 0.6 &
2.5 & 1.4 & 3.1 & 0.9 & 10.9 & 9.5 & 6.8 & 12.8 & 7.8 & 5.0 & 8.5 & 7.9
& 1.5 & 3.3 & 1.2 \\
GPT-4o mini & 2.4 & 1.6 & 1.5 & 0.4 & 0.3 & 0.1 & 0.3 & 0.2 & 2.3 & 8.2
& 12.3 & 2.2 & 2.8 & 9.3 & 8.9 & 3.9 & 7.5 & 3.4 & 2.5 & 6.1 & 3.0 & 9.1
& 8.3 & 3.5 \\
Claude Haiku 4.5 & 1.8 & 1.0 & 2.0 & 5.0 & 1.8 & 5.8 & 8.3 & 7.9 & 1.2 &
2.0 & 2.4 & 4.8 & 5.0 & 4.9 & 5.7 & 3.0 & 9.4 & 6.6 & 4.1 & 5.5 & 2.0 &
2.7 & 3.6 & 3.3 \\
Gemini 3 Flash & 3.2 & 2.9 & 1.8 & 2.0 & 2.0 & 2.8 & 1.5 & 5.1 & 4.2 &
7.8 & 3.4 & 1.1 & 1.4 & 9.0 & 3.5 & 7.6 & 6.4 & 3.9 & 5.4 & 6.6 & 4.3 &
5.4 & 4.9 & 4.0 \\
Gemini 3.5 Flash-Lite & 1.0 & 1.4 & 1.2 & 3.1 & 2.1 & 0.8 & 1.2 & 0.9 &
1.3 & 8.4 & 3.1 & 4.0 & 5.4 & 10.0 & 7.0 & 6.3 & 7.8 & 5.4 & 8.1 & 5.2 &
3.0 & 5.5 & 3.9 & 4.1 \\
GPT-6 Luna & 5.5 & 2.3 & 2.6 & 0.7 & 7.9 & 1.2 & 0.1 & 0.2 & 1.8 & 6.6 &
3.2 & 4.6 & 2.5 & 7.4 & 3.8 & 4.7 & 10.4 & 8.9 & 5.2 & 7.0 & 3.5 & 1.8 &
5.6 & 2.5 \\
Claude Haiku 5.5 & 1.5 & 0.9 & 1.8 & 1.0 & 1.6 & 3.7 & 6.7 & 8.3 & 0.8 &
3.3 & 1.4 & 9.3 & 6.5 & 5.2 & 6.5 & 4.2 & 15.1 & 3.4 & 1.7 & 6.7 & 5.0 &
1.4 & 3.6 & 0.5 \\
\bottomrule\noalign{}
\end{tabular}
\par}

\emph{Note.} Permutation importance of each item, with negative values
set to zero, as a percentage of the LLM's total; each row sums to 100.

}

\portraittablehere{\small}{

\textbf{Table~S4.6}

\emph{Invariance and Classification With the Simulated Students Weighted
to the Real Composition}

{\centering
\begin{tabular}{@{}
  >{\raggedright\arraybackslash}p{(\linewidth - 12\tabcolsep) * \real{0.3116}}
  >{\raggedright\arraybackslash}p{(\linewidth - 12\tabcolsep) * \real{0.1365}}
  >{\raggedright\arraybackslash}p{(\linewidth - 12\tabcolsep) * \real{0.1365}}
  >{\raggedleft\arraybackslash}p{(\linewidth - 12\tabcolsep) * \real{0.1157}}
  >{\raggedleft\arraybackslash}p{(\linewidth - 12\tabcolsep) * \real{0.1157}}
  >{\raggedleft\arraybackslash}p{(\linewidth - 12\tabcolsep) * \real{0.0682}}
  >{\raggedleft\arraybackslash}p{(\linewidth - 12\tabcolsep) * \real{0.1157}}@{}}
\toprule\noalign{}
\begin{minipage}[b]{\linewidth}\raggedright
LLM
\end{minipage} & \begin{minipage}[b]{\linewidth}\raggedright
MLR level
\end{minipage} & \begin{minipage}[b]{\linewidth}\raggedright
MLR level, weighted
\end{minipage} & \begin{minipage}[b]{\linewidth}\raggedleft
Metric ΔCFI, weighted
\end{minipage} & \begin{minipage}[b]{\linewidth}\raggedleft
Scalar ΔCFI, weighted
\end{minipage} & \begin{minipage}[b]{\linewidth}\raggedleft
AUC
\end{minipage} & \begin{minipage}[b]{\linewidth}\raggedleft
AUC, weighted
\end{minipage} \\
\midrule\noalign{}
Llama 3.1 8B & Configural & Configural & −.023 & −.111 & .989 & .989 \\
Qwen2.5 72B & Configural & Configural & −.021 & −.070 & .999 & .999 \\
Llama 3.3 70B & Configural & Configural & −.043 & −.044 & 1.000 &
1.000 \\
Phi-4 & Configural & Configural & −.017 & −.081 & 1.000 & 1.000 \\
DeepSeek-V3 & Configural & Metric & −.010 & −.043 & 1.000 & 1.000 \\
Gemma 3 27B & Configural & Configural & −.026 & −.086 & 1.000 & 1.000 \\
gpt-oss-120b & Metric & Metric & −.008 & −.051 & 1.000 & 1.000 \\
Mistral Small 4 & Configural & Configural & −.013 & −.030 & .997 &
.997 \\
Gemma 4 31B & Metric & Metric & −.008 & −.039 & 1.000 & 1.000 \\
Nemotron 3.5 Lightning & Metric & Metric & −.008 & −.072 & .995 &
.995 \\
Granite 4.2 8B & Metric & Metric & −.003 & −.098 & 1.000 & 1.000 \\
GLM-5.3 Flash & Metric & Metric & −.009 & −.030 & 1.000 & 1.000 \\
MiMo V2.6 Pro & Configural & Configural & −.017 & −.029 & 1.000 &
.999 \\
DeepSeek-V4.1 Flash & Configural & Metric & −.010 & −.024 & 1.000 &
1.000 \\
Inkling 2 Mini & Configural & Configural & −.022 & −.044 & 1.000 &
1.000 \\
Hy4 Flash & Configural & Metric & −.010 & −.047 & 1.000 & 1.000 \\
Qwen4 35B-A3B & Metric & Metric & −.005 & −.026 & 1.000 & 1.000 \\
GPT-4o mini & Configural & Configural & −.026 & −.077 & 1.000 & 1.000 \\
Claude Haiku 4.5 & Configural & Configural & −.015 & −.047 & 1.000 &
1.000 \\
Gemini 3 Flash & Configural & Configural & −.014 & −.042 & 1.000 &
1.000 \\
Gemini 3.5 Flash-Lite & Configural & Configural & −.014 & −.023 & 1.000
& 1.000 \\
GPT-6 Luna & Configural & Configural & −.015 & −.050 & 1.000 & 1.000 \\
Claude Haiku 5.5 & Configural & Configural & −.011 & −.057 & 1.000 &
1.000 \\
\bottomrule\noalign{}
\end{tabular}
\par}

\emph{Note.} Weighted = simulated students weighted so that their joint
distribution of grade and subject and their proportions of girls and of
students eligible for free or reduced-price lunch match those of the
real students (the weights of the marginal statistics; real students
weighted 1): sampling weights in the MLR invariance models (normalized
within each group) and forests trained on weighted samples with a
weighted AUC in the classifier test. Levels and criteria as in
Table~S4.2.

}

\widetablehere{\small}{

\textbf{Table~S4.7}

\emph{WLSMV Invariance With Bounded Estimates, and the Response
Categories Never Used}

{\centering
\begin{tabular}{@{}
  >{\raggedright\arraybackslash}p{(\linewidth - 20\tabcolsep) * \real{0.2147}}
  >{\raggedleft\arraybackslash}p{(\linewidth - 20\tabcolsep) * \real{0.0532}}
  >{\raggedleft\arraybackslash}p{(\linewidth - 20\tabcolsep) * \real{0.0920}}
  >{\raggedright\arraybackslash}p{(\linewidth - 20\tabcolsep) * \real{0.0634}}
  >{\raggedleft\arraybackslash}p{(\linewidth - 20\tabcolsep) * \real{0.0757}}
  >{\raggedleft\arraybackslash}p{(\linewidth - 20\tabcolsep) * \real{0.0982}}
  >{\raggedright\arraybackslash}p{(\linewidth - 20\tabcolsep) * \real{0.0757}}
  >{\raggedleft\arraybackslash}p{(\linewidth - 20\tabcolsep) * \real{0.0757}}
  >{\raggedleft\arraybackslash}p{(\linewidth - 20\tabcolsep) * \real{0.0818}}
  >{\raggedleft\arraybackslash}p{(\linewidth - 20\tabcolsep) * \real{0.0941}}
  >{\raggedleft\arraybackslash}p{(\linewidth - 20\tabcolsep) * \real{0.0757}}@{}}
\toprule\noalign{}
\begin{minipage}[b]{\linewidth}\raggedright
LLM
\end{minipage} & \begin{minipage}[b]{\linewidth}\raggedleft
ΔCFI
\end{minipage} & \begin{minipage}[b]{\linewidth}\raggedleft
ΔRMSEA
\end{minipage} & \begin{minipage}[b]{\linewidth}\raggedright
Meets criteria
\end{minipage} & \begin{minipage}[b]{\linewidth}\raggedleft
ΔCFI, bounded
\end{minipage} & \begin{minipage}[b]{\linewidth}\raggedleft
ΔRMSEA, bounded
\end{minipage} & \begin{minipage}[b]{\linewidth}\raggedright
Meets criteria, bounded
\end{minipage} & \begin{minipage}[b]{\linewidth}\raggedleft
Largest factor \textbar{}\emph{r}\textbar, bounded
\end{minipage} & \begin{minipage}[b]{\linewidth}\raggedleft
Residual variances at 0
\end{minipage} & \begin{minipage}[b]{\linewidth}\raggedleft
Categories never used
\end{minipage} & \begin{minipage}[b]{\linewidth}\raggedleft
Real students using them (\%)
\end{minipage} \\
\midrule\noalign{}
Llama 3.1 8B & −.101 & .036 & No & −.101 & .036 & No & 0.900 & 0 & 0 &
0.0 \\
Qwen2.5 72B & −.021 & .017 & No & −.021 & .016 & No & 0.918 & 1 & 29 &
57.3 \\
Llama 3.3 70B & −.001 & .002 & Yes & n.c. & & & & & 41 & 96.0 \\
Phi-4 & −.061 & .019 & No & −.060 & .019 & No & 0.890 & 1 & 26 & 84.5 \\
DeepSeek-V3 & −.015 & .009 & No & −.015 & .009 & No & 0.940 & 3 & 14 &
32.3 \\
Gemma 3 27B & −.022 & .008 & No & −.021 & .008 & No & 0.913 & 3 & 38 &
99.4 \\
gpt-oss-120b & −.002 & .009 & Yes & −.002 & .009 & Yes & 0.906 & 5 & 35
& 91.9 \\
Mistral Small 4 & −.045 & .010 & No & −.045 & .010 & No & 0.896 & 0 & 6
& 64.5 \\
Gemma 4 31B & −.001 & .001 & Yes & −.001 & .001 & Yes & 1.007 & 5 & 47 &
96.8 \\
Nemotron 3.5 Lightning & −.022 & .032 & No & −.022 & .032 & No & 0.952 &
0 & 0 & 0.0 \\
Granite 4.2 8B & .000 & .008 & Yes & .000 & .008 & Yes & 1.001 & 5 & 36
& 99.3 \\
GLM-5.3 Flash & −.006 & .004 & Yes & −.006 & .004 & Yes & 0.984 & 2 & 46
& 95.1 \\
MiMo V2.6 Pro & −.007 & .003 & Yes & −.007 & .003 & Yes & 0.949 & 3 & 19
& 83.9 \\
DeepSeek-V4.1 Flash & −.006 & .004 & Yes & −.006 & .004 & Yes & 0.961 &
1 & 30 & 91.4 \\
Inkling 2 Mini & −.013 & .005 & No & −.013 & .005 & No & 0.979 & 1 & 42
& 92.0 \\
Hy4 Flash & −.004 & .004 & Yes & −.004 & .004 & Yes & 0.997 & 4 & 39 &
95.2 \\
Qwen4 35B-A3B & −.002 & .003 & Yes & −.002 & .003 & Yes & 0.982 & 3 & 21
& 92.5 \\
GPT-4o mini & −.048 & .016 & No & −.048 & .016 & No & 0.887 & 0 & 44 &
88.7 \\
Claude Haiku 4.5 & −.001 & .004 & Yes & n.c. & & & & & 36 & 93.8 \\
Gemini 3 Flash & −.004 & .003 & Yes & −.003 & .002 & Yes & 0.988 & 6 &
30 & 57.3 \\
Gemini 3.5 Flash-Lite & −.002 & .003 & Yes & −.002 & .003 & Yes & 0.975
& 3 & 41 & 87.5 \\
GPT-6 Luna & n.c. & & & n.c. & & & & & 69 & 99.9 \\
Claude Haiku 5.5 & −.001 & .004 & Yes & −.001 & .004 & Yes & 0.946 & 8 &
48 & 99.7 \\
\bottomrule\noalign{}
\end{tabular}
\par}

\emph{Note.} Bounded = configural model with standardized loadings and
factor correlations within {[}−1, 1{]} (delta parameterization) and
constrained model with residual variances of at least 0 (theta
parameterization, fixing negative variances at 0 until none remained);
largest factor \textbar{}\emph{r}\textbar{} = largest absolute factor
correlation in either group of the bounded models, which the constrained
model does not bound (values above 1 make the latent correlation matrix
improper); residual variances at 0 = their number in the constrained
model, each of which adds one degree of freedom to it and makes the
item's standardized loading in the simulated group 1. n.c. = constrained
model not converged. Categories never used = response categories (of
136) that the LLM never gave; real students using them = percentage of
real students with complete responses who gave at least one of them.

}

\subsection{S5. Variance Components and Decision
Studies}\label{s5.-variance-components-and-decision-studies}

Tables~S5.1 to S5.5 report the G study of each LLM, the LLMs needed for
dependable profile means, the replicates each LLM needs, the
within-profile dispersion of each item, and the real students grouped by
the simulated profiles. Tables~S5.6 and S5.7 report the D studies for
shorter scales: profile means on fewer items, and the G and D studies
within each dimension. All variance components are REML estimates.

\portraittablehere{\small}{

\textbf{Table~S5.1}

\emph{Variance Components of Standardized Item Scores Within Each LLM}

{\centering
\begin{tabular}{@{}
  >{\raggedright\arraybackslash}p{(\linewidth - 10\tabcolsep) * \real{0.2877}}
  >{\raggedleft\arraybackslash}p{(\linewidth - 10\tabcolsep) * \real{0.1425}}
  >{\raggedleft\arraybackslash}p{(\linewidth - 10\tabcolsep) * \real{0.1425}}
  >{\raggedleft\arraybackslash}p{(\linewidth - 10\tabcolsep) * \real{0.1425}}
  >{\raggedleft\arraybackslash}p{(\linewidth - 10\tabcolsep) * \real{0.1425}}
  >{\raggedleft\arraybackslash}p{(\linewidth - 10\tabcolsep) * \real{0.1425}}@{}}
\toprule\noalign{}
\begin{minipage}[b]{\linewidth}\raggedright
Source
\end{minipage} & \begin{minipage}[b]{\linewidth}\raggedleft
Profile (\emph{C})
\end{minipage} & \begin{minipage}[b]{\linewidth}\raggedleft
Item (\emph{I})
\end{minipage} & \begin{minipage}[b]{\linewidth}\raggedleft
Profile × item (\emph{CI})
\end{minipage} & \begin{minipage}[b]{\linewidth}\raggedleft
Replicate (\emph{R:C})
\end{minipage} & \begin{minipage}[b]{\linewidth}\raggedleft
Residual (\emph{RI:C, e})
\end{minipage} \\
\midrule\noalign{}
Real students & 0.060 (6.0) & 0.000 (0.0) & 0.034 (3.4) & 0.292 (29.2) &
0.612 (61.3) \\
Llama 3.1 8B & 0.030 (2.5) & 0.297 (25.4) & 0.022 (1.9) & 0.182 (15.6) &
0.640 (54.6) \\
Qwen2.5 72B & 0.050 (13.8) & 0.144 (39.9) & 0.013 (3.7) & 0.054 (15.1) &
0.099 (27.6) \\
Llama 3.3 70B & 0.087 (21.1) & 0.169 (40.7) & 0.106 (25.6) & 0.017 (4.1)
& 0.035 (8.6) \\
Phi-4 & 0.031 (6.9) & 0.227 (50.9) & 0.014 (3.2) & 0.035 (7.8) & 0.139
(31.1) \\
DeepSeek-V3 & 0.046 (14.3) & 0.122 (37.6) & 0.016 (5.1) & 0.052 (16.0) &
0.087 (27.0) \\
Gemma 3 27B & 0.038 (11.2) & 0.167 (49.3) & 0.040 (11.9) & 0.018 (5.2) &
0.076 (22.3) \\
gpt-oss-120b & 0.041 (13.7) & 0.134 (45.0) & 0.019 (6.5) & 0.026 (8.8) &
0.078 (26.1) \\
Mistral Small 4 & 0.056 (9.0) & 0.246 (40.0) & 0.021 (3.3) & 0.052 (8.5)
& 0.241 (39.1) \\
Gemma 4 31B & 0.115 (33.1) & 0.092 (26.6) & 0.090 (26.0) & 0.011 (3.1) &
0.039 (11.3) \\
Nemotron 3.5 Lightning & 0.063 (7.8) & 0.182 (22.6) & 0.005 (0.7) &
0.271 (33.7) & 0.283 (35.2) \\
Granite 4.2 8B & 0.009 (1.5) & 0.412 (71.9) & 0.004 (0.6) & 0.055 (9.6)
& 0.094 (16.4) \\
GLM-5.3 Flash & 0.050 (20.6) & 0.079 (32.5) & 0.032 (13.1) & 0.019 (7.6)
& 0.064 (26.3) \\
MiMo V2.6 Pro & 0.067 (22.8) & 0.081 (27.5) & 0.034 (11.7) & 0.037
(12.6) & 0.075 (25.4) \\
DeepSeek-V4.1 Flash & 0.083 (24.8) & 0.067 (20.2) & 0.048 (14.3) & 0.051
(15.3) & 0.085 (25.5) \\
Inkling 2 Mini & 0.056 (21.3) & 0.074 (28.0) & 0.048 (18.0) & 0.019
(7.0) & 0.068 (25.8) \\
Hy4 Flash & 0.070 (26.7) & 0.081 (30.7) & 0.036 (13.8) & 0.020 (7.4) &
0.056 (21.4) \\
Qwen4 35B-A3B & 0.177 (35.3) & 0.169 (33.8) & 0.052 (10.4) & 0.039 (7.8)
& 0.064 (12.7) \\
GPT-4o mini & 0.022 (6.1) & 0.173 (47.3) & 0.021 (5.6) & 0.009 (2.4) &
0.141 (38.6) \\
Claude Haiku 4.5 & 0.127 (31.8) & 0.153 (38.4) & 0.063 (15.9) & 0.015
(3.7) & 0.040 (10.2) \\
Gemini 3 Flash & 0.100 (35.2) & 0.066 (23.3) & 0.042 (14.8) & 0.023
(8.0) & 0.054 (18.8) \\
Gemini 3.5 Flash-Lite & 0.115 (42.3) & 0.051 (18.9) & 0.044 (16.3) &
0.013 (4.9) & 0.048 (17.6) \\
GPT-6 Luna & 0.035 (15.0) & 0.118 (50.3) & 0.042 (18.0) & 0.007 (2.9) &
0.032 (13.7) \\
Claude Haiku 5.5 & 0.094 (30.5) & 0.116 (37.6) & 0.049 (15.9) & 0.010
(3.2) & 0.040 (12.8) \\
\bottomrule\noalign{}
\end{tabular}
\par}

\emph{Note.} Variance (percentage of the total) from the REML estimates
of the balanced design of 180 profiles × 24 items × 20 replicates per
LLM. For real students, the components are classroom, item, classroom ×
item, student within classroom, and residual, from a crossed
random-effects model (REML with BOBYQA); the item component is zero by
standardization. Item scores are standardized on the real students' item
means and \emph{SD}s, with Disengagement items reverse-scored.

}

\portraittablehere{\small}{

\textbf{Table~S5.2}

\emph{LLMs Needed for the G and D Coefficients of Profile Means to Reach
.80}

{\centering
\begin{tabular}{@{}
  >{\raggedleft\arraybackslash}p{(\linewidth - 4\tabcolsep) * \real{0.4639}}
  >{\raggedleft\arraybackslash}p{(\linewidth - 4\tabcolsep) * \real{0.2680}}
  >{\raggedleft\arraybackslash}p{(\linewidth - 4\tabcolsep) * \real{0.2680}}@{}}
\toprule\noalign{}
\begin{minipage}[b]{\linewidth}\raggedleft
Replicates per profile
\end{minipage} & \begin{minipage}[b]{\linewidth}\raggedleft
LLMs for \emph{E}ρ² ≥ .80
\end{minipage} & \begin{minipage}[b]{\linewidth}\raggedleft
LLMs for Φ ≥ .80
\end{minipage} \\
\midrule\noalign{}
1 & 7 & 20 \\
5 & 3 & 16 \\
10 & 3 & 16 \\
20 & 3 & 16 \\
50 & 2 & 16 \\
\bottomrule\noalign{}
\end{tabular}
\par}

\emph{Note.} \emph{E}ρ² = G (generalizability) coefficient, for relative
decisions; Φ = D (dependability) coefficient, for absolute decisions.
Pooled design of Table~5, with LLMs and replicates as random facets and
the 24 items as a fixed facet (\(n_I = 24\)), as in Panel B of Table~5.

}

\widetablehere{\small}{

\textbf{Table~S5.3}

\emph{Replicates Needed Within Each LLM and Within-Profile Dispersion}

{\centering
\begin{tabular}{@{}
  >{\raggedright\arraybackslash}p{(\linewidth - 16\tabcolsep) * \real{0.2328}}
  >{\raggedleft\arraybackslash}p{(\linewidth - 16\tabcolsep) * \real{0.0820}}
  >{\raggedleft\arraybackslash}p{(\linewidth - 16\tabcolsep) * \real{0.0909}}
  >{\raggedleft\arraybackslash}p{(\linewidth - 16\tabcolsep) * \real{0.0998}}
  >{\raggedleft\arraybackslash}p{(\linewidth - 16\tabcolsep) * \real{0.0998}}
  >{\raggedleft\arraybackslash}p{(\linewidth - 16\tabcolsep) * \real{0.0998}}
  >{\raggedleft\arraybackslash}p{(\linewidth - 16\tabcolsep) * \real{0.0953}}
  >{\raggedleft\arraybackslash}p{(\linewidth - 16\tabcolsep) * \real{0.0976}}
  >{\raggedleft\arraybackslash}p{(\linewidth - 16\tabcolsep) * \real{0.1020}}@{}}
\toprule\noalign{}
\begin{minipage}[b]{\linewidth}\raggedright
Source
\end{minipage} & \begin{minipage}[b]{\linewidth}\raggedleft
\emph{E}ρ², 1 replicate
\end{minipage} & \begin{minipage}[b]{\linewidth}\raggedleft
\emph{E}ρ², 20 replicates
\end{minipage} & \begin{minipage}[b]{\linewidth}\raggedleft
Replicates for .80
\end{minipage} & \begin{minipage}[b]{\linewidth}\raggedleft
Replicates for .90
\end{minipage} & \begin{minipage}[b]{\linewidth}\raggedleft
Geometric mean \emph{SD} ratio
\end{minipage} & \begin{minipage}[b]{\linewidth}\raggedleft
Minimum \emph{SD} ratio
\end{minipage} & \begin{minipage}[b]{\linewidth}\raggedleft
Maximum \emph{SD} ratio
\end{minipage} & \begin{minipage}[b]{\linewidth}\raggedleft
Composite \emph{SD} ratio
\end{minipage} \\
\midrule\noalign{}
Real students & .13 & .75 & 27 & 59 & & & & \\
Llama 3.1 8B & .13 & .75 & 28 & 62 & 0.93 & 0.70 & 1.30 & 0.81 \\
Qwen2.5 72B & .46 & .94 & 5 & 11 & 0.39 & 0.16 & 0.56 & 0.42 \\
Llama 3.3 70B & .83 & .99 & 1 & 2 & 0.22 & 0.08 & 0.36 & 0.25 \\
Phi-4 & .44 & .94 & 6 & 12 & 0.43 & 0.33 & 0.57 & 0.34 \\
DeepSeek-V3 & .46 & .94 & 5 & 11 & 0.39 & 0.32 & 0.48 & 0.41 \\
Gemma 3 27B & .66 & .97 & 3 & 5 & 0.30 & 0.13 & 0.49 & 0.25 \\
gpt-oss-120b & .59 & .97 & 3 & 7 & 0.33 & 0.22 & 0.51 & 0.30 \\
Mistral Small 4 & .48 & .95 & 5 & 10 & 0.56 & 0.41 & 0.81 & 0.44 \\
Gemma 4 31B & .91 & .99 & 1 & 1 & 0.22 & 0.17 & 0.31 & 0.19 \\
Nemotron 3.5 Lightning & .18 & .82 & 18 & 41 & 0.77 & 0.62 & 1.00 &
0.94 \\
Granite 4.2 8B & .13 & .75 & 27 & 60 & 0.37 & 0.24 & 0.61 & 0.41 \\
GLM-5.3 Flash & .71 & .98 & 2 & 4 & 0.29 & 0.23 & 0.38 & 0.23 \\
MiMo V2.6 Pro & .63 & .97 & 3 & 6 & 0.35 & 0.27 & 0.49 & 0.35 \\
DeepSeek-V4.1 Flash & .61 & .97 & 3 & 6 & 0.38 & 0.30 & 0.49 & 0.40 \\
Inkling 2 Mini & .73 & .98 & 2 & 4 & 0.30 & 0.26 & 0.41 & 0.25 \\
Hy4 Flash & .77 & .99 & 2 & 3 & 0.28 & 0.21 & 0.36 & 0.26 \\
Qwen4 35B-A3B & .81 & .99 & 1 & 3 & 0.33 & 0.22 & 0.49 & 0.36 \\
GPT-4o mini & .61 & .97 & 3 & 6 & 0.39 & 0.24 & 0.63 & 0.21 \\
Claude Haiku 4.5 & .89 & .99 & 1 & 2 & 0.24 & 0.19 & 0.29 & 0.22 \\
Gemini 3 Flash & .80 & .99 & 1 & 3 & 0.27 & 0.14 & 0.40 & 0.25 \\
Gemini 3.5 Flash-Lite & .88 & .99 & 1 & 2 & 0.24 & 0.12 & 0.33 & 0.21 \\
GPT-6 Luna & .82 & .99 & 1 & 2 & 0.20 & 0.14 & 0.35 & 0.16 \\
Claude Haiku 5.5 & .89 & .99 & 1 & 2 & 0.22 & 0.15 & 0.30 & 0.18 \\
\bottomrule\noalign{}
\end{tabular}
\par}

\emph{Note.} \emph{E}ρ² = G coefficient of an LLM's own profile means
(the LLM treated as fixed), with replicates as the only random facet and
the 24 items fixed, so that the D coefficient equals it; for real
students, students within demographic cells. \emph{SD} ratio = simulated
pooled within-profile \emph{SD} divided by the real pooled within-cell
\emph{SD} of the item (Grades 4--9 cells with complete demographic
records); composite = the same ratio for the mean of the 24 standardized
items.

}

\widetablehere{\scriptsize\setlength{\tabcolsep}{3pt}}{

\textbf{Table~S5.4}

\emph{Within-Profile Standard Deviation Ratio of Each Item}

{\centering
\begin{tabular}{@{}
  >{\raggedright\arraybackslash}p{(\linewidth - 48\tabcolsep) * \real{0.1872}}
  >{\raggedleft\arraybackslash}p{(\linewidth - 48\tabcolsep) * \real{0.0339}}
  >{\raggedleft\arraybackslash}p{(\linewidth - 48\tabcolsep) * \real{0.0339}}
  >{\raggedleft\arraybackslash}p{(\linewidth - 48\tabcolsep) * \real{0.0339}}
  >{\raggedleft\arraybackslash}p{(\linewidth - 48\tabcolsep) * \real{0.0339}}
  >{\raggedleft\arraybackslash}p{(\linewidth - 48\tabcolsep) * \real{0.0339}}
  >{\raggedleft\arraybackslash}p{(\linewidth - 48\tabcolsep) * \real{0.0339}}
  >{\raggedleft\arraybackslash}p{(\linewidth - 48\tabcolsep) * \real{0.0339}}
  >{\raggedleft\arraybackslash}p{(\linewidth - 48\tabcolsep) * \real{0.0339}}
  >{\raggedleft\arraybackslash}p{(\linewidth - 48\tabcolsep) * \real{0.0339}}
  >{\raggedleft\arraybackslash}p{(\linewidth - 48\tabcolsep) * \real{0.0339}}
  >{\raggedleft\arraybackslash}p{(\linewidth - 48\tabcolsep) * \real{0.0339}}
  >{\raggedleft\arraybackslash}p{(\linewidth - 48\tabcolsep) * \real{0.0339}}
  >{\raggedleft\arraybackslash}p{(\linewidth - 48\tabcolsep) * \real{0.0339}}
  >{\raggedleft\arraybackslash}p{(\linewidth - 48\tabcolsep) * \real{0.0339}}
  >{\raggedleft\arraybackslash}p{(\linewidth - 48\tabcolsep) * \real{0.0339}}
  >{\raggedleft\arraybackslash}p{(\linewidth - 48\tabcolsep) * \real{0.0339}}
  >{\raggedleft\arraybackslash}p{(\linewidth - 48\tabcolsep) * \real{0.0339}}
  >{\raggedleft\arraybackslash}p{(\linewidth - 48\tabcolsep) * \real{0.0339}}
  >{\raggedleft\arraybackslash}p{(\linewidth - 48\tabcolsep) * \real{0.0339}}
  >{\raggedleft\arraybackslash}p{(\linewidth - 48\tabcolsep) * \real{0.0339}}
  >{\raggedleft\arraybackslash}p{(\linewidth - 48\tabcolsep) * \real{0.0339}}
  >{\raggedleft\arraybackslash}p{(\linewidth - 48\tabcolsep) * \real{0.0339}}
  >{\raggedleft\arraybackslash}p{(\linewidth - 48\tabcolsep) * \real{0.0339}}
  >{\raggedleft\arraybackslash}p{(\linewidth - 48\tabcolsep) * \real{0.0339}}@{}}
\toprule\noalign{}
\begin{minipage}[b]{\linewidth}\raggedright
LLM
\end{minipage} & \begin{minipage}[b]{\linewidth}\raggedleft
AE1
\end{minipage} & \begin{minipage}[b]{\linewidth}\raggedleft
AE2
\end{minipage} & \begin{minipage}[b]{\linewidth}\raggedleft
AE3
\end{minipage} & \begin{minipage}[b]{\linewidth}\raggedleft
AE4
\end{minipage} & \begin{minipage}[b]{\linewidth}\raggedleft
AE5
\end{minipage} & \begin{minipage}[b]{\linewidth}\raggedleft
BC1
\end{minipage} & \begin{minipage}[b]{\linewidth}\raggedleft
BC2
\end{minipage} & \begin{minipage}[b]{\linewidth}\raggedleft
BC3
\end{minipage} & \begin{minipage}[b]{\linewidth}\raggedleft
BP1
\end{minipage} & \begin{minipage}[b]{\linewidth}\raggedleft
BP2
\end{minipage} & \begin{minipage}[b]{\linewidth}\raggedleft
BP3
\end{minipage} & \begin{minipage}[b]{\linewidth}\raggedleft
BP4
\end{minipage} & \begin{minipage}[b]{\linewidth}\raggedleft
BP5
\end{minipage} & \begin{minipage}[b]{\linewidth}\raggedleft
CE1
\end{minipage} & \begin{minipage}[b]{\linewidth}\raggedleft
CE2
\end{minipage} & \begin{minipage}[b]{\linewidth}\raggedleft
CE3
\end{minipage} & \begin{minipage}[b]{\linewidth}\raggedleft
CE4
\end{minipage} & \begin{minipage}[b]{\linewidth}\raggedleft
CE5
\end{minipage} & \begin{minipage}[b]{\linewidth}\raggedleft
CE6
\end{minipage} & \begin{minipage}[b]{\linewidth}\raggedleft
CE7
\end{minipage} & \begin{minipage}[b]{\linewidth}\raggedleft
CE8
\end{minipage} & \begin{minipage}[b]{\linewidth}\raggedleft
DE1
\end{minipage} & \begin{minipage}[b]{\linewidth}\raggedleft
DE2
\end{minipage} & \begin{minipage}[b]{\linewidth}\raggedleft
DE3
\end{minipage} \\
\midrule\noalign{}
Llama 3.1 8B & 0.75 & 0.74 & 0.91 & 0.88 & 0.92 & 0.74 & 1.07 & 1.02 &
0.89 & 0.70 & 0.99 & 0.72 & 1.25 & 1.24 & 1.30 & 1.08 & 0.83 & 0.79 &
1.10 & 0.99 & 0.91 & 1.06 & 0.92 & 0.97 \\
Qwen2.5 72B & 0.35 & 0.43 & 0.56 & 0.46 & 0.44 & 0.43 & 0.43 & 0.31 &
0.47 & 0.44 & 0.43 & 0.45 & 0.52 & 0.32 & 0.47 & 0.38 & 0.45 & 0.39 &
0.36 & 0.43 & 0.36 & 0.35 & 0.32 & 0.16 \\
Llama 3.3 70B & 0.13 & 0.26 & 0.22 & 0.28 & 0.23 & 0.19 & 0.19 & 0.25 &
0.14 & 0.20 & 0.26 & 0.29 & 0.08 & 0.25 & 0.16 & 0.29 & 0.24 & 0.34 &
0.12 & 0.25 & 0.36 & 0.21 & 0.30 & 0.31 \\
Phi-4 & 0.35 & 0.40 & 0.47 & 0.47 & 0.41 & 0.46 & 0.44 & 0.57 & 0.45 &
0.40 & 0.45 & 0.51 & 0.51 & 0.44 & 0.52 & 0.39 & 0.37 & 0.35 & 0.41 &
0.45 & 0.38 & 0.33 & 0.39 & 0.40 \\
DeepSeek-V3 & 0.32 & 0.38 & 0.39 & 0.40 & 0.39 & 0.45 & 0.46 & 0.48 &
0.36 & 0.32 & 0.34 & 0.47 & 0.34 & 0.32 & 0.48 & 0.36 & 0.38 & 0.44 &
0.39 & 0.48 & 0.36 & 0.33 & 0.34 & 0.36 \\
Gemma 3 27B & 0.23 & 0.32 & 0.25 & 0.35 & 0.36 & 0.30 & 0.30 & 0.44 &
0.18 & 0.23 & 0.31 & 0.40 & 0.13 & 0.33 & 0.49 & 0.27 & 0.42 & 0.29 &
0.37 & 0.32 & 0.20 & 0.26 & 0.30 & 0.38 \\
gpt-oss-120b & 0.38 & 0.34 & 0.35 & 0.40 & 0.36 & 0.38 & 0.39 & 0.51 &
0.37 & 0.36 & 0.35 & 0.43 & 0.37 & 0.28 & 0.31 & 0.25 & 0.32 & 0.32 &
0.30 & 0.35 & 0.28 & 0.23 & 0.22 & 0.32 \\
Mistral Small 4 & 0.51 & 0.51 & 0.48 & 0.59 & 0.61 & 0.60 & 0.62 & 0.79
& 0.56 & 0.42 & 0.48 & 0.57 & 0.81 & 0.63 & 0.61 & 0.48 & 0.55 & 0.41 &
0.55 & 0.51 & 0.50 & 0.56 & 0.60 & 0.64 \\
Gemma 4 31B & 0.23 & 0.24 & 0.21 & 0.24 & 0.27 & 0.21 & 0.24 & 0.21 &
0.30 & 0.21 & 0.21 & 0.27 & 0.20 & 0.18 & 0.27 & 0.17 & 0.19 & 0.17 &
0.20 & 0.25 & 0.18 & 0.23 & 0.27 & 0.31 \\
Nemotron 3.5 Lightning & 0.80 & 0.77 & 0.86 & 0.91 & 0.90 & 0.89 & 0.85
& 1.00 & 0.79 & 0.69 & 0.63 & 0.87 & 0.88 & 0.80 & 0.77 & 0.66 & 0.72 &
0.64 & 0.66 & 0.69 & 0.62 & 0.80 & 0.65 & 0.81 \\
Granite 4.2 8B & 0.45 & 0.34 & 0.39 & 0.44 & 0.37 & 0.48 & 0.59 & 0.61 &
0.38 & 0.31 & 0.52 & 0.32 & 0.40 & 0.34 & 0.36 & 0.32 & 0.30 & 0.24 &
0.33 & 0.25 & 0.24 & 0.40 & 0.36 & 0.57 \\
GLM-5.3 Flash & 0.32 & 0.27 & 0.28 & 0.32 & 0.27 & 0.32 & 0.26 & 0.34 &
0.29 & 0.27 & 0.23 & 0.38 & 0.31 & 0.31 & 0.32 & 0.26 & 0.27 & 0.25 &
0.27 & 0.27 & 0.23 & 0.33 & 0.32 & 0.33 \\
MiMo V2.6 Pro & 0.36 & 0.32 & 0.32 & 0.36 & 0.37 & 0.37 & 0.41 & 0.49 &
0.37 & 0.29 & 0.30 & 0.33 & 0.43 & 0.35 & 0.46 & 0.33 & 0.33 & 0.29 &
0.34 & 0.35 & 0.31 & 0.32 & 0.27 & 0.35 \\
DeepSeek-V4.1 Flash & 0.40 & 0.39 & 0.37 & 0.44 & 0.41 & 0.40 & 0.40 &
0.49 & 0.42 & 0.34 & 0.35 & 0.44 & 0.42 & 0.36 & 0.37 & 0.33 & 0.32 &
0.30 & 0.32 & 0.33 & 0.30 & 0.40 & 0.41 & 0.44 \\
Inkling 2 Mini & 0.29 & 0.30 & 0.29 & 0.31 & 0.31 & 0.31 & 0.29 & 0.41 &
0.32 & 0.31 & 0.34 & 0.35 & 0.26 & 0.29 & 0.32 & 0.26 & 0.28 & 0.26 &
0.26 & 0.29 & 0.27 & 0.32 & 0.32 & 0.35 \\
Hy4 Flash & 0.27 & 0.32 & 0.30 & 0.34 & 0.36 & 0.23 & 0.21 & 0.36 & 0.35
& 0.26 & 0.27 & 0.34 & 0.33 & 0.25 & 0.31 & 0.22 & 0.29 & 0.25 & 0.24 &
0.23 & 0.27 & 0.27 & 0.31 & 0.34 \\
Qwen4 35B-A3B & 0.33 & 0.35 & 0.32 & 0.36 & 0.34 & 0.36 & 0.36 & 0.49 &
0.37 & 0.26 & 0.30 & 0.31 & 0.30 & 0.33 & 0.36 & 0.32 & 0.31 & 0.22 &
0.30 & 0.34 & 0.27 & 0.37 & 0.36 & 0.41 \\
GPT-4o mini & 0.26 & 0.46 & 0.47 & 0.43 & 0.49 & 0.53 & 0.48 & 0.63 &
0.43 & 0.39 & 0.47 & 0.51 & 0.30 & 0.31 & 0.41 & 0.34 & 0.35 & 0.39 &
0.40 & 0.38 & 0.32 & 0.26 & 0.24 & 0.36 \\
Claude Haiku 4.5 & 0.25 & 0.25 & 0.23 & 0.25 & 0.28 & 0.25 & 0.25 & 0.28
& 0.27 & 0.23 & 0.21 & 0.26 & 0.20 & 0.19 & 0.27 & 0.24 & 0.20 & 0.20 &
0.23 & 0.25 & 0.23 & 0.23 & 0.29 & 0.24 \\
Gemini 3 Flash & 0.34 & 0.27 & 0.29 & 0.30 & 0.26 & 0.29 & 0.26 & 0.14 &
0.32 & 0.27 & 0.27 & 0.40 & 0.33 & 0.26 & 0.28 & 0.25 & 0.25 & 0.26 &
0.27 & 0.21 & 0.20 & 0.28 & 0.28 & 0.31 \\
Gemini 3.5 Flash-Lite & 0.28 & 0.26 & 0.28 & 0.27 & 0.27 & 0.33 & 0.29 &
0.27 & 0.26 & 0.23 & 0.23 & 0.25 & 0.12 & 0.20 & 0.21 & 0.22 & 0.29 &
0.21 & 0.22 & 0.25 & 0.20 & 0.26 & 0.27 & 0.29 \\
GPT-6 Luna & 0.19 & 0.18 & 0.17 & 0.24 & 0.20 & 0.22 & 0.28 & 0.35 &
0.19 & 0.19 & 0.22 & 0.24 & 0.20 & 0.16 & 0.23 & 0.19 & 0.15 & 0.17 &
0.21 & 0.21 & 0.14 & 0.15 & 0.16 & 0.28 \\
Claude Haiku 5.5 & 0.15 & 0.23 & 0.15 & 0.22 & 0.26 & 0.29 & 0.28 & 0.30
& 0.26 & 0.23 & 0.21 & 0.22 & 0.23 & 0.19 & 0.23 & 0.22 & 0.18 & 0.19 &
0.21 & 0.20 & 0.19 & 0.23 & 0.26 & 0.30 \\
\bottomrule\noalign{}
\end{tabular}
\par}

\emph{Note.} Simulated pooled within-profile \emph{SD} divided by the
real pooled within-cell \emph{SD} of the item; 1 = the real students'
dispersion.

}

\portraittablehere{\small}{

\textbf{Table~S5.5}

\emph{Variance Components of Real Students Grouped by the Simulated
Profiles}

{\centering
\begin{tabular}{@{}
  >{\raggedright\arraybackslash}p{(\linewidth - 4\tabcolsep) * \real{0.5094}}
  >{\raggedleft\arraybackslash}p{(\linewidth - 4\tabcolsep) * \real{0.2453}}
  >{\raggedleft\arraybackslash}p{(\linewidth - 4\tabcolsep) * \real{0.2453}}@{}}
\toprule\noalign{}
\begin{minipage}[b]{\linewidth}\raggedright
Component
\end{minipage} & \begin{minipage}[b]{\linewidth}\raggedleft
Profiles
\end{minipage} & \begin{minipage}[b]{\linewidth}\raggedleft
Profiles and classrooms
\end{minipage} \\
\midrule\noalign{}
Profile & 0.048 (5.0) & 0.022 (2.3) \\
Classroom & & 0.038 (3.9) \\
Student & 0.296 (30.7) & 0.276 (28.9) \\
Item & 0.000 (0.0) & 0.000 (0.0) \\
Profile × item & 0.016 (1.7) & 0.008 (0.8) \\
Classroom × item & & 0.023 (2.4) \\
Student × item, residual & 0.603 (62.6) & 0.588 (61.6) \\
\bottomrule\noalign{}
\end{tabular}
\par}

\emph{Note.} Variance (percentage of the total) of standardized item
scores of the real students in Grades 4--9 with known gender and lunch
status, grouped by the profiles of grade × gender × lunch status ×
subject (REML with BOBYQA): students nested in profiles, as replicates
are in the simulated design, and profiles crossed with classrooms (a
classroom has one grade and subject but students of both genders and
lunch statuses). For comparison, the profiles of Grades 4--9 account for
a median of 16.0\% of the simulated item variance (range 1.0\% to
38.8\%; REML components of each LLM).

}

\portraittablehere{\small}{

\textbf{Table~S5.6}

\emph{D Studies for Profile Means on Fewer Items}

{\centering
\begin{tabular}{@{}
  >{\raggedleft\arraybackslash}p{(\linewidth - 12\tabcolsep) * \real{0.0976}}
  >{\raggedleft\arraybackslash}p{(\linewidth - 12\tabcolsep) * \real{0.1504}}
  >{\raggedleft\arraybackslash}p{(\linewidth - 12\tabcolsep) * \real{0.1504}}
  >{\raggedleft\arraybackslash}p{(\linewidth - 12\tabcolsep) * \real{0.1504}}
  >{\raggedleft\arraybackslash}p{(\linewidth - 12\tabcolsep) * \real{0.1504}}
  >{\raggedleft\arraybackslash}p{(\linewidth - 12\tabcolsep) * \real{0.1504}}
  >{\raggedleft\arraybackslash}p{(\linewidth - 12\tabcolsep) * \real{0.1504}}@{}}
\toprule\noalign{}
\begin{minipage}[b]{\linewidth}\raggedleft
Items
\end{minipage} & \begin{minipage}[b]{\linewidth}\raggedleft
Fixed items, 1 LLM
\end{minipage} & \begin{minipage}[b]{\linewidth}\raggedleft
Fixed items, 3 LLMs
\end{minipage} & \begin{minipage}[b]{\linewidth}\raggedleft
Fixed items, 23 LLMs
\end{minipage} & \begin{minipage}[b]{\linewidth}\raggedleft
Random items, 1 LLM
\end{minipage} & \begin{minipage}[b]{\linewidth}\raggedleft
Random items, 3 LLMs
\end{minipage} & \begin{minipage}[b]{\linewidth}\raggedleft
Random items, 23 LLMs
\end{minipage} \\
\midrule\noalign{}
1 & .57 / .20 & .80 / .42 & .97 / .85 & .41 / .11 & .58 / .20 & .70 /
.29 \\
3 & .62 / .20 & .83 / .43 & .97 / .85 & .55 / .16 & .74 / .31 & .86 /
.52 \\
5 & .64 / .21 & .84 / .44 & .98 / .86 & .59 / .18 & .78 / .35 & .91 /
.62 \\
8 & .65 / .21 & .85 / .44 & .98 / .86 & .62 / .19 & .81 / .38 & .93 /
.69 \\
24 & .66 / .21 & .85 / .44 & .98 / .86 & .65 / .20 & .84 / .42 & .96 /
.79 \\
\bottomrule\noalign{}
\end{tabular}
\par}

\emph{Note.} Each cell gives \emph{E}ρ² / Φ of profile means with 20
replicates per profile. \emph{E}ρ² = G (generalizability) coefficient,
for relative decisions; Φ = D (dependability) coefficient, for absolute
decisions. Pooled design of Table~5 (LLMs and replicates as random
facets). Fixed items are the given items of a scale or subscale
(universe-score variance \(\sigma^2_C + \sigma^2_{CI}/n_I\), with the
variance components averaged over the 24 items of all five dimensions);
random items are a sample from a domain of items, so that the profile ×
item component counts as error for both coefficients and the item
component for Φ. 24 fixed items reproduce Panel B of Table~5. Table~S5.7
gives the same coefficients within each dimension.

}

\widetablehere{\scriptsize\setlength{\tabcolsep}{3pt}}{

\textbf{Table~S5.7}

\emph{Variance Components and D Studies Within Each Dimension}

\emph{Panel A: Variance components (percentage of the dimension's
total)}

{\centering
\begin{tabular}{@{}
  >{\raggedright\arraybackslash}p{(\linewidth - 22\tabcolsep) * \real{0.2029}}
  >{\raggedleft\arraybackslash}p{(\linewidth - 22\tabcolsep) * \real{0.0164}}
  >{\raggedleft\arraybackslash}p{(\linewidth - 22\tabcolsep) * \real{0.0393}}
  >{\raggedleft\arraybackslash}p{(\linewidth - 22\tabcolsep) * \real{0.0851}}
  >{\raggedleft\arraybackslash}p{(\linewidth - 22\tabcolsep) * \real{0.0851}}
  >{\raggedleft\arraybackslash}p{(\linewidth - 22\tabcolsep) * \real{0.0851}}
  >{\raggedleft\arraybackslash}p{(\linewidth - 22\tabcolsep) * \real{0.0769}}
  >{\raggedleft\arraybackslash}p{(\linewidth - 22\tabcolsep) * \real{0.0851}}
  >{\raggedleft\arraybackslash}p{(\linewidth - 22\tabcolsep) * \real{0.0769}}
  >{\raggedleft\arraybackslash}p{(\linewidth - 22\tabcolsep) * \real{0.0769}}
  >{\raggedleft\arraybackslash}p{(\linewidth - 22\tabcolsep) * \real{0.0851}}
  >{\raggedleft\arraybackslash}p{(\linewidth - 22\tabcolsep) * \real{0.0851}}@{}}
\toprule\noalign{}
\begin{minipage}[b]{\linewidth}\raggedright
Dimension
\end{minipage} & \begin{minipage}[b]{\linewidth}\raggedleft
\(n_I\)
\end{minipage} & \begin{minipage}[b]{\linewidth}\raggedleft
Total
\end{minipage} & \begin{minipage}[b]{\linewidth}\raggedleft
LLM (\emph{L})
\end{minipage} & \begin{minipage}[b]{\linewidth}\raggedleft
Profile (\emph{C})
\end{minipage} & \begin{minipage}[b]{\linewidth}\raggedleft
Item (\emph{I})
\end{minipage} & \begin{minipage}[b]{\linewidth}\raggedleft
\emph{LC}
\end{minipage} & \begin{minipage}[b]{\linewidth}\raggedleft
\emph{LI}
\end{minipage} & \begin{minipage}[b]{\linewidth}\raggedleft
\emph{CI}
\end{minipage} & \begin{minipage}[b]{\linewidth}\raggedleft
\emph{LCI}
\end{minipage} & \begin{minipage}[b]{\linewidth}\raggedleft
\emph{R:LC}
\end{minipage} & \begin{minipage}[b]{\linewidth}\raggedleft
\emph{RI:LC, e}
\end{minipage} \\
\midrule\noalign{}
Affective Engagement (AE) & 5 & 0.578 & 0.142 (24.5) & 0.113 (19.5) &
0.068 (11.7) & 0.037 (6.4) & 0.038 (6.5) & 0.010 (1.7) & 0.014 (2.4) &
0.080 (13.9) & 0.077 (13.3) \\
Compliance (BC) & 3 & 0.484 & 0.158 (32.5) & 0.045 (9.4) & 0.006 (1.3) &
0.025 (5.2) & 0.041 (8.5) & 0.001 (0.3) & 0.015 (3.0) & 0.073 (15.2) &
0.119 (24.7) \\
Participation (BP) & 5 & 0.571 & 0.210 (36.8) & 0.053 (9.2) & 0.044
(7.7) & 0.027 (4.8) & 0.057 (10.0) & 0.007 (1.2) & 0.017 (2.9) & 0.058
(10.1) & 0.099 (17.3) \\
Cognitive Engagement (CE) & 8 & 0.477 & 0.195 (40.9) & 0.036 (7.6) &
0.025 (5.3) & 0.022 (4.7) & 0.042 (8.8) & 0.002 (0.5) & 0.009 (1.9) &
0.075 (15.8) & 0.070 (14.6) \\
Disengagement (DE) & 3 & 0.420 & 0.113 (27.0) & 0.064 (15.2) & 0.006
(1.5) & 0.034 (8.0) & 0.038 (9.1) & 0.000 (0.0) & 0.010 (2.5) & 0.063
(15.1) & 0.090 (21.5) \\
All five (Table~5) & 24 & 0.563 & 0.152 (27.0) & 0.047 (8.3) & 0.085
(15.1) & 0.021 (3.8) & 0.064 (11.3) & 0.018 (3.2) & 0.020 (3.5) & 0.045
(8.0) & 0.112 (19.9) \\
\bottomrule\noalign{}
\end{tabular}
\par}

\emph{Panel B: Profile means with 20 replicates per profile (}E\emph{ρ²
/ Φ)}

{\centering
\begin{tabular}{@{}
  >{\raggedright\arraybackslash}p{(\linewidth - 12\tabcolsep) * \real{0.3584}}
  >{\raggedleft\arraybackslash}p{(\linewidth - 12\tabcolsep) * \real{0.1069}}
  >{\raggedleft\arraybackslash}p{(\linewidth - 12\tabcolsep) * \real{0.1069}}
  >{\raggedleft\arraybackslash}p{(\linewidth - 12\tabcolsep) * \real{0.1069}}
  >{\raggedleft\arraybackslash}p{(\linewidth - 12\tabcolsep) * \real{0.1069}}
  >{\raggedleft\arraybackslash}p{(\linewidth - 12\tabcolsep) * \real{0.1069}}
  >{\raggedleft\arraybackslash}p{(\linewidth - 12\tabcolsep) * \real{0.1069}}@{}}
\toprule\noalign{}
\begin{minipage}[b]{\linewidth}\raggedright
Dimension
\end{minipage} & \begin{minipage}[b]{\linewidth}\raggedleft
The subscale (fixed), 1 LLM
\end{minipage} & \begin{minipage}[b]{\linewidth}\raggedleft
The subscale (fixed), 3 LLMs
\end{minipage} & \begin{minipage}[b]{\linewidth}\raggedleft
The subscale (fixed), 23 LLMs
\end{minipage} & \begin{minipage}[b]{\linewidth}\raggedleft
One random item, 1 LLM
\end{minipage} & \begin{minipage}[b]{\linewidth}\raggedleft
One random item, 3 LLMs
\end{minipage} & \begin{minipage}[b]{\linewidth}\raggedleft
One random item, 23 LLMs
\end{minipage} \\
\midrule\noalign{}
Affective Engagement (AE) & .72 / .37 & .88 / .64 & .98 / .93 & .62 /
.26 & .79 / .42 & .90 / .56 \\
Compliance (BC) & .56 / .18 & .79 / .40 & .97 / .84 & .47 / .15 & .72 /
.33 & .93 / .71 \\
Participation (BP) & .61 / .17 & .82 / .39 & .97 / .83 & .47 / .12 & .69
/ .25 & .85 / .45 \\
Cognitive Engagement (CE) & .57 / .14 & .80 / .32 & .97 / .79 & .47 /
.11 & .70 / .23 & .90 / .48 \\
Disengagement (DE) & .60 / .28 & .82 / .53 & .97 / .90 & .55 / .23 & .79
/ .46 & .96 / .80 \\
All five (Table~S5.6) & .66 / .21 & .85 / .44 & .98 / .86 & .41 / .11 &
.58 / .20 & .70 / .29 \\
\bottomrule\noalign{}
\end{tabular}
\par}

\emph{Note.} REML estimates of the design of Table~5 (23 LLMs × 180
profiles × 20 replicates) on the items of one dimension at a time; these
are the variance components of a multivariate G study with the five
dimensions as fixed levels (Brennan, 2001), without the covariance
components between dimensions. The pooled design of Table~5 mixes the
dimensions and their two response scales, so its item and profile × item
components include differences between dimensions. Item scores are
standardized on the real students' item means and \emph{SD}s, with
Disengagement items reverse-scored. In Panel B, the subscale = all items
of the dimension, treated as fixed (\(n_I\) = 5, 3, 5, 8, and 3; 24 for
all items); one random item = a single item drawn from the dimension's
items (from all 24 in the last row), so that the profile × item
component counts as error for both coefficients and the item component
for Φ. \emph{E}ρ² = G (generalizability) coefficient, for relative
decisions; Φ = D (dependability) coefficient, for absolute decisions.

}

\subsection{S6. Semantic Similarity and Item
Correlations}\label{s6.-semantic-similarity-and-item-correlations}

Tables~S6.1 to S6.4 report the MRQAP regressions of each source's 276
item correlations on each semantic predictor; Tables~S6.5 to S6.7
decompose the associations by pair type; Table~S6.8 summarizes the
regressions across LLMs for the predictors with and without the stem,
and Table~S6.9 tests the associations within pairs of factors.

\portraittablehere{\small}{

\textbf{Table~S6.1}

\emph{MRQAP Regressions on Raw Embedding Cosine}

{\centering
\begin{tabular}{@{}
  >{\raggedright\arraybackslash}p{(\linewidth - 16\tabcolsep) * \real{0.3097}}
  >{\raggedleft\arraybackslash}p{(\linewidth - 16\tabcolsep) * \real{0.0531}}
  >{\raggedleft\arraybackslash}p{(\linewidth - 16\tabcolsep) * \real{0.0914}}
  >{\raggedleft\arraybackslash}p{(\linewidth - 16\tabcolsep) * \real{0.0914}}
  >{\raggedleft\arraybackslash}p{(\linewidth - 16\tabcolsep) * \real{0.0914}}
  >{\raggedleft\arraybackslash}p{(\linewidth - 16\tabcolsep) * \real{0.1003}}
  >{\raggedleft\arraybackslash}p{(\linewidth - 16\tabcolsep) * \real{0.1003}}
  >{\raggedleft\arraybackslash}p{(\linewidth - 16\tabcolsep) * \real{0.0767}}
  >{\raggedleft\arraybackslash}p{(\linewidth - 16\tabcolsep) * \real{0.0855}}@{}}
\toprule\noalign{}
\begin{minipage}[b]{\linewidth}\raggedright
Source
\end{minipage} & \begin{minipage}[b]{\linewidth}\raggedleft
\emph{r}
\end{minipage} & \begin{minipage}[b]{\linewidth}\raggedleft
\emph{sr} beyond real \emph{r}
\end{minipage} & \begin{minipage}[b]{\linewidth}\raggedleft
Δ\emph{R}² beyond real \emph{r}
\end{minipage} & \begin{minipage}[b]{\linewidth}\raggedleft
\(p_{\text{QAP}}\) beyond real \emph{r}
\end{minipage} & \begin{minipage}[b]{\linewidth}\raggedleft
\emph{sr} with polarity
\end{minipage} & \begin{minipage}[b]{\linewidth}\raggedleft
\(p_{\text{QAP}}\) with polarity
\end{minipage} & \begin{minipage}[b]{\linewidth}\raggedleft
\emph{sr} with scale
\end{minipage} & \begin{minipage}[b]{\linewidth}\raggedleft
\(p_{\text{QAP}}\) with scale
\end{minipage} \\
\midrule\noalign{}
Real students & .471 & & & & .153 & \textless{} .001 & & \\
Llama 3.1 8B & .563 & .203 & .041 & \textless{} .001 & .177 &
\textless{} .001 & .090 & .096 \\
Qwen2.5 72B & .368 & −.082 & .007 & .020 & −.038 & .324 & −.058 &
.100 \\
Llama 3.3 70B & .410 & .017 & .000 & .698 & .002 & .970 & .032 & .480 \\
Phi-4 & .525 & .112 & .013 & .002 & .128 & \textless{} .001 & .061 &
.134 \\
DeepSeek-V3 & .445 & −.011 & .000 & .667 & .037 & .123 & −.007 & .800 \\
Gemma 3 27B & .459 & .073 & .005 & .182 & .103 & .079 & .059 & .301 \\
gpt-oss-120b & .549 & .138 & .019 & \textless{} .001 & .139 &
\textless{} .001 & .036 & .215 \\
Mistral Small 4 & .444 & .008 & .000 & .846 & .016 & .695 & −.017 &
.688 \\
Gemma 4 31B & .530 & .110 & .012 & \textless{} .001 & .104 & .001 & .056
& .074 \\
Nemotron 3.5 Lightning & .445 & −.008 & .000 & .790 & .060 & .006 &
−.015 & .618 \\
Granite 4.2 8B & .462 & .047 & .002 & .345 & .080 & .148 & .084 &
.086 \\
GLM-5.3 Flash & .501 & .062 & .004 & .005 & .071 & .002 & .037 & .109 \\
MiMo V2.6 Pro & .477 & .029 & .001 & .273 & .067 & .006 & .023 & .388 \\
DeepSeek-V4.1 Flash & .464 & .014 & .000 & .565 & .046 & .044 & .010 &
.676 \\
Inkling 2 Mini & .514 & .091 & .008 & .003 & .089 & .004 & .081 &
.009 \\
Hy4 Flash & .435 & −.009 & .000 & .774 & .056 & .046 & .006 & .863 \\
Qwen4 35B-A3B & .440 & −.019 & .000 & .417 & .044 & .006 & −.025 &
.284 \\
GPT-4o mini & .502 & .159 & .025 & .002 & .123 & .018 & .139 & .007 \\
Claude Haiku 4.5 & .461 & .032 & .001 & .394 & .070 & .077 & .039 &
.310 \\
Gemini 3 Flash & .424 & −.037 & .001 & .070 & .022 & .181 & −.011 &
.584 \\
Gemini 3.5 Flash-Lite & .406 & −.057 & .003 & .015 & −.004 & .865 &
−.032 & .165 \\
GPT-6 Luna & .598 & .245 & .060 & \textless{} .001 & .252 & \textless{}
.001 & .158 & \textless{} .001 \\
Claude Haiku 5.5 & .442 & −.018 & .000 & .406 & .032 & .055 & −.014 &
.508 \\
\bottomrule\noalign{}
\end{tabular}
\par}

\emph{Note.} \emph{r} = zero-order correlation between the predictor and
the item correlations across the 276 item pairs. Beyond real \emph{r} =
semipartial correlation (\emph{sr}) and increment in \emph{R}² of the
predictor when the real students' item correlations are controlled; with
polarity = controlling jointly for the real correlations and the keying
polarity of the pair (for real students, polarity only); with scale =
controlling jointly for the real correlations and whether the two items
share a response scale (the 5-point or the 7-point block).
\(p_{\text{QAP}}\) = two-sided double semi-partialing MRQAP test with
4,999 item permutations (smallest attainable \emph{p} = .0002). The
predictor includes the stem shared by all items; Table~S6.8 reports the
predictors without it.

}

\portraittablehere{\small}{

\textbf{Table~S6.2}

\emph{MRQAP Regressions on Polarity-Keyed Embedding Cosine}

{\centering
\begin{tabular}{@{}
  >{\raggedright\arraybackslash}p{(\linewidth - 16\tabcolsep) * \real{0.3097}}
  >{\raggedleft\arraybackslash}p{(\linewidth - 16\tabcolsep) * \real{0.0531}}
  >{\raggedleft\arraybackslash}p{(\linewidth - 16\tabcolsep) * \real{0.0914}}
  >{\raggedleft\arraybackslash}p{(\linewidth - 16\tabcolsep) * \real{0.0914}}
  >{\raggedleft\arraybackslash}p{(\linewidth - 16\tabcolsep) * \real{0.0914}}
  >{\raggedleft\arraybackslash}p{(\linewidth - 16\tabcolsep) * \real{0.1003}}
  >{\raggedleft\arraybackslash}p{(\linewidth - 16\tabcolsep) * \real{0.1003}}
  >{\raggedleft\arraybackslash}p{(\linewidth - 16\tabcolsep) * \real{0.0767}}
  >{\raggedleft\arraybackslash}p{(\linewidth - 16\tabcolsep) * \real{0.0855}}@{}}
\toprule\noalign{}
\begin{minipage}[b]{\linewidth}\raggedright
Source
\end{minipage} & \begin{minipage}[b]{\linewidth}\raggedleft
\emph{r}
\end{minipage} & \begin{minipage}[b]{\linewidth}\raggedleft
\emph{sr} beyond real \emph{r}
\end{minipage} & \begin{minipage}[b]{\linewidth}\raggedleft
Δ\emph{R}² beyond real \emph{r}
\end{minipage} & \begin{minipage}[b]{\linewidth}\raggedleft
\(p_{\text{QAP}}\) beyond real \emph{r}
\end{minipage} & \begin{minipage}[b]{\linewidth}\raggedleft
\emph{sr} with polarity
\end{minipage} & \begin{minipage}[b]{\linewidth}\raggedleft
\(p_{\text{QAP}}\) with polarity
\end{minipage} & \begin{minipage}[b]{\linewidth}\raggedleft
\emph{sr} with scale
\end{minipage} & \begin{minipage}[b]{\linewidth}\raggedleft
\(p_{\text{QAP}}\) with scale
\end{minipage} \\
\midrule\noalign{}
Real students & .960 & & & & .138 & \textless{} .001 & & \\
Llama 3.1 8B & .776 & −.026 & .001 & .603 & .196 & \textless{} .001 &
.039 & .475 \\
Qwen2.5 72B & .930 & .116 & .013 & .001 & .001 & .978 & .103 & .003 \\
Llama 3.3 70B & .802 & −.008 & .000 & .862 & .089 & .036 & −.014 &
.748 \\
Phi-4 & .887 & .067 & .005 & .062 & .149 & \textless{} .001 & .101 &
.010 \\
DeepSeek-V3 & .964 & .136 & .019 & \textless{} .001 & .064 & .003 & .138
& \textless{} .001 \\
\end{tabular}
\par}

\emph{Note.} Columns and tests as in Table~S6.1.

}

\portraittablehere{\small}{

\textbf{Table~S6.3}

\emph{MRQAP Regressions on SurveyBot3000 Predicted Correlations}

{\centering
\begin{tabular}{@{}
  >{\raggedright\arraybackslash}p{(\linewidth - 16\tabcolsep) * \real{0.3097}}
  >{\raggedleft\arraybackslash}p{(\linewidth - 16\tabcolsep) * \real{0.0531}}
  >{\raggedleft\arraybackslash}p{(\linewidth - 16\tabcolsep) * \real{0.0914}}
  >{\raggedleft\arraybackslash}p{(\linewidth - 16\tabcolsep) * \real{0.0914}}
  >{\raggedleft\arraybackslash}p{(\linewidth - 16\tabcolsep) * \real{0.0914}}
  >{\raggedleft\arraybackslash}p{(\linewidth - 16\tabcolsep) * \real{0.1003}}
  >{\raggedleft\arraybackslash}p{(\linewidth - 16\tabcolsep) * \real{0.1003}}
  >{\raggedleft\arraybackslash}p{(\linewidth - 16\tabcolsep) * \real{0.0767}}
  >{\raggedleft\arraybackslash}p{(\linewidth - 16\tabcolsep) * \real{0.0855}}@{}}
\toprule\noalign{}
\begin{minipage}[b]{\linewidth}\raggedright
Source
\end{minipage} & \begin{minipage}[b]{\linewidth}\raggedleft
\emph{r}
\end{minipage} & \begin{minipage}[b]{\linewidth}\raggedleft
\emph{sr} beyond real \emph{r}
\end{minipage} & \begin{minipage}[b]{\linewidth}\raggedleft
Δ\emph{R}² beyond real \emph{r}
\end{minipage} & \begin{minipage}[b]{\linewidth}\raggedleft
\(p_{\text{QAP}}\) beyond real \emph{r}
\end{minipage} & \begin{minipage}[b]{\linewidth}\raggedleft
\emph{sr} with polarity
\end{minipage} & \begin{minipage}[b]{\linewidth}\raggedleft
\(p_{\text{QAP}}\) with polarity
\end{minipage} & \begin{minipage}[b]{\linewidth}\raggedleft
\emph{sr} with scale
\end{minipage} & \begin{minipage}[b]{\linewidth}\raggedleft
\(p_{\text{QAP}}\) with scale
\end{minipage} \\
\midrule\noalign{}
Real students & .640 & & & & .151 & \textless{} .001 & & \\
Llama 3.1 8B & .653 & .170 & .029 & .001 & .147 & .003 & .108 & .019 \\
Qwen2.5 72B & .532 & −.086 & .007 & .008 & −.052 & .109 & −.072 &
.018 \\
Llama 3.3 70B & .486 & −.064 & .004 & .113 & −.080 & .056 & −.060 &
.129 \\
Phi-4 & .704 & .162 & .026 & \textless{} .001 & .174 & \textless{} .001
& .136 & \textless{} .001 \\
DeepSeek-V3 & .618 & .000 & .000 & \textgreater{} .999 & .037 & .072 &
.003 & .898 \\
\end{tabular}
\par}

\emph{Note.} Columns and tests as in Table~S6.1.

}

\portraittablehere{\small}{

\textbf{Table~S6.4}

\emph{MRQAP Regressions on NLI Entailment Minus Contradiction}

{\centering
\begin{tabular}{@{}
  >{\raggedright\arraybackslash}p{(\linewidth - 16\tabcolsep) * \real{0.3107}}
  >{\raggedleft\arraybackslash}p{(\linewidth - 16\tabcolsep) * \real{0.0533}}
  >{\raggedleft\arraybackslash}p{(\linewidth - 16\tabcolsep) * \real{0.0917}}
  >{\raggedleft\arraybackslash}p{(\linewidth - 16\tabcolsep) * \real{0.0917}}
  >{\raggedleft\arraybackslash}p{(\linewidth - 16\tabcolsep) * \real{0.0917}}
  >{\raggedleft\arraybackslash}p{(\linewidth - 16\tabcolsep) * \real{0.1006}}
  >{\raggedleft\arraybackslash}p{(\linewidth - 16\tabcolsep) * \real{0.1006}}
  >{\raggedleft\arraybackslash}p{(\linewidth - 16\tabcolsep) * \real{0.0769}}
  >{\raggedleft\arraybackslash}p{(\linewidth - 16\tabcolsep) * \real{0.0828}}@{}}
\toprule\noalign{}
\begin{minipage}[b]{\linewidth}\raggedright
Source
\end{minipage} & \begin{minipage}[b]{\linewidth}\raggedleft
\emph{r}
\end{minipage} & \begin{minipage}[b]{\linewidth}\raggedleft
\emph{sr} beyond real \emph{r}
\end{minipage} & \begin{minipage}[b]{\linewidth}\raggedleft
Δ\emph{R}² beyond real \emph{r}
\end{minipage} & \begin{minipage}[b]{\linewidth}\raggedleft
\(p_{\text{QAP}}\) beyond real \emph{r}
\end{minipage} & \begin{minipage}[b]{\linewidth}\raggedleft
\emph{sr} with polarity
\end{minipage} & \begin{minipage}[b]{\linewidth}\raggedleft
\(p_{\text{QAP}}\) with polarity
\end{minipage} & \begin{minipage}[b]{\linewidth}\raggedleft
\emph{sr} with scale
\end{minipage} & \begin{minipage}[b]{\linewidth}\raggedleft
\(p_{\text{QAP}}\) with scale
\end{minipage} \\
\midrule\noalign{}
Real students & .587 & & & & .100 & \textless{} .001 & & \\
Llama 3.1 8B & .524 & .055 & .003 & .193 & .044 & .299 & .032 & .452 \\
Qwen2.5 72B & .539 & −.011 & .000 & .695 & .003 & .914 & −.006 & .840 \\
Llama 3.3 70B & .419 & −.089 & .008 & .021 & −.095 & .013 & −.087 &
.022 \\
Phi-4 & .556 & .031 & .001 & .332 & .033 & .286 & .020 & .544 \\
DeepSeek-V3 & .564 & −.002 & .000 & .915 & .012 & .504 & −.001 & .950 \\
\end{tabular}
\par}

\emph{Note.} Columns and tests as in Table~S6.1.

}

\portraittablehere{\small}{

\textbf{Table~S6.5}

\emph{Semantic Predictors and Item Correlations for the 54 Same-Factor
Pairs}

{\centering
\begin{tabular}{@{}
  >{\raggedright\arraybackslash}p{(\linewidth - 14\tabcolsep) * \real{0.2830}}
  >{\raggedleft\arraybackslash}p{(\linewidth - 14\tabcolsep) * \real{0.0647}}
  >{\raggedleft\arraybackslash}p{(\linewidth - 14\tabcolsep) * \real{0.0782}}
  >{\raggedleft\arraybackslash}p{(\linewidth - 14\tabcolsep) * \real{0.0782}}
  >{\raggedleft\arraybackslash}p{(\linewidth - 14\tabcolsep) * \real{0.1779}}
  >{\raggedleft\arraybackslash}p{(\linewidth - 14\tabcolsep) * \real{0.1779}}
  >{\raggedleft\arraybackslash}p{(\linewidth - 14\tabcolsep) * \real{0.0701}}
  >{\raggedleft\arraybackslash}p{(\linewidth - 14\tabcolsep) * \real{0.0701}}@{}}
\toprule\noalign{}
\begin{minipage}[b]{\linewidth}\raggedright
Source
\end{minipage} & \begin{minipage}[b]{\linewidth}\raggedleft
Mean item \emph{r}
\end{minipage} & \begin{minipage}[b]{\linewidth}\raggedleft
Cosine \emph{r}
\end{minipage} & \begin{minipage}[b]{\linewidth}\raggedleft
Cosine \emph{sr}
\end{minipage} & \begin{minipage}[b]{\linewidth}\raggedleft
SurveyBot3000 \emph{r}
\end{minipage} & \begin{minipage}[b]{\linewidth}\raggedleft
SurveyBot3000 \emph{sr}
\end{minipage} & \begin{minipage}[b]{\linewidth}\raggedleft
NLI \emph{r}
\end{minipage} & \begin{minipage}[b]{\linewidth}\raggedleft
NLI \emph{sr}
\end{minipage} \\
\midrule\noalign{}
Real students & .46 & .589 & & .707 & & .319 & \\
Llama 3.1 8B & .49 & .344 & .334 & .220 & .186 & −.002 & −.045 \\
Qwen2.5 72B & .63 & .256 & .158 & .054 & −.141 & .049 & −.022 \\
Llama 3.3 70B & .56 & .273 & .120 & .079 & −.187 & .006 & −.094 \\
Phi-4 & .52 & −.028 & −.172 & .114 & −.026 & .069 & .010 \\
DeepSeek-V3 & .64 & .191 & −.048 & .059 & −.306 & .156 & .033 \\
Gemma 3 27B & .57 & −.078 & −.128 & −.123 & −.217 & −.267 & −.297 \\
\end{tabular}
\par}

\emph{Note.} \emph{r} = correlation between the predictor and the item
correlations across the pairs of this type; \emph{sr} = semipartial
correlation, the correlation of the simulated item correlations with the
predictor's residual on the real students' item correlations. Within one
pair type, raw and polarity-keyed cosines are identical or exact
negatives, so one cosine column is shown.

}

\portraittablehere{\small}{

\textbf{Table~S6.6}

\emph{Semantic Predictors and Item Correlations for the 159 Cross-Factor
Same-Key Pairs}

{\centering
\begin{tabular}{@{}
  >{\raggedright\arraybackslash}p{(\linewidth - 14\tabcolsep) * \real{0.2830}}
  >{\raggedleft\arraybackslash}p{(\linewidth - 14\tabcolsep) * \real{0.0647}}
  >{\raggedleft\arraybackslash}p{(\linewidth - 14\tabcolsep) * \real{0.0782}}
  >{\raggedleft\arraybackslash}p{(\linewidth - 14\tabcolsep) * \real{0.0782}}
  >{\raggedleft\arraybackslash}p{(\linewidth - 14\tabcolsep) * \real{0.1779}}
  >{\raggedleft\arraybackslash}p{(\linewidth - 14\tabcolsep) * \real{0.1779}}
  >{\raggedleft\arraybackslash}p{(\linewidth - 14\tabcolsep) * \real{0.0701}}
  >{\raggedleft\arraybackslash}p{(\linewidth - 14\tabcolsep) * \real{0.0701}}@{}}
\toprule\noalign{}
\begin{minipage}[b]{\linewidth}\raggedright
Source
\end{minipage} & \begin{minipage}[b]{\linewidth}\raggedleft
Mean item \emph{r}
\end{minipage} & \begin{minipage}[b]{\linewidth}\raggedleft
Cosine \emph{r}
\end{minipage} & \begin{minipage}[b]{\linewidth}\raggedleft
Cosine \emph{sr}
\end{minipage} & \begin{minipage}[b]{\linewidth}\raggedleft
SurveyBot3000 \emph{r}
\end{minipage} & \begin{minipage}[b]{\linewidth}\raggedleft
SurveyBot3000 \emph{sr}
\end{minipage} & \begin{minipage}[b]{\linewidth}\raggedleft
NLI \emph{r}
\end{minipage} & \begin{minipage}[b]{\linewidth}\raggedleft
NLI \emph{sr}
\end{minipage} \\
\midrule\noalign{}
Real students & .35 & .299 & & .377 & & .286 & \\
Llama 3.1 8B & .22 & .366 & .256 & .324 & .184 & .260 & .150 \\
Qwen2.5 72B & .49 & −.111 & −.263 & −.164 & −.368 & .142 & .009 \\
Llama 3.3 70B & .37 & .236 & .080 & .064 & −.148 & −.062 & −.224 \\
Phi-4 & .28 & .607 & .494 & .577 & .439 & .264 & .140 \\
DeepSeek-V3 & .47 & .394 & .242 & .399 & .208 & .241 & .088 \\
Gemma 3 27B & .32 & .218 & .196 & .066 & .029 & −.057 & −.090 \\
\end{tabular}
\par}

\emph{Note.} Columns as in Table~S6.5.

}

\portraittablehere{\small}{

\textbf{Table~S6.7}

\emph{Semantic Predictors and Item Correlations for the 63 Opposite-Key
Pairs}

{\centering
\begin{tabular}{@{}
  >{\raggedright\arraybackslash}p{(\linewidth - 14\tabcolsep) * \real{0.2830}}
  >{\raggedleft\arraybackslash}p{(\linewidth - 14\tabcolsep) * \real{0.0647}}
  >{\raggedleft\arraybackslash}p{(\linewidth - 14\tabcolsep) * \real{0.0782}}
  >{\raggedleft\arraybackslash}p{(\linewidth - 14\tabcolsep) * \real{0.0782}}
  >{\raggedleft\arraybackslash}p{(\linewidth - 14\tabcolsep) * \real{0.1779}}
  >{\raggedleft\arraybackslash}p{(\linewidth - 14\tabcolsep) * \real{0.1779}}
  >{\raggedleft\arraybackslash}p{(\linewidth - 14\tabcolsep) * \real{0.0701}}
  >{\raggedleft\arraybackslash}p{(\linewidth - 14\tabcolsep) * \real{0.0701}}@{}}
\toprule\noalign{}
\begin{minipage}[b]{\linewidth}\raggedright
Source
\end{minipage} & \begin{minipage}[b]{\linewidth}\raggedleft
Mean item \emph{r}
\end{minipage} & \begin{minipage}[b]{\linewidth}\raggedleft
Cosine \emph{r}
\end{minipage} & \begin{minipage}[b]{\linewidth}\raggedleft
Cosine \emph{sr}
\end{minipage} & \begin{minipage}[b]{\linewidth}\raggedleft
SurveyBot3000 \emph{r}
\end{minipage} & \begin{minipage}[b]{\linewidth}\raggedleft
SurveyBot3000 \emph{sr}
\end{minipage} & \begin{minipage}[b]{\linewidth}\raggedleft
NLI \emph{r}
\end{minipage} & \begin{minipage}[b]{\linewidth}\raggedleft
NLI \emph{sr}
\end{minipage} \\
\midrule\noalign{}
Real students & −.28 & .208 & & .060 & & .312 & \\
Llama 3.1 8B & −.12 & −.039 & −.111 & .495 & .476 & .237 & .139 \\
Qwen2.5 72B & −.31 & −.217 & −.262 & .176 & .166 & .103 & .047 \\
Llama 3.3 70B & −.48 & −.472 & −.551 & −.056 & −.075 & .060 & −.043 \\
Phi-4 & −.19 & −.087 & −.110 & .729 & .724 & .167 & .143 \\
DeepSeek-V3 & −.45 & −.246 & −.347 & .235 & .208 & .114 & −.026 \\
Gemma 3 27B & −.19 & .279 & .231 & .417 & .402 & .369 & .305 \\
\end{tabular}
\par}

\emph{Note.} Columns as in Table~S6.5.

}

\portraittablehere{\small}{

\textbf{Table~S6.8}

\emph{MRQAP Regressions Across the 23 LLMs, With and Without the Stem}

{\centering
\begin{tabular}{@{}
  >{\raggedright\arraybackslash}p{(\linewidth - 14\tabcolsep) * \real{0.3497}}
  >{\raggedleft\arraybackslash}p{(\linewidth - 14\tabcolsep) * \real{0.0784}}
  >{\raggedleft\arraybackslash}p{(\linewidth - 14\tabcolsep) * \real{0.1013}}
  >{\raggedleft\arraybackslash}p{(\linewidth - 14\tabcolsep) * \real{0.0915}}
  >{\raggedleft\arraybackslash}p{(\linewidth - 14\tabcolsep) * \real{0.1111}}
  >{\raggedleft\arraybackslash}p{(\linewidth - 14\tabcolsep) * \real{0.0915}}
  >{\raggedleft\arraybackslash}p{(\linewidth - 14\tabcolsep) * \real{0.0850}}
  >{\raggedleft\arraybackslash}p{(\linewidth - 14\tabcolsep) * \real{0.0915}}@{}}
\toprule\noalign{}
\begin{minipage}[b]{\linewidth}\raggedright
Predictor
\end{minipage} & \begin{minipage}[b]{\linewidth}\raggedleft
Mean \emph{r}
\end{minipage} & \begin{minipage}[b]{\linewidth}\raggedleft
Mean \emph{sr} beyond real \emph{r}
\end{minipage} & \begin{minipage}[b]{\linewidth}\raggedleft
LLMs \(p_{\text{QAP}}\) \textless{} .05 (+ / −)
\end{minipage} & \begin{minipage}[b]{\linewidth}\raggedleft
Mean \emph{sr} with polarity
\end{minipage} & \begin{minipage}[b]{\linewidth}\raggedleft
LLMs \(p_{\text{QAP}}\) \textless{} .05 (+ / −)
\end{minipage} & \begin{minipage}[b]{\linewidth}\raggedleft
Mean \emph{sr} with scale
\end{minipage} & \begin{minipage}[b]{\linewidth}\raggedleft
LLMs \(p_{\text{QAP}}\) \textless{} .05 (+ / −)
\end{minipage} \\
\midrule\noalign{}
Raw cosine & .472 & .048 & 8 / 2 & .073 & 13 / 0 & .032 & 3 / 0 \\
Keyed cosine & .899 & .081 & 12 / 0 & .090 & 18 / 0 & .093 & 15 / 0 \\
SurveyBot3000 & .622 & .049 & 9 / 2 & .067 & 13 / 0 & .040 & 9 / 2 \\
NLI & .532 & −.005 & 1 / 1 & .001 & 1 / 1 & −.009 & 0 / 1 \\
Raw cosine, no stem & .348 & .043 & 9 / 3 & .067 & 16 / 0 & .031 & 6 /
0 \\
Keyed cosine, no stem & .898 & .078 & 13 / 0 & .069 & 16 / 0 & .090 & 16
/ 0 \\
SurveyBot3000, no stem & .569 & .069 & 11 / 2 & .088 & 16 / 0 & .063 &
11 / 2 \\
\end{tabular}
\par}

\emph{Note.} Means across the 23 LLMs of the statistics of Tables~S6.1
to S6.4, for the predictors computed from the complete item texts (with
the stem) and from the item statements alone (without the stem). + / − =
numbers of LLMs with a statistically significant positive or negative
semipartial correlation (two-sided \(p_{\text{QAP}}\) \textless{} .05).

}

\widetablehere{\small}{

\textbf{Table~S6.9}

\emph{Semantic Predictors Within Pairs of Factors: Within-Factor
Permutation Tests}

{\centering
\begin{tabular}{@{}
  >{\raggedright\arraybackslash}p{(\linewidth - 18\tabcolsep) * \real{0.3117}}
  >{\raggedright\arraybackslash}p{(\linewidth - 18\tabcolsep) * \real{0.2316}}
  >{\raggedleft\arraybackslash}p{(\linewidth - 18\tabcolsep) * \real{0.0628}}
  >{\raggedleft\arraybackslash}p{(\linewidth - 18\tabcolsep) * \real{0.0563}}
  >{\raggedleft\arraybackslash}p{(\linewidth - 18\tabcolsep) * \real{0.0628}}
  >{\raggedleft\arraybackslash}p{(\linewidth - 18\tabcolsep) * \real{0.0563}}
  >{\raggedleft\arraybackslash}p{(\linewidth - 18\tabcolsep) * \real{0.0411}}
  >{\raggedleft\arraybackslash}p{(\linewidth - 18\tabcolsep) * \real{0.0714}}
  >{\raggedleft\arraybackslash}p{(\linewidth - 18\tabcolsep) * \real{0.0390}}
  >{\raggedleft\arraybackslash}p{(\linewidth - 18\tabcolsep) * \real{0.0671}}@{}}
\toprule\noalign{}
\begin{minipage}[b]{\linewidth}\raggedright
Pairs
\end{minipage} & \begin{minipage}[b]{\linewidth}\raggedright
Predictor
\end{minipage} & \begin{minipage}[b]{\linewidth}\raggedleft
Pairs of factors
\end{minipage} & \begin{minipage}[b]{\linewidth}\raggedleft
Mean \emph{sr}
\end{minipage} & \begin{minipage}[b]{\linewidth}\raggedleft
Mean partial \emph{r}
\end{minipage} & \begin{minipage}[b]{\linewidth}\raggedleft
LLMs with \emph{sr} \textgreater{} 0
\end{minipage} & \begin{minipage}[b]{\linewidth}\raggedleft
Null \emph{SD}
\end{minipage} & \begin{minipage}[b]{\linewidth}\raggedleft
Critical \textbar{}\emph{sr}\textbar{}
\end{minipage} & \begin{minipage}[b]{\linewidth}\raggedleft
\emph{p}
\end{minipage} & \begin{minipage}[b]{\linewidth}\raggedleft
\emph{p} (Holm)
\end{minipage} \\
\midrule\noalign{}
All (276) & Raw cosine & 15 & .041 & .143 & 22 & .016 & .044 & .007 &
.082 \\
& Keyed cosine & & .048 & .172 & 22 & .018 & .051 & .007 & .082 \\
& SurveyBot3000 & & .016 & .067 & 16 & .017 & .046 & .367 &
\textgreater{} .999 \\
& NLI & & .014 & .067 & 19 & .010 & .026 & .133 & \textgreater{} .999 \\
& Raw cosine, no stem & & .023 & .077 & 19 & .012 & .034 & .060 & \\
\end{tabular}
\par}

\emph{Note.} Mean \emph{sr} = mean across the 23 LLMs of the semipartial
correlation of the simulated item correlations with the predictor's
residual on the real item correlations and on indicators of the pairs of
factors (AE--AE to DE--DE); mean partial \emph{r} = the same with the
simulated correlations also residualized on these controls; LLMs with
\emph{sr} \textgreater{} 0 = number of the 23 LLMs with a positive
\emph{sr} (all LLMs' responses concern the same items and are compared
with the same real correlations, so these counts are not independent
replications). \emph{p} = two-sided test against 99,999 permutations of
the items within their factors, which keep every pair in its type and
pair of factors (and so its response scale), with double semi-partialing
(Dekker et al., 2007): each permuted residual was residualized again on
the controls, because the permutations keep it orthogonal to the pairs
of factors but not to the real correlations. Null \emph{SD} = \emph{SD}
of the statistic over the permutations (whose means, −.0001 to .0004,
show that residualizing on the pairs of factors centers them at 0).
Within a pair type, the keyed cosine equals the raw cosine or its
negative. \emph{p} (Holm) = \emph{p} adjusted by Holm's (1979) procedure
across the 13 tests of the predictors with the stem; critical
\textbar{}\emph{sr}\textbar{} = the absolute mean \emph{sr} at which
\emph{p} would have reached Holm's threshold for the smallest \emph{p}
(.05/13). Without the second residualization (single semi-partialing),
the null \emph{SD}s of the 13 tests were 25\% to 50\% larger, and no
test was statistically significant after Holm's correction (smallest
adjusted \emph{p} = .455).

}

\subsection{S7. Fidelity Profiles and Item-Level
Discrepancies}\label{s7.-fidelity-profiles-and-item-level-discrepancies}

Tables~S7.1 to S7.4 report the six discrepancies with their ceilings and
floors, the criterion scores and composites with 95\% bootstrap
confidence intervals, and the rank intervals; Tables~S7.5 to S7.7 report
the agreement among criteria, their split-half dependability, and the
variance shares of the item-level discrepancies, whose matrices are in
Tables~S7.8 to S7.11.

\widetablehere{\small}{

\textbf{Table~S7.1}

\emph{Discrepancies From Real Students, With the Sampling Ceilings and
Null Floors}

{\centering
\begin{tabular}{@{}
  >{\raggedright\arraybackslash}p{(\linewidth - 16\tabcolsep) * \real{0.2023}}
  >{\raggedleft\arraybackslash}p{(\linewidth - 16\tabcolsep) * \real{0.0751}}
  >{\raggedleft\arraybackslash}p{(\linewidth - 16\tabcolsep) * \real{0.0886}}
  >{\raggedleft\arraybackslash}p{(\linewidth - 16\tabcolsep) * \real{0.1098}}
  >{\raggedleft\arraybackslash}p{(\linewidth - 16\tabcolsep) * \real{0.0867}}
  >{\raggedleft\arraybackslash}p{(\linewidth - 16\tabcolsep) * \real{0.0886}}
  >{\raggedleft\arraybackslash}p{(\linewidth - 16\tabcolsep) * \real{0.1503}}
  >{\raggedright\arraybackslash}p{(\linewidth - 16\tabcolsep) * \real{0.1098}}
  >{\raggedleft\arraybackslash}p{(\linewidth - 16\tabcolsep) * \real{0.0886}}@{}}
\toprule\noalign{}
\begin{minipage}[b]{\linewidth}\raggedright
LLM
\end{minipage} & \begin{minipage}[b]{\linewidth}\raggedleft
Marginal (mean \textbar SMD\textbar)
\end{minipage} & \begin{minipage}[b]{\linewidth}\raggedleft
Dispersion (mean \textbar log \emph{SD} ratio\textbar)
\end{minipage} & \begin{minipage}[b]{\linewidth}\raggedleft
Correlational (SRMR)
\end{minipage} & \begin{minipage}[b]{\linewidth}\raggedleft
Structural (RMSD)
\end{minipage} & \begin{minipage}[b]{\linewidth}\raggedleft
Group differences (mean \textbar Δ\emph{d}\textbar)
\end{minipage} & \begin{minipage}[b]{\linewidth}\raggedleft
Distinguishability (AUC)
\end{minipage} & \begin{minipage}[b]{\linewidth}\raggedright
AUC 95\% CI
\end{minipage} & \begin{minipage}[b]{\linewidth}\raggedleft
Group differences on the real \emph{SD} scale (mean \textbar Δ\textbar)
\end{minipage} \\
\midrule\noalign{}
Llama 3.1 8B & 0.855 & 0.153 & .170 & .212 & 0.288 & .989 & {[}.987,
.992{]} & 0.273 \\
Qwen2.5 72B & 0.334 & 0.933 & .184 & .157 & 0.465 & .999 & {[}.998,
1.000{]} & 0.276 \\
Llama 3.3 70B & 0.349 & 1.519 & .287 & .284 & 0.580 & 1.000 & {[}1.000,
1.000{]} & 0.308 \\
Phi-4 & 0.444 & 0.856 & .124 & .147 & 0.482 & 1.000 & {[}.999, 1.000{]}
& 0.282 \\
DeepSeek-V3 & 0.290 & 0.954 & .175 & .136 & 0.342 & 1.000 & {[}.999,
1.000{]} & 0.201 \\
Gemma 3 27B & 1.222 & 1.210 & .170 & .192 & 0.395 & 1.000 & {[}1.000,
1.000{]} & 0.218 \\
gpt-oss-120b & 0.279 & 1.095 & .163 & .229 & 0.446 & 1.000 & {[}1.000,
1.000{]} & 0.256 \\
Mistral Small 4 & 0.806 & 0.584 & .120 & .129 & 0.340 & .997 & {[}.997,
.998{]} & 0.237 \\
Gemma 4 31B & 0.353 & 1.498 & .277 & .220 & 0.500 & 1.000 & {[}1.000,
1.000{]} & 0.241 \\
Nemotron 3.5 Lightning & 0.360 & 0.262 & .226 & .169 & 0.271 & .995 &
{[}.994, .996{]} & 0.251 \\
Granite 4.2 8B & 1.021 & 0.982 & .295 & .295 & 0.324 & 1.000 & {[}1.000,
1.000{]} & 0.240 \\
GLM-5.3 Flash & 0.283 & 1.241 & .156 & .153 & 0.351 & 1.000 & {[}1.000,
1.000{]} & 0.141 \\
MiMo V2.6 Pro & 0.468 & 1.057 & .188 & .154 & 0.348 & 1.000 & {[}.999,
1.000{]} & 0.156 \\
DeepSeek-V4.1 Flash & 0.474 & 0.971 & .217 & .168 & 0.375 & 1.000 &
{[}1.000, 1.000{]} & 0.197 \\
Inkling 2 Mini & 0.268 & 1.196 & .178 & .193 & 0.445 & 1.000 & {[}1.000,
1.000{]} & 0.230 \\
Hy4 Flash & 0.320 & 1.256 & .212 & .176 & 0.417 & 1.000 & {[}1.000,
1.000{]} & 0.147 \\
Qwen4 35B-A3B & 0.776 & 1.108 & .343 & .215 & 0.481 & 1.000 & {[}1.000,
1.000{]} & 0.243 \\
GPT-4o mini & 0.351 & 0.945 & .231 & .318 & 0.341 & 1.000 & {[}.999,
1.000{]} & 0.200 \\
Claude Haiku 4.5 & 0.443 & 1.431 & .322 & .201 & 0.549 & 1.000 &
{[}1.000, 1.000{]} & 0.269 \\
Gemini 3 Flash & 0.279 & 1.310 & .256 & .170 & 0.377 & 1.000 & {[}1.000,
1.000{]} & 0.165 \\
Gemini 3.5 Flash-Lite & 0.184 & 1.410 & .268 & .179 & 0.468 & 1.000 &
{[}1.000, 1.000{]} & 0.204 \\
GPT-6 Luna & 0.296 & 1.615 & .216 & .208 & 0.447 & 1.000 & {[}1.000,
1.000{]} & 0.137 \\
Claude Haiku 5.5 & 0.697 & 1.505 & .235 & .169 & 0.444 & 1.000 &
{[}1.000, 1.000{]} & 0.169 \\
Ceiling & 0.031 & 0.020 & .026 & .021 & 0.090 & .500 & & 0.089 \\
Floor & 0.650 & 0.185 & .367 & .691 & 0.231 & .985 & & 0.231 \\
\bottomrule\noalign{}
\end{tabular}
\par}

\emph{Note.} Ceiling = expected discrepancy between independent real
samples of the comparison sizes; floor = discrepancy of the null
generator (Table~2). Each criterion score is \emph{S} = 1 − (\emph{D} −
ceiling) / (floor − ceiling). The AUC confidence interval uses DeLong's
variance estimator for clustered data. Group differences on the real
\emph{SD} scale = the sensitivity version of the group-difference
criterion (Table~S7.5, Panel B): each simulated difference divided by
the real students' pooled \emph{SD} of the two groups, compared with the
real Cohen's \emph{d}; its floor is the same as that of the criterion.

}

\portraittablehere{\footnotesize}{

\textbf{Table~S7.2}

\emph{Criterion Scores With 95\% Bootstrap Confidence Intervals:
Marginal, Dispersion, Correlational, and Structural Fidelity}

{\centering
\begin{tabular}{@{}
  >{\raggedright\arraybackslash}p{(\linewidth - 8\tabcolsep) * \real{0.2425}}
  >{\raggedleft\arraybackslash}p{(\linewidth - 8\tabcolsep) * \real{0.2125}}
  >{\raggedleft\arraybackslash}p{(\linewidth - 8\tabcolsep) * \real{0.2125}}
  >{\raggedleft\arraybackslash}p{(\linewidth - 8\tabcolsep) * \real{0.1755}}
  >{\raggedleft\arraybackslash}p{(\linewidth - 8\tabcolsep) * \real{0.1570}}@{}}
\toprule\noalign{}
\begin{minipage}[b]{\linewidth}\raggedright
LLM
\end{minipage} & \begin{minipage}[b]{\linewidth}\raggedleft
Marginal
\end{minipage} & \begin{minipage}[b]{\linewidth}\raggedleft
Dispersion
\end{minipage} & \begin{minipage}[b]{\linewidth}\raggedleft
Correlational
\end{minipage} & \begin{minipage}[b]{\linewidth}\raggedleft
Structural
\end{minipage} \\
\midrule\noalign{}
Llama 3.1 8B & −0.33 {[}−0.41, −0.25{]} & 0.20 {[}0.12, 0.28{]} & 0.58
{[}0.54, 0.61{]} & 0.71 {[}0.69, 0.73{]} \\
Qwen2.5 72B & 0.51 {[}0.49, 0.53{]} & −4.54 {[}−4.62, −4.29{]} & 0.54
{[}0.47, 0.59{]} & 0.80 {[}0.78, 0.81{]} \\
Llama 3.3 70B & 0.49 {[}0.46, 0.51{]} & −8.10 {[}−8.89, −7.45{]} & 0.23
{[}0.16, 0.29{]} & 0.61 {[}0.54, 0.65{]} \\
Phi-4 & 0.33 {[}0.28, 0.38{]} & −4.07 {[}−4.16, −3.84{]} & 0.71 {[}0.65,
0.74{]} & 0.81 {[}0.79, 0.83{]} \\
DeepSeek-V3 & 0.58 {[}0.56, 0.60{]} & −4.67 {[}−4.87, −4.32{]} & 0.56
{[}0.49, 0.62{]} & 0.83 {[}0.81, 0.84{]} \\
Gemma 3 27B & −0.92 {[}−1.02, −0.83{]} & −6.22 {[}−6.37, −5.89{]} & 0.58
{[}0.54, 0.60{]} & 0.74 {[}0.71, 0.77{]} \\
gpt-oss-120b & 0.60 {[}0.57, 0.62{]} & −5.53 {[}−5.65, −5.22{]} & 0.60
{[}0.56, 0.62{]} & 0.69 {[}0.66, 0.71{]} \\
Mistral Small 4 & −0.25 {[}−0.36, −0.16{]} & −2.42 {[}−2.50, −2.17{]} &
0.72 {[}0.67, 0.76{]} & 0.84 {[}0.81, 0.86{]} \\
Gemma 4 31B & 0.48 {[}0.39, 0.55{]} & −7.97 {[}−8.23, −7.60{]} & 0.26
{[}0.21, 0.30{]} & 0.70 {[}0.67, 0.73{]} \\
Nemotron 3.5 Lightning & 0.47 {[}0.41, 0.52{]} & −0.46 {[}−0.59,
−0.21{]} & 0.41 {[}0.36, 0.46{]} & 0.78 {[}0.76, 0.79{]} \\
Granite 4.2 8B & −0.60 {[}−0.69, −0.51{]} & −4.84 {[}−4.95, −4.60{]} &
0.21 {[}0.17, 0.25{]} & 0.59 {[}0.56, 0.62{]} \\
GLM-5.3 Flash & 0.59 {[}0.53, 0.63{]} & −6.41 {[}−6.51, −6.17{]} & 0.62
{[}0.56, 0.65{]} & 0.80 {[}0.78, 0.82{]} \\
MiMo V2.6 Pro & 0.29 {[}0.20, 0.38{]} & −5.29 {[}−5.39, −5.02{]} & 0.52
{[}0.44, 0.57{]} & 0.80 {[}0.78, 0.82{]} \\
DeepSeek-V4.1 Flash & 0.28 {[}0.18, 0.37{]} & −4.77 {[}−4.86, −4.52{]} &
0.44 {[}0.38, 0.48{]} & 0.78 {[}0.76, 0.79{]} \\
Inkling 2 Mini & 0.62 {[}0.59, 0.65{]} & −6.14 {[}−6.23, −5.88{]} & 0.55
{[}0.50, 0.58{]} & 0.74 {[}0.70, 0.77{]} \\
Hy4 Flash & 0.53 {[}0.47, 0.58{]} & −6.50 {[}−6.62, −6.20{]} & 0.46
{[}0.37, 0.54{]} & 0.77 {[}0.74, 0.79{]} \\
Qwen4 35B-A3B & −0.20 {[}−0.34, −0.10{]} & −5.60 {[}−5.76, −5.28{]} &
0.07 {[}−0.03, 0.15{]} & 0.71 {[}0.69, 0.73{]} \\
GPT-4o mini & 0.48 {[}0.45, 0.51{]} & −4.61 {[}−4.69, −4.39{]} & 0.40
{[}0.35, 0.44{]} & 0.56 {[}0.53, 0.60{]} \\
Claude Haiku 4.5 & 0.34 {[}0.26, 0.40{]} & −7.56 {[}−7.77, −7.20{]} &
0.13 {[}0.04, 0.21{]} & 0.73 {[}0.65, 0.75{]} \\
Gemini 3 Flash & 0.60 {[}0.54, 0.65{]} & −6.83 {[}−7.13, −6.48{]} & 0.32
{[}0.22, 0.44{]} & 0.78 {[}0.75, 0.80{]} \\
Gemini 3.5 Flash-Lite & 0.75 {[}0.71, 0.77{]} & −7.44 {[}−7.68, −7.08{]}
& 0.29 {[}0.18, 0.39{]} & 0.76 {[}0.74, 0.78{]} \\
GPT-6 Luna & 0.57 {[}0.53, 0.60{]} & −8.68 {[}−8.91, −8.36{]} & 0.44
{[}0.37, 0.48{]} & 0.72 {[}0.63, 0.75{]} \\
Claude Haiku 5.5 & −0.07 {[}−0.18, 0.03{]} & −8.01 {[}−8.29, −7.62{]} &
0.39 {[}0.26, 0.48{]} & 0.78 {[}0.76, 0.80{]} \\
\bottomrule\noalign{}
\end{tabular}
\par}

\emph{Note.} 1 = real sampling ceiling; 0 = null floor. Intervals come
from 200 cluster-bootstrap resamples of classrooms and profiles.

}

\widetablehere{\small}{

\textbf{Table~S7.3}

\emph{Criterion Scores With 95\% Bootstrap Confidence Intervals: Group
Differences, Distinguishability, and Composites}

{\centering
\begin{tabular}{@{}
  >{\raggedright\arraybackslash}p{(\linewidth - 8\tabcolsep) * \real{0.2263}}
  >{\raggedleft\arraybackslash}p{(\linewidth - 8\tabcolsep) * \real{0.1983}}
  >{\raggedleft\arraybackslash}p{(\linewidth - 8\tabcolsep) * \real{0.2306}}
  >{\raggedleft\arraybackslash}p{(\linewidth - 8\tabcolsep) * \real{0.1983}}
  >{\raggedleft\arraybackslash}p{(\linewidth - 8\tabcolsep) * \real{0.1466}}@{}}
\toprule\noalign{}
\begin{minipage}[b]{\linewidth}\raggedright
LLM
\end{minipage} & \begin{minipage}[b]{\linewidth}\raggedleft
Group differences
\end{minipage} & \begin{minipage}[b]{\linewidth}\raggedleft
Distinguishability
\end{minipage} & \begin{minipage}[b]{\linewidth}\raggedleft
Mean score
\end{minipage} & \begin{minipage}[b]{\linewidth}\raggedleft
Floored mean
\end{minipage} \\
\midrule\noalign{}
Llama 3.1 8B & −0.41 {[}−1.10, −0.12{]} & −0.009 {[}−0.013, −0.004{]} &
0.12 {[}0.01, 0.17{]} & 0.25 {[}0.23, 0.26{]} \\
Qwen2.5 72B & −1.66 {[}−2.85, −0.97{]} & −0.029 {[}−0.030, −0.028{]} &
−0.73 {[}−0.91, −0.61{]} & 0.31 {[}0.29, 0.32{]} \\
Llama 3.3 70B & −2.48 {[}−3.79, −1.37{]} & −0.031 {[}−0.031, −0.031{]} &
−1.55 {[}−1.80, −1.33{]} & 0.22 {[}0.20, 0.23{]} \\
Phi-4 & −1.78 {[}−2.52, −0.89{]} & −0.030 {[}−0.030, −0.029{]} & −0.67
{[}−0.79, −0.52{]} & 0.31 {[}0.29, 0.32{]} \\
DeepSeek-V3 & −0.79 {[}−1.67, −0.28{]} & −0.030 {[}−0.030, −0.029{]} &
−0.59 {[}−0.71, −0.49{]} & 0.33 {[}0.31, 0.34{]} \\
Gemma 3 27B & −1.16 {[}−2.12, −0.69{]} & −0.031 {[}−0.031, −0.031{]} &
−1.17 {[}−1.33, −1.08{]} & 0.22 {[}0.21, 0.23{]} \\
gpt-oss-120b & −1.52 {[}−2.51, −0.79{]} & −0.031 {[}−0.031, −0.030{]} &
−0.87 {[}−1.02, −0.72{]} & 0.31 {[}0.30, 0.32{]} \\
Mistral Small 4 & −0.77 {[}−1.63, −0.34{]} & −0.025 {[}−0.027, −0.024{]}
& −0.32 {[}−0.45, −0.25{]} & 0.26 {[}0.25, 0.27{]} \\
Gemma 4 31B & −1.91 {[}−3.24, −1.45{]} & −0.031 {[}−0.031, −0.030{]} &
−1.41 {[}−1.62, −1.32{]} & 0.24 {[}0.22, 0.26{]} \\
Nemotron 3.5 Lightning & −0.28 {[}−1.03, −0.06{]} & −0.021 {[}−0.023,
−0.019{]} & 0.15 {[}0.03, 0.20{]} & 0.28 {[}0.26, 0.29{]} \\
Granite 4.2 8B & −0.66 {[}−1.31, −0.35{]} & −0.031 {[}−0.031, −0.031{]}
& −0.89 {[}−0.99, −0.81{]} & 0.13 {[}0.12, 0.14{]} \\
GLM-5.3 Flash & −0.85 {[}−1.88, −0.23{]} & −0.030 {[}−0.031, −0.030{]} &
−0.88 {[}−1.05, −0.77{]} & 0.34 {[}0.32, 0.35{]} \\
MiMo V2.6 Pro & −0.83 {[}−1.99, −0.13{]} & −0.030 {[}−0.030, −0.029{]} &
−0.76 {[}−0.95, −0.62{]} & 0.27 {[}0.24, 0.29{]} \\
DeepSeek-V4.1 Flash & −1.02 {[}−2.01, −0.35{]} & −0.030 {[}−0.031,
−0.030{]} & −0.72 {[}−0.89, −0.58{]} & 0.25 {[}0.22, 0.27{]} \\
Inkling 2 Mini & −1.52 {[}−2.48, −1.03{]} & −0.031 {[}−0.031, −0.030{]}
& −0.96 {[}−1.10, −0.87{]} & 0.32 {[}0.30, 0.33{]} \\
Hy4 Flash & −1.32 {[}−2.39, −0.45{]} & −0.031 {[}−0.031, −0.030{]} &
−1.02 {[}−1.20, −0.86{]} & 0.29 {[}0.27, 0.31{]} \\
Qwen4 35B-A3B & −1.77 {[}−3.08, −0.99{]} & −0.031 {[}−0.031, −0.031{]} &
−1.14 {[}−1.37, −0.96{]} & 0.13 {[}0.11, 0.15{]} \\
GPT-4o mini & −0.78 {[}−1.47, −0.28{]} & −0.030 {[}−0.030, −0.030{]} &
−0.66 {[}−0.76, −0.57{]} & 0.24 {[}0.23, 0.25{]} \\
Claude Haiku 4.5 & −2.25 {[}−3.78, −1.20{]} & −0.031 {[}−0.031,
−0.030{]} & −1.44 {[}−1.70, −1.22{]} & 0.20 {[}0.18, 0.22{]} \\
Gemini 3 Flash & −1.04 {[}−2.17, −0.37{]} & −0.030 {[}−0.031, −0.030{]}
& −1.03 {[}−1.22, −0.91{]} & 0.28 {[}0.27, 0.30{]} \\
Gemini 3.5 Flash-Lite & −1.68 {[}−2.97, −1.02{]} & −0.031 {[}−0.031,
−0.030{]} & −1.22 {[}−1.44, −1.09{]} & 0.30 {[}0.28, 0.32{]} \\
GPT-6 Luna & −1.53 {[}−2.62, −1.04{]} & −0.031 {[}−0.031, −0.031{]} &
−1.42 {[}−1.62, −1.31{]} & 0.29 {[}0.26, 0.30{]} \\
Claude Haiku 5.5 & −1.51 {[}−2.83, −0.78{]} & −0.031 {[}−0.031,
−0.031{]} & −1.41 {[}−1.65, −1.24{]} & 0.19 {[}0.17, 0.21{]} \\
\bottomrule\noalign{}
\end{tabular}
\par}

\emph{Note.} Distinguishability intervals add normal draws from the
clustered standard error of each AUC to the bootstrap. Mean score = mean
of the six criterion scores; floored mean = the same after truncating
negative scores at 0.

}

\widetablehere{\scriptsize}{

\textbf{Table~S7.4}

\emph{Ranks of the LLMs Under Each Criterion and Composite, With 95\%
Bootstrap Intervals}

{\centering
\begin{tabular}{@{}
  >{\raggedright\arraybackslash}p{(\linewidth - 18\tabcolsep) * \real{0.1810}}
  >{\raggedleft\arraybackslash}p{(\linewidth - 18\tabcolsep) * \real{0.0776}}
  >{\raggedleft\arraybackslash}p{(\linewidth - 18\tabcolsep) * \real{0.0776}}
  >{\raggedleft\arraybackslash}p{(\linewidth - 18\tabcolsep) * \real{0.0776}}
  >{\raggedleft\arraybackslash}p{(\linewidth - 18\tabcolsep) * \real{0.0793}}
  >{\raggedleft\arraybackslash}p{(\linewidth - 18\tabcolsep) * \real{0.0983}}
  >{\raggedleft\arraybackslash}p{(\linewidth - 18\tabcolsep) * \real{0.0776}}
  >{\raggedleft\arraybackslash}p{(\linewidth - 18\tabcolsep) * \real{0.0793}}
  >{\raggedleft\arraybackslash}p{(\linewidth - 18\tabcolsep) * \real{0.1345}}
  >{\raggedleft\arraybackslash}p{(\linewidth - 18\tabcolsep) * \real{0.1172}}@{}}
\toprule\noalign{}
\begin{minipage}[b]{\linewidth}\raggedright
LLM
\end{minipage} & \begin{minipage}[b]{\linewidth}\raggedleft
Mean score
\end{minipage} & \begin{minipage}[b]{\linewidth}\raggedleft
Floored mean
\end{minipage} & \begin{minipage}[b]{\linewidth}\raggedleft
Marginal
\end{minipage} & \begin{minipage}[b]{\linewidth}\raggedleft
Dispersion
\end{minipage} & \begin{minipage}[b]{\linewidth}\raggedleft
Correlational
\end{minipage} & \begin{minipage}[b]{\linewidth}\raggedleft
Structural
\end{minipage} & \begin{minipage}[b]{\linewidth}\raggedleft
Group differences
\end{minipage} & \begin{minipage}[b]{\linewidth}\raggedleft
Distinguishability
\end{minipage} & \begin{minipage}[b]{\linewidth}\raggedleft
Mean rank
\end{minipage} \\
\midrule\noalign{}
Llama 3.1 8B & 2 {[}1, 2{]} & 15 {[}13, 17{]} & 21 {[}21, 21{]} & 1
{[}1, 1{]} & 6 {[}3, 10{]} & 17 {[}14, 19{]} & 2 {[}1, 7{]} & 1 {[}1,
1{]} & 8.0 {[}7.2, 9.3{]} \\
Qwen2.5 72B & 8 {[}5, 10{]} & 6 {[}3, 8{]} & 9 {[}8, 11{]} & 5 {[}5,
7{]} & 9 {[}5, 11{]} & 6 {[}3, 8{]} & 17 {[}8, 22{]} & 4 {[}4, 6{]} &
8.3 {[}6.3, 9.7{]} \\
Llama 3.3 70B & 23 {[}19, 23{]} & 18 {[}17, 20{]} & 10 {[}9, 13{]} & 22
{[}19, 23{]} & 20 {[}18, 21{]} & 21 {[}21, 23{]} & 23 {[}16, 23{]} & 23
{[}20, 23{]} & 19.8 {[}18.7, 20.2{]} \\
Phi-4 & 6 {[}4, 8{]} & 5 {[}3, 9{]} & 15 {[}14, 17{]} & 4 {[}4, 4{]} & 2
{[}1, 2{]} & 3 {[}2, 9{]} & 20 {[}8, 22{]} & 5 {[}5, 8{]} & 8.2 {[}6.3,
9.2{]} \\
DeepSeek-V3 & 4 {[}4, 6{]} & 2 {[}1, 4{]} & 6 {[}4, 7{]} & 7 {[}5, 9{]}
& 7 {[}3, 10{]} & 2 {[}1, 3{]} & 6 {[}2, 12{]} & 7 {[}5, 9{]} & 5.8
{[}4.3, 6.7{]} \\
Gemma 3 27B & 17 {[}15, 18{]} & 19 {[}18, 20{]} & 23 {[}23, 23{]} & 14
{[}13, 15{]} & 5 {[}4, 10{]} & 13 {[}10, 16{]} & 11 {[}7, 16{]} & 19
{[}12, 23{]} & 14.2 {[}12.7, 15.8{]} \\
gpt-oss-120b & 10 {[}9, 13{]} & 4 {[}3, 6{]} & 4 {[}3, 7{]} & 11 {[}11,
12{]} & 4 {[}3, 7{]} & 20 {[}17, 20{]} & 15 {[}7, 20{]} & 13 {[}10,
19{]} & 11.2 {[}9.8, 12.5{]} \\
Mistral Small 4 & 3 {[}3, 3{]} & 13 {[}11, 15{]} & 20 {[}19, 20{]} & 3
{[}3, 3{]} & 1 {[}1, 2{]} & 1 {[}1, 2{]} & 4 {[}3, 13{]} & 3 {[}3, 3{]}
& 5.3 {[}5.2, 7.0{]} \\
Gemma 4 31B & 20 {[}19, 23{]} & 16 {[}14, 18{]} & 12 {[}9, 13{]} & 20
{[}20, 22{]} & 19 {[}17, 20{]} & 19 {[}15, 20{]} & 21 {[}17, 23{]} & 16
{[}11, 20{]} & 17.8 {[}16.2, 18.8{]} \\
Nemotron 3.5 Lightning & 1 {[}1, 2{]} & 11 {[}9, 12{]} & 13 {[}10, 13{]}
& 2 {[}2, 2{]} & 14 {[}11, 16{]} & 9 {[}6, 11{]} & 1 {[}1, 7{]} & 2
{[}2, 2{]} & 6.8 {[}5.8, 7.8{]} \\
Granite 4.2 8B & 12 {[}9, 15{]} & 22 {[}22, 23{]} & 22 {[}22, 22{]} & 9
{[}7, 9{]} & 21 {[}18, 22{]} & 22 {[}21, 23{]} & 3 {[}2, 13{]} & 22
{[}19, 23{]} & 16.5 {[}15.7, 18.0{]} \\
GLM-5.3 Flash & 11 {[}9, 13{]} & 1 {[}1, 2{]} & 5 {[}2, 7{]} & 15 {[}14,
16{]} & 3 {[}3, 6{]} & 4 {[}3, 9{]} & 8 {[}1, 14{]} & 10 {[}9, 16{]} &
7.5 {[}6.3, 9.5{]} \\
MiMo V2.6 Pro & 9 {[}5, 11{]} & 12 {[}9, 14{]} & 16 {[}14, 17{]} & 10
{[}10, 10{]} & 10 {[}6, 11{]} & 5 {[}3, 6{]} & 7 {[}1, 12{]} & 6 {[}4,
8{]} & 9.0 {[}7.3, 10.2{]} \\
DeepSeek-V4.1 Flash & 7 {[}5, 9{]} & 14 {[}12, 17{]} & 17 {[}15, 17{]} &
8 {[}7, 9{]} & 13 {[}11, 15{]} & 7 {[}7, 11{]} & 9 {[}4, 13{]} & 9 {[}7,
13{]} & 10.5 {[}9.5, 11.8{]} \\
Inkling 2 Mini & 13 {[}12, 15{]} & 3 {[}2, 6{]} & 2 {[}2, 3{]} & 13
{[}13, 14{]} & 8 {[}5, 10{]} & 14 {[}11, 17{]} & 14 {[}11, 22{]} & 12
{[}9, 18{]} & 10.5 {[}9.3, 12.0{]} \\
Hy4 Flash & 14 {[}11, 15{]} & 8 {[}5, 10{]} & 8 {[}5, 11{]} & 16 {[}15,
16{]} & 11 {[}10, 15{]} & 11 {[}7, 13{]} & 12 {[}5, 18{]} & 14 {[}10,
23{]} & 12.0 {[}10.5, 14.0{]} \\
Qwen4 35B-A3B & 16 {[}15, 18{]} & 23 {[}22, 23{]} & 19 {[}19, 20{]} & 12
{[}11, 12{]} & 23 {[}22, 23{]} & 18 {[}15, 20{]} & 19 {[}13, 22{]} & 18
{[}13, 22{]} & 18.2 {[}16.0, 19.0{]} \\
GPT-4o mini & 5 {[}4, 8{]} & 17 {[}13, 17{]} & 11 {[}9, 13{]} & 6 {[}5,
7{]} & 15 {[}11, 18{]} & 23 {[}22, 23{]} & 5 {[}2, 12{]} & 8 {[}5, 11{]}
& 11.3 {[}10.3, 12.5{]} \\
Claude Haiku 4.5 & 22 {[}19, 23{]} & 20 {[}19, 21{]} & 14 {[}14, 16{]} &
19 {[}18, 20{]} & 22 {[}21, 23{]} & 15 {[}13, 20{]} & 22 {[}18, 23{]} &
17 {[}11, 23{]} & 18.2 {[}16.8, 19.5{]} \\
Gemini 3 Flash & 15 {[}13, 16{]} & 10 {[}7, 12{]} & 3 {[}2, 8{]} & 17
{[}17, 17{]} & 17 {[}14, 19{]} & 10 {[}3, 13{]} & 10 {[}2, 15{]} & 11
{[}9, 19{]} & 11.3 {[}9.5, 13.2{]} \\
Gemini 3.5 Flash-Lite & 18 {[}16, 18{]} & 7 {[}3, 9{]} & 1 {[}1, 1{]} &
18 {[}18, 19{]} & 18 {[}16, 21{]} & 12 {[}10, 14{]} & 18 {[}10, 21{]} &
15 {[}11, 19{]} & 13.7 {[}12.0, 15.0{]} \\
GPT-6 Luna & 21 {[}19, 23{]} & 9 {[}7, 13{]} & 7 {[}4, 7{]} & 23 {[}22,
23{]} & 12 {[}11, 16{]} & 16 {[}14, 20{]} & 16 {[}10, 22{]} & 21 {[}19,
23{]} & 15.8 {[}15.0, 17.7{]} \\
Claude Haiku 5.5 & 19 {[}19, 23{]} & 21 {[}20, 21{]} & 18 {[}18, 18{]} &
21 {[}20, 22{]} & 16 {[}12, 17{]} & 8 {[}6, 11{]} & 13 {[}9, 21{]} & 20
{[}14, 22{]} & 16.0 {[}14.2, 17.5{]} \\
\bottomrule\noalign{}
\end{tabular}
\par}

\emph{Note.} 1 = closest to real students among the 23 LLMs. Mean rank =
mean of the six criterion ranks.

}

\portraittablehere{\small}{

\textbf{Table~S7.5}

\emph{Agreement Among the Six Criteria Across the 23 LLMs}

\emph{Panel A: Spearman rank correlations among the criteria}

{\centering
\begin{tabular}{@{}
  >{\raggedright\arraybackslash}p{(\linewidth - 10\tabcolsep) * \real{0.5494}}
  >{\raggedleft\arraybackslash}p{(\linewidth - 10\tabcolsep) * \real{0.1296}}
  >{\raggedleft\arraybackslash}p{(\linewidth - 10\tabcolsep) * \real{0.0802}}
  >{\raggedleft\arraybackslash}p{(\linewidth - 10\tabcolsep) * \real{0.0802}}
  >{\raggedleft\arraybackslash}p{(\linewidth - 10\tabcolsep) * \real{0.0802}}
  >{\raggedleft\arraybackslash}p{(\linewidth - 10\tabcolsep) * \real{0.0802}}@{}}
\toprule\noalign{}
\begin{minipage}[b]{\linewidth}\raggedright
Criterion
\end{minipage} & \begin{minipage}[b]{\linewidth}\raggedleft
1
\end{minipage} & \begin{minipage}[b]{\linewidth}\raggedleft
2
\end{minipage} & \begin{minipage}[b]{\linewidth}\raggedleft
3
\end{minipage} & \begin{minipage}[b]{\linewidth}\raggedleft
4
\end{minipage} & \begin{minipage}[b]{\linewidth}\raggedleft
5
\end{minipage} \\
\midrule\noalign{}
1. Marginal & & & & & \\
2. Dispersion & −.34 & & & & \\
3. Correlational & .04 & .48 & & & \\
4. Structural & .03 & .31 & .55 & & \\
5. Group differences & −.28 & .62 & .33 & .22 & \\
6. Distinguishability & .00 & .82 & .58 & .55 & .51 \\
\bottomrule\noalign{}
\end{tabular}
\par}

\emph{Panel B: Group differences standardized within each dataset or on
the real students' scale}

{\centering
\begin{tabular}{@{}
  >{\raggedright\arraybackslash}p{(\linewidth - 4\tabcolsep) * \real{0.6640}}
  >{\raggedleft\arraybackslash}p{(\linewidth - 4\tabcolsep) * \real{0.1787}}
  >{\raggedleft\arraybackslash}p{(\linewidth - 4\tabcolsep) * \real{0.1573}}@{}}
\toprule\noalign{}
\begin{minipage}[b]{\linewidth}\raggedright
Statistic
\end{minipage} & \begin{minipage}[b]{\linewidth}\raggedleft
Cohen's \emph{d} within each dataset (criterion)
\end{minipage} & \begin{minipage}[b]{\linewidth}\raggedleft
Real students' pooled \emph{SD}
\end{minipage} \\
\midrule\noalign{}
Kendall's \emph{W} across the six criteria & .414 & .341 \\
Spearman ρ of the group-difference and dispersion scores & .62 & −.33 \\
Group-difference scores, range & −2.48 to −0.28 & −0.54 to 0.66 \\
LLMs below the null floor on group differences & 23 & 11 \\
LLMs in the bottom third under all three composites & 6 & 5 \\
\bottomrule\noalign{}
\end{tabular}
\par}

\emph{Note.} Kendall's \emph{W} = .414 (χ²{[}22{]} = 54.6, \emph{p}
\textless{} .001); \emph{W} = .358 without distinguishability. Panel B
replaces the group-difference criterion by its version on the real
students' scale (Table~S7.1), whose denominators do not shrink with
compressed simulated \emph{SD}s, and recomputes the agreement and the
composites. The two group-difference scores correlated .32 across the
LLMs, and the rankings by the three composites correlated .99 (mean
score), .84 (floored mean), and .94 (mean rank) with those of Table~7.
The LLMs in the bottom third under all three composites were Claude
Haiku 4.5, Claude Haiku 5.5, Gemma 3 27B, Gemma 4 31B, Llama 3.3 70B,
and Qwen4 35B-A3B with Cohen's \emph{d} within each dataset, and Claude
Haiku 4.5, Gemma 3 27B, Gemma 4 31B, Llama 3.3 70B, and Qwen4 35B-A3B on
the real students' scale.

}

\portraittablehere{\small}{

\textbf{Table~S7.6}

\emph{Split-Half Dependability of the Criterion Scores}

{\centering
\begin{tabular}{@{}
  >{\raggedright\arraybackslash}p{(\linewidth - 6\tabcolsep) * \real{0.3436}}
  >{\raggedleft\arraybackslash}p{(\linewidth - 6\tabcolsep) * \real{0.1586}}
  >{\raggedleft\arraybackslash}p{(\linewidth - 6\tabcolsep) * \real{0.1586}}
  >{\raggedleft\arraybackslash}p{(\linewidth - 6\tabcolsep) * \real{0.3392}}@{}}
\toprule\noalign{}
\begin{minipage}[b]{\linewidth}\raggedright
Criterion
\end{minipage} & \begin{minipage}[b]{\linewidth}\raggedleft
\emph{r} between halves
\end{minipage} & \begin{minipage}[b]{\linewidth}\raggedleft
ρ between halves
\end{minipage} & \begin{minipage}[b]{\linewidth}\raggedleft
Spearman--Brown
\end{minipage} \\
\midrule\noalign{}
Marginal & 1.000 & .996 & 1.000 \\
Dispersion & .999 & .995 & .999 \\
Correlational & .997 & .998 & .998 \\
Structural & .971 & .964 & .985 \\
Group differences & .976 & .974 & .988 \\
Distinguishability & .996 & .856 & .998 \\
Mean score & .998 & .989 & .999 \\
Floored mean & .996 & .994 & .998 \\
\bottomrule\noalign{}
\end{tabular}
\par}

\emph{Note.} Scores computed separately from replicates 1--10 and 11--20
of every profile, correlated across the 23 LLMs (\emph{r} = Pearson; ρ =
Spearman).

}

\portraittablehere{\small}{

\textbf{Table~S7.7}

\emph{Variance Shares of the Item-Level Discrepancies}

{\centering
\begin{tabular}{@{}
  >{\raggedright\arraybackslash}p{(\linewidth - 6\tabcolsep) * \real{0.6168}}
  >{\raggedleft\arraybackslash}p{(\linewidth - 6\tabcolsep) * \real{0.1317}}
  >{\raggedleft\arraybackslash}p{(\linewidth - 6\tabcolsep) * \real{0.1198}}
  >{\raggedleft\arraybackslash}p{(\linewidth - 6\tabcolsep) * \real{0.1317}}@{}}
\toprule\noalign{}
\begin{minipage}[b]{\linewidth}\raggedright
Discrepancy
\end{minipage} & \begin{minipage}[b]{\linewidth}\raggedleft
LLM (\%)
\end{minipage} & \begin{minipage}[b]{\linewidth}\raggedleft
Item (\%)
\end{minipage} & \begin{minipage}[b]{\linewidth}\raggedleft
LLM × item (\%)
\end{minipage} \\
\midrule\noalign{}
\textbar SMD\textbar{} & 43.8 & 12.0 & 44.2 \\
TVD & 35.9 & 25.1 & 39.1 \\
\textbar log \emph{SD} ratio\textbar{} & 78.8 & 4.0 & 17.2 \\
Item correlation RMSD & 55.8 & 2.9 & 41.3 \\
\bottomrule\noalign{}
\end{tabular}
\par}

\emph{Note.} REML variance components of each 23 × 24 LLM-by-item
discrepancy matrix (Tables~S7.8 to S7.11), as percentages of their sum;
with one value per LLM and item, the LLM × item component includes the
residual.

}

\widetablehere{\scriptsize\setlength{\tabcolsep}{3pt}}{

\textbf{Table~S7.8}

\emph{Item-Level Discrepancies From Real Students: Absolute Standardized
Mean Difference}

{\centering
\begin{tabular}{@{}
  >{\raggedright\arraybackslash}p{(\linewidth - 48\tabcolsep) * \real{0.1872}}
  >{\raggedleft\arraybackslash}p{(\linewidth - 48\tabcolsep) * \real{0.0339}}
  >{\raggedleft\arraybackslash}p{(\linewidth - 48\tabcolsep) * \real{0.0339}}
  >{\raggedleft\arraybackslash}p{(\linewidth - 48\tabcolsep) * \real{0.0339}}
  >{\raggedleft\arraybackslash}p{(\linewidth - 48\tabcolsep) * \real{0.0339}}
  >{\raggedleft\arraybackslash}p{(\linewidth - 48\tabcolsep) * \real{0.0339}}
  >{\raggedleft\arraybackslash}p{(\linewidth - 48\tabcolsep) * \real{0.0339}}
  >{\raggedleft\arraybackslash}p{(\linewidth - 48\tabcolsep) * \real{0.0339}}
  >{\raggedleft\arraybackslash}p{(\linewidth - 48\tabcolsep) * \real{0.0339}}
  >{\raggedleft\arraybackslash}p{(\linewidth - 48\tabcolsep) * \real{0.0339}}
  >{\raggedleft\arraybackslash}p{(\linewidth - 48\tabcolsep) * \real{0.0339}}
  >{\raggedleft\arraybackslash}p{(\linewidth - 48\tabcolsep) * \real{0.0339}}
  >{\raggedleft\arraybackslash}p{(\linewidth - 48\tabcolsep) * \real{0.0339}}
  >{\raggedleft\arraybackslash}p{(\linewidth - 48\tabcolsep) * \real{0.0339}}
  >{\raggedleft\arraybackslash}p{(\linewidth - 48\tabcolsep) * \real{0.0339}}
  >{\raggedleft\arraybackslash}p{(\linewidth - 48\tabcolsep) * \real{0.0339}}
  >{\raggedleft\arraybackslash}p{(\linewidth - 48\tabcolsep) * \real{0.0339}}
  >{\raggedleft\arraybackslash}p{(\linewidth - 48\tabcolsep) * \real{0.0339}}
  >{\raggedleft\arraybackslash}p{(\linewidth - 48\tabcolsep) * \real{0.0339}}
  >{\raggedleft\arraybackslash}p{(\linewidth - 48\tabcolsep) * \real{0.0339}}
  >{\raggedleft\arraybackslash}p{(\linewidth - 48\tabcolsep) * \real{0.0339}}
  >{\raggedleft\arraybackslash}p{(\linewidth - 48\tabcolsep) * \real{0.0339}}
  >{\raggedleft\arraybackslash}p{(\linewidth - 48\tabcolsep) * \real{0.0339}}
  >{\raggedleft\arraybackslash}p{(\linewidth - 48\tabcolsep) * \real{0.0339}}
  >{\raggedleft\arraybackslash}p{(\linewidth - 48\tabcolsep) * \real{0.0339}}@{}}
\toprule\noalign{}
\begin{minipage}[b]{\linewidth}\raggedright
LLM
\end{minipage} & \begin{minipage}[b]{\linewidth}\raggedleft
AE1
\end{minipage} & \begin{minipage}[b]{\linewidth}\raggedleft
AE2
\end{minipage} & \begin{minipage}[b]{\linewidth}\raggedleft
AE3
\end{minipage} & \begin{minipage}[b]{\linewidth}\raggedleft
AE4
\end{minipage} & \begin{minipage}[b]{\linewidth}\raggedleft
AE5
\end{minipage} & \begin{minipage}[b]{\linewidth}\raggedleft
BC1
\end{minipage} & \begin{minipage}[b]{\linewidth}\raggedleft
BC2
\end{minipage} & \begin{minipage}[b]{\linewidth}\raggedleft
BC3
\end{minipage} & \begin{minipage}[b]{\linewidth}\raggedleft
BP1
\end{minipage} & \begin{minipage}[b]{\linewidth}\raggedleft
BP2
\end{minipage} & \begin{minipage}[b]{\linewidth}\raggedleft
BP3
\end{minipage} & \begin{minipage}[b]{\linewidth}\raggedleft
BP4
\end{minipage} & \begin{minipage}[b]{\linewidth}\raggedleft
BP5
\end{minipage} & \begin{minipage}[b]{\linewidth}\raggedleft
CE1
\end{minipage} & \begin{minipage}[b]{\linewidth}\raggedleft
CE2
\end{minipage} & \begin{minipage}[b]{\linewidth}\raggedleft
CE3
\end{minipage} & \begin{minipage}[b]{\linewidth}\raggedleft
CE4
\end{minipage} & \begin{minipage}[b]{\linewidth}\raggedleft
CE5
\end{minipage} & \begin{minipage}[b]{\linewidth}\raggedleft
CE6
\end{minipage} & \begin{minipage}[b]{\linewidth}\raggedleft
CE7
\end{minipage} & \begin{minipage}[b]{\linewidth}\raggedleft
CE8
\end{minipage} & \begin{minipage}[b]{\linewidth}\raggedleft
DE1
\end{minipage} & \begin{minipage}[b]{\linewidth}\raggedleft
DE2
\end{minipage} & \begin{minipage}[b]{\linewidth}\raggedleft
DE3
\end{minipage} \\
\end{tabular}
\par}

\emph{Note.} Absolute standardized mean difference between weighted
simulated and real item means.

}

\widetablehere{\scriptsize\setlength{\tabcolsep}{3pt}}{

\textbf{Table~S7.9}

\emph{Item-Level Discrepancies From Real Students: Total Variation
Distance}

{\centering
\begin{tabular}{@{}
  >{\raggedright\arraybackslash}p{(\linewidth - 48\tabcolsep) * \real{0.1872}}
  >{\raggedleft\arraybackslash}p{(\linewidth - 48\tabcolsep) * \real{0.0339}}
  >{\raggedleft\arraybackslash}p{(\linewidth - 48\tabcolsep) * \real{0.0339}}
  >{\raggedleft\arraybackslash}p{(\linewidth - 48\tabcolsep) * \real{0.0339}}
  >{\raggedleft\arraybackslash}p{(\linewidth - 48\tabcolsep) * \real{0.0339}}
  >{\raggedleft\arraybackslash}p{(\linewidth - 48\tabcolsep) * \real{0.0339}}
  >{\raggedleft\arraybackslash}p{(\linewidth - 48\tabcolsep) * \real{0.0339}}
  >{\raggedleft\arraybackslash}p{(\linewidth - 48\tabcolsep) * \real{0.0339}}
  >{\raggedleft\arraybackslash}p{(\linewidth - 48\tabcolsep) * \real{0.0339}}
  >{\raggedleft\arraybackslash}p{(\linewidth - 48\tabcolsep) * \real{0.0339}}
  >{\raggedleft\arraybackslash}p{(\linewidth - 48\tabcolsep) * \real{0.0339}}
  >{\raggedleft\arraybackslash}p{(\linewidth - 48\tabcolsep) * \real{0.0339}}
  >{\raggedleft\arraybackslash}p{(\linewidth - 48\tabcolsep) * \real{0.0339}}
  >{\raggedleft\arraybackslash}p{(\linewidth - 48\tabcolsep) * \real{0.0339}}
  >{\raggedleft\arraybackslash}p{(\linewidth - 48\tabcolsep) * \real{0.0339}}
  >{\raggedleft\arraybackslash}p{(\linewidth - 48\tabcolsep) * \real{0.0339}}
  >{\raggedleft\arraybackslash}p{(\linewidth - 48\tabcolsep) * \real{0.0339}}
  >{\raggedleft\arraybackslash}p{(\linewidth - 48\tabcolsep) * \real{0.0339}}
  >{\raggedleft\arraybackslash}p{(\linewidth - 48\tabcolsep) * \real{0.0339}}
  >{\raggedleft\arraybackslash}p{(\linewidth - 48\tabcolsep) * \real{0.0339}}
  >{\raggedleft\arraybackslash}p{(\linewidth - 48\tabcolsep) * \real{0.0339}}
  >{\raggedleft\arraybackslash}p{(\linewidth - 48\tabcolsep) * \real{0.0339}}
  >{\raggedleft\arraybackslash}p{(\linewidth - 48\tabcolsep) * \real{0.0339}}
  >{\raggedleft\arraybackslash}p{(\linewidth - 48\tabcolsep) * \real{0.0339}}
  >{\raggedleft\arraybackslash}p{(\linewidth - 48\tabcolsep) * \real{0.0339}}@{}}
\toprule\noalign{}
\begin{minipage}[b]{\linewidth}\raggedright
LLM
\end{minipage} & \begin{minipage}[b]{\linewidth}\raggedleft
AE1
\end{minipage} & \begin{minipage}[b]{\linewidth}\raggedleft
AE2
\end{minipage} & \begin{minipage}[b]{\linewidth}\raggedleft
AE3
\end{minipage} & \begin{minipage}[b]{\linewidth}\raggedleft
AE4
\end{minipage} & \begin{minipage}[b]{\linewidth}\raggedleft
AE5
\end{minipage} & \begin{minipage}[b]{\linewidth}\raggedleft
BC1
\end{minipage} & \begin{minipage}[b]{\linewidth}\raggedleft
BC2
\end{minipage} & \begin{minipage}[b]{\linewidth}\raggedleft
BC3
\end{minipage} & \begin{minipage}[b]{\linewidth}\raggedleft
BP1
\end{minipage} & \begin{minipage}[b]{\linewidth}\raggedleft
BP2
\end{minipage} & \begin{minipage}[b]{\linewidth}\raggedleft
BP3
\end{minipage} & \begin{minipage}[b]{\linewidth}\raggedleft
BP4
\end{minipage} & \begin{minipage}[b]{\linewidth}\raggedleft
BP5
\end{minipage} & \begin{minipage}[b]{\linewidth}\raggedleft
CE1
\end{minipage} & \begin{minipage}[b]{\linewidth}\raggedleft
CE2
\end{minipage} & \begin{minipage}[b]{\linewidth}\raggedleft
CE3
\end{minipage} & \begin{minipage}[b]{\linewidth}\raggedleft
CE4
\end{minipage} & \begin{minipage}[b]{\linewidth}\raggedleft
CE5
\end{minipage} & \begin{minipage}[b]{\linewidth}\raggedleft
CE6
\end{minipage} & \begin{minipage}[b]{\linewidth}\raggedleft
CE7
\end{minipage} & \begin{minipage}[b]{\linewidth}\raggedleft
CE8
\end{minipage} & \begin{minipage}[b]{\linewidth}\raggedleft
DE1
\end{minipage} & \begin{minipage}[b]{\linewidth}\raggedleft
DE2
\end{minipage} & \begin{minipage}[b]{\linewidth}\raggedleft
DE3
\end{minipage} \\
\end{tabular}
\par}

\emph{Note.} Total variation distance between weighted simulated and
real category distributions.

}

\widetablehere{\scriptsize\setlength{\tabcolsep}{3pt}}{

\textbf{Table~S7.10}

\emph{Item-Level Discrepancies From Real Students: Absolute Log Standard
Deviation Ratio}

{\centering
\begin{tabular}{@{}
  >{\raggedright\arraybackslash}p{(\linewidth - 48\tabcolsep) * \real{0.1872}}
  >{\raggedleft\arraybackslash}p{(\linewidth - 48\tabcolsep) * \real{0.0339}}
  >{\raggedleft\arraybackslash}p{(\linewidth - 48\tabcolsep) * \real{0.0339}}
  >{\raggedleft\arraybackslash}p{(\linewidth - 48\tabcolsep) * \real{0.0339}}
  >{\raggedleft\arraybackslash}p{(\linewidth - 48\tabcolsep) * \real{0.0339}}
  >{\raggedleft\arraybackslash}p{(\linewidth - 48\tabcolsep) * \real{0.0339}}
  >{\raggedleft\arraybackslash}p{(\linewidth - 48\tabcolsep) * \real{0.0339}}
  >{\raggedleft\arraybackslash}p{(\linewidth - 48\tabcolsep) * \real{0.0339}}
  >{\raggedleft\arraybackslash}p{(\linewidth - 48\tabcolsep) * \real{0.0339}}
  >{\raggedleft\arraybackslash}p{(\linewidth - 48\tabcolsep) * \real{0.0339}}
  >{\raggedleft\arraybackslash}p{(\linewidth - 48\tabcolsep) * \real{0.0339}}
  >{\raggedleft\arraybackslash}p{(\linewidth - 48\tabcolsep) * \real{0.0339}}
  >{\raggedleft\arraybackslash}p{(\linewidth - 48\tabcolsep) * \real{0.0339}}
  >{\raggedleft\arraybackslash}p{(\linewidth - 48\tabcolsep) * \real{0.0339}}
  >{\raggedleft\arraybackslash}p{(\linewidth - 48\tabcolsep) * \real{0.0339}}
  >{\raggedleft\arraybackslash}p{(\linewidth - 48\tabcolsep) * \real{0.0339}}
  >{\raggedleft\arraybackslash}p{(\linewidth - 48\tabcolsep) * \real{0.0339}}
  >{\raggedleft\arraybackslash}p{(\linewidth - 48\tabcolsep) * \real{0.0339}}
  >{\raggedleft\arraybackslash}p{(\linewidth - 48\tabcolsep) * \real{0.0339}}
  >{\raggedleft\arraybackslash}p{(\linewidth - 48\tabcolsep) * \real{0.0339}}
  >{\raggedleft\arraybackslash}p{(\linewidth - 48\tabcolsep) * \real{0.0339}}
  >{\raggedleft\arraybackslash}p{(\linewidth - 48\tabcolsep) * \real{0.0339}}
  >{\raggedleft\arraybackslash}p{(\linewidth - 48\tabcolsep) * \real{0.0339}}
  >{\raggedleft\arraybackslash}p{(\linewidth - 48\tabcolsep) * \real{0.0339}}
  >{\raggedleft\arraybackslash}p{(\linewidth - 48\tabcolsep) * \real{0.0339}}@{}}
\toprule\noalign{}
\begin{minipage}[b]{\linewidth}\raggedright
LLM
\end{minipage} & \begin{minipage}[b]{\linewidth}\raggedleft
AE1
\end{minipage} & \begin{minipage}[b]{\linewidth}\raggedleft
AE2
\end{minipage} & \begin{minipage}[b]{\linewidth}\raggedleft
AE3
\end{minipage} & \begin{minipage}[b]{\linewidth}\raggedleft
AE4
\end{minipage} & \begin{minipage}[b]{\linewidth}\raggedleft
AE5
\end{minipage} & \begin{minipage}[b]{\linewidth}\raggedleft
BC1
\end{minipage} & \begin{minipage}[b]{\linewidth}\raggedleft
BC2
\end{minipage} & \begin{minipage}[b]{\linewidth}\raggedleft
BC3
\end{minipage} & \begin{minipage}[b]{\linewidth}\raggedleft
BP1
\end{minipage} & \begin{minipage}[b]{\linewidth}\raggedleft
BP2
\end{minipage} & \begin{minipage}[b]{\linewidth}\raggedleft
BP3
\end{minipage} & \begin{minipage}[b]{\linewidth}\raggedleft
BP4
\end{minipage} & \begin{minipage}[b]{\linewidth}\raggedleft
BP5
\end{minipage} & \begin{minipage}[b]{\linewidth}\raggedleft
CE1
\end{minipage} & \begin{minipage}[b]{\linewidth}\raggedleft
CE2
\end{minipage} & \begin{minipage}[b]{\linewidth}\raggedleft
CE3
\end{minipage} & \begin{minipage}[b]{\linewidth}\raggedleft
CE4
\end{minipage} & \begin{minipage}[b]{\linewidth}\raggedleft
CE5
\end{minipage} & \begin{minipage}[b]{\linewidth}\raggedleft
CE6
\end{minipage} & \begin{minipage}[b]{\linewidth}\raggedleft
CE7
\end{minipage} & \begin{minipage}[b]{\linewidth}\raggedleft
CE8
\end{minipage} & \begin{minipage}[b]{\linewidth}\raggedleft
DE1
\end{minipage} & \begin{minipage}[b]{\linewidth}\raggedleft
DE2
\end{minipage} & \begin{minipage}[b]{\linewidth}\raggedleft
DE3
\end{minipage} \\
\end{tabular}
\par}

\emph{Note.} Absolute log ratio of the simulated to the real pooled item
\emph{SD} within the profiles of Grades 4--9 (the \emph{SD} of the
dispersion criterion).

}

\widetablehere{\scriptsize\setlength{\tabcolsep}{3pt}}{

\textbf{Table~S7.11}

\emph{Item-Level Discrepancies From Real Students: Item Correlation
RMSD}

{\centering
%
\par}

\emph{Note.} Root mean square difference between the simulated and real
correlations of the item with the other 23 items.

}

\end{document}